\documentclass[aps,prd,reprint,nofootinbib,amsmath,amssymb,longbibliography,floatfix,showkeys]{revtex4-2}
\usepackage[T1]{fontenc}
\usepackage{graphicx,microtype,xcolor,tikz}
\usetikzlibrary{arrows.meta,patterns}
\definecolor{sea}{HTML}{006D6A}
\definecolor{clay}{HTML}{AC461C}
\definecolor{vio}{HTML}{604593}
\definecolor{navy}{HTML}{17394B}
\definecolor{discblue}{HTML}{1A50AD}
\definecolor{discred}{HTML}{C1123B}
\usepackage[hidelinks]{hyperref}
\newcommand{\ii}{\mathrm{i}}
\newcommand{\dd}{\mathrm{d}}

\newcommand{\ctr}{\vec{x}_\perp}
\newcommand{\ord}{\mathcal{O}}
\newcommand{\prref}[4]{\href{https://doi.org/10.1103/PhysRev#1.#2.#3}{Phys.\ Rev.\ #1 \textbf{#2}, #3 (#4)}}
\newcommand{\paperkeywords}{Glasma, Color Glass Condensate, heavy-ion collisions, Yang--Mills fields, rapidity dependence}
\hypersetup{pdfkeywords={\paperkeywords}}
\hypersetup{pdfauthor={Guangyao Chen},pdftitle={The (3+1)-dimensional Glasma in collisions of longitudinally extended nuclei}}
\newcommand{\fourFSgrid}{%
\resizebox{\textwidth}{!}{%
\begin{tikzpicture}[x=1cm,y=.90cm,>=Latex,line cap=round,line join=round,
 every node/.style={inner sep=1.5pt},
 tick/.style={font=\small,text=quiet},
 vertex/.style={font=\small,fill=white,inner xsep=2.5pt,inner ysep=1.3pt,rounded corners=1.2pt},
 eqn/.style={font=\small,inner sep=.5pt}]
 \definecolor{quiet}{HTML}{465356}\def\X{7.16}\def\Y{2.57}
 \fill[clay!7] (-\X,0) rectangle (0,\Y);
 \fill[navy!5] (0,0) rectangle (\X,\Y);
 \fill[vio!6] (-\X,-\Y) rectangle (0,0);
 \fill[sea!7] (0,-\Y) rectangle (\X,0);
 \foreach \u in {-\X,0,\X} \draw[sea!83,line width=.8pt] (\u,-\Y)--(\u,\Y);
 \foreach \v in {-\Y,0,\Y} \draw[clay!83,line width=.8pt] (-\X,\v)--(\X,\v);
 \node[tick,left=5pt] at (-\X,\Y) {\(\xi^+=\delta^+\)};
 \node[tick,left=5pt] at (-\X,0) {\(\xi^+=0\)};
 \node[tick,left=5pt] at (-\X,-\Y) {\(\xi^+=-\delta^+\)};
 \node[tick,below=8pt] at (-\X,-\Y) {\(\xi^-=-\delta^-\)};
 \node[tick,below=8pt] at (0,-\Y) {\(\xi^-=0\)};
 \node[tick,below=8pt] at (\X,-\Y) {\(\xi^-=\delta^-\)};
 \foreach \pt in {(-\X,\Y),(0,\Y),(\X,\Y),(\X,0),(\X,-\Y)}
   \draw[draw=quiet,fill=white,line width=.78pt] \pt circle(2.1pt);
 \node[vertex,right=3.5pt,text=quiet] at (-\X,\Y) {\(P_{\kappa-1,\lambda+1}\)};
 \node[vertex,left=3.5pt,text=quiet] at (0,\Y) {\(P_{\kappa,\lambda+1}\)};
 \node[vertex,left=3.5pt,text=quiet] at (\X,\Y) {\(P_{\kappa+1,\lambda+1}\)};
 \node[vertex,left=3.5pt,text=quiet] at (\X,0) {\(P_{\kappa+1,\lambda}\)};
 \node[vertex,left=3.5pt,text=quiet] at (\X,-\Y) {\(P_{\kappa+1,\lambda-1}\)};
 \foreach \x/\y/\c in {-\X/0/clay,0/0/navy,-\X/-\Y/vio,0/-\Y/sea}
   \draw[fill=\c,draw=white,line width=.65pt] (\x,\y) circle(3.05pt);
   \node[vertex,fill=clay,text=white,right=4pt] at (-\X,0) {\(P_{\kappa-1,\lambda}\)};
   \node[vertex,fill=navy,text=white,left=4pt] at (0,0) {\(P_{\kappa\lambda}\)};
 \node[vertex,fill=vio,text=white,right=4pt] at (-\X,-\Y) {\(P_{\kappa-1,\lambda-1}\)};
 \node[vertex,fill=sea,text=white,left=4pt] at (0,-\Y) {\(P_{\kappa,\lambda-1}\)};
   \node[text=vio] at (-3.58,-.87) {\textbf{Diagonal}\quad \(\mathrm{FS}_{\kappa-1,\lambda-1}\)};
   \node[text=navy] at (3.95,1.72) {\textbf{Outgoing}\quad \(\mathrm{FS}_{\kappa\lambda}\)};
   \node[text=clay] at (-3.58,1.72) {\textbf{Left}\quad \(\mathrm{FS}_{\kappa-1,\lambda}\)};
   \node[text=sea] at (3.58,-.87) {\textbf{Below}\quad \(\mathrm{FS}_{\kappa,\lambda-1}\)};
   \node[eqn] at (-3.58,.92) {\((\xi^-+\delta^-)A^+_{\kappa-1,\lambda}+\xi^+ A^-_{\kappa-1,\lambda}=0\)};
   \node[eqn] at (3.58,.92) {\(\xi^- A^+_{\kappa\lambda}+\xi^+ A^-_{\kappa\lambda}=0\)};
   \node[eqn] at (-3.58,-1.68) {\((\xi^-+\delta^-)A^+_{\kappa-1,\lambda-1}\!+\!(\xi^++\delta^+)A^-_{\kappa-1,\lambda-1}\!=\!0\)};
   \node[eqn] at (3.58,-1.68) {\(\xi^- A^+_{\kappa,\lambda-1}+(\xi^++\delta^+)A^-_{\kappa,\lambda-1}=0\)};
\end{tikzpicture}}}

\begin{document}
\title{The \texorpdfstring{\((3+1)\)}{(3+1)}-dimensional Glasma\texorpdfstring{\\}{ }in collisions of longitudinally extended nuclei}
\author{Guangyao Chen}
\email{ychen3@ju.edu}
\affiliation{Department of Chemistry and Physics, Jacksonville University, Jacksonville, Florida 32211, USA}
\date{December 22, 2026}

\begin{abstract}
In high-energy nuclear collisions, the Glasma fields produced at first contact evolve as the nuclei pass through each other. In the Kovner, McLerran, and Weigert (KMW) model, each nucleus consists of a single infinitely thin sheet of color charge, so first and last contact coincide. The KMW solution is boost invariant, and its initial Glasma fields are purely longitudinal. We extend the KMW matching conditions to nuclei modeled as finite stacks of uniformly spaced sheets. Transverse electric and magnetic fields can then develop between first and last contact. The boundary data for the subsequent evolution retain the effects of earlier crossings in two ways. Matching at successive crossings and evolution between them fix the transverse gauge potential and longitudinal electric field at last contact. The two transverse field profiles inherited from earlier crossings, one just behind the last sheet of each nucleus, determine how these quantities continue to vary along the respective sheets. We generalize the Fries--Kapusta--Li proper-time expansion to a formal series in two independent light-cone coordinates. We solve the full nonlinear Yang--Mills equations recursively for the rapidity-dependent Glasma fields between crossings and inside the forward light cone of the last crossing. We make no expansion in the color source strength of either nucleus. In the dilute limit, we sum the series in closed form for each transverse Fourier mode of the longitudinal electric field. For a family of sources with two charged sheets per nucleus, we show analytically that finite longitudinal extent can break boost invariance about first contact. At fixed transverse position and proper time since first contact, the longitudinal electric energy density varies with spacetime rapidity. We establish this result in the dilute limit and, for strong fields, sufficiently soon after last contact. Within the Color Glass Condensate effective theory of QCD, our results lay the groundwork for deriving rapidity-dependent hydrodynamic initial conditions from the color currents of the incoming nuclei. Measurements of hadron rapidity distributions and longitudinal flow decorrelations could then probe the partonic structure of the colliding nuclei. Better knowledge of that structure could in turn constrain the hydrodynamic initial conditions and reduce uncertainties in extracting the transport properties of the quark--gluon plasma.
\end{abstract}
\maketitle

\section{Introduction}

A central goal of relativistic heavy-ion physics is to determine the transport properties of the quark--gluon plasma~\cite{BuszaReview}. In a noncentral collision, the pressure gradients are generally larger along the short axis of the nuclear overlap region than along its long axis. The resulting anisotropic expansion gives rise to elliptic flow of the final hadrons. Shear viscosity suppresses elliptic flow. The ratio of shear viscosity to entropy density that we infer from the measured elliptic flow therefore depends on the assumed eccentricity of the initial energy density distribution~\cite{LuzumRomatschke}.

Within a single collision, the energy density can vary along the beam direction, as can the eccentricity and orientation of its transverse profile~\cite{SchenkeSchlichting}. These variations affect both particle production and collective flow. Experiments at the Relativistic Heavy Ion Collider (RHIC) and the Large Hadron Collider (LHC) have measured a variety of observables sensitive to the longitudinal structure of heavy-ion collisions, including hadron rapidity and pseudorapidity distributions~\cite{BRAHMSRapidity,ALICEMultiplicity}, the \mbox{pseudorapidity} dependence of anisotropic flow~\cite{PHOBOSFlow,STARFlow,ALICEFlow}, and correlations of anisotropic flow between separated pseudorapidity intervals~\cite{PHENIXPlanes,CMSFlow,ATLASFlow}. In Pb+Pb collisions, these correlations weaken as the separation increases~\cite{CMSFlow,ATLASFlow}. For elliptic and triangular flow in Pb+Pb collisions at \(5.02~\mathrm{TeV}\) per nucleon pair, ATLAS estimated that variations in the flow magnitude and the event-plane orientation contribute comparably to this decorrelation~\cite{ATLASFlow}. To relate these observations to the structure of the colliding nuclei, we need to follow the three-dimensional expansion of the matter produced in each collision. At the onset of viscous hydrodynamics, we therefore need the energy--momentum tensor as a function of transverse position and spacetime rapidity for each event.

Bjorken~\cite{Bjorken} described the longitudinal expansion near midrapidity by assuming boost invariance. The energy density at a given proper time is then independent of spacetime rapidity. In \((3+1)\)-dimensional hydrodynamics, one can prescribe the dependence of the initial energy density on spacetime rapidity. Schenke, Jeon, and Gale~\cite{MUSIC}, for example, multiplied the transverse energy density profile by a function of spacetime rapidity consisting of a central plateau and two Gaussian tails. They adjusted the widths of the plateau and the tails to experimental data. This prescription allows the energy density to vary with spacetime rapidity while leaving the eccentricity and orientation of its transverse profile unchanged. This fit leaves open how the initial rapidity profile is related to the partonic structure of the colliding nuclei. Predicting the full three-dimensional energy--momentum tensor from QCD requires us to determine how the colliding nuclei deposit energy and momentum and how the produced matter evolves before hydrodynamics applies.

To calculate the energy--momentum tensor at early times, we start from the distribution of color charge in each incoming nucleus. In the McLerran--Venugopalan model~\cite{MV}, fast partons in a large nucleus act as color sources for gluons carrying a small fraction \(x\) of a nucleon's longitudinal momentum. The large occupation numbers of these gluons allow us to describe them by a classical field. This separation of sources and fields underlies the Color Glass Condensate effective theory of QCD~\cite{ILM,GelisReview}.

\looseness=-1 In the Color Glass Condensate, we specify the color currents of the incoming nuclei, including their longitudinal structure. The classical Yang--Mills equations then determine the spacetime rapidity dependence of the energy density produced in the collision. By following the subsequent evolution of the produced matter, we can therefore use measurements of hadron rapidity distributions and longitudinal flow decorrelations to probe the partonic structure of the colliding nuclei. Conversely, a better understanding of the partonic structure of nuclei can help constrain the initial conditions for viscous hydrodynamics. This would reduce one of the largest sources of systematic uncertainty in extracting the transport properties of the quark--gluon plasma from measurements of collective flow~\cite{LuzumRomatschke,JiaNuclearStructure}.

Kovner, McLerran, and Weigert (KMW)~\cite{KMW} modeled each nucleus as a single sheet of color charge moving at the speed of light. By matching the Yang--Mills fields across the two sheets, they determined the initial conditions for the gluon fields produced in the collision, now known as the Glasma. The resulting solution is boost invariant. The initial electric and magnetic fields are purely longitudinal~\mbox{\cite{LappiMcLerran,FKL}}.

In the original impact-parameter-dependent Glasma model (IP-Glasma)~\cite{IPGlasma}, fluctuations in the nucleon positions and color charges lead to event-by-event fluctuations in the transverse energy density profile. Within each event, however, this profile is independent of spacetime rapidity at fixed proper time. Gale \emph{et al.}~\cite{GlasmaHydro} evolved the Glasma fields using the classical Yang--Mills equations. From the resulting energy--momentum tensor they extracted the local energy density and flow velocity. They used these quantities to initialize viscous hydrodynamics and calculate the flow harmonics at RHIC and the LHC.

Even when the Glasma is boost invariant, its initial conditions can depend on the longitudinal ordering of the color charges in each nucleus. To see why, consider a high-energy quark traversing a nucleus at a fixed transverse position. Each successive slice of the nucleus rotates the quark's color state. These color rotations need not commute~\cite{ILM,WeigertReview}. Their ordered product defines the Wilson line that enters the KMW initial conditions~\cite{LappiWilson,IPGlasma}. If we keep the color rotations and their order fixed, we can bring the slices together into a single sheet without changing the Wilson line or the KMW initial conditions.

One source of rapidity dependence is the quantum evolution of the gluon distributions in the incoming nuclei toward smaller \(x\). We take the direction of motion of nucleus~1 as the positive \(z\) direction. At midrapidity, gluon production probes the same momentum fraction \(x\) in both nuclei. At fixed transverse momentum, increasing the gluon rapidity probes larger \(x\) in nucleus~1 and smaller \(x\) in nucleus~2. Schenke and Schlichting~\cite{SchenkeSchlichting} used the small-\(x\) evolution of the Wilson lines to model the dependence of the initial Glasma fields on spacetime rapidity. Away from midrapidity they evolved the Wilson lines of the two nuclei over different rapidity intervals. They then solved the classical Yang--Mills equations independently at each spacetime rapidity to determine the subsequent time evolution. McDonald, Jeon, and Gale~\cite{MJG} subsequently solved the \((3+1)\)-dimensional Yang--Mills equations, retaining the coupling between the Glasma fields at different spacetime rapidities.

A second source of rapidity dependence is the finite longitudinal extent of the nuclei. It affects the gluon distributions in the incoming nuclei and, at fixed beam energy, sets the nuclear passage time. The Glasma fields can evolve during this interval from first to last contact. Lam and Mahlon~\cite{LamMahlon} extended the McLerran--Venugopalan model to describe gluons carrying a sufficiently large momentum fraction \(x\) to resolve the longitudinal distribution of color charge in a nucleus. \"Oz\"onder and Fries~\cite{OzonderFries} used the resulting \(x\)-dependent gluon distributions to estimate the rapidity profile of the initial energy density. They retained the expression for the energy density derived for a boost-invariant collision, which treats the interaction as instantaneous. To justify this approximation, they compared the passage time with the characteristic time \(1/Q_s\) for the gluon fields to evolve, where \(Q_s\) is the saturation momentum. Taking the nuclear radius \(R_A\) as the rest-frame length of each nucleus, they argued that the passage time \(R_A/\gamma\) is shorter than \(1/Q_s\) at sufficiently high beam Lorentz factor \(\gamma\).

Real-time lattice simulations solve the classical Yang--Mills equations as the two nuclei pass through each other~\cite{GIM,IM,SS,MH}. These calculations show that the finite longitudinal extent of the nuclei alone can produce a Glasma energy density that varies with spacetime rapidity. In the dilute limit, Ipp \emph{et al.}~\cite{IMSS,dilute} obtained analytic expressions for the Glasma fields in the charge-free region between the receding nuclei. In this approximation, the produced fields are linear in the color charge density of each nucleus.

Our aim is to determine analytically what replaces the KMW initial conditions when strong fields evolve during nuclear passage. To isolate the effect of finite passage time, we prescribe the incoming color sources without including their quantum evolution toward smaller~\(x\). We use this analysis to test boost invariance by varying \mbox{spacetime rapidity} at fixed proper time and \mbox{transverse position.} We measure both proper time and \mbox{spacetime rapidity} from first contact, about which the KMW solution is \mbox{boost invariant.}

Whether the Glasma fields change appreciably during nuclear passage depends on how the passage time compares with their characteristic evolution time. For head-on Au+Au collisions at a center-of-mass energy per nucleon pair of \(\sqrt{s_{NN}}=200~\mathrm{GeV}\), we estimate a passage time of \(2R/\gamma\simeq0.12~\mathrm{fm}/c\) by taking the rest-frame length of each nucleus to be twice its half-density radius \(R\) (Sec.~\ref{sec:geometry}). This interval is short compared with typical hydrodynamic starting times of \(0.4\)--\(1.0~\mathrm{fm}/c\) at RHIC~\cite{BuszaReview}. Consider, however, a mode of the longitudinal electric field with transverse momentum \(k_\perp=2~\mathrm{GeV}\), of order \(Q_s\) at RHIC~\cite{OzonderFries}. In the dilute limit, this mode evolves on a time scale \(1/k_\perp\simeq0.10~\mathrm{fm}/c\), comparable to the passage time. In Sec.~\ref{sec:diluteresum} we follow the contribution to this mode produced at first contact. By last contact its amplitude has decreased by \(33.6\%\) in this Au+Au example. In Pb+Pb collisions at \(\sqrt{s_{NN}}=5.02~\mathrm{TeV}\), the shorter passage time gives a decrease of only \(0.06\%\) at the same \(k_\perp\). When we compare the field of the separated sheets with the dilute KMW field at the same spacetime point, the contribution from the two leading sheets cancels because it evolves from first contact in both calculations (Sec.~\ref{sec:diluteresum}).

In earlier work we used the proper-time expansion of Fries, Kapusta, and Li~\cite{FKL} to calculate the energy--momentum tensor and early transverse energy flow of the boost-invariant Glasma~\cite{ChenFlow,CFKL}. In the KMW geometry used in those calculations, first and last contact coincide. The initial electric and magnetic fields are purely longitudinal. Their transverse covariant gradients generate transverse electric and magnetic fields as the Glasma evolves. For nuclei of finite longitudinal extent, this evolution begins while the nuclei still overlap. The Glasma can therefore already carry transverse fields at last contact. Here we generalize the KMW initial conditions to include this evolution without expanding in the source strengths.

To follow the Glasma fields from first to last contact, we model each nucleus as \(N\) uniformly spaced sheets of color charge moving at the speed of light. Each sheet represents one longitudinal slice of the nucleus and carries a covariantly conserved color current. A crossing occurs when a sheet of one nucleus meets a sheet of the other. At first contact we apply the KMW initial conditions to the two leading sheets. At subsequent crossings we must also account for the evolution of the fields produced at earlier crossings. The partial Wilson line through a given sheet is the ordered product of the color rotations induced by that sheet and all preceding sheets. At fixed \(N\) and fixed partial Wilson lines, changing the sheet spacings leaves the color rotation induced by each sheet unchanged. It changes the time available for the Glasma fields to evolve between crossings.

\begin{figure*}[t]
\centering
\begin{tikzpicture}[x=1cm,y=1cm,>=Latex,font=\small,text=navy,line cap=round,
 event/.style={fill=navy,text=white,rounded corners=2pt,font=\sffamily\footnotesize\bfseries,inner sep=2.6pt},
 pt/.style={fill=vio,text=white,circle,inner sep=1.4pt,font=\sffamily\footnotesize\bfseries}]
\begin{scope}
\node at(0,5.98){\textbf{(a)}\quad Laboratory coordinates};
\begin{scope}\clip(-3.42,-.54)rectangle(3.42,5.50);
\fill[sea!8](0,0)--(-1.38,1.38)--(0,2.76)--(1.38,1.38)--cycle;
\fill[vio!7](0,2.76)--(-3,5.76)--(3,5.76)--cycle;
\fill[vio!18](0,2.76)--(-1.65,4.41)--(-.65,5.41)--(1,3.76)--cycle;
\draw[sea,line width=1.1pt,->](-.5,-.5)--(3.33,3.33);
\draw[clay,line width=1.1pt,->](.5,-.5)--(-3.33,3.33);
\draw[sea,line width=1.1pt,->](-3.22,-.46)--(2.67,5.43);
\draw[clay,line width=1.1pt,->](3.22,-.46)--(-2.67,5.43);
\end{scope}
\foreach \x/\y/\col/\idx in {-3.33/3.33/clay/1,-2.67/5.43/clay/2,2.67/5.43/sea/2,3.33/3.33/sea/1}{
  \node[above=3pt,inner sep=0pt,text=\col] at (\x,\y) {\(\boldsymbol{\idx}\)};
}
\draw[->](-3.56,-.61)--(3.59,-.61)node[right]{$z$};
\draw[->](-3.56,-.61)--(-3.56,5.65)node[above]{$t$};
\draw[navy] (0,-.65)--(0,-.57) node[below=1pt] {\scriptsize $0$};
\draw[navy] (-3.60,0)--(-3.52,0) node[left=2pt] {\scriptsize $0$};
\draw[navy] (-3.60,2.76)--(-3.52,2.76);
\node[left=1pt,font=\scriptsize] at (-3.60,2.76) {\(L_0/\gamma\)};
\draw[vio,dashed,thick](-1.65,4.41)--(-.65,5.41)--(1,3.76);
\draw[sea,line width=2.3pt](0,2.76)--(1,3.76);
\draw[clay,line width=2.3pt](0,2.76)--(-1.65,4.41);
\foreach \x/\y/\t in {0/0/11,-1.38/1.38/21,1.38/1.38/12,0/2.76/22}{\node[event]at(\x,\y){\(P_{\t}\)};}
\node[pt]at(-.65,5.41){P};\node[pt,fill=sea]at(1,3.76){A};\node[pt,fill=clay]at(-1.65,4.41){B};
\node at(0,1.38){Region~\((1,1)\)};\node at(-1.63,2.91){Region~\((2,1)\)};\node at(1.63,2.91){Region~\((1,2)\)};
\node at(1.23,5.12){Region~\((2,2)\)};
\end{scope}
\begin{scope}[shift={(5.58,.11)}]
\node at(2.65,5.87){\textbf{(b)}\quad Light-cone coordinates};
\fill[sea!8](0,0) rectangle(2.37,2.37);
\fill[vio!7](2.37,2.37)rectangle(5.98,5.34);
\fill[vio!18](2.37,2.37)rectangle(5.204,4.087);
\foreach \q in {0,2.37}{
\draw[sea,line width=1.1pt,->](\q,-.49)--(\q,5.4);
\draw[clay,line width=1.1pt,->](-.46,\q)--(6.08,\q);}
\draw[vio,dashed,thick](2.37,4.087)--(5.204,4.087)--(5.204,2.37);
\draw[sea,line width=2.3pt](2.37,2.37)--(2.37,4.087);
\draw[clay,line width=2.3pt](2.37,2.37)--(5.204,2.37);
\foreach \x/\y/\t in {0/0/11,2.37/0/21,0/2.37/12,2.37/2.37/22}{\node[event]at(\x,\y){\(P_{\t}\)};}
\node[pt]at(5.204,4.087){P};\node[pt,fill=sea]at(2.37,4.087){A};\node[pt,fill=clay]at(5.204,2.37){B};
\node at(1.185,1.185){Region~\((1,1)\)};\node at(4.15,1.18){Region~\((2,1)\)};\node at(1.185,3.74){Region~\((1,2)\)};
\node at(3.86,4.94){Region~\((2,2)\)};
\node[above]at(0,5.38){$x^+$};\node[right]at(6.08,0){$x^-$};
\node[below] at (2.37,-.50) {\(x_2^-\)};
\node[left] at (-.47,2.37) {\(x_2^+\)};
% A dimension arrow spans the two sheet positions at fixed conjugate coordinate.
\draw[<->,black!75,thin] (0,-.58)--(2.37,-.58)
  node[midway,below,inner sep=1.4pt] {\(\delta^-\)};
\draw[<->,black!75,thin] (-.57,0)--(-.57,2.37)
  node[midway,left,inner sep=1.4pt] {\(\delta^+\)};
\end{scope}
\end{tikzpicture}
\caption{The Glasma evolves between first contact at \(P_{11}\) and last contact at \(P_{22}\). Each nucleus consists of two sheets of color charge moving at the speed of light. In (a), 1 labels the leading sheet and 2 the rear sheet of each nucleus. Panels (a) and (b) show the same collision at a fixed transverse position \(\ctr\) in laboratory coordinates \((t,z)\) and light-cone coordinates \(x^\pm=(t\pm z)/\sqrt2\), respectively. In the symmetric collider frame of Sec.~\ref{sec:geometry}, the rest-frame separation \(L_0\) between the two sheets of each nucleus gives a passage time \(L_0/\gamma\) and light-cone spacings \(\delta^\pm=L_0/(\sqrt2\,\gamma)\) (double arrows). The two right-moving sheets of nucleus~1 (teal) follow \(x^-=0\) and \(x^-=x_2^-=\delta^-\). The two left-moving sheets of nucleus~2 (orange) follow \(x^+=0\) and \(x^+=x_2^+=\delta^+\). At \(P_{21}\), sheet~2 of nucleus~1 meets sheet~1 of nucleus~2. At fixed \(t\), \(x^-\) increases as \(z\) decreases. The simultaneous crossings \(P_{21}\) and \(P_{12}\) therefore appear in reverse order along the horizontal axis in (b). The two numbers in each region label count the sheets of nuclei~1 and~2, respectively, that have passed a given point in that region. Just before last contact at \(P_{22}\), region \((1,1)\) lies between the two incoming sheets, while regions \((2,1)\) and \((1,2)\) lie immediately behind the incoming sheets of nuclei~1 and~2, respectively. The observation point \(P\) lies in region \((2,2)\). The dashed lines \(P\mathsf{A}\) and \(P\mathsf{B}\) show the two branches of the past light cone of \(P\) at fixed \(\ctr\). They intersect sheet~2 of nucleus~1 at \(\mathsf{A}\) and sheet~2 of nucleus~2 at \(\mathsf{B}\), respectively. The darker purple shading marks the part of region \((2,2)\) inside this cone. The thick segments \(P_{22}\mathsf{A}\) and \(P_{22}\mathsf{B}\) carry the boundary profiles that enter the calculation at \(P\) [Eq.~\eqref{eq:lastvertex} and Fig.~\ref{fig:outgoing}]. The two transverse dimensions are suppressed in the figure. Boundary data at neighboring transverse coordinates can also influence the fields at \(P\), provided that the corresponding spacetime points lie on or inside its past light cone.}\label{fig:geometry}
\end{figure*}
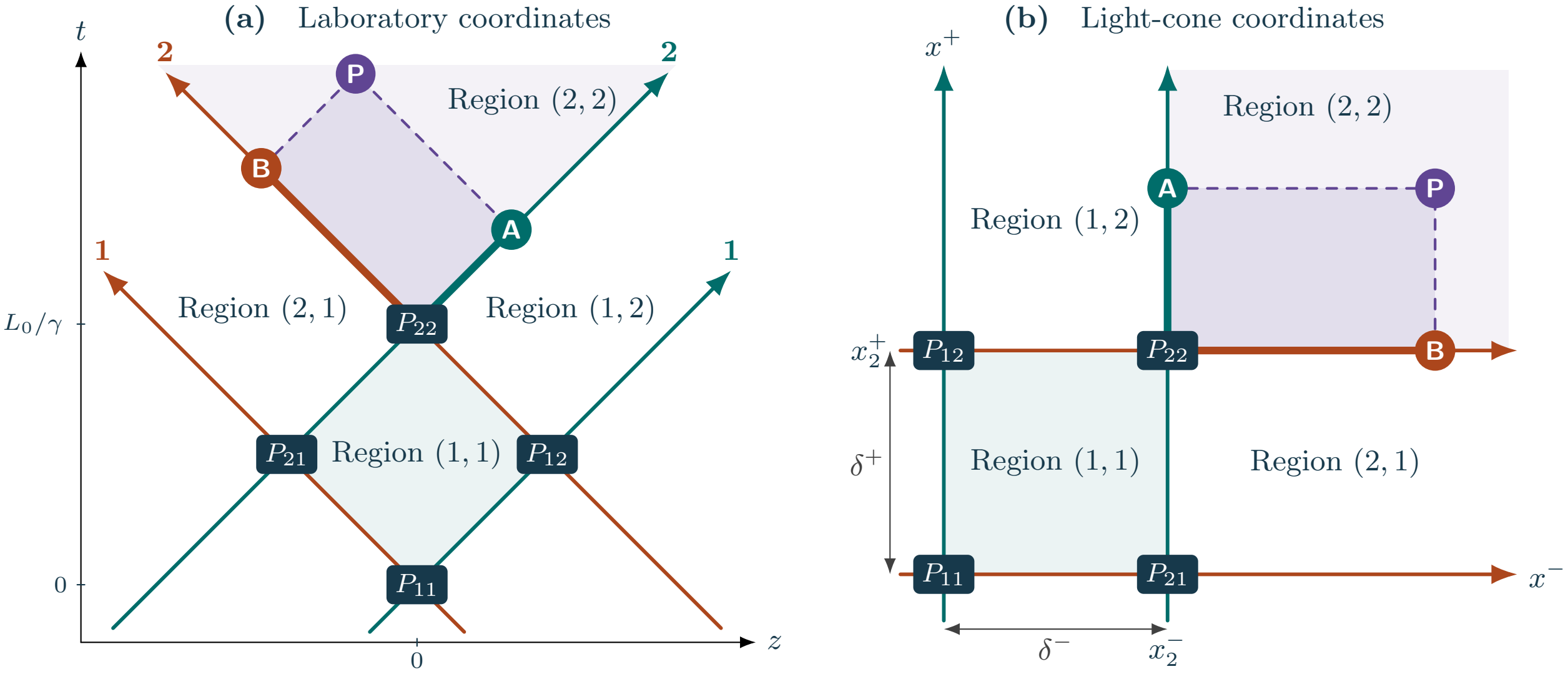

Since the color currents are confined to the sheets, each crossing marks the beginning of a new charge-free region of the Glasma [Fig.~\ref{fig:geometry}(a)]. We measure proper time and spacetime rapidity from that crossing. With this origin, the local Fock--Schwinger (FS) gauge sets the proper-time component of the gauge potential to zero. In this temporal gauge, the color covariant derivative with respect to local proper time reduces to an ordinary derivative. We choose the local FS gauge in this paper so that the same Yang--Mills equations in temporal gauge govern the evolution between crossings and after last contact (Sec.~\ref{sec:regionalym}).

In Fig.~\ref{fig:geometry}(a), each nucleus has two sheets. The two indices of a region count how many sheets of nuclei~1 and~2, respectively, have passed a given point. Just before last contact at \(P_{22}\), region \((1,1)\) lies between the incoming sheets. Regions \((2,1)\) and \((1,2)\) lie immediately behind the incoming sheets of nuclei~1 and~2, respectively. Since the fields can be discontinuous across either sheet, we need their limits from all three regions.

We derive the matching conditions in Sec.~\ref{sec:matching} and apply them at successive crossings in Sec.~\ref{sec:stack}. At \(P_{22}\) the three incident regions have different FS origins. Matching requires a single gauge for all three limits. We can choose any of the three FS gauges. We use Wilson lines along the incoming sheets to determine the gauge transformations that bring the limits from \((1,1)\) and \((1,2)\) into the FS gauge of region \((2,1)\) before matching.

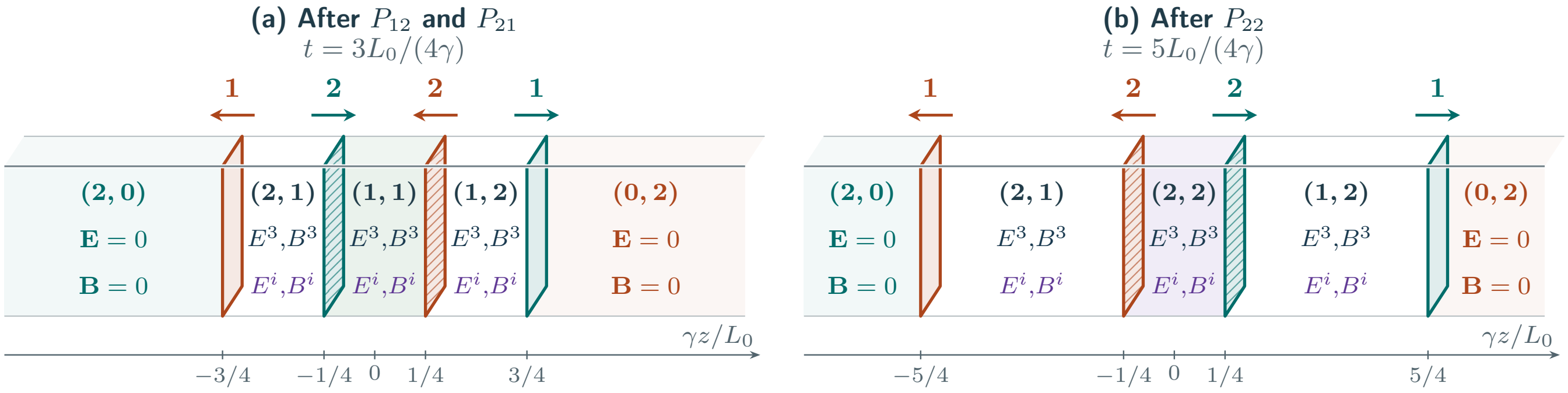
\begin{figure*}[t]
\centering
\definecolor{transverse}{HTML}{5E3693}
\definecolor{navy}{HTML}{18384E}
\definecolor{ink}{HTML}{203B48}
\definecolor{quiet}{HTML}{52646D}
\definecolor{past}{HTML}{EAF2EC}
\definecolor{future}{HTML}{F0ECF7}
\tikzset{
 motion/.style={-{Stealth[length=4pt,width=4pt]},line width=.9pt},
 axis/.style={-{Stealth[length=3.4pt]},draw=quiet,line width=.45pt},
 region/.style={font=\small,inner sep=0pt},
 heading/.style={font=\sffamily\bfseries,inner sep=0pt}}
% One plot unit is half the equal-time sheet separation. The front edge of each transverse plane
% is at its physical z. A fixed oblique projection represents transverse x.
\def\depth{.193}
\def\rise{.34}
\def\height{1.70}
\def\face{(0,0)--(\depth,\rise)--(\depth,\height+\rise)--(0,\height)--cycle}
\newcommand{\sheet}[3]{% longitudinal plot coordinate, nucleus, sheet index
  \begin{scope}[shift={(#1,0)}]
   \ifnum#2=1 \def\sheetcolor{sea}\def\direction{1}\else
              \def\sheetcolor{clay}\def\direction{-1}\fi
   \fill[\sheetcolor!12] \face;
   \ifnum#3=2
     \fill[pattern=north east lines,pattern color=\sheetcolor!63] \face;
   \fi
   \draw[draw=\sheetcolor,line width=1pt,line join=round] \face;
   \draw[motion,\sheetcolor] ({.5*\depth-.22*\direction},2.28)
                         -- ({.5*\depth+.22*\direction},2.28);
   \node[font=\small,text=\sheetcolor,inner sep=0pt] at ({.5*\depth},2.59)
        {\(\boldsymbol{#3}\)};
  \end{scope}}
\newcommand{\gapfields}[3]{% projected center and the two sheet counts
  \node[region,text=ink,font=\footnotesize] at (#1,1.39) {\(\boldsymbol{(#2,#3)}\)};
  \node[region,text=navy,font=\footnotesize,scale=.96] at (#1,.88) {\(E^3{,}B^3\)};
  \node[region,text=transverse,font=\footnotesize,scale=.96] at (#1,.35) {\(E^i{,}B^i\)};}
\newcommand{\exteriorfields}[4]{% both exterior regions have zero regular fields
  \node[region,text=#4,font=\footnotesize] at (#1,1.39) {\(\boldsymbol{(#2,#3)}\)};
  \node[region,text=#4,font=\footnotesize] at (#1,.88) {\(\mathbf E=0\)};
  \node[region,text=#4,font=\footnotesize] at (#1,.35) {\(\mathbf B=0\)};}
\newcommand{\slice}[3]{% time in units of L_0/gamma, sheet count in central gap, fill
  \pgfmathsetmacro{\rightlead}{2*(#1)}
  \pgfmathsetmacro{\righttrail}{\rightlead-2}
  \pgfmathsetmacro{\leftlead}{-\rightlead}
  \pgfmathsetmacro{\lefttrail}{-\righttrail}
  \pgfmathsetmacro{\inner}{abs(\righttrail)}
  % Outside the leading sheets, only one nucleus has passed.
  \fill[sea!5] (-3.65,0) rectangle (\leftlead,\height);
  \fill[clay!5] (\rightlead,0) rectangle (3.65,\height);
  \fill[sea!4] (-3.65,\height)--(\leftlead,\height)
    --(\leftlead+\depth,\height+\rise)--(-3.65+\depth,\height+\rise)--cycle;
  \fill[clay!4] (\rightlead,\height)--(3.65,\height)
    --(3.65+\depth,\height+\rise)--(\rightlead+\depth,\height+\rise)--cycle;
  \fill[#3] (-\inner,0) rectangle (\inner,\height);
  \fill[#3!75!white] (-\inner,\height)--(\inner,\height)
    --(\inner+\depth,\height+\rise)--(-\inner+\depth,\height+\rise)--cycle;
  \draw[quiet!45,line width=.35pt]
    (-3.65,0)--(3.65,0)
    ({-3.65+\depth},\height+\rise)--({3.65+\depth},\height+\rise);
  \sheet{\leftlead}{2}{1}
  \sheet{\rightlead}{1}{1}
  \sheet{\righttrail}{1}{2}
  \sheet{\lefttrail}{2}{2}
  % The front rim passes in front of every projected sheet, including the hatching.
  \draw[overlay,quiet!82,line width=.57pt,preaction={draw=white,line width=1.28pt}]
    (-3.65,\height)--(3.65,\height);
  % Center each field pair between the visible faces of adjacent sheets.
  \exteriorfields{{(-3.65+\leftlead)/2}}{2}{0}{sea}
  \exteriorfields{{(\rightlead+\depth+3.65)/2}}{0}{2}{clay}
  \gapfields{{(-\rightlead-\inner+\depth)/2}}{2}{1}
  \gapfields{{.5*\depth}}{#2}{#2}
  \gapfields{{(\rightlead+\inner+\depth)/2}}{1}{2}
  \draw[axis] (-3.65,-.44)--(3.80,-.44)
    node[above left,font=\footnotesize,text=quiet,inner sep=1.6pt] {\(\gamma z/L_0\)};
  \ifnum#2=1\relax\def\outertick{3/4}\else\def\outertick{5/4}\fi
  \foreach \z/\ticklabel in {-\rightlead/{-\outertick},-.5/{-1/4},0/{0},.5/{1/4},\rightlead/{\outertick}}{
    \draw[quiet,line width=.45pt] (\z,-.39)--(\z,-.49);
    \node[below,font=\scriptsize,text=quiet,inner sep=1.8pt] at (\z,-.49) {\(\ticklabel\)};
  }}
\begin{tikzpicture}[x=1.151cm,y=1cm,text=ink]
\begin{scope}
  \node[heading] at ({.5*\depth},3.35) {(a) After \(P_{12}\) and \(P_{21}\)};
  \node[font=\small,text=quiet] at ({.5*\depth},3.02) {\(t=3L_0/(4\gamma)\)};
  \slice{.75}{1}{past}
\end{scope}
\begin{scope}[xshift=9.07cm]
  \node[heading] at ({.5*\depth},3.35) {(b) After \(P_{22}\)};
  \node[font=\small,text=quiet] at ({.5*\depth},3.02) {\(t=5L_0/(4\gamma)\)};
  \slice{1.25}{2}{future}
\end{scope}

\end{tikzpicture}
\caption{The Glasma can have transverse fields at last contact because it evolves while the nuclei overlap. The snapshots show the collision in Fig.~\ref{fig:geometry} before and after \(P_{22}\). The arrows point right for nucleus~1 (teal) and left for nucleus~2 (orange). The numbers above the arrows label the sheets, and hatching marks sheet~2 of each nucleus. A pair such as \((2,1)\) labels a region. The regular fields shown here exclude the delta-function contributions on the sheets. At \(P_{11}\) they are purely longitudinal (\(E^3,B^3\)), as in the single-sheet KMW solution. Transverse covariant gradients of these longitudinal fields can generate transverse fields \(E^i,B^i\) (\(i=1,2\)). The purple labels in (a) indicate where these fields can develop in regions \((2,1)\), \((1,1)\) and \((1,2)\). The light-cone components \(F^{i+}\) and \(F^{i-}\) are different combinations of these transverse fields. At \(P_{22}\) we express the incident limits in the Fock--Schwinger (FS) gauge of region \((2,1)\), with origin at \(P_{21}\). Region \((2,2)\) in (b) then inherits \(F^{i+}\) from \((2,1)\) and \(F^{i-}\) from \((1,2)\) [Eq.~\eqref{eq:lastvertex}]. In regions \((2,0)\) and \((0,2)\), only one nucleus has passed. In the absence of incoming radiation, its gauge potential is a pure gauge, so \(\mathbf E=\mathbf B=0\).}\label{fig:planes}
\end{figure*}

At last contact we match the three incident field limits to determine the transverse gauge potential and the longitudinal electric field. The Glasma can also develop transverse electric and magnetic fields during nuclear passage (Fig.~\ref{fig:planes}). To evolve the Glasma beyond last contact, we need a different combination of these fields just behind each outgoing sheet. At fixed transverse position, each combination defines a profile along its sheet. The fields at \(P\) in Fig.~\ref{fig:geometry}(b), for example, depend on the full profiles along both thick segments. Together, the two values at last contact and the two profiles form the boundary data that generalize the KMW initial conditions [Eq.~\eqref{eq:lastvertex}]. The matched values include the changes accumulated during nuclear passage, and the profiles inherited from earlier crossings determine how the transverse gauge potential and longitudinal electric field vary along the outgoing sheets. We then take the sheet spacings to zero at fixed \(N\) and fixed partial Wilson lines. Under the uniform bounds on the fields and their derivatives specified in Appendix~\ref{app:profiles}, the two values approach their KMW limits and both profiles vanish uniformly on fixed finite segments of the outgoing sheets.

The proper time measured from a crossing vanishes on both outgoing sheets, yet the fields can vary along each sheet. In Sec.~\ref{sec:rec} we therefore expand the gauge potentials in the two independent light-cone displacements from the crossing. The boundary data and the source-free Yang--Mills equations determine the coefficients recursively. To our knowledge, this is the first analytical construction that follows the full nonlinear evolution of the rapidity-dependent Glasma fields through successive sheet crossings and beyond last contact. We make no expansion in the color source strength of either nucleus. In future work we will test the convergence of this formal series at finite sheet spacing.

Along the leading sheets we can integrate the Yang--Mills equations directly without assuming that the series converges (Sec.~\ref{sec:gaugerec}). In the local FS gauge, the transverse covariant gradients of the longitudinal fields are constant along each leading sheet between successive crossings. The transverse fields just behind that sheet therefore vary linearly with the elapsed laboratory time. In Fig.~\ref{fig:geometry}(a) this holds from first contact at \(P_{11}\) to \(P_{12}\) along the leading sheet of nucleus~1 and to \(P_{21}\) along that of nucleus~2. This result is exact at arbitrary source strength.

In Sec.~\ref{sec:forward} we regroup the light-cone series in powers of proper time at fixed spacetime rapidity, both measured from last contact. In the dilute limit we sum the series in closed form for each transverse Fourier mode of the longitudinal electric field. Each term in Eq.~\eqref{eq:dilutesum} comes from one sheet of each nucleus and evolves with the proper time measured from their crossing.

\begingroup\spaceskip=3.33pt plus 2.0pt minus 1.11pt The choice of time origin matters when testing longitudinal boost invariance. Two points at the same proper time measured from last contact can have different proper times measured from first contact (Sec.~\ref{sec:shift}). Even if the Glasma is boost invariant about first contact, a scalar observable can therefore vary with \mbox{spacetime rapidity} measured from last contact simply because it~evolves~with~time.\par\endgroup

We measure both the proper time \(\tau_{11}\) and the spacetime rapidity \(\eta_{11}\) from first contact at \(P_{11}\). We compare the longitudinal electric energy density at different values of \(\eta_{11}\) while holding \(\tau_{11}\) and transverse position fixed. Since the longitudinal electric energy density is gauge invariant and transforms as a scalar under longitudinal boosts, any dependence on \(\eta_{11}\) rules out boost invariance about \(P_{11}\).

\looseness=-1 In Secs.~\ref{sec:shift} and~\ref{sec:strongboost} we demonstrate this rapidity dependence analytically for a family of sources with two sheets per nucleus. All four sheets carry color charge. For our choice of sources, KMW matching gives a nonzero longitudinal electric field at first contact. In the dilute limit, the physical origin of the rapidity dependence is particularly transparent. Even at fixed \(\tau_{11}\), the proper time available for the field produced at \(P_{21}\) to evolve varies with \(\eta_{11}\). For the same family of sources, we establish the breaking of boost invariance just after last contact without expanding in the source strengths or assuming that the series converges between crossings. Thus the finite longitudinal extent of the nuclei alone can break boost invariance about first contact in both the dilute and strong-field regimes.

In this example, we specify the positions and color charge distributions of the sheets. The Yang--Mills equations then determine how the longitudinal electric energy density varies with spacetime rapidity. For an arbitrary number of sheets per nucleus, we extend the KMW matching conditions to successive crossings and evolve the strong fields between them. This procedure determines the boundary data on the forward light cone of last contact. From these data we obtain a formal series solution for the Glasma fields inside the forward light cone without prescribing their rapidity dependence. Our long-term goal is to calculate, event by event, the full \mbox{\((3+1)\)-dimensional} profile of the Glasma energy--momentum tensor in the Color Glass Condensate effective theory of QCD. After pre-equilibrium evolution, this tensor would provide the initial conditions for viscous hydrodynamics. Comparing the resulting predictions with measurements of hadron rapidity distributions and longitudinal flow decorrelations could help constrain both the transport properties of the quark--gluon plasma and the longitudinal distribution of color charge in the colliding nuclei.

\section{Longitudinal extent in the eikonal approximation}\label{sec:geometry}

The Glasma begins to evolve while the nuclei still overlap. We model each nucleus as a finite stack of \(N\) uniformly spaced sheets of color charge. We treat \(N\) as a model input. In principle, the choice of \(N\) should reflect both the longitudinal extent of each nucleus and the correlation length of its color charge density along the beam direction~\cite{IMSS,dilute}. We number the sheets in each nucleus from 1 at the front to \(N\) at the rear. The leading sheets meet at first contact and the rear sheets at last contact. The time between these two crossings in the laboratory frame is the nuclear passage time. After last contact, both nuclei have passed every point between the two rear sheets. We measure proper time \(\tau_{11}\) and spacetime rapidity \(\eta_{11}\) from first contact. For \(N\ge2\), a finite interval in \(\eta_{11}\) opens between the rear sheets once \(\tau_{11}\) exceeds its value at last contact. At fixed \(\tau_{11}\), this interval specifies where we can evolve the Glasma from the boundary data at last contact.

We set the laboratory time \(t\) and longitudinal position \(z\) to zero at first contact and use \(c=1\). Nucleus~1 moves along \(+z\) with speed \(\beta_1\), and nucleus~2 along \(-z\) with speed \(\beta_2\). Let \(L_{0,1}\) and \(L_{0,2}\) be the distances between sheets 1 and \(N\) in the respective nuclear rest frames. At equal laboratory time, these separations are \(L_{0,1}/\gamma_1\) and \(L_{0,2}/\gamma_2\), where \(\gamma_1=(1-\beta_1^2)^{-1/2}\) and \(\gamma_2=(1-\beta_2^2)^{-1/2}\) are the beam Lorentz factors. At \(t=0\), the rear sheet of nucleus~1 lies at negative \(z\) and that of nucleus~2 at positive \(z\). The two rear sheets therefore follow
\[
\begin{aligned}
 z&=\beta_1t-L_{0,1}/\gamma_1 &&\text{(nucleus 1)},\\
 z&=-\beta_2t+L_{0,2}/\gamma_2 &&\text{(nucleus 2)}.
\end{aligned}
\]

At leading eikonal order we set the sheet velocities to \(+1\) and \(-1\) while keeping the separations calculated at the actual beam speeds. In light-cone coordinates \(x^\pm=(t\pm z)/\sqrt{2}\), the leading sheets follow \(x^-=0\) and \(x^+=0\). For the eikonal trajectories of the rear sheets, the terms proportional to \(t\) cancel in \(t-z\) for nucleus~1 and in \(t+z\) for nucleus~2. The rear sheets therefore remain at fixed light-cone separations \(L^-\) and \(L^+\) from their respective leading sheets,
\[
 x^-=L^-=\frac{L_{0,1}}{\sqrt{2}\,\gamma_1},\qquad
 x^+=L^+=\frac{L_{0,2}}{\sqrt{2}\,\gamma_2}.
\]

The same cancellation holds for every sheet in each nucleus. Sheet \(\kappa\) of nucleus~1 follows \(x^-=x_\kappa^-\) and sheet \(\lambda\) of nucleus~2 follows \(x^+=x_\lambda^+\), with \(1\le\kappa,\lambda\le N\). We take these sheet positions to be independent of the transverse coordinate \(\ctr\). The two sheets meet at \(P_{\kappa\lambda}=(x_\kappa^-,x_\lambda^+)\). The leading sheets meet at \(P_{11}=(0,0)\), and the rear sheets have \(x_N^-=L^-\) and \(x_N^+=L^+\). For \(N\ge2\), we divide \(L^-\) and \(L^+\) into \(N-1\) equal gaps of size \(\delta^-\) and \(\delta^+\), respectively. Counting these gaps from the leading sheet of each nucleus gives
\[
 \delta^\pm=\frac{L^\pm}{N-1},\qquad
 x_\kappa^-=(\kappa-1)\delta^-,\quad x_\lambda^+=(\lambda-1)\delta^+ .
\]
The spacing \(\delta^-\) in nucleus~1 can differ from \(\delta^+\) in nucleus~2. We first spread the color current of each sheet over a layer of finite width. In the thin-sheet limit we take the layer widths to zero at fixed positive spacings \(\delta^\pm\) (Appendix~\ref{app:thin}). To study the KMW limit, we then take the spacings to zero at fixed \(N\) and fixed partial Wilson lines (Sec.~\ref{sec:finitesum}). In the single-sheet KMW model, \(N=1\) and first and last contact coincide at \(P_{11}\).

A spacetime point away from the sheets lies in region \((\kappa,\lambda)\) if exactly \(\kappa\) sheets of nucleus~1 and \(\lambda\) sheets of nucleus~2 have passed it. Each count ranges from 0 to \(N\). We call regions with either index zero exterior regions. For \(\kappa,\lambda\ge1\), the past vertex of the region is \(P_{\kappa\lambda}\). The next sheet of nucleus~1 bounds the region in \(x^-\), and the next sheet of nucleus~2 bounds it in \(x^+\). Once all \(N\) sheets of either nucleus have passed, the corresponding coordinate has no upper bound. For \(N=2\), Fig.~\ref{fig:geometry} shows all four crossings and Fig.~\ref{fig:planes} shows the fields before and after last contact. For example, region \((2,1)\) in Fig.~\ref{fig:geometry}(b) begins at \(P_{21}\). It lies behind both sheets of nucleus~1 and between the two sheets of nucleus~2, so \(x^->x_2^-\) and \(0<x^+<x_2^+\). For any \(N\ge2\), \(P_{22}=(\delta^-,\delta^+)\). It marks last contact only for \(N=2\).

For \(N\ge2\), the two rear sheets meet at \(P_{NN}=(L^-,L^+)\). The subscripts on \(\tau_{\kappa\lambda}\) and \(\eta_{\kappa\lambda}\) identify the crossing \(P_{\kappa\lambda}\) from which we measure proper time and spacetime rapidity. From \(t=(x^-+x^+)/\sqrt2\) and \(\tau_{11}^2=t^2-z^2=2x^+x^-\), we obtain the laboratory passage time and the proper time elapsed between first and last contact at fixed \(\ctr\), respectively,
\[
 t(P_{NN})=\frac{L^-+L^+}{\sqrt2},\qquad
 \tau_{11}(P_{NN})=\sqrt{2L^-L^+}.
\]
At fixed \(L^\pm\), increasing \(N\) shortens the laboratory time between successive crossings on each sheet while leaving \(t(P_{NN})\) and \(\tau_{11}(P_{NN})\) unchanged. For identical nuclei in the symmetric collider frame we set \(L_{0,1}=L_{0,2}=L_0\), \(\beta_1=\beta_2=\beta\) and \(\gamma_1=\gamma_2=\gamma\). First and last contact occur at \(z=0\), so the laboratory passage time is \(t_{\rm pass}=\tau_{11}(P_{NN})=L_0/\gamma\).

Equating the positions of the two rear sheets at finite beam speed gives \(t_{\rm pass}^{(\beta)}=L_0/(\gamma\beta)\). At the same Lorentz-contracted separation, this passage time exceeds the eikonal value by a fraction \(1/\beta-1\simeq1/(2\gamma^2)\). With \(\gamma\simeq\sqrt{s_{NN}}/(2m_N)\) and nucleon mass \(m_N=0.939~\mathrm{GeV}\), this correction is only \(0.0044\%\) for RHIC Au+Au collisions at \(\sqrt{s_{NN}}=200~\mathrm{GeV}\) and is even smaller at the LHC. We therefore use the eikonal passage time in the following estimates.

For head-on collisions we place sheets 1 and \(N\) of each nucleus at opposite half-density points on the beam axis. This gives a rest-frame length \(L_0\simeq2R\), where \(R\) is the nuclear half-density radius. We use this separation at every \(\ctr\). To set this length, we use the conventional half-density radii of smooth, spherical Woods--Saxon profiles, \(R_{\rm Au}=6.38~\mathrm{fm}\) and \(R_{\rm Pb}=6.62~\mathrm{fm}\) (Table~1 of Ref.~\cite{ShouGeometry}). We obtain \(t_{\rm pass}\simeq0.12~\mathrm{fm}/c\) for Au+Au at \(200~\mathrm{GeV}\). For Pb+Pb the corresponding times are \(5.0\times10^{-3}~\mathrm{fm}/c\) at \(5.02~\mathrm{TeV}\) and \(4.6\times10^{-3}~\mathrm{fm}/c\) at \(5.36~\mathrm{TeV}\).

For the same gold profile with surface diffuseness \(0.535~\mathrm{fm}\), the density falls to \(5\%\) of its central value at radius \(r\simeq8.0~\mathrm{fm}\). When we place sheets 1 and \(N\) at this radius, \(L_0\simeq16~\mathrm{fm}\) and the passage time at \(200~\mathrm{GeV}\) increases from \(0.12\) to \(0.15~\mathrm{fm}/c\). This increase of about \(25\%\) is much larger than the \(0.0044\%\) correction from the finite beam speed.

The positions of the rear sheets also determine the range of spacetime rapidities at which both nuclei have passed the observation point. This point lies in region \((N,N)\) if \(x^->L^-\) and \(x^+>L^+\). At fixed \(\tau_{11}=\sqrt{2x^+x^-}\) we write \(x^\pm=\tau_{11}e^{\pm\eta_{11}}/\sqrt2\), where \(\eta_{11}=\tfrac12\ln(x^+/x^-)\). Substitution in the two inequalities gives
\[
 \ln\frac{\sqrt2\,L^+}{\tau_{11}}<\eta_{11}
     <\ln\frac{\tau_{11}}{\sqrt2\,L^-}
\]
for \(L^-,L^+>0\). Sheet \(N\) of nucleus~2 determines the lower rapidity limit, and sheet \(N\) of nucleus~1 determines the upper limit. Beyond either limit, one rear sheet has yet to reach the observation point, so we cannot evolve the Glasma there from the boundary data at last contact. The interval opens when \(\tau_{11}>\tau_{11}(P_{NN})\). In the symmetric frame, \(L^-=L^+=t_{\rm pass}/\sqrt2\), so \(|\eta_{11}|<\ln(\tau_{11}/t_{\rm pass})\). At fixed \(\tau_{11}\), a shorter passage time gives a wider interval.

For illustration, we take \(\tau_{11}=0.8~\mathrm{fm}/c\), the default hydrodynamic starting time used by Gale \emph{et al.}~\cite{GaleHybrid} following pre-equilibrium kinetic evolution. For Au+Au at \(200~\mathrm{GeV}\), the upper limit on \(|\eta_{11}|\) decreases from about \(1.9\) to \(1.7\) when we move sheets 1 and \(N\) from the half-density radius to the \(5\%\)-density radius. For Pb+Pb at the same \(\tau_{11}\), placing sheets 1 and \(N\) at the half-density radius gives upper limits of about \(5.1\) at \(\sqrt{s_{NN}}=5.02~\mathrm{TeV}\) and \(5.2\) at \(5.36~\mathrm{TeV}\).

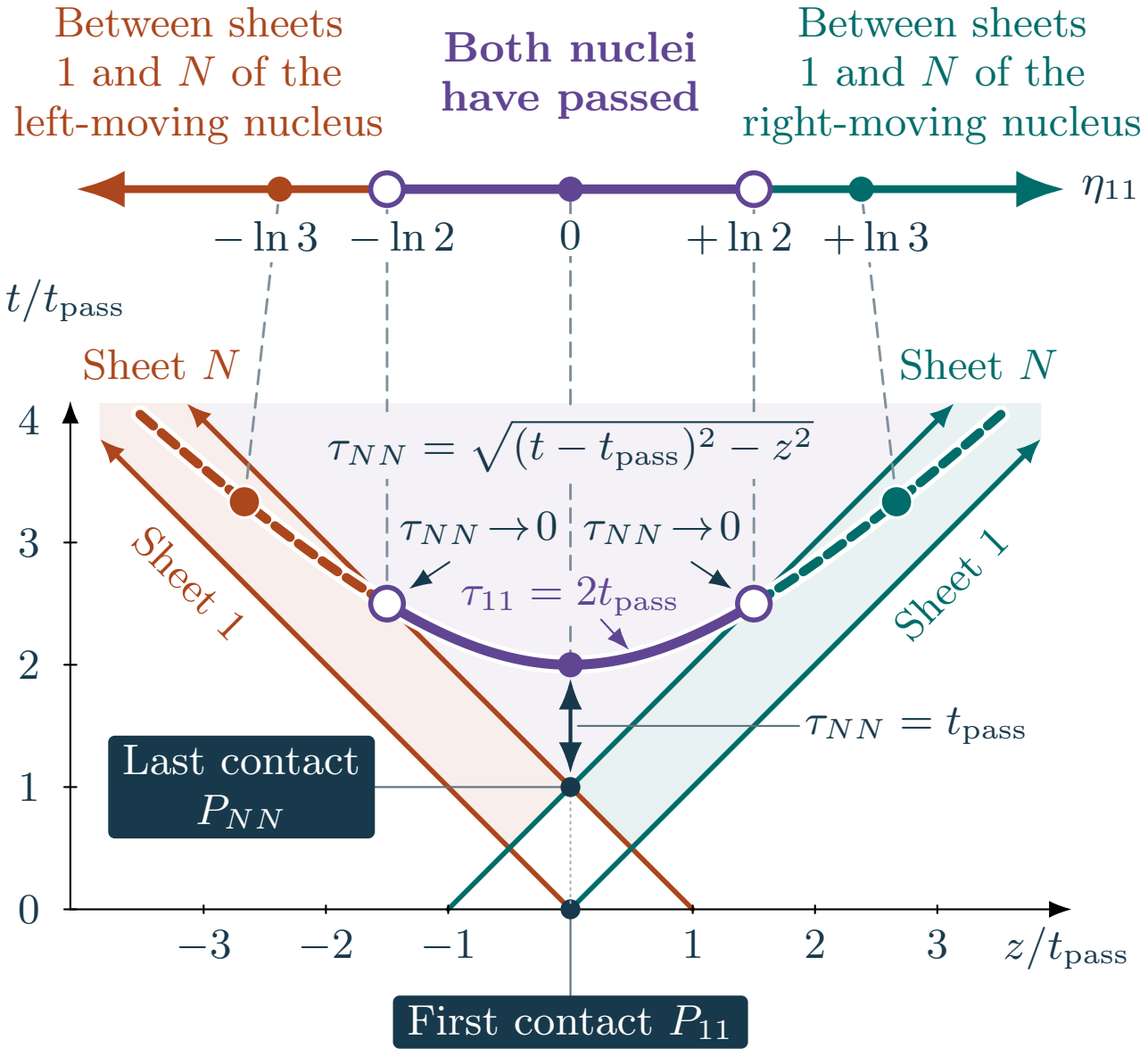
\begin{figure}[t]
\centering
\begin{tikzpicture}[x=25.8pt,y=25.8pt,>=Latex,line cap=round,line join=round,
  every node/.style={inner sep=1.5pt},text=navy,font=\small,
  event/.style={fill=navy,text=white,rounded corners=1.4pt,inner xsep=3pt,inner ysep=2pt},
  guide/.style={densely dashed,navy!55,line width=.55pt},
  limit/.style={draw=vio,fill=white,line width=1.05pt},
  sheet/.style={line width=1.05pt,-{Latex[length=5.3pt,width=4.4pt]}}]
% Both views use the same scale and center for z/t_pass.
\path (-4.75,0)--(4.75,0);
% Units of t_pass, c=1. The leading sheets follow z=+/-t and
% the last sheets follow z=+/-(t-1). Intermediate sheets are suppressed.
% On tau_11=2 the intersections with the latter are (+/-1.5,2.5).
\fill[vio!7] (0,1)--(-3.14,4.14)--(3.14,4.14)--cycle;
\foreach \s/\col in {-1/clay,1/sea}{
  \begin{scope}[xscale=\s]
    \fill[\col!9] (0,1)--(.5,.5)--(3.85,3.85)--(3.85,4.14)--(3.14,4.14)--cycle;
  \end{scope}
}
\foreach \s/\col in {-1/clay,1/sea}{
  \begin{scope}[xscale=\s]
    \draw[\col,sheet] (0,0)--(3.85,3.85);
    \draw[\col,sheet] (-1,0)--(3.14,4.14);
  \end{scope}
  \node[rotate={45*\s},text=\col] at ({\s*3.11},2.67) {Sheet 1};
  \node[text=\col] at ({\s*3.34},4.46) {Sheet \(N\)};
}
% Laboratory axes at fixed transverse position.
\draw[->] (-4.09,0)--(4.10,0) node[anchor=north east,xshift=14pt,yshift=-2pt] {\(z/t_{\rm pass}\)};
\draw[->] (-4.09,0)--(-4.09,4.16) node[above=15pt,xshift=-1pt] {\(t/t_{\rm pass}\)};
\foreach \u in {0,1,2,3,4}
  \draw (-4.14,\u)--(-4.04,\u) node[left=6pt] {\(\u\)};
\foreach \u in {-3,-2,-1,1,2,3}
  \draw (\u,.032)--(\u,-.032) node[below=2pt] {\(\u\)};
\draw[navy!70,thin] (0,0)--(0,-.76);
\node[event,below=18pt] at (0,0) {First contact \(P_{11}\)};
\fill[navy] (0,0) circle (2.1pt);
% At midrapidity only, proper time from P_NN equals the vertical time interval.
\draw[navy!38,densely dotted] (0,.05)--(0,1);
\draw[navy!70,thin] (-1.75,1)--(0,1);
\fill[navy] (0,1) circle (2.1pt);
\node[event,align=center] at (-2.69,1) {Last contact\\\(P_{NN}\)};
\draw[navy,<->,line width=.8pt] (0,1.11)--(0,1.89);
\draw[navy!70,thin] (.06,1.5)--(1.87,1.5);
\node[text=navy] at (2.83,1.5) {\(\tau_{NN}=t_{\rm pass}\)};
% Horizontal axis above the diagram is rapidity, not a second z scale.
% Guides use positions proportional to eta_11, with ln 2 at 1.5 units.
\foreach \s in {-1,1}
  \draw[guide] ({1.5*\s},2.5)--({1.5*\s},5.89);
\draw[guide] (0,2)--(0,5.89);
\node[text=navy,fill=vio!7,inner sep=1.4pt] at (0,3.79)
  {\(\tau_{NN}=\sqrt{(t-t_{\rm pass})^2-z^2}\)};
\draw[white,line width=3.8pt,domain=-3.52:3.52,samples=121] plot (\x,{sqrt(4+\x*\x)});
\foreach \s/\col in {-1/clay,1/sea}
  \draw[\col,line width=1.95pt,dash pattern=on 4pt off 2.2pt,domain=1.5:3.52,samples=45]
   plot ({\s*\x},{sqrt(4+\x*\x)});
\draw[vio,line width=2.1pt,domain=-1.5:1.5,samples=81] plot (\x,{sqrt(4+\x*\x)});
\foreach \s in {-1,1}
  \draw[limit] ({1.5*\s},2.5) circle (3.45pt);
\fill[vio] (0,2) circle (2.65pt);
\node[fill=vio!7,text=vio,inner sep=1.4pt] at (0,2.56) {\(\tau_{11}=2t_{\rm pass}\)};
\draw[vio,thin,->] (.25,2.37)--(.48,2.12);
% On approaching the open circles one local light-cone displacement vanishes.
\foreach \s in {-1,1}{
  \node[text=navy] at ({\s*.75},3.12) {\(\tau_{NN}\!\to\!0\)};
  \draw[navy,thin,->] ({\s*.99},2.84)--({\s*1.32},2.62);
}
% The examples at eta=+/-ln 3 have (z,t)=(+/-8/3,10/3).
\pgfmathsetmacro{\sampleeta}{1.5*ln(3)/ln(2)}
\foreach \s/\col in {-1/clay,1/sea}{
  \draw[guide] ({\s*8/3},{10/3})--({\s*\sampleeta},5.89);
  \fill[\col,draw=white,line width=.55pt] ({\s*8/3},{10/3}) circle (3.35pt);
}
% The rapidity interval and its two excluded endpoints.
\draw[clay,line width=1.65pt,<-] (-4.05,5.89)--(-1.5,5.89);
\draw[sea,line width=1.65pt,->] (1.5,5.89)--(4.05,5.89)
   node[right=1pt,navy] {\(\eta_{11}\)};
\draw[vio,line width=2pt] (-1.5,5.89)--(1.5,5.89);
\foreach \s/\sgn in {-1/-,1/+}{
  \draw[limit] ({1.5*\s},5.89) circle (3.45pt);
  \node[below=5pt,inner xsep=.5pt,fill=white] at ({1.38*\s},5.89) {\(\sgn\ln 2\)};
}
\foreach \s/\col/\sgn in {-1/clay/-,1/sea/+}{
 \fill[\col] ({\s*\sampleeta},5.89) circle (2.65pt);
 \node[below=5pt,inner xsep=.5pt,fill=white] at ({\s*(\sampleeta+.12)},5.89) {\(\sgn\ln 3\)};
}
\fill[vio] (0,5.89) circle (2.65pt);
\node[below=5pt,fill=white] at (0,5.89) {\(0\)};
\node[align=center,text=clay] at (-3.04,6.82) {Between sheets\\1 and \(N\) of the\\left-moving nucleus};
\node[align=center,text=vio,font=\small\bfseries] at (0,6.82) {Both nuclei\\have passed};
\node[align=center,text=sea] at (3.04,6.82) {Between sheets\\1 and \(N\) of the\\right-moving nucleus};
\end{tikzpicture}
\caption{At fixed proper time from first contact, the solid purple segment marks the interval in spacetime rapidity over which both nuclei have passed the observation point. The diagonal arrows trace the first and last of the \(N\) sheets of each nucleus in the symmetric collider frame at fixed \(\ctr\). Purple shading marks region \((N,N)\). The dashed portions of the curve lie between sheets 1 and \(N\) of the right-moving nucleus in the teal band and of the left-moving nucleus in the orange band. Along the entire curve, \(\tau_{11}=\sqrt{t^2-z^2}=2t_{\rm pass}\), where \(t_{\rm pass}\) is the time from first to last contact. The gray dashed lines connect the five marked points to their spacetime rapidities \(\eta_{11}\). At midrapidity the vertical double arrow extends from last contact at \(P_{NN}\) to the purple point. Both lie at \(z=0\), so the proper time between them is \(\tau_{NN}=2t_{\rm pass}-t_{\rm pass}=t_{\rm pass}\). The curve meets sheet \(N\) of the right-moving nucleus (teal) at \(\eta_{11}=\ln 2\) and sheet \(N\) of the left-moving nucleus (orange) at \(\eta_{11}=-\ln 2\). The open circles mark the excluded endpoints of the interval \(|\eta_{11}|<\ln 2\). Both lie on the forward light cone of \(P_{NN}\), where \(t-t_{\rm pass}=|z|\). Thus \(\tau_{NN}\) approaches zero at either end of the purple segment.}\label{fig:rapidityinterval}
\end{figure}

\begin{figure}[t]
\centering
\begin{tikzpicture}[x=25.8pt,y=1pt,>=Latex, font=\small, text=navy, line cap=round,
 line join=round, every node/.style={inner sep=1.6pt}]
% Both views use the same scale and center for z/t_pass.
\path (-4.75,0)--(4.75,0);
% Each row is a snapshot in the symmetric collider frame. The vertical
% front edges at z/t_pass = +/-T and +/-(T-1) are the outer sheet positions.
\foreach \k/\T/\timeval/\letter in {0/2/2/a,1/2.5/{5/2}/b,2/{10/3}/{10/3}/c}{
 \begin{scope}[yshift={-66*\k*1pt}]
  \pgfmathsetmacro{\frontZ}{\T}
  \pgfmathsetmacro{\backZ}{\frontZ-1}
  \node at (0,34) {\textbf{(\letter)}\enspace\(t/t_{\rm pass}=\timeval\)};
  \fill[vio!7] (-\backZ,-12) rectangle (\backZ,12);
  \foreach \s/\col in {-1/clay,1/sea}{
   \fill[\col!9] ({\s*\backZ},-12) rectangle ({\s*\frontZ},12);
   \fill[\col!5] ({\s*\backZ},12)--({\s*\frontZ},12)
     --({\s*\frontZ+.14},19)--({\s*\backZ+.14},19)--cycle;
  }
  \fill[vio!4] (-\backZ,12)--(\backZ,12)--({\backZ+.14},19)--({-\backZ+.14},19)--cycle;
  \draw[navy!42,thin] (-3.55,-12)--(3.55,-12);
  \foreach \s/\col in {-1/clay,1/sea}{
   \foreach \pos/\idx in {\frontZ/1,\backZ/N}{
    \begin{scope}[shift={({\s*\pos},0)}]
     \def\face{(0,-12)--(.14,-5)--(.14,19)--(0,12)--cycle}
     \fill[\col!12] \face;
     \ifdim\pos pt<\frontZ pt
      \fill[pattern=north east lines,pattern color=\col!80] \face;
     \fi
     \draw[\col,line width=.85pt] \face;
     \draw[\col,-{Stealth[length=4pt,width=4pt]},line width=.86pt]
        ({.07-.21*\s},24)--({.07+.21*\s},24);
     \node[text=\col,below=1pt] at (0,-12) {\(\idx\)};
    \end{scope}
   }
  }
  \ifnum\k=0
    \fill[vio] (0,0) circle[radius=3pt];
    \node[text=vio,above=2.5pt] at (0,0) {\(\eta_{11}=0\)};
  \else
    \foreach \s/\col/\sgn in {-1/clay/-,1/sea/+}{
      \ifnum\k=1
        \draw[vio,fill=white,line width=1.05pt] ({\s*1.5},0) circle[radius=3.4pt];
        \draw[navy!65,thin,shorten >=5pt] ({\s*2.77},0)--({\s*1.5},0);
        \node[text=vio] at ({\s*3.72},0) {\(\eta_{11}=\sgn\ln 2\)};
      \else
        \draw[fill=\col,draw=white,line width=.65pt] ({\s*8/3},0) circle[radius=3.2pt];
        \node[text=\col] at ({\s*1.13},0) {\(\eta_{11}=\sgn\ln 3\)};
        \draw[navy!65,thin,shorten >=5pt] ({\s*2.12},0)--({\s*8/3},0);
      \fi
    }
  \fi
 \end{scope}
}
\draw[navy,->] (-4.09,-167)--(4.10,-167) node[anchor=north east,xshift=14pt,yshift=-2pt] {\(z/t_{\rm pass}\)};
\foreach \z in {-3,-2,-1,0,1,2,3}
  \draw (\z,-169)--(\z,-165) node[below=4pt] {\(\z\)};
\end{tikzpicture}
\caption{The laboratory snapshots show why only one of the five marked points in Fig.~\ref{fig:rapidityinterval} lies behind both nuclei. All five have the same proper time \(\tau_{11}=2t_{\rm pass}\) from first contact but occur at three laboratory times. Their coordinates are \(t=\tau_{11}\cosh\eta_{11}\) and \(z=\tau_{11}\sinh\eta_{11}\). Arrows indicate motion and hatching marks sheet \(N\). The shading has the same meaning as in Fig.~\ref{fig:rapidityinterval}. \textbf{(a)} At midrapidity both nuclei have passed the purple point. \textbf{(b)} At each rapidity limit the open circle lies on sheet \(N\) of one nucleus. \textbf{(c)} At \(\eta_{11}=\ln 3\), sheet~1 of the right-moving nucleus has passed the teal point, while sheet~\(N\) has yet to reach it. The orange point at \(-\ln 3\) lies between the corresponding sheets of the left-moving nucleus.}\label{fig:rapiditysnapshots}
\end{figure}
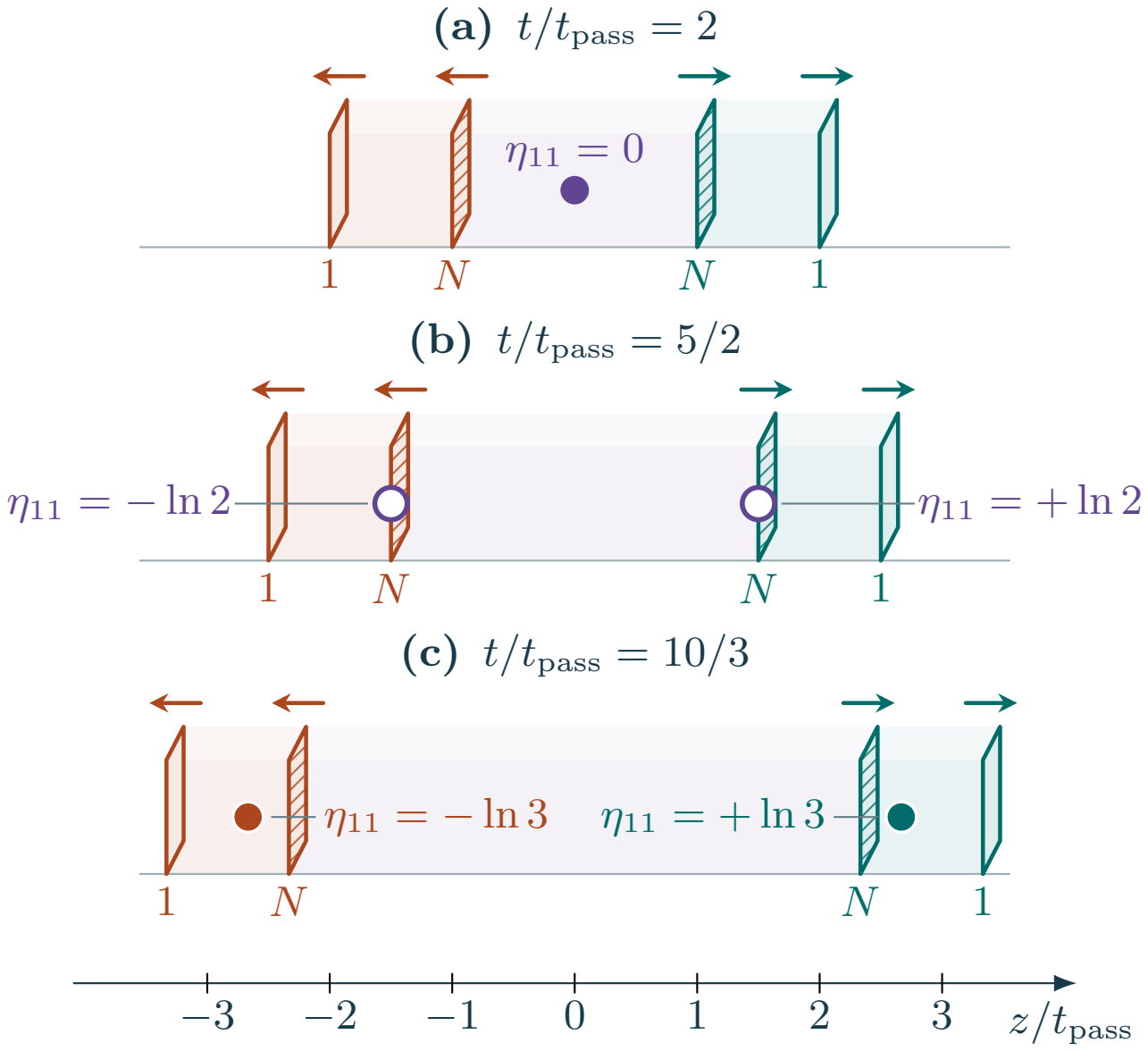

\begingroup\clubpenalties 4 10000 10000 10000 0
For \(\tau_{11}=2t_{\rm pass}\), the solid purple segment in Fig.~\ref{fig:rapidityinterval} corresponds to \(|\eta_{11}|<\ln 2\). Since \(t=\tau_{11}\cosh\eta_{11}\), points at opposite spacetime rapidities occur at the same laboratory time. Figure~\ref{fig:rapiditysnapshots} therefore shows the positions of the sheets at three laboratory times for the five marked points. The open circles at \(\eta_{11}=\pm\ln 2\) lie on the rear sheets, so both endpoints are excluded. At \(\eta_{11}=\pm\ln 3\), one nucleus is still passing the observation point.
\par\endgroup

The solid purple segment in Fig.~\ref{fig:rapidityinterval} lies inside the forward light cone of last contact at \(P_{NN}\). To describe the Glasma evolution in this region (Sec.~\ref{sec:forward}), we measure proper time \(\tau_{NN}\) and spacetime rapidity \(\eta_{NN}\) from \(P_{NN}\). With light-cone displacements \(\xi^\pm=x^\pm-L^\pm\) from this crossing, we have \(\tau_{NN}^2=2\xi^+\xi^-\). In the symmetric frame, \(\sqrt2L^\pm=t_{\rm pass}\). Substituting \(\xi^\pm=\tau_{NN}e^{\pm\eta_{NN}}/\sqrt2\) into \(x^\pm=L^\pm+\xi^\pm\) gives
\[
 \tau_{11}e^{\pm\eta_{11}}=t\pm z
       =t_{\rm pass}+\tau_{NN} e^{\pm\eta_{NN}}.
\]
Solving for \(\tau_{NN}e^{\pm\eta_{NN}}\) and multiplying the two expressions eliminates \(\eta_{NN}\), giving
\[
 \begin{aligned}
 \tau_{NN}^2&=(t-t_{\rm pass})^2-z^2\\
             &=\tau_{11}^2+t_{\rm pass}^2-2t_{\rm pass}\,t.
 \end{aligned}
\]
Along the purple segment in Fig.~\ref{fig:rapidityinterval}, the proper time measured from first contact is fixed at \(\tau_{11}=2t_{\rm pass}\), while the proper time \(\tau_{NN}\) measured from last contact varies. Only the last term in the expression for \(\tau_{NN}^2\) depends on rapidity. Since the laboratory time \(t=\tau_{11}\cosh\eta_{11}\) is smallest at midrapidity, \(\tau_{NN}\) is largest there. As we approach either open circle from midrapidity, \(t\) increases from \(2t_{\rm pass}\) to \(5t_{\rm pass}/2\) [Fig.~\ref{fig:rapiditysnapshots}(a) and (b)], while \(\tau_{NN}\) decreases from \(t_{\rm pass}\) to zero. A longitudinal boost about \(P_{11}\) changes \(\eta_{11}\) at fixed \(\tau_{11}\) and \(\ctr\). Since the longitudinal electric energy density is a scalar under these boosts, boost invariance about \(P_{11}\) would require it to be constant along the purple segment (Sec.~\ref{sec:shift}).

At the right open circle in Fig.~\ref{fig:rapidityinterval}, \(\xi^-=0\) and \(\xi^+>0\). At the left open circle, \(\xi^+=0\) and \(\xi^->0\). Only at \(P_{NN}\) do both displacements vanish. Thus \(\tau_{NN}=0\) along both outgoing sheets. The regular fields just behind sheet \(N\) of nucleus~1 (\(\xi^-=0\)) can vary with \(\xi^+\). Those just behind sheet \(N\) of nucleus~2 (\(\xi^+=0\)) can vary with \(\xi^-\). We take these field limits from inside region \((N,N)\), excluding the delta functions supported on the sheets.

By last contact, the Glasma has already evolved for a laboratory time \(t_{\rm pass}\). In the two-sheet example of Fig.~\ref{fig:planes}, the regular fields at \(P_{11}\) in the limit from \((1,1)\) are purely longitudinal. Their transverse covariant derivatives generate transverse electric and magnetic fields as the Glasma evolves~\cite{FKL,ChenFlow,CFKL}. In the symmetric frame the crossings \(P_{12}\) and \(P_{21}\) occur at \(t=t_{\rm pass}/2\). The regular fields in region \((1,1)\) set the initial values of the \(F^{i+}\) profile along \(P_{12}P_{22}\) and the \(F^{i-}\) profile along \(P_{21}P_{22}\) [Eq.~\eqref{eq:firsttransfer}]. At \(P_{22}\), with all field limits expressed in the FS gauge of region \((2,1)\), region \((2,2)\) inherits the regular transverse components \(F^{i+}\) from \((2,1)\) and \(F^{i-}\) from \((1,2)\) [Eq.~\eqref{eq:lastvertex}]. Determining the outgoing transverse gauge potential and longitudinal electric field at this crossing also requires the incident fields from region \((1,1)\).

\section{Local matching at a sheet crossing}\label{sec:matching}

Just before \(P_{22}\) in Fig.~\ref{fig:geometry}(b), region \((1,1)\) lies between the two incoming sheets. Its fields therefore enter the discontinuities across both sheets. The longitudinal electric field \(F^{+-}\) can already be nonzero in all three incident regions, \((1,1)\), \((2,1)\) and \((1,2)\). At the earlier crossings \(P_{21}\) and \(P_{12}\), only region \((1,1)\) can supply such a field. At first contact \(P_{11}\), the longitudinal electric field vanishes in all three incident regions.

We first recall the KMW initial conditions at \(P_{11}\) and then derive the matching conditions at an arbitrary crossing \(P_{\kappa\lambda}\). To isolate the contribution generated at the crossing, we express all four field limits in the same gauge and compare the discontinuity across each sheet before and after the crossing. At leading eikonal order the transverse current vanishes, so the transverse Yang--Mills equation preserves the discontinuity in the transverse gauge potential \(A_\perp^i\). Gauss's law and covariant conservation of the sheet currents imply that the change in the discontinuity in \(F^{+-}\) is proportional to the commutator of the two incident discontinuities in \(A_\perp^i\).

\subsection{First contact and the KMW initial conditions}\label{sec:kmw}

In the absence of incoming radiation, the field strength satisfies \(F^{\mu\nu}=0\) in region \((0,0)\) ahead of both nuclei. We choose the gauge potential to vanish throughout this region, \(A^\mu=0\). At first contact \(P_{11}\), the two incident discontinuities in \(A_\perp^i\) then reduce to the transverse gauge potentials in regions \((1,0)\) and \((0,1)\). Each potential is a pure gauge in its own region, so the regular field strength vanishes there. The two potentials need not commute, and their commutator can generate a longitudinal electric field in \((1,1)\).

We use the conventions of Appendix~A of Ref.~\cite{CFKL}. An arrow over a symbol denotes a transverse vector. The spacetime indices \(\mu,\nu\) run over \(0,1,2,3\) in Cartesian coordinates and \(+,-,1,2\) in light-cone coordinates. We write \(x^0=t\), \(x^1=x\), \(x^2=y\), \(x^3=z\) and sum repeated transverse indices \(i,j=1,2\). With \(g_{+-}=g_{-+}=1\) and \(g_{ij}=-\delta_{ij}\), raising the derivative index gives \(\partial^+=\partial/\partial x^-\), \(\partial^-=\partial/\partial x^+\) and \(\partial^i=-\partial/\partial x^i\).

We denote the generators of \(\mathrm{SU}(N_c)\) in the fundamental representation by \(t^{\underline a}\), where the underlined color index \(\underline a\) runs from \(1\) to \(N_c^2-1\). We normalize the generators according to \(\mathrm{Tr}(t^{\underline a}t^{\underline b})=\delta^{\underline a\underline b}/2\), where \(\mathrm{Tr}\) denotes the color trace in the fundamental representation. Here \(N_c\) is the number of colors, with \(N_c=3\) in QCD. We represent the gauge potential \(A^\mu\) and the color current \(J^\nu\) by traceless Hermitian matrices in color space and denote the QCD coupling constant by \(g\). We define the covariant derivative \(D^\mu=\partial^\mu-\ii g A^\mu\) and write \([X,Y]=XY-YX\) for the commutator of two color matrices. Using the product rule and the definition \(F^{\mu\nu}=(\ii/g)[D^\mu,D^\nu]\) of the field strength, we obtain
\begin{equation}
\begin{aligned}
 {}[D^\mu,X]&=\partial^\mu X-\ii g[A^\mu,X],\\
 F^{\mu\nu}&=\partial^\mu A^\nu-\partial^\nu A^\mu-\ii g[A^\mu,A^\nu].
\end{aligned}\label{eq:fieldstrength}
\end{equation}
The Yang--Mills equations with source \(J^\nu\) read
\[
 [D_\mu,F^{\mu\nu}]=J^\nu .
\]

At leading eikonal order the transverse color current vanishes, \(J^i=0\), even after successive crossings. A color charge on the leading sheet of nucleus~2 can receive a finite transverse impulse when it crosses the leading sheet of nucleus~1 at \(P_{11}\). Along its trajectory, \(\dd x^i/\dd x^-=p^i/p^-\), where \(p^\mu\) is its kinetic four-momentum. This ratio vanishes as \(p^-\to\infty\) at fixed \(p^i\). For nucleus~1, \(\dd x^i/\dd x^+=p^i/p^+\) likewise vanishes as \(p^+\to\infty\) at fixed \(p^i\). The charges therefore move at fixed \(\ctr\) to this order.

The leading sheets follow \(x^-=0\) for nucleus~1 and \(x^+=0\) for nucleus~2 [Fig.~\ref{fig:geometry}(b)]. They carry only \(J^+\) and \(J^-\), respectively~\cite{ChenFlow,CFKL}. In a general gauge we write
\[
 \begin{aligned}
 J^+_{1,1}&=\delta(x^-)\rho_{1,1}(x^+,\ctr),\\
 J^-_{2,1}&=\delta(x^+)\rho_{2,1}(x^-,\ctr),\qquad J^i=0 .
 \end{aligned}
\]
The color charges per unit transverse area are \(\rho_{1,1}\) and \(\rho_{2,1}\). The paired subscripts on \(J\) and \(\rho\) give the nucleus number first and the sheet number second. For example, \(\rho_{2,1}\) belongs to sheet~1 of the left-moving nucleus~2 [Fig.~\ref{fig:planes}(a)]. At \(P_{21}\) this sheet meets sheet~2 of the right-moving nucleus~1. In region \((2,1)\), two sheets of nucleus~1 and one of nucleus~2 have passed the observation point.

We impose covariant conservation on each sheet current separately. Each charge is then parallel transported along its trajectory~\cite{GIM}. Even at fixed \(\ctr\), the charge can rotate in color space. In a general gauge, \(\rho_{1,1}\) can therefore vary with \(x^+\) and \(\rho_{2,1}\) with \(x^-\). For dilute sources in covariant gauge, Eqs.~(18) and (19) of Ref.~\cite{dilute} give the resulting leading corrections to \(J^-\) and \(J^+\), respectively.

For nucleus~1 we choose the light-cone gauge \(A^+=0\) and denote the transverse potential in \((1,0)\) by \(A_1^i\). For nucleus~2 we choose the light-cone gauge \(A^-=0\) and denote the transverse potential in \((0,1)\) by \(A_2^i\). The single subscript on \(A_1^i\) or \(A_2^i\) identifies the isolated nucleus, while the pair \(\kappa\lambda\) on a Glasma field identifies the region \((\kappa,\lambda)\). In Sec.~\ref{sec:leading} we construct these two pure gauges from the current profiles across the sheets [Eqs.~\eqref{eq:poissoncov} and~\eqref{eq:partialwilson}]. Both solutions have \(A^+=A^-=0\) and therefore satisfy the FS gauge condition \(x^-A^++x^+A^-=0\) with origin at \(P_{11}\).

In region \((1,1)\) we write \(A^i=A_\perp^i\) and express both longitudinal components in terms of a single color matrix \(A\) through \(A^\pm=\pm x^\pm A\). This form satisfies the same FS condition. Under a longitudinal boost about \(P_{11}\), the boost factors cancel in \(A=A^+/x^+=-A^-/x^-\) inside \((1,1)\). We therefore call \(A\) the scalar potential. The Cartesian time component is \(A^0=(A^++A^-)/\sqrt2=zA\).

The subscript \((0)\) denotes the zeroth-order coefficient in the expansion in \(\tau_{11}\). As we approach \(P_{11}\) from inside \((1,1)\), the KMW initial conditions give~\cite{KMW,CFKL}
\begin{equation}
 \begin{aligned}
 A_{\perp(0)}^i&=A_{\perp,11}^i(P_{11})=A_1^i+A_2^i,\\
 A_{(0)}&=A_{11}(P_{11})=-\frac{\ii g}{2}[A_1^j,A_2^j].
 \end{aligned}\label{eq:kmwdata}
\end{equation}

The two incident discontinuities \(A_1^i\) and \(A_2^i\) also determine the longitudinal electric and magnetic fields produced at first contact. Substituting the KMW potentials into \(F^{+-}\) and \(F^{21}\) and keeping the zeroth-order terms in \(\tau_{11}\), we recover the fields given in Ref.~\cite{ChenFlow} and in Eqs.~(34) and (35) of Ref.~\cite{CFKL},
\[
 \begin{aligned}
 E_0&=E^3_{(0)}=F^{+-}_{(0)}=-2A_{(0)}=\ii g[A_1^j,A_2^j],\\
 B_0&=B^3_{(0)}=F^{21}_{(0)}=\ii g\epsilon^{ij}[A_1^i,A_2^j],
 \end{aligned}
\]
where \(\epsilon^{ij}\) is the antisymmetric tensor in the transverse plane, with \(\epsilon^{12}=+1\). With \(A^\pm=\pm x^\pm A\), the terms \(\partial^+A^-\) and \(-\partial^-A^+\) in \(F^{+-}\) each contribute \(-A_{(0)}\), and \([A^+,A^-]=0\). When we insert \(A_1^i+A_2^i\) in \(F^{21}\), the terms from each nucleus alone vanish because its potential is a pure gauge. Only the mixed commutators contribute to \(B_0\).

\phantomsection\label{def:transversefields}For the transverse fields in Fig.~\ref{fig:planes}, we use \(E^i=F^{i0}\), \(B^1=F^{32}\) and \(B^2=F^{13}\). Since \(F^{i3}=\epsilon^{ij}B^j\), transforming the second index to light-cone coordinates gives \(F^{i\pm}=(E^i\pm\epsilon^{ij}B^j)/\sqrt2\). The leading terms in the regular parts of \(F_{11}^{i\pm}\) are proportional to \(\tau_{11}e^{\pm\eta_{11}}=\sqrt2\,x^\pm\) [see Ref.~\cite{ChenFlow} and Eq.~(36) of Ref.~\cite{CFKL}]. Both vanish as we approach \(P_{11}\) from inside \((1,1)\), so the initial Glasma fields are purely longitudinal.

At \(P_{11}\) the entire longitudinal electric field \(E_0\) comes from the commutator of \(A_1^j\) and \(A_2^j\). At later crossings the incident regions can already carry longitudinal electric fields. We must determine how these fields contribute to the outgoing field and what additional field is generated at the crossing.

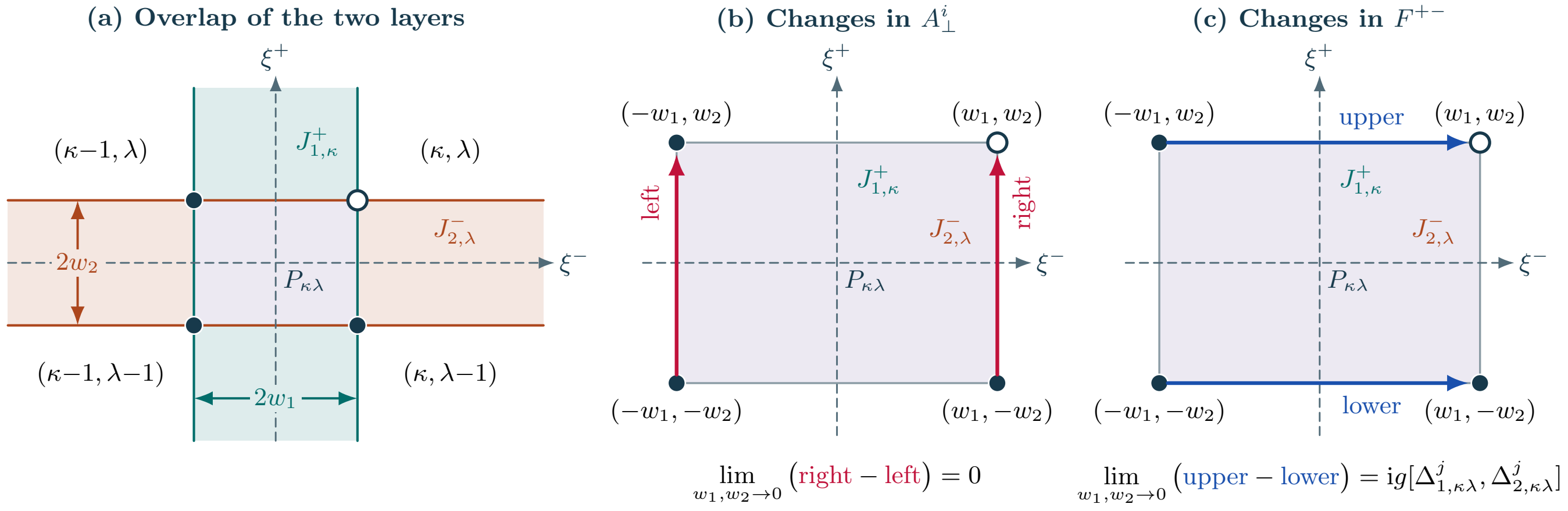
\begin{figure*}[t]
\centering
\resizebox{.99\textwidth}{!}{%
\begin{tikzpicture}[x=1cm,y=1cm,>=Latex,line cap=round,line join=round,
 every node/.style={inner sep=1.4pt},
 heading/.style={font=\bfseries,text=navy},
 axis/.style={draw=navy!75,line width=.6pt,dash pattern=on 3pt off 2pt,-{Latex[length=2mm]}},
 side/.style={draw=navy!50,line width=.7pt},
 edge/.style={line width=1.32pt,shorten <=3pt,shorten >=4pt,-{Latex[length=2.7mm,width=2.1mm]}},
 known/.style={circle,fill=navy,draw=white,line width=.55pt,inner sep=0pt,minimum size=6.2pt},
 unknown/.style={circle,draw=navy,fill=white,line width=1.1pt,inner sep=0pt,minimum size=6.8pt}]
% The first coordinate is xi minus. The second is xi plus.
\node[heading] at (0,3.04) {(a) Overlap of the two layers};
\fill[sea!13] (-1.02,-2.22) rectangle (1.02,2.18);
\fill[clay!13] (-3.34,-.78) rectangle (3.34,.78);
\fill[vio!12] (-1.02,-.78) rectangle (1.02,.78);
\foreach \x in {-1.02,1.02} \draw[sea,line width=.85pt] (\x,-2.22)--(\x,2.18);
\foreach \y in {-.78,.78} \draw[clay,line width=.85pt] (-3.34,\y)--(3.34,\y);
\draw[axis] (-3.34,0)--(3.48,0) node[right,text=navy] {\(\xi^-\)};
\draw[axis] (0,-2.22)--(0,2.34) node[above,text=navy] {\(\xi^+\)};
\node[below right=1pt,text=navy] at (0,0) {\(P_{\kappa\lambda}\)};
\node[text=sea] at (.52,1.49) {\(J^+_{1,\kappa}\)};
\node[text=clay] at (2.24,.4) {\(J^-_{2,\lambda}\)};
\draw[sea,<->,line width=.82pt] (-1.02,-1.69)--(1.02,-1.69)
 node[midway,fill=sea!13] {\(2w_1\)};
\draw[clay,<->,line width=.82pt] (-2.47,-.78)--(-2.47,.78)
 node[midway,fill=clay!13] {\(2w_2\)};
\node at (-2.18,1.39) {\((\kappa{-}1,\lambda)\)};
\node at ( 2.18,1.39) {\((\kappa,\lambda)\)};
\node at (-2.18,-1.39) {\((\kappa{-}1,\lambda{-}1)\)};
\node at ( 2.18,-1.39) {\((\kappa,\lambda{-}1)\)};
\foreach \xy in {(-1.02,-.78),(1.02,-.78),(-1.02,.78)} \node[known] at \xy {};
\node[unknown] at (1.02,.78) {};
% Enlarge the same four corners for both subtractions.
\foreach \cx in {7.00,13.02}{
 \begin{scope}[shift={(\cx,0)}]
 \draw[side,fill=vio!12] (-2.00,-1.50) rectangle (2.00,1.50);
 % Same axes, origin and currents as in (a). Keep the edge differences
 % separate from the coordinate arrows in the enlarged views.
 \draw[axis] (-2.42,0)--(2.43,0) node[right,text=navy] {\(\xi^-\)};
 \draw[axis] (0,-2.15)--(0,2.34) node[above,text=navy] {\(\xi^+\)};
 \node[below right=1pt,text=navy] at (0,0) {\(P_{\kappa\lambda}\)};
 \node[text=sea] at (.52,1.02) {\(J^+_{1,\kappa}\)};
 \node[text=clay] at (1.42,.4) {\(J^-_{2,\lambda}\)};
 \node[above=4pt] at (-2.00,1.50) {\((-w_1,w_2)\)};
 \node[above=4pt] at (2.00,1.50) {\((w_1,w_2)\)};
 \node[below=4pt] at (-2.00,-1.50) {\((-w_1,-w_2)\)};
 \node[below=4pt] at (2.00,-1.50) {\((w_1,-w_2)\)};
 \foreach \xy in {(-2.00,-1.50),(2.00,-1.50),(-2.00,1.50)} \node[known] at \xy {};
 \node[unknown] at (2.00,1.50) {};
 \end{scope}}
\begin{scope}[shift={(7.00,0)}]
 \node[heading] at (0,3.04) {(b) Changes in \(A_\perp^i\)};
 \foreach \x in {-2.00,2.00} \draw[edge,discred] (\x,-1.50)--(\x,1.50);
 \node[discred,rotate=90] at (-2.33,.75) {left};
 \node[discred,rotate=90] at (2.33,.75) {right};
 \node at (0,-2.75) {\(\displaystyle\lim_{w_1,w_2\to0}\big(\textcolor{discred}{\text{right}}-\textcolor{discred}{\text{left}}\big)=0\)};
\end{scope}
\begin{scope}[shift={(13.02,0)}]
 \node[heading] at (0,3.04) {(c) Changes in \(F^{+-}\)};
 \foreach \y in {-1.50,1.50} \draw[edge,discblue] (-2.00,\y)--(2.00,\y);
 \node[discblue,above=3pt] at (.65,1.50) {upper};
 \node[discblue,below=3pt] at (.65,-1.50) {lower};
 \node at (0,-2.75) {\(\displaystyle\lim_{w_1,w_2\to0}\big(\textcolor{discblue}{\text{upper}}-\textcolor{discblue}{\text{lower}}\big)=\ii g[\Delta_{1,\kappa\lambda}^j,\Delta_{2,\kappa\lambda}^j]\)};
\end{scope}
\end{tikzpicture}%
}
\caption{We compare the fields on opposite edges of the overlap rectangle to derive the matching rules in Fig.~\ref{fig:graphrules}. Giving each sheet a smooth current profile of finite width makes the nonlinear terms in Gauss's law well defined. \textbf{(a)} At fixed \(\ctr\), the vertical layer of width \(2w_1\) in \(\xi^-\) contains the current of sheet \(\kappa\) of nucleus~1. The horizontal layer of width \(2w_2\) in \(\xi^+\) contains the current of sheet \(\lambda\) of nucleus~2. As \(w_1,w_2\to0\), all four corners approach \(P_{\kappa\lambda}\) at the intersection of the dashed axes. The Yang--Mills equations determine the limiting values of the transverse gauge potential \(A_\perp^i\) and the longitudinal electric field \(F^{+-}=E^3\) at the open circle from those at the three filled circles. We assume that the limits at all four corners agree with the corresponding regional limits (Appendix~\ref{app:cornerlimits}). \textbf{(b,c)} We enlarge the overlap and label the corners by \((\xi^-,\xi^+)\). In both panels we choose the light-cone gauge \(A^-=0\) throughout the overlap. Covariant current conservation then makes \(J^+_{1,\kappa}\) independent of \(\xi^+\) at fixed \(\xi^-\) and \(\ctr\). We fix the residual gauge freedom so that the transformation to the gauge used for matching (Sec.~\ref{sec:crossframes}) is the identity at \(P_{\kappa\lambda}\) for every \(\ctr\). Here and in Fig.~\ref{fig:graphrules}, red arrows cross sheet \(\lambda\) and blue arrows cross sheet \(\kappa\). Each arrow gives the field at its head minus the field at its tail, with \(A_\perp^i\) in (b) and \(F^{+-}\) in (c). The arrows shrink to zero length even when the field differences approach nonzero limits. \textbf{(b)} With \(J^i=0\), the changes in \(A_\perp^i\) along the two red arrows become equal in the limit [Eqs.~\eqref{eq:thinshift} and~\eqref{eq:trans}]. \textbf{(c)} We integrate Gauss's law along the blue arrows and subtract the lower integral from the upper. The source integrals cancel by covariant current conservation. The commutator in the transverse covariant derivative gives the change in the discontinuity of \(F^{+-}\) [Eq.~\eqref{eq:electric}]. In the commutator below panel (c), \(\Delta^j_{1,\kappa\lambda}\) and \(\Delta^j_{2,\kappa\lambda}\) are the discontinuities in \(A_\perp^j\) across sheets \(\kappa\) and \(\lambda\), respectively, before the crossing (lower blue and left red arrows in Fig.~\ref{fig:graphrules}).}
\label{fig:layeroverlap}
\end{figure*}

\subsection{Matching at an arbitrary crossing}\label{sec:crossframes}

At \(P_{\kappa\lambda}\) we determine the outgoing \(A_\perp^i\) and \(F^{+-}\) from their limits in the three incident regions. We derive the matching conditions in the light-cone gauge \(A^-=0\) throughout the overlap of the two layers of finite width (Fig.~\ref{fig:layeroverlap}). We check the result for \(F^{+-}\) by integrating Gauss's law across sheet \(\lambda\) in the gauge \(A^+=0\). To apply the matching conditions (Fig.~\ref{fig:graphrules}), we express all three incident limits in the same gauge at the crossing. We then evolve the outgoing fields in the local FS gauge of region \((\kappa,\lambda)\).

We measure the proper time \(\tau_{\kappa\lambda}\) from \(P_{\kappa\lambda}=(x_\kappa^-,x_\lambda^+)\). The light-cone displacements from this crossing are \(\xi^-=x^--x_\kappa^-\) and \(\xi^+=x^+-x_\lambda^+\). Since the sheet positions are fixed, \(\partial_-=\partial/\partial\xi^-=\partial^+\) and \(\partial_+=\partial/\partial\xi^+=\partial^-\). Choosing the same origin for the local FS gauge \(\mathrm{FS}_{\kappa\lambda}\) makes it a temporal gauge for evolution in \(\tau_{\kappa\lambda}\) (Sec.~\ref{sec:regionalym}). For \(1\leq\kappa,\lambda\leq N\) the gauge condition reads
\begin{equation}
 (x^--x_\kappa^-)A^+ + (x^+-x_\lambda^+)A^-=0 .
 \label{eq:localfs}
\end{equation}

At \(P_{11}\) this is the KMW gauge condition. Inside \((\kappa,\lambda)\) we write \(A^\pm=\pm\xi^\pm A_{\kappa\lambda}\). On the outgoing horizontal segment of sheet \(\lambda\) of nucleus~2 (Fig.~\ref{fig:graphrules}), \(\xi^+=0\) and \(\xi^->0\), so Eq.~\eqref{eq:localfs} gives \(A^+=0\) and hence \(D^+=\partial_-\). On the outgoing vertical segment of sheet \(\kappa\) of nucleus~1, \(\xi^-=0\) and \(\xi^+>0\), so \(A^-=0\) and \(D^-=\partial_+\). In \(\mathrm{FS}_{\kappa\lambda}\) we use these ordinary derivatives to evolve \(A_\perp^i\) and \(F^{+-}\) along the two sheets [Sec.~\ref{sec:between}, Eq.~\eqref{eq:edgeevolve}].

At fixed \(\ctr\), we assume that \(A^\mu\), the regular parts of \(F^{\mu\nu}\) and the transverse derivatives needed below extend continuously to the edges and vertices of each region in its own gauge. We also assume that transverse differentiation commutes with these limits. Within a given region, taking \(\xi^-\) and \(\xi^+\) to zero in either order then gives the same limit at \(P_{\kappa\lambda}\). In particular, the boundary values above give \(A^+=A^-=0\) by continuity from \((\kappa,\lambda)\), even though Eq.~\eqref{eq:localfs} alone imposes no constraint at the crossing. Different regions can give different limits.

For \(\kappa,\lambda>1\), the four regions meeting at \(P_{\kappa\lambda}\) have different FS origins (Fig.~\ref{fig:fsorigins}). We choose the gauge \(\mathrm{FS}_{\kappa,\lambda-1}\) of region \((\kappa,\lambda-1)\) for matching. The fields evolved from \(P_{\kappa,\lambda-1}\) along sheet \(\kappa\) of nucleus~1 are already in this gauge. Only the limits from \((\kappa-1,\lambda)\) and \((\kappa-1,\lambda-1)\) then require gauge transformations (Sec.~\ref{sec:crossinggauges}).

At first contact \(P_{11}\), we match in a gauge with \(A^\mu=0\) throughout region \((0,0)\). At the other crossings involving a leading sheet, we match in the light-cone gauge already shared by the two incident exterior regions (Sec.~\ref{sec:leading}). At \(P_{\kappa1}\) with \(\kappa>1\), we use the light-cone gauge \(A^+=0\) of nucleus~1 in region \((\kappa,0)\). Similarly, at \(P_{1\lambda}\) with \(\lambda>1\), we use the light-cone gauge \(A^-=0\) of nucleus~2 in region \((0,\lambda)\).

\begin{figure*}[t]
\centering
\resizebox{.986\textwidth}{!}{%
\begin{tikzpicture}[x=1cm,y=1cm,>=Latex,line cap=round,
  txt/.style={anchor=west,inner sep=0pt},
  arr/.style={line width=1.35pt,-{Latex[length=2.5mm]}},
  lab/.style={inner sep=1pt}]
\fill[vio!6] (-3.72,-2.93) rectangle (0,0);
\fill[sea!6] (0,-2.93) rectangle (3.72,0);
\fill[clay!6] (-3.72,0) rectangle (0,2.93);
\fill[navy!5] (0,0) rectangle (3.72,2.93);
\draw[clay,line width=1.04pt,->] (-3.72,0)--(3.91,0) node[right,black,inner sep=2pt] {\(\xi^-\)};
\draw[sea,line width=1.04pt,->] (0,-2.93)--(0,3.11) node[right,black,inner sep=4pt] {\(\xi^+\)};
\node[anchor=west,text=sea,inner sep=1pt] at (.14,.98) {\(J^+_{1,\kappa}\)};
\node[anchor=north,text=clay,inner sep=1pt] at (1.22,-.12) {\(J^-_{2,\lambda}\)};
\node[text=navy,inner sep=0pt] at (-2.32, 2.66) {\(\boldsymbol{(\kappa-1,\lambda)}\)};
\node[text=navy,inner sep=0pt] at ( 2.32, 2.66) {\(\boldsymbol{(\kappa,\lambda)}\)};
\node[text=navy,inner sep=0pt] at (-2.32,-2.66) {\(\boldsymbol{(\kappa-1,\lambda-1)}\)};
\node[text=navy,inner sep=0pt] at ( 2.32,-2.66) {\(\boldsymbol{(\kappa,\lambda-1)}\)};
\node[inner sep=0pt] at (-2.32,-1.87) {\(\begin{gathered}A_{\perp,\kappa-1,\lambda-1}^i\\[2pt]F_{\kappa-1,\lambda-1}^{+-}\end{gathered}\)};
\node[inner sep=0pt] at (2.32,-1.87) {\(\begin{gathered}A_{\perp,\kappa,\lambda-1}^i\\[2pt]F_{\kappa,\lambda-1}^{+-}\end{gathered}\)};
\node[inner sep=0pt] at (-2.32,1.87) {\(\begin{gathered}A_{\perp,\kappa-1,\lambda}^i\\[2pt]F_{\kappa-1,\lambda}^{+-}\end{gathered}\)};
\node[inner sep=0pt] at (2.32,1.87) {\(\begin{gathered}A_{\perp,\kappa\lambda}^i\\[2pt]F_{\kappa\lambda}^{+-}\end{gathered}\)};
\draw[arr,discblue] (-1.13,-1.87)--(1.13,-1.87);
\draw[arr,discblue] (-1.13, 1.87)--(1.13, 1.87);
\node[lab,text=discblue] at (-.61,-2.29) {lower};
\node[lab,text=discblue] at (-.61, 2.29) {upper};
\draw[arr,discred] (-2.32,-1.08)--(-2.32,1.08);
\draw[arr,discred] ( 2.32,-1.08)--( 2.32,1.08);
\node[lab,left,text=discred] at (-2.43,.39) {left};
\node[lab,right,text=discred] at (2.43,.39) {right};
\fill (0,0) circle (1.6pt) node[below left,inner sep=3pt] {\(P_{\kappa\lambda}\)};
\begin{scope}[shift={(4.84,0)}]
\node[txt,font=\bfseries,text=sea] at (0,2.84) {Across sheet \(\kappa\) of nucleus 1 at \(\xi^-=0\)};
\node[txt] at (0,2.02) {\(\displaystyle
 \underbrace{A_{\perp,\kappa\lambda}^i-A_{\perp,\kappa-1,\lambda}^i}_{\text{\color{discblue}upper}}
 =\underbrace{A_{\perp,\kappa,\lambda-1}^i-A_{\perp,\kappa-1,\lambda-1}^i}_{\text{\color{discblue}lower}}
 =\textcolor{discblue}{\Delta_{1,\kappa\lambda}^i}\)};
\node[txt] at (0,0.82) {\(\displaystyle
 \underbrace{F_{\kappa\lambda}^{+-}-F_{\kappa-1,\lambda}^{+-}}_{\text{\color{discblue}upper}}
 =\underbrace{F_{\kappa,\lambda-1}^{+-}-F_{\kappa-1,\lambda-1}^{+-}}_{\text{\color{discblue}lower}}
 +\ii g[\textcolor{discblue}{\Delta_{1,\kappa\lambda}^j},\textcolor{discred}{\Delta_{2,\kappa\lambda}^j}]\)};
\draw[black!35] (0,.05)--(10.65,.05);
\node[txt,font=\bfseries,text=clay] at (0,-0.35) {Across sheet \(\lambda\) of nucleus 2 at \(\xi^+=0\)};
\node[txt] at (0,-1.16) {\(\displaystyle
 \underbrace{A_{\perp,\kappa\lambda}^i-A_{\perp,\kappa,\lambda-1}^i}_{\text{\color{discred}right}}
 =\underbrace{A_{\perp,\kappa-1,\lambda}^i-A_{\perp,\kappa-1,\lambda-1}^i}_{\text{\color{discred}left}}
 =\textcolor{discred}{\Delta_{2,\kappa\lambda}^i}\)};
\node[txt] at (0,-2.36) {\(\displaystyle
 \underbrace{F_{\kappa\lambda}^{+-}-F_{\kappa,\lambda-1}^{+-}}_{\text{\color{discred}right}}
 =\underbrace{F_{\kappa-1,\lambda}^{+-}-F_{\kappa-1,\lambda-1}^{+-}}_{\text{\color{discred}left}}
 +\ii g[\textcolor{discblue}{\Delta_{1,\kappa\lambda}^j},\textcolor{discred}{\Delta_{2,\kappa\lambda}^j}]\)};
\end{scope}
\end{tikzpicture}%
}
\caption{These graphical matching rules determine the outgoing \(A_\perp^i\) and \(F^{+-}\) at an arbitrary sheet crossing \(P_{\kappa\lambda}\) from their limits in the three incident regions. The field limits from all four regions must be expressed in the same gauge. Figure~\ref{fig:fsorigins} shows which incident limits require a gauge transformation for \(\kappa,\lambda>1\). Each arrow gives the discontinuity \(X_{\rm head}-X_{\rm tail}\) for \(X=A_\perp^i\) or \(F^{+-}\). The blue arrows show this difference across sheet \(\kappa\) before (lower) and after (upper) the crossing. The red arrows show it across sheet \(\lambda\) before (left) and after (right). At leading eikonal order \(J^i=0\), so the discontinuity in \(A_\perp^i\) is unchanged [Eq.~\eqref{eq:trans}]. For \(F^{+-}\), the change (upper minus lower or right minus left) is the commutator in Eq.~\eqref{eq:electric}, as follows from Gauss's law and covariant current conservation. Either pair determines the outgoing fields [Eq.~\eqref{eq:mk}]. If we apply the same smooth gauge transformation to all four regions, the transverse derivative term cancels in each difference of \(A_\perp^i\) (Sec.~\ref{sec:crossinggauges}). The discontinuities and the commutator then undergo the same color rotation, so Eqs.~\eqref{eq:trans} and~\eqref{eq:electric} retain their form.}\label{fig:graphrules}
\end{figure*}

A discontinuity in \(A_\perp^j\) across sheet \(\kappa\) produces a delta function in \(F^{j+}\) through the term \(-\partial_-A_\perp^j\). At fixed \(\xi^+\), the \(\nu=+\) Yang--Mills equation gives Gauss's law. The commutator \([A_\perp^j,F^{j+}]\) in this equation then involves the product of the delta function with a discontinuous potential. To define this product, we give each sheet a smooth current profile of finite width. The color current of sheet \(\kappa\) of nucleus~1 is confined to \(|\xi^-|\leq w_1\), and that of sheet \(\lambda\) of nucleus~2 to \(|\xi^+|\leq w_2\) [Fig.~\ref{fig:layeroverlap}(a)]. We choose the half-widths \(w_1\) and \(w_2\) small enough that no other sheet enters the overlap region. At every finite width we impose \(J^i=0\) and covariant conservation of each sheet current separately. We evaluate the nonlinear terms before taking \(w_1,w_2\to0\) at fixed \(N\), sheet positions and partial Wilson lines (Appendix~\ref{app:thin}).

Our source model prescribes the same form for the limiting currents as at first contact (Sec.~\ref{sec:kmw}), \(J^+_{1,\kappa}=\delta(\xi^-)\rho_{1,\kappa}(x^+,\ctr)\) and \(J^-_{2,\lambda}=\delta(\xi^+)\rho_{2,\lambda}(x^-,\ctr)\), with no additional current at the crossing.

To compare the fields at the four corners in Fig.~\ref{fig:layeroverlap}(a), we choose the light-cone gauge \(A^-=0\) throughout the overlap rectangle \(|\xi^-|\le w_1\), \(|\xi^+|\le w_2\). In this gauge, \([D^-,F^{i+}]\) and \([D^-,J^+]\) reduce to ordinary derivatives with respect to \(\xi^+\). Gauge transformations independent of \(\xi^+\) preserve \(A^-=0\). We use this residual freedom to make the transformation to the gauge used for matching equal to \(\mathbf1\) at \(P_{\kappa\lambda}\) for every \(\ctr\).

In this \(A^-=0\) gauge we assume uniform bounds throughout the overlap on \(A^+\), \(A_\perp^i\), \(F^{+-}\), \(F^{ij}\) and the transverse covariant derivatives \([D^i,A^+]\), \([D^i,F^{+-}]\) and \([D^j,F^{ji}]\). We also bound the total variation of \(A_\perp^i\) across sheet \(\kappa\) uniformly in \(\xi^+\) [Eq.~\eqref{eq:thintv}]. All bounds hold on a compact transverse neighborhood independently of both widths (Appendix~\ref{app:crossbounds}).

The overlap bounds alone do not identify the field values at the moving corners with the regional limits (Appendix~\ref{app:cornerlimits}). As the widths vanish, we assume that \(A_\perp^i\) and \(F^{+-}\) at the three filled circles in Fig.~\ref{fig:layeroverlap}(a) approach the incident limits from the adjoining regions expressed in the gauge chosen for matching (Secs.~\ref{sec:crossinggauges} and~\ref{sec:leading}). The Yang--Mills equations then determine the limits at the open circle \((w_1,w_2)\), pointwise in \(\ctr\) for \(A_\perp^i\) and in the sense of distributions for \(F^{+-}\). We separately assume that these limits agree with those from the outgoing region \((\kappa,\lambda)\).

\emph{Matching the transverse potential.} At \(P_{\kappa\lambda}\) the lower blue and left red arrows in Fig.~\ref{fig:graphrules} give the incident discontinuities in \(A_\perp^i\) across sheets \(\kappa\) and \(\lambda\), respectively. Here and in Eqs.~\eqref{eq:trans}, \eqref{eq:electric}, and~\eqref{eq:mk}, the subscripts on the incident fields identify the regions from which we take the limits. We express all three limits in the gauge chosen for matching before taking differences. Thus
\begin{equation}
\begin{aligned}
 \Delta_{1,\kappa\lambda}^i&=A_{\perp,\kappa,\lambda-1}^i-A_{\perp,\kappa-1,\lambda-1}^i,\\
 \Delta_{2,\kappa\lambda}^i&=A_{\perp,\kappa-1,\lambda}^i-A_{\perp,\kappa-1,\lambda-1}^i .
\end{aligned}\label{eq:incidentdiff}
\end{equation}

To test whether the discontinuities change at the crossing, we examine \(F^{i+}\) inside sheet \(\kappa\) as sheet \(\lambda\) passes. At finite width the transverse Yang--Mills equation with \(J^i=0\) fixes the sum of \([D^-,F^{i+}]\) and \([D^+,F^{i-}]\), while the \((i,+,-)\) component of the Bianchi identity fixes their difference. Adding and subtracting these equations gives
\begin{equation}
\begin{aligned}
 2[D^-,F^{i+}]&=-[D^i,F^{+-}]-[D^j,F^{ji}],\\
 2[D^+,F^{i-}]&=\phantom{-}[D^i,F^{+-}]-[D^j,F^{ji}].
\end{aligned}\label{eq:transversepair}
\end{equation}

In the \(A^-=0\) gauge the left side of the first line of Eq.~\eqref{eq:transversepair} reduces to \(2\partial_+F^{i+}\). Both terms on the right are bounded independently of the widths. Thus \(F^{i+}\) changes by only \(\ord(w_2)\) from \(\xi^+=-w_2\) to \(w_2\) at fixed \(\xi^-,\ctr\), even if \(F^{i+}\) itself grows as \(w_1\to0\) [Eq.~\eqref{eq:thinpulse}].

At fixed \(\xi^-\) and \(\ctr\), let \(\Delta_{\xi^+}X(\xi^-)=X(\xi^-,w_2)-X(\xi^-,-w_2)\) denote the change from the lower to the upper edge in Fig.~\ref{fig:layeroverlap}(b). From the definition of \(F^{i+}\) in Eq.~\eqref{eq:fieldstrength}, \(\partial_-A_\perp^i=[D^i,A^+]-F^{i+}\). Since \([D^i,A^+]\) is bounded and \(\Delta_{\xi^+}F^{i+}=\ord(w_2)\), the derivative \(\partial_-\Delta_{\xi^+}A_\perp^i\) is uniformly bounded. Integrating from the left edge over a distance of at most \(2w_1\) shows that \(\Delta_{\xi^+}A_\perp^i(\xi^-)\) differs from the left red arrow by at most a constant times \(w_1\) [Eq.~\eqref{eq:thinshift}]. It therefore tends uniformly to \(\Delta_{2,\kappa\lambda}^i\) throughout sheet \(\kappa\). In particular, the right and left red arrows in Fig.~\ref{fig:graphrules} are equal. Rearranging the four corner values gives the same equality for the blue arrows. Thus
\begin{equation}
\begin{aligned}
 A_{\perp,\kappa\lambda}^i-A_{\perp,\kappa-1,\lambda}^i&=\Delta_{1,\kappa\lambda}^i,\\
 A_{\perp,\kappa\lambda}^i-A_{\perp,\kappa,\lambda-1}^i&=\Delta_{2,\kappa\lambda}^i .
\end{aligned}\label{eq:trans}
\end{equation}

At \(P_{22}\), for example, we express all three incident limits in \(\mathrm{FS}_{21}\). By Eq.~\eqref{eq:trans}, adding the difference \(A_{\perp,21}^i-A_{\perp,11}^i\) along the lower blue arrow to \(A_{\perp,12}^i\) gives \(A_{\perp,22}^i\). For \(F^{+-}\), the two blue arrows can differ, as they do at first contact (Sec.~\ref{sec:kmw}).

\emph{Matching the longitudinal electric field.} To compare the discontinuity in \(F^{+-}\) across sheet \(\kappa\) before and after the crossing, we use Gauss's law at fixed \(\xi^+\) and covariant conservation of the current on that sheet,
\[
 -[D^+,F^{+-}]-[D^j,F^{j+}]=J^+,\qquad [D^-,J^+]=0 .
\]
At fixed \(\ctr\), we integrate Gauss's law from \(\xi^-=-w_1\) to \(w_1\) along each blue arrow in Fig.~\ref{fig:layeroverlap}(c) and subtract the lower integral from the upper. In the local \(A^-=0\) gauge, \(\partial_+J^+=0\), so the source integrals cancel at finite width.

In the thin-sheet limit the integral of the bounded commutator \(\ii g[A^+,F^{+-}]\) vanishes. In Fig.~\ref{fig:graphrules} the change in the discontinuity of \(F^{+-}\) is the upper blue arrow minus the lower one. The term \(-\partial_-F^{+-}\) contributes the negative of this difference. Since the source integrals cancel, the contribution from \(-[D^j,F^{j+}]\) must equal the difference itself.

\phantomsection\label{eq:thinflux}The nonlinear term in \(-[D^j,F^{j+}]\) is \(\ii g[A^j,F^{j+}]\). Adding and subtracting the commutator of the upper-edge potential with the lower-edge field strength gives
\[
\begin{aligned}
 \Delta_{\xi^+}[A^j,F^{j+}]
 &=[A^j(\xi^-,w_2),\Delta_{\xi^+}F^{j+}]\\
 &\quad+[\Delta_{\xi^+}A^j,F^{j+}(\xi^-,-w_2)].
\end{aligned}
\]
The first term integrates to \(\ord(w_1w_2)\) because \(A^j\) is bounded and \(\Delta_{\xi^+}F^{j+}=\ord(w_2)\) [Eq.~\eqref{eq:thinpulse}]. The same estimate holds for the difference of the integrals of \(-\partial^jF^{j+}\) after integration by parts against a smooth transverse test function of compact support (Appendix~\ref{app:flux}).

In the second term, the integral of the incident \(F^{j+}\) across sheet \(\kappa\) along the lower edge can remain nonzero as \(w_1\to0\). In \(F^{j+}=[D^j,A^+]-\partial_-A^j\), the bounded term \([D^j,A^+]\) integrates to zero in the limit, while \(-\partial_-A^j\) gives \(-\Delta_{1,\kappa\lambda}^j\). By Eq.~\eqref{eq:thinshift} and the incident corner limits, \(\Delta_{\xi^+}A^j\) tends uniformly to \(\Delta_{2,\kappa\lambda}^j\) throughout the layer. Since the integral of \(\|F^{j+}\|\) stays bounded [Eq.~\eqref{eq:thintv} and Appendix~\ref{app:flux}], the commutator contribution tends to
\[
 \ii g[\Delta_{2,\kappa\lambda}^j,-\Delta_{1,\kappa\lambda}^j]
 =\ii g[\Delta_{1,\kappa\lambda}^j,\Delta_{2,\kappa\lambda}^j].
\]

The discontinuity across sheet \(\kappa\) after the crossing is therefore
\begin{equation}
\begin{aligned}
 F_{\kappa\lambda}^{+-}-F_{\kappa-1,\lambda}^{+-}
 &= F_{\kappa,\lambda-1}^{+-}-F_{\kappa-1,\lambda-1}^{+-}\\
 &\quad+\ii g[\Delta_{1,\kappa\lambda}^j,\Delta_{2,\kappa\lambda}^j].
\end{aligned}\label{eq:electric}
\end{equation}

\begin{figure*}[t]
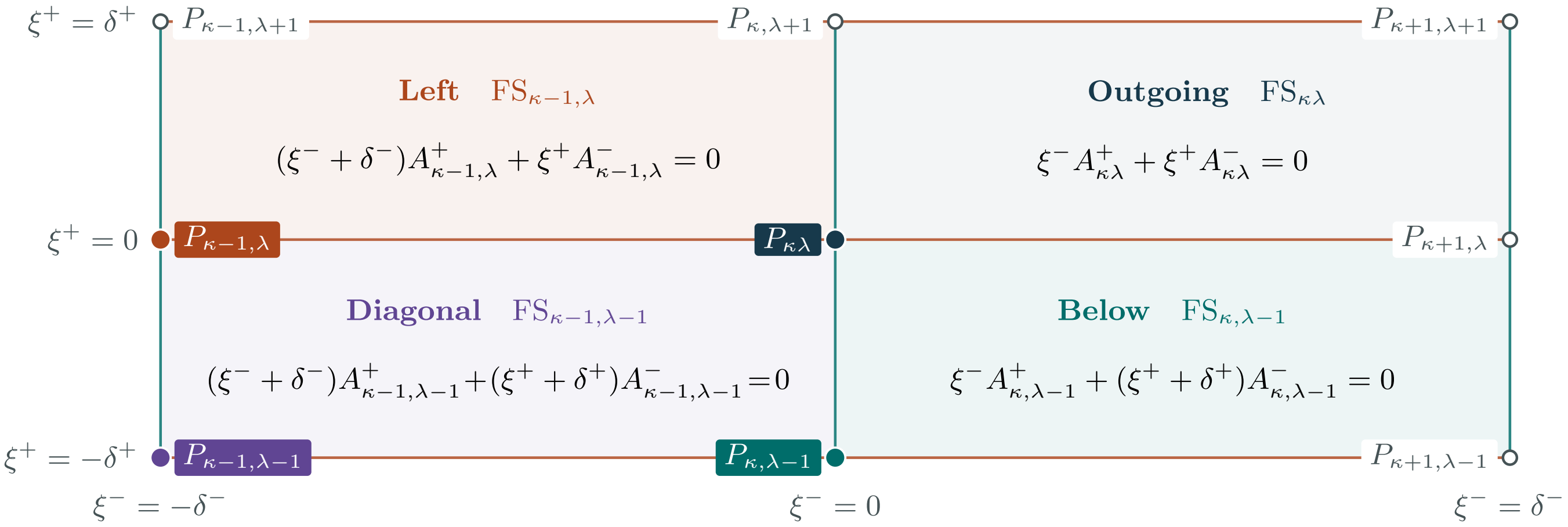

\centering
\fourFSgrid
\caption{For \(\kappa,\lambda>1\), the four regions meeting at \(P_{\kappa\lambda}\) have different Fock--Schwinger (FS) gauge origins. To apply the graphical matching rules of Fig.~\ref{fig:graphrules}, we must express the three incident field limits at \(P_{\kappa\lambda}\) in the same gauge. We match in the FS gauge of region \((\kappa,\lambda-1)\), shown at lower right. Its origin \(P_{\kappa,\lambda-1}\) lies directly below \(P_{\kappa\lambda}\). Before applying Eq.~\eqref{eq:mk}, we transform only the limits from \((\kappa-1,\lambda)\) on the left and \((\kappa-1,\lambda-1)\) diagonally opposite the outgoing region. Section~\ref{sec:crossinggauges} gives both transformations into \(\mathrm{FS}_{\kappa,\lambda-1}\). Each filled dot marks the FS origin [Eq.~\eqref{eq:localfs}] of the region above and to its right. We measure \(\xi^\pm\) from \(P_{\kappa\lambda}\). To obtain the coordinates of the same point relative to each incident region's FS origin, add \(\delta^-\) to \(\xi^-\) in \((\kappa-1,\lambda)\) on the left, \(\delta^+\) to \(\xi^+\) in \((\kappa,\lambda-1)\) below, and both shifts in the diagonal region \((\kappa-1,\lambda-1)\). Open circles mark other crossings. Omit the rightmost line for \(\kappa=N\) and the top line for \(\lambda=N\).}
\label{fig:fsorigins}
\end{figure*}

Regrouping the four limits of \(F^{+-}\) in Eq.~\eqref{eq:electric} shows that the right red arrow minus the left in Fig.~\ref{fig:graphrules} gives the same commutator. The \(\nu=-\) Yang--Mills equation, Gauss's law at fixed \(\xi^-\), provides a check. We choose the light-cone gauge \(A^+=0\) throughout the same overlap rectangle. We set the transformation from the \(A^-=0\) gauge to this gauge equal to \(\mathbf1\) along \(\xi^-=0\) for every \(\ctr\). In this gauge we impose the same bounds with the two light-cone directions interchanged. Appendix~\ref{app:crossbounds} shows that the two gauges give the same limiting corner values. Integrating across sheet \(\lambda\) and subtracting the left integral from the right gives the same relation. The sign from \(F^{-+}=-F^{+-}\) cancels the sign from reversing the commutator.

The calculation in Appendix~\ref{app:flux} establishes Eq.~\eqref{eq:electric} in the sense of distributions in \(\ctr\). We assume that the regional limits of \(A_\perp^i\) and \(F^{+-}\) are continuous in \(\ctr\). Equation~\eqref{eq:electric} then holds at every transverse position. At fixed \(N\), sheet positions and incident limits, Eqs.~\eqref{eq:trans} and~\eqref{eq:electric} are independent of the shapes of the current profiles allowed by Appendix~\ref{app:thin} and of the relative rates at which \(w_1\) and \(w_2\) vanish (Appendix~\ref{app:flux}).

\emph{The outgoing potentials at the crossing.} We now transform the matched fields to the outgoing FS gauge \(\mathrm{FS}_{\kappa\lambda}\). We fix the residual freedom in \(\mathrm{FS}_{\kappa\lambda}\) so that the transformation from the gauge used for matching is the identity at \(P_{\kappa\lambda}\) for every \(\ctr\) (Sec.~\ref{sec:crossinggauges}). Its transverse derivatives therefore vanish there. Both \(F^{+-}\) and \(A_\perp^i\) retain their matched values at the crossing.

To obtain the scalar potential \(A_{\kappa\lambda}\) from \(F^{+-}\) in Eq.~\eqref{eq:electric}, we use the local FS condition~\eqref{eq:localfs}. Since \(A^\pm=\pm\xi^\pm A_{\kappa\lambda}\) are proportional to the same color matrix, \([A^+,A^-]=0\). Substituting these potentials into Eq.~\eqref{eq:fieldstrength} gives
\begin{equation}
 F_{\kappa\lambda}^{+-}=-(2+\xi^-\partial_-+\xi^+\partial_+)A_{\kappa\lambda}.
 \label{eq:fsvertexfield}
\end{equation}

\begingroup\interlinepenalty=10000
We take the limit at \(P_{\kappa\lambda}\) without assuming that the derivative terms in Eq.~\eqref{eq:fsvertexfield} vanish there. At fixed local spacetime rapidity we write \(\xi^\pm=s v^\pm\) with \(v^\pm>0\) fixed. Along this path \(\xi^-\partial_-+\xi^+\partial_+=s\,\dd/\dd s\), so Eq.~\eqref{eq:fsvertexfield} gives \(\dd(s^2 A_{\kappa\lambda})/\dd s=-s F_{\kappa\lambda}^{+-}\). Bounded \(A^\pm\) imply \(s^2 A_{\kappa\lambda}\to0\) as \(s\downarrow0\). Integrating from \(0\) to \(s\), dividing by \(s^2\) and using continuity of \(F_{\kappa\lambda}^{+-}\) gives \(F_{\kappa\lambda}^{+-}=-2 A_{\kappa\lambda}\) at \(P_{\kappa\lambda}\).

We solve Eqs.~\eqref{eq:trans} and \eqref{eq:electric} for the outgoing fields and use this relation to obtain \(A_{\perp,\kappa\lambda}^i\) and \(A_{\kappa\lambda}\) at \(P_{\kappa\lambda}\),
\begin{equation}
\boxed{\begin{aligned}
 A_{\perp,\kappa\lambda}^i&=A_{\perp,\kappa,\lambda-1}^i+A_{\perp,\kappa-1,\lambda}^i-A_{\perp,\kappa-1,\lambda-1}^i,\\[3pt]
 A_{\kappa\lambda}&=-\tfrac12\Big\{F_{\kappa,\lambda-1}^{+-}+F_{\kappa-1,\lambda}^{+-}-F_{\kappa-1,\lambda-1}^{+-}\\
 &\hspace{30pt}+\ii g[\Delta_{1,\kappa\lambda}^j,\Delta_{2,\kappa\lambda}^j]\Big\}.
\end{aligned}}\label{eq:mk}
\end{equation}
\par\endgroup

\begingroup\advance\baselineskip by -.44pt
At \(P_{11}\) all three incident \(F^{+-}\) vanish and \(\Delta_{1,11}^i=A_1^i\), \(\Delta_{2,11}^i=A_2^i\). Equation~\eqref{eq:mk} recovers the KMW initial conditions in Eq.~\eqref{eq:kmwdata}.

At \(P_{22}\) we express all three incident limits in \(\mathrm{FS}_{21}\). Equation~\eqref{eq:electric} then gives the outgoing longitudinal electric field
\[
 F_{22}^{+-}
 =\underbrace{F_{12}^{+-}+\big(F_{21}^{+-}-F_{11}^{+-}\big)}_{\text{inherited from earlier crossings}}
 +\underbrace{\ii g[\Delta_{1,22}^j,\Delta_{2,22}^j]}_{\text{generated at }P_{22}} .
\]
The difference in parentheses is the discontinuity in \(F^{+-}\) across sheet~2 of nucleus~1 before the crossing (lower blue arrow in Fig.~\ref{fig:graphrules}). Even if the commutator vanishes, the fields inherited from earlier crossings can give a nonzero outgoing \(F^{+-}\).

The matched transverse potential and its transverse derivatives fix the longitudinal magnetic field \(F^{21}\). As shown in Sec.~\ref{sec:between}, away from crossings the regular \(F^{i+}\) is continuous across sheet \(\lambda\) and the regular \(F^{i-}\) across sheet \(\kappa\) when the limits on both sides are expressed in the same gauge. For \(\kappa,\lambda>1\), we take the limits in Eq.~\eqref{eq:rays} along the two outgoing sheets back to \(P_{\kappa\lambda}\). Region \((\kappa,\lambda)\) thus inherits \(F^{i+}\) from \((\kappa,\lambda-1)\) and \(F^{i-}\) from \((\kappa-1,\lambda)\).
\par\endgroup

\section{Boundary conditions for successive sheet crossings}\label{sec:stack}

\begingroup\advance\baselineskip by -.44pt
Equation~\eqref{eq:mk} determines the outgoing gauge potentials at a crossing from the limits of \(A_\perp^i\) and \(F^{+-}\) in the three incident regions. Consider \(P_{22}\) in Fig.~\ref{fig:geometry}(b). Evaluating the solution in region \((1,1)\) at \(P_{22}\) gives one of the three limits directly. The same solution supplies the regular transverse fields that drive the evolution of \(A_\perp^i\) and \(F^{+-}\) along \(P_{21}P_{22}\) and \(P_{12}P_{22}\). Starting from the matched values at \(P_{21}\) and \(P_{12}\), we thus obtain the limits from \((2,1)\) and \((1,2)\) without solving for the fields in the interiors of these two regions. The three incident regions have different FS origins. We choose to match in \(\mathrm{FS}_{21}\), the gauge of region \((2,1)\), and therefore transform the limits from \((1,2)\) and \((1,1)\) into this gauge.

We repeat this procedure at successive crossings to determine the boundary data at last contact \(P_{NN}\). We take the regional solutions as given here and derive them recursively in Sec.~\ref{sec:rec}. To evolve the Glasma beyond last contact, we need the matched values of \(A_\perp^i\) and \(F^{+-}\) at \(P_{NN}\) and the full regular transverse field profile just behind each outgoing sheet. At \(P_{NN}\) itself, these profiles enter the pressure anisotropy and transverse energy flow only through their endpoint values (Sec.~\ref{sec:pressure}).
\par\endgroup

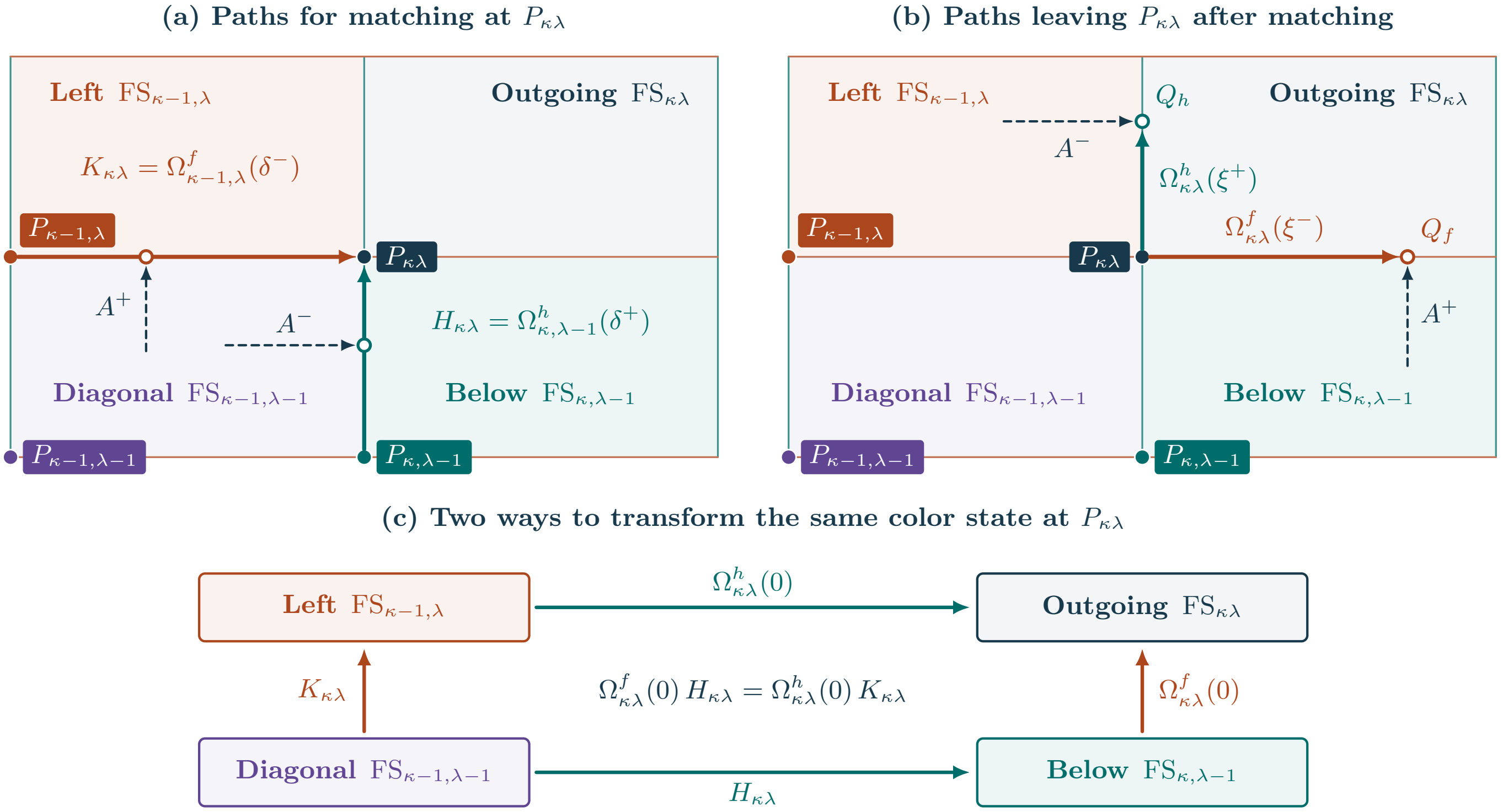
\begin{figure*}[t]
\centering
\resizebox{\textwidth}{!}{%
\begin{tikzpicture}[x=1pt,y=1pt,>=Latex,line cap=round,line join=round,
 every node/.style={font=\small,inner sep=1pt},
 title/.style={font=\small\bfseries,text=navy},
 point/.style={text=white,rounded corners=1.3pt,inner xsep=2.7pt,inner ysep=1.6pt},
 run/.style={line width=1.38pt,-{Latex[length=6pt,width=5pt]},shorten >=2.6pt,shorten <=2.6pt},
 limit/.style={navy,dash pattern=on 2.5pt off 1.9pt,line width=.8pt,-{Latex[length=5pt,width=4pt]},shorten >=2.8pt}]
% Both panels show the same four FS origins as fig:fsorigins.
\foreach \u in {0,264}{
 \begin{scope}[shift={(\u,0)}]
  \fill[clay!7] (-120,0) rectangle (0,68);
  \fill[navy!5] (0,0) rectangle (120,68);
  \fill[vio!6] (-120,-68) rectangle (0,0);
  \fill[sea!7] (0,-68) rectangle (120,0);
  \foreach \x in {-120,0,120} \draw[sea!75,line width=.6pt] (\x,-68)--(\x,68);
  \foreach \y in {-68,0,68} \draw[clay!75,line width=.6pt] (-120,\y)--(120,\y);
  \node[text=clay] at (-79,55) {\textbf{Left}\enspace\(\mathrm{FS}_{\kappa-1,\lambda}\)};
  \node[text=navy] at (77,55) {\textbf{Outgoing}\enspace\(\mathrm{FS}_{\kappa\lambda}\)};
  \node[text=vio] at (-62,-47) {\textbf{Diagonal}\enspace\(\mathrm{FS}_{\kappa-1,\lambda-1}\)};
  \node[text=sea] at (60,-47) {\textbf{Below}\enspace\(\mathrm{FS}_{\kappa,\lambda-1}\)};
  \node[point,fill=clay,above right=3pt] at (-120,0) {\(P_{\kappa-1,\lambda}\)};
  \node[point,fill=vio,right=4pt] at (-120,-68) {\(P_{\kappa-1,\lambda-1}\)};
  \node[point,fill=sea,right=4pt] at (0,-68) {\(P_{\kappa,\lambda-1}\)};
  \foreach \x/\y/\c in {-120/0/clay,0/0/navy,-120/-68/vio,0/-68/sea}
    \draw[fill=\c,draw=white,line width=.55pt] (\x,\y) circle(2.55pt);
 \end{scope}
}
\begin{scope}
 \node[title] at (0,81) {(a) Paths for matching at \(P_{\kappa\lambda}\)};
 \node[point,fill=navy,right=4pt] at (0,0) {\(P_{\kappa\lambda}\)};
 \draw[clay,run] (-120,0)--(0,0);
 \draw[sea,run] (0,-68)--(0,0);
 \node[text=clay] at (-59,30) {\(K_{\kappa\lambda}=\Omega^f_{\kappa-1,\lambda}(\delta^-)\)};
 \node[text=sea] at (60,-22) {\(H_{\kappa\lambda}=\Omega^h_{\kappa,\lambda-1}(\delta^+)\)};
 \draw[limit] (-74,-32)--(-74,0) node[midway,left=3pt] {\(A^+\)};
 \draw[limit] (-47,-30)--(0,-30) node[midway,above=3pt] {\(A^-\)};
 \draw[draw=clay,fill=white,line width=1pt] (-74,0) circle(2.1pt);
 \draw[draw=sea,fill=white,line width=1pt] (0,-30) circle(2.1pt);
\end{scope}
\begin{scope}[shift={(264,0)}]
 \node[title] at (0,81) {(b) Paths leaving \(P_{\kappa\lambda}\) after matching};
 \node[point,fill=navy,left=4pt] at (0,0) {\(P_{\kappa\lambda}\)};
 \draw[clay,run] (0,0)--(90,0) node[midway,above=3pt,text=clay] {\(\Omega^f_{\kappa\lambda}(\xi^-)\)};
 \draw[sea,run] (0,0)--(0,46) node[pos=.58,right=4pt,text=sea] {\(\Omega^h_{\kappa\lambda}(\xi^+)\)};
 \draw[limit] (90,-37)--(90,0) node[midway,right=3pt] {\(A^+\)};
 \draw[limit] (-47,46)--(0,46) node[midway,below=3pt] {\(A^-\)};
 \draw[draw=clay,fill=white,line width=1pt] (90,0) circle(2.1pt) node[above right=3pt,text=clay] {\(Q_f\)};
 \draw[draw=sea,fill=white,line width=1pt] (0,46) circle(2.1pt) node[above right=3pt,text=sea] {\(Q_h\)};
\end{scope}
% Panel (c) compares regional gauges at one point, with the same
% four region colors and matrix colors as in (a) and (b).
\begin{scope}[shift={(132,-147)},
 gauge/.style={rounded corners=2pt,line width=.8pt,minimum height=23pt,
     minimum width=112pt,inner xsep=5pt},
 change/.style={line width=1.2pt,-{Latex[length=5.8pt,width=4.8pt]},
     shorten >=2pt,shorten <=2pt}]
 \node[title] at (0,58) {(c) Two ways to transform the same color state at \(P_{\kappa\lambda}\)};
 \node[gauge,draw=clay,fill=clay!7,text=clay] (fsL) at (-132,28)
    {\textbf{Left}\enspace\(\mathrm{FS}_{\kappa-1,\lambda}\)};
 \node[gauge,draw=navy,fill=navy!5,text=navy] (fsO) at (132,28)
    {\textbf{Outgoing}\enspace\(\mathrm{FS}_{\kappa\lambda}\)};
 \node[gauge,draw=vio,fill=vio!6,text=vio] (fsD) at (-132,-28)
    {\textbf{Diagonal}\enspace\(\mathrm{FS}_{\kappa-1,\lambda-1}\)};
 \node[gauge,draw=sea,fill=sea!7,text=sea] (fsB) at (132,-28)
    {\textbf{Below}\enspace\(\mathrm{FS}_{\kappa,\lambda-1}\)};
 \draw[change,clay] (fsD.north)--(fsL.south)
    node[midway,left=4pt] {\(K_{\kappa\lambda}\)};
 \draw[change,sea] (fsD.east)--(fsB.west)
    node[midway,below=2pt] {\(H_{\kappa\lambda}\)};
 \draw[change,sea] (fsL.east)--(fsO.west)
    node[midway,above=2pt] {\(\Omega^h_{\kappa\lambda}(0)\)};
 \draw[change,clay] (fsB.north)--(fsO.south)
    node[midway,right=4pt] {\(\Omega^f_{\kappa\lambda}(0)\)};
 \node[text=navy] at (0,0)
    {\(\Omega^f_{\kappa\lambda}(0)\,H_{\kappa\lambda}
          =\Omega^h_{\kappa\lambda}(0)\,K_{\kappa\lambda}\)};
\end{scope}
\end{tikzpicture}}
\caption{Matching at \(P_{\kappa\lambda}\) with \(\kappa,\lambda>1\) requires three field limits in the same gauge (Fig.~\ref{fig:graphrules}). We choose \(\mathrm{FS}_{\kappa,\lambda-1}\) with origin \(P_{\kappa,\lambda-1}\) (Fig.~\ref{fig:fsorigins}), so the limit from \((\kappa,\lambda-1)\) needs no transformation. Orange arrows refer to sheet \(\lambda\) of nucleus~2 and teal arrows to sheet \(\kappa\) of nucleus~1. In (a) and (b), solid arrows give the integration directions for Eq.~\eqref{eq:sheetf} on the horizontal segments and Eq.~\eqref{eq:sheeth} on the vertical segments. The open circles mark arbitrary points on the sheets. At each point we take the limit of the potential from the side indicated by the dashed arrow. \textbf{(a)} Both paths into \(P_{\kappa\lambda}\) use the potential in region \((\kappa-1,\lambda-1)\). Integrating horizontally with \(A^+\) gives \(K_{\kappa\lambda}\), which maps the gauge of this region to \(\mathrm{FS}_{\kappa-1,\lambda}\) at the crossing. Integrating vertically with \(A^-\) gives \(H_{\kappa\lambda}\), which maps it to \(\mathrm{FS}_{\kappa,\lambda-1}\). We therefore apply \(H_{\kappa\lambda}\) to the limit from \((\kappa-1,\lambda-1)\) and \(K_{\kappa\lambda}^{-1}\) followed by \(H_{\kappa\lambda}\) to the limit from \((\kappa-1,\lambda)\). \textbf{(b)} With \((\xi^-,\xi^+)\) measured from \(P_{\kappa\lambda}\), follow the two outgoing sheets to \(Q_f=(\xi^-,0)\) and \(Q_h=(0,\xi^+)\). Use \(A^+\) from \((\kappa,\lambda-1)\) below the horizontal sheet to obtain \(\Omega^f_{\kappa\lambda}\) at \(Q_f\) and \(A^-\) from \((\kappa-1,\lambda)\) to the left of the vertical sheet to obtain \(\Omega^h_{\kappa\lambda}\) at \(Q_h\). These transformations give the transverse field profiles in \(\mathrm{FS}_{\kappa\lambda}\) [Eq.~\eqref{eq:rays}]. \textbf{(c)} The colored arrows now connect the gauges on opposite sides of each sheet at the same spacetime point \(P_{\kappa\lambda}\). Each route combines an endpoint matrix from (a) with an initial matrix from (b). Compatibility requires both routes from \(\mathrm{FS}_{\kappa-1,\lambda-1}\) to \(\mathrm{FS}_{\kappa\lambda}\) to give the same result for every quark color state [Eq.~\eqref{eq:vertexpaths}]. We use the residual freedom in \(\mathrm{FS}_{\kappa\lambda}\) to set \(\Omega^f_{\kappa\lambda}(0)=\mathbf1\) at every transverse position. The equality in (c) then gives \(\Omega^h_{\kappa\lambda}(0)=H_{\kappa\lambda}K_{\kappa\lambda}^{-1}\).}
\label{fig:fspaths}
\end{figure*}

\subsection{Gauge transformations along the sheets and at crossings}\label{sec:crossinggauges}

At last contact \(P_{NN}\), each of the two sheets has already crossed \(N-1\) sheets of the opposing nucleus. For \(N>1\), this is an example of an interior crossing \(P_{\kappa\lambda}\), where \(\kappa,\lambda>1\). At a leading crossing, at least one of the two sheets is the first in its nucleus (\(\kappa=1\) or \(\lambda=1\)).

\looseness=1 At an interior crossing \(P_{\kappa\lambda}\), we match in \(\mathrm{FS}_{\kappa,\lambda-1}\), with origin \(P_{\kappa,\lambda-1}\) (Fig.~\ref{fig:fsorigins}). The limit from \((\kappa,\lambda-1)\) is already in this gauge. Let \(H_{\kappa\lambda}\) and \(K_{\kappa\lambda}\) denote the gauge transformations at the ends of the incoming vertical and horizontal segments in Fig.~\ref{fig:fspaths}(a), respectively. We apply \(H_{\kappa\lambda}\) to the limit from \((\kappa-1,\lambda-1)\). For the limit from \((\kappa-1,\lambda)\), we first apply \(K_{\kappa\lambda}^{-1}\) to return to \(\mathrm{FS}_{\kappa-1,\lambda-1}\), then apply \(H_{\kappa\lambda}\). Each incoming segment at one crossing is an outgoing segment at an earlier crossing. We therefore first derive how the gauge transformations vary along the two outgoing segments in Fig.~\ref{fig:fspaths}(b). We measure \(\xi^\pm\) from \(P_{\kappa\lambda}\). Figure~\ref{fig:fsorigins} gives the coordinate shifts to the incident \mbox{FS origins.}

\phantomsection\label{gauge:action}\looseness=1 A gauge transformation \(\Omega(x^-,x^+,\ctr)\in\mathrm{SU}(N_c)\) maps a quark color state \(\chi\in\mathbb C^{N_c}\) to \(\Omega\chi\) and acts on the~fields~as
\[
 \begin{aligned}
 \mathcal T_\Omega[A^\mu]&=\Omega A^\mu\Omega^\dagger+\tfrac{\ii}{g}\Omega\partial^\mu\Omega^\dagger,\\
 \mathcal T_\Omega[F^{\mu\nu}]&=\Omega F^{\mu\nu}\Omega^\dagger .
 \end{aligned}
\]
\looseness=1 Since the transformation of \(A_\perp^i\) contains a transverse derivative of \(\Omega\), we require unique limits of both \(\Omega\) and \(\partial^i\Omega\) at the crossings where a sheet segment begins or ends. The color current transforms in the same way as \(F^{\mu\nu}\). If \(\Omega\) varies across a layer, we first transform the current at each point and then integrate across the layer. For \(\Omega\) smooth across the sheet and held fixed in the thin-sheet limit, Eq.~\eqref{eq:weakcurrent} gives \(\rho'=\Omega\rho\Omega^\dagger\) for the color charge per unit transverse area, with \(\Omega\) evaluated on~the~sheet.

Let \(A^\mu\) denote the gauge potential in the incident region. To express it in the outgoing gauge \(\mathrm{FS}_{\kappa\lambda}\) with origin \(P_{\kappa\lambda}\), we impose Eq.~\eqref{eq:localfs} on \(\mathcal T_\Omega[A^\mu]\). Multiplying on the right by \(\Omega\) and using \(\partial^\mu(\Omega\Omega^\dagger)=0\) gives
\begin{equation}
 (\xi^-\partial_-+\xi^+\partial_+)\Omega
 =-\ii g\,\Omega(\xi^- A^++\xi^+ A^-).
 \label{eq:fstransport}
\end{equation}

On the outgoing horizontal segment, \(\xi^+=0\), so only \(A^+\) enters the right side of Eq.~\eqref{eq:fstransport}. Similarly, only \(A^-\) enters on the vertical segment, where \(\xi^-=0\). For \(\lambda>1\), \(A^+\) can be nonzero just below the horizontal sheet in \(\mathrm{FS}_{\kappa,\lambda-1}\), yet it vanishes just above the sheet in \(\mathrm{FS}_{\kappa\lambda}\). We therefore compare the two sides of each sheet in a single gauge away from crossings. Throughout the horizontal layer of sheet \(\lambda\), we choose \(A^-=0\). The definition of \(F^{+-}\) in Eq.~\eqref{eq:fieldstrength} then gives \(\partial_+A^+=-F^{+-}\). Since \(F^{+-}\) remains bounded as the layer shrinks, integration across its width \(2w_2\) at fixed \(x^-,\ctr\) gives a difference of order \(w_2\) between the two edge values of \(A^+\). Under the assumptions of Appendix~\ref{app:crossbounds}, the two limits therefore agree in this gauge. Similarly, throughout the vertical layer of sheet \(\kappa\), we choose \(A^+=0\) and integrate \(\partial_-A^-=F^{+-}\) at fixed \(x^+,\ctr\) to establish continuity of \(A^-\). The difference between the regional limits of each component thus comes entirely from the change of gauge. We can therefore use the incident limits in Eq.~\eqref{eq:fstransport}. In Fig.~\ref{fig:fspaths}(b), the dashed arrows indicate from which side of each sheet we take the incident potential. The solid arrows indicate the directions along which we integrate Eq.~\eqref{eq:fstransport}.

We take the regular transverse field limits from inside the outgoing region \((\kappa,\lambda)\). With the other coordinates fixed, we write \(X(a\pm0)=\lim_{\epsilon\downarrow0}X(a\pm\epsilon)\), abbreviated as \(X(0^\pm)\) at \(a=0\). In \(\mathrm{FS}_{\kappa\lambda}\), the profiles on the horizontal and vertical sheets are \(f^i_{\kappa\lambda}(\xi^-)=F^{i+}_{\kappa\lambda}(\xi^-,0^+)\) and \(h^i_{\kappa\lambda}(\xi^+)=F^{i-}_{\kappa\lambda}(0^+,\xi^+)\), respectively. We denote the gauge transformations used to obtain these profiles by \(\Omega^f_{\kappa\lambda}\) and \(\Omega^h_{\kappa\lambda}\). We label each profile and its gauge transformation by the crossing where the segment begins, and each endpoint matrix by the crossing where it ends. Thus \(f^i_{12},\Omega^f_{12},K_{22}\) refer to the horizontal segment \(P_{12}P_{22}\), and \(h^i_{21},\Omega^h_{21},H_{22}\) to the vertical segment \(P_{21}P_{22}\).

On the horizontal sheet (\(\lambda>1\)), \(\Omega^f\equiv\Omega^f_{\kappa\lambda}(\xi^-)\) transforms the incident limit from \(\mathrm{FS}_{\kappa,\lambda-1}\) to \(\mathrm{FS}_{\kappa\lambda}\) at \(Q_f=(\xi^-,0)\). Measured from the incident FS origin \(P_{\kappa,\lambda-1}\), the arguments of the incident potential are \((\xi^-,\delta^+-0)\). Using \(A^\pm=\pm\xi^\pm A\) in the local coordinates of the incident region (Sec.~\ref{sec:crossframes}) gives the first line below. Setting \(\xi^+=0\) in Eq.~\eqref{eq:fstransport} and dividing by \(\xi^->0\) gives the second,
\begin{equation}
 \begin{aligned}
 A^+_{\kappa,\lambda-1}&=\delta^+A_{\kappa,\lambda-1},\\
 \partial_-\Omega^f&=-\ii g\,\Omega^f A^+_{\kappa,\lambda-1}
                   =-\ii g\,\delta^+\,\Omega^f A_{\kappa,\lambda-1}.
 \end{aligned}\label{eq:sheetf}
\end{equation}
Similarly, on the vertical sheet (\(\kappa>1\)), \(\Omega^h\equiv\Omega^h_{\kappa\lambda}(\xi^+)\) transforms the incident limit from \(\mathrm{FS}_{\kappa-1,\lambda}\) to \(\mathrm{FS}_{\kappa\lambda}\) at \(Q_h=(0,\xi^+)\). The incident potential has arguments \((\delta^--0,\xi^+)\) measured from \(P_{\kappa-1,\lambda}\). Applying the same parametrization and setting \(\xi^-=0\), \(\xi^+>0\) in Eq.~\eqref{eq:fstransport} gives
\begin{equation}
 \begin{aligned}
 A^-_{\kappa-1,\lambda}&=-\delta^-A_{\kappa-1,\lambda},\\
 \partial_+\Omega^h&=-\ii g\,\Omega^h A^-_{\kappa-1,\lambda}
                   =+\ii g\,\delta^-\,\Omega^h A_{\kappa-1,\lambda}.
 \end{aligned}\label{eq:sheeth}
\end{equation}
In each transformation the derivative term cancels the rotated incident potential along the sheet, giving \(A'^+(Q_f)=A'^-(Q_h)=0\), as required by the outgoing FS gauge condition~\eqref{eq:localfs}. For \(\lambda=1\) we use the isolated-nucleus gauge \(A^+=0\) in \((\kappa,0)\). For \(\kappa=1\) we use \(A^-=0\) in \((0,\lambda)\) (Sec.~\ref{sec:leading}).

For \(\kappa>1\), a color charge on sheet \(\kappa\) of nucleus~1 moves along \(x^-=x_\kappa^-\). In \(\mathrm{FS}_{\kappa\lambda}\) this trajectory lies at local \(\xi^-=0\), where \(A^-=0\) by Eq.~\eqref{eq:localfs}. The Wilson line along this segment is therefore \(\mathbf1\). In \(\mathrm{FS}_{\kappa-1,\lambda}\) the same trajectory lies at local \(\xi^-=\delta^-\), so the Wilson line \(W_h(\xi^+)\) from \(P_{\kappa\lambda}\) to \(Q_h\) can differ from \(\mathbf1\). Equation~\eqref{eq:sheeth} gives \(\Omega^h(\xi^+)=\Omega^h(0)W_h^{-1}(\xi^+)\) (Appendix~\ref{app:segments}). The inverse Wilson line undoes the color rotation along the segment in \(\mathrm{FS}_{\kappa-1,\lambda}\), while \(\Omega^h(0)\) changes the gauge at \(P_{\kappa\lambda}\). Similarly, for \(\lambda>1\), Eq.~\eqref{eq:sheetf} gives \(\Omega^f(\xi^-)=\Omega^f(0)W_f^{-1}(\xi^-)\), where \(W_f\) runs from \(P_{\kappa\lambda}\) to \(Q_f\) in \(\mathrm{FS}_{\kappa,\lambda-1}\).

We now return to the two segments ending at an interior crossing \(P_{\kappa\lambda}\) [Fig.~\ref{fig:fspaths}(a)]. Along the vertical segment from \(P_{\kappa,\lambda-1}\), we integrate Eq.~\eqref{eq:sheeth} with \(A^-\). Along the horizontal segment from \(P_{\kappa-1,\lambda}\), we integrate Eq.~\eqref{eq:sheetf} with \(A^+\). Both potentials come from region \((\kappa-1,\lambda-1)\). Evaluating the two gauge transformations at \(P_{\kappa\lambda}\) gives
\[
 H\equiv H_{\kappa\lambda}=\Omega^h_{\kappa,\lambda-1}(\delta^+),\qquad
 K\equiv K_{\kappa\lambda}=\Omega^f_{\kappa-1,\lambda}(\delta^-).
\]
At \(P_{\kappa\lambda}\), \(H\) and \(K\) map \(\mathrm{FS}_{\kappa-1,\lambda-1}\) to \(\mathrm{FS}_{\kappa,\lambda-1}\) below and \(\mathrm{FS}_{\kappa-1,\lambda}\) on the left, respectively.

The same crossing \(P_{\kappa\lambda}\) is the starting point of the two outgoing segments in Fig.~\ref{fig:fspaths}(b). Equation~\eqref{eq:fstransport} leaves their initial matrices \(\Omega^f_{\kappa\lambda}(0)\) and \(\Omega^h_{\kappa\lambda}(0)\) undetermined. The residual freedom in the outgoing gauge lets us choose one matrix. To fix the other, we assume that both routes in Fig.~\ref{fig:fspaths}(c) give the same result for every quark color state at \(P_{\kappa\lambda}\). To state this assumption precisely, choose an arbitrary reference gauge. For each of the four regions \(R\), let \(V_R(\ctr)\) transform a quark color state from the gauge of \(R\) to the reference gauge. We require \(V_R\) to be differentiable in \(\ctr\) and to have the same value at the crossing on both edges of \(R\). Each transformation from region \(R\) to an adjacent region \(S\) must then equal \(V_S^{-1}V_R\). Appendix~\ref{app:paths} gives a sufficient condition for compatibility. In addition to a uniform bound on \(F^{+-}\) as the overlap shrinks, we require the Wilson lines along its edges, expressed in the chosen regional bases, to approach the corresponding gauge transformations at the crossing.

At \(P_{\kappa\lambda}\) we can transform a quark color state from \(\mathrm{FS}_{\kappa-1,\lambda-1}\) to \(\mathrm{FS}_{\kappa\lambda}\) in two ways [Fig.~\ref{fig:fspaths}(c)]. Through region \((\kappa,\lambda-1)\), we first apply \(H\) and then \(\Omega^f_{\kappa\lambda}(0)\). Through region \((\kappa-1,\lambda)\), we first apply \(K\) and then \(\Omega^h_{\kappa\lambda}(0)\). In either case the matrices associated with the intermediate region cancel, giving
\begin{equation}
 \belowdisplayskip=\baselineskip
 \thickmuskip=2mu
 \Omega^f_{\kappa\lambda}(0)H=\Omega^h_{\kappa\lambda}(0)K
 \Rightarrow
 [\Omega^f_{\kappa\lambda}(0)]^{-1}\Omega^h_{\kappa\lambda}(0)=HK^{-1}.\label{eq:vertexpaths}
\end{equation}
Conversely, if Eq.~\eqref{eq:vertexpaths} holds, we can choose any one of the four regional gauges as the reference gauge. Both routes from the opposite region then give the same transformation. This equality concerns gauge transformations at a single spacetime point. Wilson lines along distinct paths can differ (Appendix~\ref{app:rowsum}). For matching, \(HK^{-1}\) transforms the incident limit from \((\kappa-1,\lambda)\) into \(\mathrm{FS}_{\kappa,\lambda-1}\). Equation~\eqref{eq:vertexpaths} fixes only the relative transformation between the two initial matrices, leaving one of them free to choose.

\phantomsection\label{gauge:initial}We use this freedom to keep the matched values of \(A_\perp^i\) and \(F^{+-}\) unchanged when we pass to the outgoing gauge \(\mathrm{FS}_{\kappa\lambda}\) at the crossing. A residual gauge transformation preserves the FS condition with origin \(P_{\kappa\lambda}\). Since the potential already satisfies Eq.~\eqref{eq:localfs}, the right side of Eq.~\eqref{eq:fstransport} vanishes, giving \((\xi^-\partial_-+\xi^+\partial_+)\Omega_{\rm res}=0\). Thus \(\Omega_{\rm res}\) is constant along each straight line from \(P_{\kappa\lambda}\) at fixed \(\ctr\). Requiring unique limits of \(\Omega_{\rm res}\) and \(\partial^i\Omega_{\rm res}\) at the crossing leaves a single transformation \(\Omega_{\rm res}(\ctr)\) independent of \(\xi^\pm\). Since we change only the outgoing gauge, this matrix multiplies both initial matrices on the left [Fig.~\ref{fig:fspaths}(c)]. Let \(\Omega_0(\ctr)\) denote the initial value of \(\Omega^f_{\kappa\lambda}\) before we fix this residual freedom. At every crossing we choose \(\Omega_{\rm res}=\Omega_0^\dagger\), so
\[
 \Omega^f_{\kappa\lambda}(0,\ctr)=\Omega_{\rm res}\Omega_0=\Omega_0^\dagger\Omega_0=\mathbf1 .
\]
At an interior crossing Eq.~\eqref{eq:vertexpaths} then fixes the other initial matrix, \(\Omega_{\kappa\lambda}\equiv\Omega^h_{\kappa\lambda}(0,\ctr)=HK^{-1}\). It equals \(\mathbf1\) if and only if \(H=K\).

For example, in a formal expansion in the sheet spacings, the leading term in \(\Omega_{22}-\mathbf1\) is \(-\ii g\,\delta^-\delta^+ F^{+-}_{11}(P_{11})\) (Appendix~\ref{app:segments}). It is proportional to the longitudinal electric field at first contact and to the area \(\delta^-\delta^+\) of region \((1,1)\) in the \((x^-,x^+)\) plane.

At leading crossings we use the matching gauges of Sec.~\ref{sec:crossframes}. At \(P_{\kappa1}\), \(\Omega^f_{\kappa1}(0)\) transforms from the \(A^+=0\) gauge in \((\kappa,0)\) to \(\mathrm{FS}_{\kappa1}\). At \(P_{1\lambda}\), \(\Omega^h_{1\lambda}(0)\) transforms from the \(A^-=0\) gauge in \((0,\lambda)\) to \(\mathrm{FS}_{1\lambda}\). As shown in Sec.~\ref{sec:leading}, \(\Omega^f_{\kappa\lambda}(0)=\Omega^h_{\kappa\lambda}(0)=\mathbf1\) whenever \(\kappa=1\) or \(\lambda=1\), so \(\Omega_{\kappa1}=\Omega_{1\lambda}=\mathbf1\).

At an interior crossing \(P_{\kappa\lambda}\) with \(\kappa,\lambda>1\), we match in \(\mathrm{FS}_{\kappa,\lambda-1}\). For \(X=A_\perp^i,F^{+-}\), subtract the light-cone coordinates of each incident field's FS origin from those of \(P_{\kappa\lambda}\) to obtain its local arguments (Fig.~\ref{fig:fsorigins}). \phantomsection\label{gauge:incident}We denote the three incident limits expressed in \(\mathrm{FS}_{\kappa,\lambda-1}\) by \(\widehat X\). They are
\[
 \begin{aligned}
 \text{Below}\quad &\widehat X_{\kappa,\lambda-1}=X_{\kappa,\lambda-1}(0^+,\delta^+-0),\\
 \text{Left}\quad &\widehat X_{\kappa-1,\lambda}=\mathcal T_{HK^{-1}}[X_{\kappa-1,\lambda}(\delta^--0,0^+)],\\
 \text{Diagonal}\quad &\widehat X_{\kappa-1,\lambda-1}=\mathcal T_H[X_{\kappa-1,\lambda-1}(\delta^--0,\delta^+-0)].
 \end{aligned}
\]
When transforming \(A_\perp^i\), we include the transverse derivative term in \(\mathcal T_\Omega[A_\perp^i]\). We use these hatted limits to evaluate \(\Delta_{1,\kappa\lambda}^i\) and \(\Delta_{2,\kappa\lambda}^i\) in Eq.~\eqref{eq:incidentdiff} and then apply Eq.~\eqref{eq:mk}. In Appendix~\ref{app:cornerlimits} we assume that the three incident corner limits in the local \(A^-=0\) gauge agree with these hatted limits. Since we choose \(\Omega^f_{\kappa\lambda}(0,\ctr)=\mathbf1\) at every transverse position, its transverse derivative also vanishes at the crossing. We can therefore use the matched values of \(A_\perp^i\) and \(F^{+-}\) directly as initial values in \(\mathrm{FS}_{\kappa\lambda}\).

\subsection{Partial Wilson lines and matching at leading crossings}\label{sec:leading}

The three incident regions at \(P_{22}\) have their FS origins at the leading crossings \(P_{11}\), \(P_{21}\), and \(P_{12}\) [Fig.~\ref{fig:geometry}(b)]. To apply the matching procedure of Sec.~\ref{sec:crossinggauges} at \(P_{22}\), we must first determine the fields at these earlier crossings. We now show that the matched potentials \(A_\perp^i\) and \(A\) retain the KMW form of Eq.~\eqref{eq:kmwdata} at every leading crossing \(P_{\kappa1}\) or \(P_{1\lambda}\), even at finite sheet spacings. For each nucleus we construct the transverse potential from the partial Wilson line through the sheet involved in the crossing.

For nucleus~1 alone, the Yang--Mills equations take a particularly simple form in covariant gauge, \(\partial_\mu A^\mu_{\rm cov}=0\). We take a solution with only one nonzero component, \(A^+_{\rm cov}(x^-,\ctr)=\sum_{\kappa=1}^{N}A^+_{1,\kappa,\rm cov}(x^-,\ctr)\), where \(A^+_{1,\kappa,\rm cov}\) is the contribution from sheet \(\kappa\). Since \(A^i_{\rm cov}=0\), the transverse covariant derivative reduces to an ordinary derivative. Substituting \(F^{i+}=\partial^i A^+_{\rm cov}\) and \(F^{+-}=0\) into the \(+\) component of the Yang--Mills equations (Sec.~\ref{sec:kmw}) gives the transverse Poisson equation
\begin{equation}
 -\Delta_\perp A^+_{\rm cov}=J^+_{\rm cov},\qquad
 \Delta_\perp=\partial_x^2+\partial_y^2 .
 \label{eq:poissoncov}
\end{equation}
Here \(J^+_{\rm cov}\) is the color current of nucleus~1 in covariant gauge. With fixed transverse boundary conditions we solve Eq.~\eqref{eq:poissoncov} at each \(x^-\). Since the layers of nucleus~1 do not overlap, only sheet \(\kappa\) contributes to the current within \(|x^--x_\kappa^-|\leq w_1\).

To obtain the transverse potential in region \((\kappa,0)\), we transform to the light-cone gauge \(A^+=0\) of Sec.~\ref{sec:crossinggauges}. Setting \(\mathcal T_U[A^+_{\rm cov}]=0\) in the \hyperref[gauge:action]{transformation law} of Sec.~\ref{sec:crossinggauges} and multiplying on the left by \(U^\dagger\) gives \(\partial_-U^\dagger=\ii g A^+_{\rm cov}U^\dagger\). A bracketed index after the nucleus label counts the sheets included. We set \(U_{1[0]}=\mathbf1\) ahead of the first sheet and integrate in order of increasing \(x^-\) at fixed \(\ctr\). The path-ordering operator \(\mathcal P\) places factors at larger \(x^-\) to the left. Integrating across sheet \(\kappa\) gives the first line below, while transforming \(A^i_{\rm cov}=0\) gives the second~\cite{ILM,IVReview},
\begin{equation}
 \belowdisplayskip=\baselineskip
\thickmuskip=2mu
\begin{aligned}
 U_{1[\kappa]}^\dagger&=\mathcal P\exp\!\left[\ii g\!\int_{x_\kappa^- - w_1}^{x_\kappa^- + w_1}\!\dd x^-\, A^+_{1,\kappa,\rm cov}(x^-)\right]U_{1[\kappa-1]}^\dagger,\\
 A_{1[\kappa]}^i&=\frac{\ii}{g}U_{1[\kappa]}\partial^i U_{1[\kappa]}^\dagger .
\end{aligned}\label{eq:partialwilson}
\end{equation}
In covariant gauge, the partial Wilson line \(U_{1[\kappa]}^\dagger\) rotates the color state \(\chi\) of a quark as it traverses the first \(\kappa\) sheets of nucleus~1. Its inverse \(U_{1[\kappa]}\) transforms the gauge potential to light-cone gauge in \((\kappa,0)\). The full nucleus gives \(U_{1[N]}^\dagger\). If the potentials at different \(x^-\) within a sheet do not commute, changing their order in Eq.~\eqref{eq:partialwilson} can change \(U_{1[\kappa]}^\dagger\) even at fixed integrated color charge density. We can specify the partial Wilson lines directly in place of the longitudinal charge distribution within each sheet.

For nucleus~2, we interchange \(+\) and \(-\) in Eqs.~\eqref{eq:poissoncov} and~\eqref{eq:partialwilson}. In the partial Wilson line \(U_{2[\lambda]}^\dagger\), the operator \(\mathcal P\) places factors at larger \(x^+\) to the left. Its inverse \(U_{2[\lambda]}\) transforms the potential from covariant gauge to the light-cone gauge \(A^-=0\), giving \(A_{2[\lambda]}^i\) in \((0,\lambda)\). We evaluate the ordered products for both nuclei at finite sheet widths and then take \(w_1,w_2\to0\) at fixed \(N\), sheet positions and partial Wilson lines (Appendix~\ref{app:thin}).

We call these two light-cone gauges the exterior gauges. At each leading crossing after \(P_{11}\), two of the three incident regions share the same exterior gauge. At \(P_{21}\), for example, Eq.~\eqref{eq:partialwilson} gives \(A_{1[1]}^i\) in \((1,0)\) and \(A_{1[2]}^i\) in \((2,0)\). Although the transverse potentials can differ, both are expressed in the same \(A^+=0\) gauge of nucleus~1.

Our choice \(A^\mu=0\) in region \((0,0)\) gives \(A_{1[0]}^i=A_{2[0]}^i=0\). With the same color basis for both nuclei in \((0,0)\) and the residual gauge choice of Sec.~\ref{sec:crossinggauges}, we have \(\Omega^f_{11}(0)=\Omega^h_{11}(0)=\mathbf1\). Along the leading horizontal sheet of nucleus~2, \(A^+=0\) in the exterior gauge of nucleus~1, so Eq.~\eqref{eq:fstransport} gives \(\partial_-\Omega^f_{\kappa1}=0\). Similarly, along the leading vertical sheet of nucleus~1, \(A^-=0\) in the exterior gauge of nucleus~2 gives \(\partial_+\Omega^h_{1\lambda}=0\). At \(P_{21}\), the transformation from \((1,0)\) to \((1,1)\) is therefore \(\Omega^f_{11}(\delta^-)=\mathbf1\). Since \((1,0)\) and \((2,0)\) already share the same gauge, the compatibility argument leading to Eq.~\eqref{eq:vertexpaths} gives \(\Omega^h_{21}(0)=\Omega^f_{21}(0)=\mathbf1\). Repeating this argument along the two leading sheets shows that both transformations into the outgoing FS gauge start at the identity at every leading crossing.

\begin{figure*}[t]
\centering
\resizebox{\textwidth}{!}{%
\begin{tikzpicture}[x=1cm,y=1cm,line cap=round,line join=round,
 every node/.style={inner sep=1.4pt,text=navy},
 heading/.style={font=\bfseries,anchor=base},
 flow/.style={line width=1.32pt,-{Latex[length=6pt,width=5pt]}},
 approach/.style={draw=navy,line width=.78pt,dash pattern=on 2.3pt off 1.7pt,-{Latex[length=4.5pt,width=4.1pt]}},
 window/.style={line width=.55pt},
 gauge/.style={draw=#1,fill=#1!7,text=#1,rounded corners=2pt,line width=.82pt,inner xsep=4.3pt,minimum width=4.06cm,minimum height=.80cm,font=\normalsize},
 change/.style={line width=1pt,-{Latex[length=5.5pt,width=5.1pt]},shorten <=1.4pt,shorten >=1.4pt}]
% Panel (a). These arrows are in spacetime.
\begin{scope}
 \node[heading] at (3.05,4.68) {(a) Evolution to \(P_{22}\)};
 \fill[vio!6] (.58,.54) rectangle (4.34,3.10);
 \fill[clay!7] (.58,3.10) rectangle (4.34,4.12);
 \fill[sea!7] (4.34,.54) rectangle (5.95,3.10);
 \draw[window,clay] (.30,.54)--(5.95,.54);
 \draw[window,sea] (.58,.54)--(.58,4.12);
 \draw[window,clay!75] (4.34,3.10)--(5.95,3.10);
 \draw[window,sea!75] (4.34,3.10)--(4.34,4.12);
 \draw[flow,clay,shorten >=2.6pt] (.58,3.10)--(4.34,3.10)
   node[pos=.62,below=2pt,text=clay] {\(\Omega^f_{12}(\xi^-)\)};
 \draw[flow,sea,shorten >=2.6pt] (4.34,.54)--(4.34,3.10)
   node[pos=.59,left=2pt,text=sea] {\(\Omega^h_{21}(\xi^+)\)};
 \foreach \x/\y in {.58/.54,.58/3.10,4.34/.54,4.34/3.10} \fill[navy] (\x,\y) circle (1.85pt);
 \node[below=2pt] at (.58,.54) {\(P_{11}\)};
 \node[below=2pt] at (4.34,.54) {\(P_{21}\)};
 \node[below right=1pt] at (.58,3.10) {\(P_{12}\)};
 \node[above right=1pt] at (4.34,3.10) {\(\boldsymbol{P_{22}}\)};
 \node[text=vio] at (1.33,1.00) {\(\boldsymbol{(1,1)}\)};
 \node[text=clay] at (1.28,3.66) {\((1,2)\)};
 \node[text=sea] at (5.14,.99) {\((2,1)\)};
 \draw[approach] (1.91,1.82)--(1.91,3.04);
 \node[left=2pt] at (1.91,2.04) {\(F_{11}^{i+}\)};
 \node[above=3pt,text=clay] at (2.96,3.10) {\(f_{12}^i(\xi^-)\)};
 \draw[approach] (2.62,1.51)--(4.28,1.51);
 \node[below=2pt] at (3.38,1.51) {\(F_{11}^{i-}\)};
 \node[right=2pt,text=sea] at (4.34,1.84) {\(h_{21}^i(\xi^+)\)};
 \draw[navy!75,thin,-{Latex[length=3.7pt]}] (5.07,.13)--(5.62,.13) node[right] {\(x^-\)};
 \draw[navy!75,thin,-{Latex[length=3.7pt]}] (.07,3.42)--(.07,3.95) node[above] {\(x^+\)};
\end{scope}
% Panel (b). Gauge maps at a single event, with no spacetime axes.
\begin{scope}[xshift=6.41cm]
 \node[heading] at (3.61,4.68) {(b) Gauge transformations at \(P_{22}\)};
% Each box names the gauge and its origin. The maps act at P22.
 \node[gauge=clay] (g12) at (2.38,3.75)
   {\(\mathrm{FS}_{12}\quad\text{origin }P_{12}\)};
 \node[gauge=vio] (g11) at (2.38,2.13)
   {\(\mathrm{FS}_{11}\quad\text{origin }P_{11}\)};
 \node[gauge=sea,fill=sea,text=white] (g21) at (2.38,.51)
   {\(\mathrm{FS}_{21}\quad\text{origin }P_{21}\)};
 \draw[change,clay] ([xshift=-8pt]g11.north)--node[left=2pt,text=clay] {\(K_{22}\)} ([xshift=-8pt]g12.south);
 \draw[change,clay] ([xshift=8pt]g12.south)--node[right=2pt,text=clay] {\(K_{22}^{-1}\)} ([xshift=8pt]g11.north);
 \draw[change,sea] (g11.south)--node[right=2pt,text=sea] {\(H_{22}\)} (g21.north);
 \draw[change,navy,rounded corners=4pt] (g12.east)--(5.97,3.75)--(5.97,.51)--(g21.east);
 \node[fill=white,align=center,inner sep=1.7pt] at (5.97,2.13) {\(\Omega_{22}=H_{22}K_{22}^{-1}\)};
\end{scope}
% Panel (c). Both regular limits are expressed in the outgoing local FS gauge.
\begin{scope}[xshift=14.02cm]
 \node[heading] at (3.05,4.68) {(c) Profiles leaving \(P_{\kappa\lambda}\)};
 \fill[vio!6] (.05,.06) rectangle (2.24,1.67);
 \node[text=vio,font=\footnotesize] at (1.14,.54) {\((\kappa{-}1,\lambda{-}1)\)};
 \fill[clay!7] (.05,1.67) rectangle (2.24,4.05);
 \fill[sea!7] (2.24,.06) rectangle (5.57,1.67);
 \fill[navy!5] (2.24,1.67) rectangle (5.57,4.05);
 \draw[window,sea] (2.24,.06)--(2.24,1.67);
 \draw[window,clay] (.05,1.67)--(2.24,1.67);
 \draw[flow,sea] (2.24,1.67)--(2.24,4.19) node[right=2pt,text=sea] {\(\xi^+\)};
 \draw[flow,clay] (2.24,1.67)--(5.74,1.67) node[right,text=clay] {\(\xi^-\)};
 \fill[navy] (2.24,1.67) circle (2pt);
 \node[below left=1pt] at (2.24,1.67) {\(P_{\kappa\lambda}\)};
 \node at (1.14,3.68) {\((\kappa{-}1,\lambda)\)};
 \node at (4.04,3.68) {\(\boldsymbol{(\kappa,\lambda)}\)};
 \node at (3.94,.39) {\((\kappa,\lambda{-}1)\)};
 \node at (.79,2.89) {\(F^{i-}_{\kappa-1,\lambda}\)};
 \draw[approach] (1.46,2.89)--(2.18,2.89);
 \node[right=3pt,text=sea] at (2.24,2.89) {\(h_{\kappa\lambda}^i(\xi^+)\)};
 \node[left=3pt] at (4.49,1.1) {\(F^{i+}_{\kappa,\lambda-1}\)};
 \draw[approach] (4.49,.75)--(4.49,1.61);
 \node[above=3pt,text=clay] at (4.49,1.67) {\(f_{\kappa\lambda}^i(\xi^-)\)};
\end{scope}
\end{tikzpicture}%
}
\caption{The solution in region \((1,1)\) and the matched values at \(P_{12}\) and \(P_{21}\) determine the three incident limits of \(A_\perp^i\) and \(F^{+-}\) needed for matching at \(P_{22}\). \textbf{(a)} We measure \(\xi^-\) from \(P_{12}\) along the horizontal segment and \(\xi^+\) from \(P_{21}\) along the vertical segment. In region \((1,1)\), the dashed arrows select \(F^{i+}_{11}\) just below the horizontal sheet and \(F^{i-}_{11}\) just to the left of the vertical sheet. The resulting profiles \(f^i_{12}\) in \(\mathrm{FS}_{12}\) and \(h^i_{21}\) in \(\mathrm{FS}_{21}\) drive the evolution from \(P_{12}\) and \(P_{21}\) along the solid arrows [Eqs.~\eqref{eq:rays} and \eqref{eq:edgeevolve}]. For the third limit, evaluate the solution in \((1,1)\) at \((\delta^-,\delta^+)\) measured from \(P_{11}\). \textbf{(b)} All arrows in this panel represent changes of gauge at \(P_{22}\). We choose \(\mathrm{FS}_{21}\) for matching (Sec.~\ref{sec:crossinggauges}), so the limit from region \((2,1)\) below the crossing enters Eq.~\eqref{eq:mk} unchanged. We apply \(H_{22}\) to the limit from the diagonal region \((1,1)\) and \(H_{22}K_{22}^{-1}\) to the limit from region \((1,2)\) on the left. \textbf{(c)} The solid arrows follow the outgoing sheets from an arbitrary interior crossing \(P_{\kappa\lambda}\). For \(\kappa=\lambda=2\), panel (a) shows the evolution to \(P_{22}\) and panel (c) shows the profiles leaving it. Away from crossings, \(J^i=0\) and the bounds of Appendix~\ref{app:crossbounds} imply that the difference in \(F^{i+}\) between the two edges of a horizontal layer vanishes with its width. The same holds for \(F^{i-}\) across a vertical layer. We assume that the edge values approach the regular limits in the adjoining regions. These limits then agree across each sheet when expressed in the outgoing gauge \(\mathrm{FS}_{\kappa\lambda}\). Along the two outgoing segments from \(P_{\kappa\lambda}\), Eq.~\eqref{eq:rays} gives \(f^i_{\kappa\lambda}\) from region \((\kappa,\lambda-1)\) below and \(h^i_{\kappa\lambda}\) from region \((\kappa-1,\lambda)\) on the left, both in \(\mathrm{FS}_{\kappa\lambda}\). For three sheets per nucleus, \(f^i_{22}\) drives the evolution to \(P_{32}\) and \(h^i_{22}\) to \(P_{23}\) (Fig.~\ref{fig:causalgrid}).}\label{fig:boundarygauges}
\end{figure*}
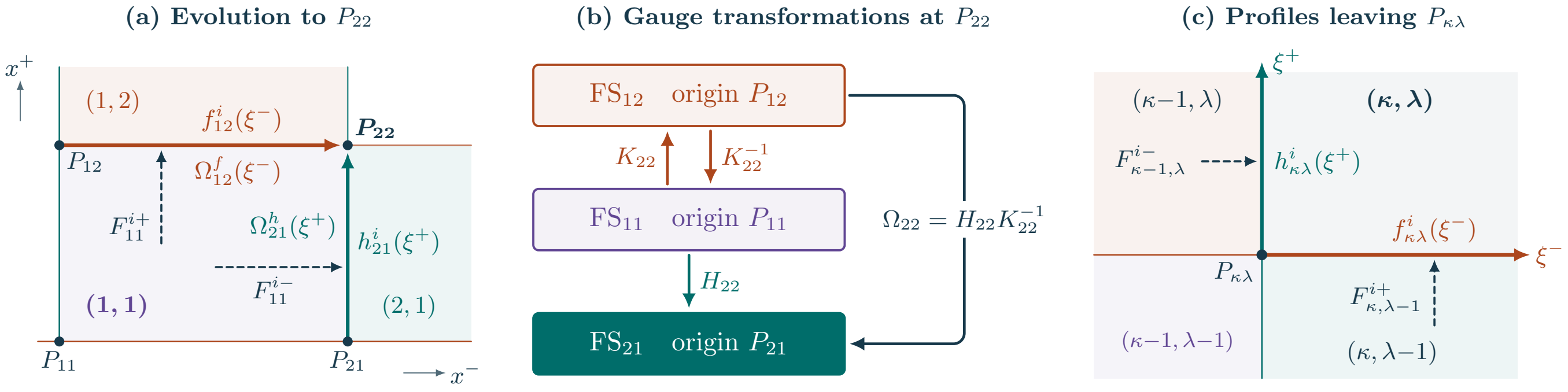

We call the part of a leading sheet between successive crossings a leading segment. The transformation from the exterior gauge to the adjoining FS gauge remains the identity along this segment. We can therefore use the incident limits of \(A_\perp^i\) and \(F^{+-}\) directly at the next crossing.

Both leading sheets move at the speed of light, so the Glasma fields produced in the collision cannot propagate ahead of either sheet. In the absence of incoming radiation, the potentials in \((\kappa,0)\) and \((0,\lambda)\) are therefore the pure gauges of nuclei~1 and~2 alone, respectively. Thus the regular \(F^{i+}\) vanishes just ahead of the leading sheet of nucleus~2, and the regular \(F^{i-}\) vanishes just ahead of the leading sheet of nucleus~1. Continuity across the respective sheets away from crossings (Sec.~\ref{sec:between}) gives \(f_{\kappa1}^i(\xi^-)=0\) and \(h_{1\lambda}^i(\xi^+)=0\). These equalities hold at every \(\ctr\), so the transverse covariant divergences of both profiles also vanish. In the FS gauge centered at the start of each leading segment, Eq.~\eqref{eq:edgeevolve} below then gives zero for the derivatives of \(A_\perp^i\) and \(F^{+-}\) along the sheet. At fixed \(\ctr\), both fields remain constant along the segment.

Starting with the KMW fields at \(P_{11}\), consider successive crossings \(P_{\kappa1}\) along the leading sheet of nucleus~2. Between crossings, the transverse potential is constant on each side of this sheet. Equation~\eqref{eq:trans} preserves its discontinuity at each crossing, so \(\Delta_{2,\kappa1}^i=A_{2[1]}^i\) for all \(\kappa\). At \(P_{\kappa1}\) with \(\kappa>1\), Eq.~\eqref{eq:trans} adds \(\Delta_{1,\kappa1}^i=A_{1[\kappa]}^i-A_{1[\kappa-1]}^i\) to the transverse potential from \((\kappa-1,1)\). The longitudinal electric field inherited from \(P_{\kappa-1,1}\) is \(\ii g[A_{1[\kappa-1]}^j,A_{2[1]}^j]\). Since \(F^{+-}=0\) in both exterior regions \((\kappa-1,0)\) and \((\kappa,0)\), Eq.~\eqref{eq:electric} adds \(\ii g[\Delta_{1,\kappa1}^j,A_{2[1]}^j]\) to this field. Combining the two commutators replaces the first entry \(A_{1[\kappa-1]}^j\) by \(A_{1[\kappa-1]}^j+\Delta_{1,\kappa1}^j=A_{1[\kappa]}^j\). Similarly, at \(P_{1\lambda}\) each new sheet of nucleus~2 adds \(A_{2[\lambda]}^i-A_{2[\lambda-1]}^i\) to the transverse potential and changes the second entry of the commutator to \(A_{2[\lambda]}^j\). Using \(A=-F^{+-}/2\) at each crossing [Eq.~\eqref{eq:mk}] gives
\begin{equation}
\boxed{\begin{aligned}
 A_{\perp,\kappa1}^i(P_{\kappa1})&=A_{1[\kappa]}^i+A_{2[1]}^i,\\
 A_{\kappa1}(P_{\kappa1})&=-\tfrac{\ii g}{2}[A_{1[\kappa]}^j,A_{2[1]}^j],\\[4pt]
 A_{\perp,1\lambda}^i(P_{1\lambda})&=A_{1[1]}^i+A_{2[\lambda]}^i,\\
 A_{1\lambda}(P_{1\lambda})&=-\tfrac{\ii g}{2}[A_{1[1]}^j,A_{2[\lambda]}^j].
\end{aligned}}\label{eq:outer}
\end{equation}
At first contact \(A_{1[1]}^i=A_1^i\) and \(A_{2[1]}^i=A_2^i\), recovering the KMW initial conditions [Eq.~\eqref{eq:kmwdata}].

To obtain two of the three incident limits at \(P_{22}\), we evolve the matched values in Eq.~\eqref{eq:outer} from \(P_{12}\) and \(P_{21}\) along the horizontal and vertical segments in Fig.~\ref{fig:boundarygauges}(a), respectively. Both segments now border the Glasma in region \((1,1)\), whose transverse fields can drive the evolution of \(A_\perp^i\) and \(F^{+-}\) between crossings.

\subsection{Field evolution along the sheets between crossings}\label{sec:between}

To evolve \(A_\perp^i\) and \(F^{+-}\) along each outgoing sheet, we need the transverse field profile just behind it. We obtain this profile by expressing the corresponding regular field just ahead of the sheet in the outgoing FS gauge [Fig.~\ref{fig:boundarygauges}(c)]. Along \(P_{12}P_{22}\), we obtain \(f^i_{12}\) from \(F^{i+}_{11}\) just below the horizontal sheet. Along \(P_{21}P_{22}\), we obtain \(h^i_{21}\) from \(F^{i-}_{11}\) just to the left of the vertical sheet [Fig.~\ref{fig:boundarygauges}(a)].

To compare the regular fields on the two sides of a sheet, consider a finite segment of sheet \(\lambda\) of nucleus~2 away from all crossings. As in Sec.~\ref{sec:crossinggauges}, we choose the light-cone gauge \(A^-=0\) throughout the horizontal layer \(|\xi^+|\leq w_2\). The first line of Eq.~\eqref{eq:transversepair}, derived for \(J^i=0\), then has \(2\partial_+F^{i+}\) on the left. Its right side remains bounded independently of both sheet widths (Appendix~\ref{app:crossbounds}). Integrating from \(\xi^+=-w_2\) to \(w_2\) at fixed \(x^-,\ctr\) shows that the two edge values of \(F^{i+}\) differ by \(\ord(w_2)\). We assume that each edge value approaches the regular field limit in the adjoining region as \(w_1,w_2\to0\). The two limits therefore agree in this gauge. Similarly, for sheet \(\kappa\) of nucleus~1, we choose \(A^+=0\) throughout the vertical layer \(|\xi^-|\leq w_1\) and integrate the second line of Eq.~\eqref{eq:transversepair} at fixed \(x^+,\ctr\) to establish continuity of \(F^{i-}\).

\looseness=-1 We now return to the regional FS gauges. The two limits of each field agree when expressed in the same gauge. We therefore transform \(F^{i+}\) from \(\mathrm{FS}_{\kappa,\lambda-1}\) below the horizontal sheet and \(F^{i-}\) from \(\mathrm{FS}_{\kappa-1,\lambda}\) to the left of the vertical sheet into \(\mathrm{FS}_{\kappa\lambda}\). Using Eqs.~\eqref{eq:sheetf} and~\eqref{eq:sheeth}, we obtain
\begin{equation}
\begin{aligned}
 f_{\kappa\lambda}^i(\xi^-)&=\mathcal T_{\Omega^f_{\kappa\lambda}}\!\left[F_{\kappa,\lambda-1}^{i+}(\xi^-,\delta^+-0)\right],\\
 h_{\kappa\lambda}^i(\xi^+)&=\mathcal T_{\Omega^h_{\kappa\lambda}}\!\left[F_{\kappa-1,\lambda}^{i-}(\delta^--0,\xi^+)\right].
\end{aligned}\label{eq:rays}
\end{equation}
The first line applies for \(\lambda>1\), the second for \(\kappa>1\). The arguments \(\delta^+-0\) and \(\delta^--0\) specify the limits from below and from the left, measured from \(P_{\kappa,\lambda-1}\) and \(P_{\kappa-1,\lambda}\), respectively. Each segment extends from \(P_{\kappa\lambda}\) to the next crossing, or indefinitely if there is none. When we omit the one-sided limit signs on a sheet or at a crossing, we take the limit from within the specified region.

\begin{figure}[t]
\centering
\resizebox{\columnwidth}{!}{%
\begin{tikzpicture}[x=1cm,y=1cm,line cap=round,
   gridpt/.style={draw=navy!48,fill=white,text=navy,rounded corners=2.2pt,
     line width=.58pt,inner sep=0pt,minimum width=1.30cm,minimum height=.77cm,font=\large},
   tail/.style={gridpt,draw=navy,fill=navy,text=white},
   edge/.style={line width=1.18pt,-{Latex[length=5.8pt,width=5.4pt]},shorten >=1.7pt,shorten <=1.6pt},
   interior/.style={edge,draw=vio,dash pattern=on 4pt off 3.2pt},
   emph/.style={line width=2.05pt,-{Latex[length=7pt,width=6.5pt]}},
   alongone/.style={pos=.80,inner sep=1pt,text=sea,font=\large},
   alongtwo/.style={pos=.77,inner sep=1pt,text=clay,font=\large},
   through/.style={pos=.70,fill=white,text=vio,inner sep=2pt,font=\large},
   axis/.style={draw=navy!75,line width=.53pt,-{Latex[length=4.6pt]}}]
\begin{scope}[alongone/.append style={left=4pt},alongtwo/.append style={above=3pt}]
% Equal diagram spacings show the ordering of the sheets.
\draw[axis] (-1.08,-1.02)--(9.12,-1.02) node[right,navy] {\(x^-\)};
\draw[axis] (-1.08,-1.02)--(-1.08,9.00) node[above,navy] {\(x^+\)};
\foreach \pos/\i in {0/1,4.05/2,8.10/3}{
   \draw[navy!70] (\pos,-.94)--(\pos,-1.10) node[below,navy] {\(x^-_{\i}\)};
   \draw[navy!70] (-1,\pos)--(-1.16,\pos) node[left,navy] {\(x^+_{\i}\)};
}
\node[tail] (v11) at (0,0) {\(P_{11}\)};
\node[gridpt] (v21) at (4.05,0) {\(P_{21}\)};
\node[gridpt] (v31) at (8.10,0) {\(P_{31}\)};
\node[gridpt] (v12) at (0,4.05) {\(P_{12}\)};
\node[gridpt,draw=vio,fill=vio!12,text=vio,line width=1pt] (v22) at (4.05,4.05) {\(P_{22}\)};
\node[gridpt,draw=sea,fill=sea!12,text=sea,line width=1pt] (v32) at (8.10,4.05) {\(P_{32}\)};
\node[gridpt] (v13) at (0,8.10) {\(P_{13}\)};
\node[gridpt,draw=clay,fill=clay!12,text=clay,line width=1pt] (v23) at (4.05,8.10) {\(P_{23}\)};
\node[tail] (v33) at (8.10,8.10) {\(P_{33}\)};
% Each cell is labeled by the two sheets that meet at its lower left corner.
\foreach \i/\x in {1/1.04,2/5.09}
 \foreach \j/\y in {1/2.78,2/6.83}
  \node[text=navy,font=\large,inner sep=1pt] at (\x,\y) {\((\i,\j)\)};
% The label on each arrow acts on the evolved limits at the destination.
\foreach \a/\b in {11/12,12/13,21/22,22/23,31/32}
   \draw[edge,sea] (v\a)--node[alongone]{\(\mathbf1\)}(v\b);
\foreach \a/\b in {11/21,21/31}
   \draw[edge,clay] (v\a)--node[alongtwo]{\(\mathbf1\)}(v\b);
\foreach \a/\b in {12/22,22/32,13/23}
   \draw[edge,clay] (v\a)--node[alongtwo]{\(\Omega_{\b}\)}(v\b);
\foreach \a/\b in {11/22,21/32,12/23}
   \draw[interior] (v\a)--node[through]{\(H_{\b}\)}(v\b);
\draw[edge,sea,emph] (v32)--node[alongone]{\(\mathbf1\)}(v33);
\draw[edge,clay,emph] (v23)--node[alongtwo]{\(\Omega_{33}\)}(v33);
\draw[interior,emph] (v22)--node[through]{\(H_{33}\)}(v33);
\end{scope}
\draw[sea,line width=1.8pt] (-1.04,-2.19)--(-.34,-2.19) node[right=3pt,font=\large] {Nucleus 1 (fixed \(x^-\))};
\draw[clay,line width=1.8pt] (4.54,-2.19)--(5.24,-2.19) node[right=3pt,font=\large] {Nucleus 2 (fixed \(x^+\))};
\end{tikzpicture}%
}
\caption{For three sheets per nucleus, the fields at \(P_{32}\) and \(P_{23}\) can be calculated independently once we have matched at \(P_{22}\). Both enter the matching at last contact, \(P_{33}\). Equation~\eqref{eq:outer} supplies the bottom row and left column directly from the partial Wilson lines. The partial Wilson line through a given sheet is the ordered product of the color rotations induced by that sheet and all sheets ahead of it in the same nucleus. At the remaining crossings we use Eq.~\eqref{eq:mk}. Solid arrows follow sheets of nucleus~1 (teal) and nucleus~2 (orange). Along each segment we evolve \(A_\perp^i\) and \(F^{+-}\) using Eq.~\eqref{eq:edgeevolve}. Both remain constant along each leading segment (Sec.~\ref{sec:leading}). For each dashed arrow, we evaluate the solution in the intervening region at its opposite corner (Fig.~\ref{fig:advance}). At the destination of each arrow, we apply the indicated gauge transformation to the incident limit before matching. For example, the identity matrix \(\mathbf1\) on \(P_{21}P_{22}\) indicates that the limit from \((2,1)\) is already in the matching gauge \(\mathrm{FS}_{21}\) at \(P_{22}\). The transformation \(\Omega^h_{21}\) used to obtain \(h^i_{21}\) can vary along the same segment [Fig.~\ref{fig:boundarygauges}(a)]. Its endpoint value \(H_{22}\) acts on the limit from \((1,1)\), so it labels the dashed arrow from \(P_{11}\) to \(P_{22}\). The dark boxes mark first and last contact. The shaded boxes at \(P_{32}\), \(P_{23}\), and \(P_{22}\) match the colors of the three thick arrows carrying the corresponding limits to \(P_{33}\). To match in \(\mathrm{FS}_{32}\), keep the limit from \((3,2)\) unchanged (\(\mathbf1\)), transform the limit from \((2,3)\) by \(\Omega_{33}=H_{33}K_{33}^{-1}\), and transform the limit from \((2,2)\) by \(H_{33}\). We obtain \(K_{33}\) by integrating Eq.~\eqref{eq:sheetf} along \(P_{23}P_{33}\) and \(H_{33}\) by integrating Eq.~\eqref{eq:sheeth} along \(P_{32}P_{33}\).}\label{fig:causalgrid}
\end{figure}
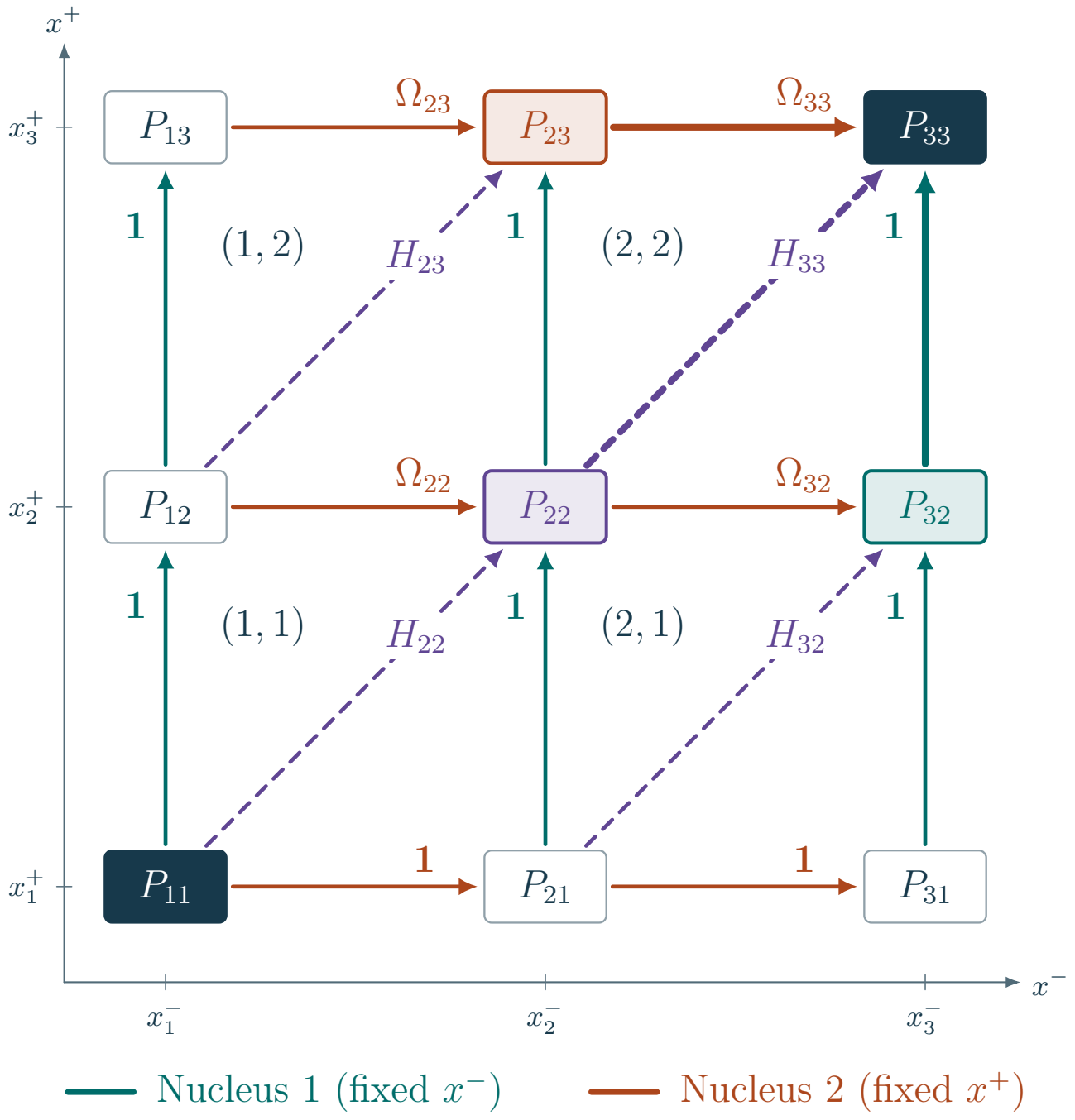

We now use the transverse field profiles to evolve \(A_\perp^i\) and \(F^{+-}\) from \(P_{\kappa\lambda}\) along the two outgoing segments. We take the regular field limits from inside \((\kappa,\lambda)\), where \(J^+=J^-=0\). In \(\mathrm{FS}_{\kappa\lambda}\), Eq.~\eqref{eq:localfs} gives \(A^+=0\) on the horizontal segment and \(A^-=0\) on the vertical segment at every transverse position. Thus \(D^+=\partial_-\) and \(D^-=\partial_+\) on the respective segments. In the definitions of \(F^{i+}\) and \(F^{i-}\) in Eq.~\eqref{eq:fieldstrength}, only the derivatives of \(A_\perp^i\) along the \mbox{respective} sheets remain. The \(\nu=+\) and \(\nu=-\) Yang--Mills equations determine \(\partial_-F^{+-}\) and \(\partial_+F^{+-}\), respectively. Their opposite signs follow from \(F^{-+}=-F^{+-}\). We obtain
\begin{equation}
\begin{aligned}
 \partial_- A_{\perp,\kappa\lambda}^i(\xi^-,0)&=-f_{\kappa\lambda}^i(\xi^-),\\
 \partial_- F_{\kappa\lambda}^{+-}(\xi^-,0)&=-[D^j,f_{\kappa\lambda}^j](\xi^-,0),\\
 \partial_+ A_{\perp,\kappa\lambda}^i(0,\xi^+)&=-h_{\kappa\lambda}^i(\xi^+),\\
 \partial_+ F_{\kappa\lambda}^{+-}(0,\xi^+)&=\phantom{-}[D^j,h_{\kappa\lambda}^j](0,\xi^+).
\end{aligned}
\label{eq:edgeevolve}
\end{equation}
Along each sheet, the transverse field profile determines the rate of change of \(A_\perp^i\), and its transverse covariant divergence determines that of \(F^{+-}\). At \(P_{\kappa\lambda}\), we start with the matched values of \(A_\perp^i\) and \(F^{+-}=-2A_{\kappa\lambda}\) [Eq.~\eqref{eq:mk}, or Eq.~\eqref{eq:outer} at a leading crossing]. We first integrate Eq.~\eqref{eq:edgeevolve} for \(A_\perp^i\) along each sheet. This determines \(D^j_{\kappa\lambda}=\partial^j-\ii g A^j_{\perp,\kappa\lambda}\), which we then use to integrate for \(F^{+-}\). Finally, we integrate Eq.~\eqref{eq:fsvertexfield} for \(A_{\kappa\lambda}\) along each sheet, with the integration constant fixed by finiteness at \(P_{\kappa\lambda}\).

\looseness=1 Since \(f_{11}^i=h_{11}^i=0\), Eq.~\eqref{eq:edgeevolve} keeps \(A_\perp^i\) and \(F^{+-}\) constant along \(P_{11}P_{21}\) and \(P_{11}P_{12}\) at fixed \(\ctr\). The longitudinal electric and magnetic fields can still vary across the transverse plane. By Eq.~\eqref{eq:transversepair}, their transverse covariant derivatives can generate \(F_{11}^{i-}\) along \(P_{11}P_{21}\) and \(F_{11}^{i+}\) along \(P_{11}P_{12}\). Thus the Glasma can already carry transverse fields when it encounters the second sheet of either nucleus. Since \(\Omega^h_{21}(0)=\Omega^f_{12}(0)=\mathbf1\) (Sec.~\ref{sec:leading}), Eq.~\eqref{eq:rays} gives \(h_{21}^i(0)\) as the limit of \(F_{11}^{i-}\) at \(P_{21}\) and \(f_{12}^i(0)\) as the limit of \(F_{11}^{i+}\) at \(P_{12}\). To obtain the incident limits from \((2,1)\) and \((1,2)\) at \(P_{22}\), we integrate Eq.~\eqref{eq:edgeevolve} using the full profiles \(h_{21}^i\) along \(P_{21}P_{22}\) and \(f_{12}^i\) along \(P_{12}P_{22}\) [Fig.~\ref{fig:boundarygauges}(a)]. Together with the limit from \((1,1)\), these supply the three incident limits required for matching at \(P_{22}\).

\subsection{Successive matching from \texorpdfstring{\(P_{11}\) to \(P_{33}\)}{P11 to P33}}\label{sec:worked}

With two sheets per nucleus, \(P_{22}\) marks last contact. With three, the Glasma in region \((2,2)\) contributes to matching at three subsequent crossings (Fig.~\ref{fig:causalgrid}). Equation~\eqref{eq:outer} gives the potentials at the five leading crossings along the bottom row and left column of Fig.~\ref{fig:causalgrid}. Once we have matched at \(P_{22}\), we can calculate the fields at \(P_{32}\) and \(P_{23}\) independently. At last contact, \(P_{33}\), we need the incident limits from regions \((3,2)\), \((2,3)\), and \((2,2)\). The diagonal limits at \(P_{32}\), \(P_{23}\), and \(P_{33}\) require the solutions inside \((2,1)\), \((1,2)\), and \((2,2)\), respectively. The profiles just behind the second sheets can make each solution depend on the spacetime rapidity measured from its own FS origin (Sec.~\ref{sec:regionalym}).

\emph{From first contact to \(P_{22}\).} In region \((1,1)\), only the two leading sheets have passed. With the KMW initial conditions at \(P_{11}\) [Eq.~\eqref{eq:kmwdata}] and \(f_{11}^i=h_{11}^i=0\), the Glasma solution is boost invariant about \(P_{11}\)~\cite{FKL,ChenFlow,CFKL}. To obtain the incident limit of \(A_\perp^i\) and \(F^{+-}\) at \(P_{22}\), we evaluate this solution in \(\mathrm{FS}_{11}\) at \((\delta^-,\delta^+)\) measured from \(P_{11}\). The corresponding proper time is \(\tau_{11}(P_{22})=\sqrt{2\delta^-\delta^+}\) (Sec.~\ref{sec:geometry}). The same solution supplies the incident fields along \(P_{21}P_{22}\) and \(P_{12}P_{22}\) [Fig.~\ref{fig:boundarygauges}(a)].

Along \(P_{21}P_{22}\), we integrate Eq.~\eqref{eq:sheeth} with \(A^-_{11}\) to obtain \(\Omega^h_{21}\). Along \(P_{12}P_{22}\), we integrate Eq.~\eqref{eq:sheetf} with \(A^+_{11}\) to obtain \(\Omega^f_{12}\). Both transformations start at the identity (Sec.~\ref{sec:leading}). In Eq.~\eqref{eq:rays}, \(\Omega^h_{21}\) transforms \(F^{i-}_{11}\) into \(h^i_{21}\) in \(\mathrm{FS}_{21}\), and \(\Omega^f_{12}\) transforms \(F^{i+}_{11}\) into \(f^i_{12}\) in \(\mathrm{FS}_{12}\). Starting from the matched values of \(A_\perp^i\) and \(F^{+-}\) at \(P_{21}\) and \(P_{12}\) [Eqs.~\eqref{eq:mk} and~\eqref{eq:outer}], we integrate Eq.~\eqref{eq:edgeevolve} along these segments to obtain the incident limits from \((2,1)\) and \((1,2)\) at \(P_{22}\).

\emph{Matching at \(P_{22}\).} Evaluating the two gauge transformations at \(P_{22}\) gives \(H_{22}=\Omega^h_{21}(\delta^+)\) and \(K_{22}=\Omega^f_{12}(\delta^-)\). We match in \(\mathrm{FS}_{21}\), so the limit from \((2,1)\) requires no transformation. The matrix \(H_{22}\) transforms the limit from \((1,1)\) into \(\mathrm{FS}_{21}\). For the limit from \((1,2)\), we first apply \(K_{22}^{-1}\) to return to \(\mathrm{FS}_{11}\), then apply \(H_{22}\). For \(X=A_\perp^i\) or \(F^{+-}\), setting \(\kappa=\lambda=2\) in the \hyperref[gauge:incident]{three incident limits} at the end of Sec.~\ref{sec:crossinggauges} gives [Fig.~\ref{fig:boundarygauges}(b)]
\[
 \widehat X_{21}=X_{21},\quad
 \widehat X_{12}=\mathcal T_{H_{22}K_{22}^{-1}}[X_{12}],\quad
 \widehat X_{11}=\mathcal T_{H_{22}}[X_{11}].
\]
Substituting the three incident limits and the differences \(\Delta_{1,22}^j=\widehat A_{\perp,21}^j-\widehat A_{\perp,11}^j\) and \(\Delta_{2,22}^j=\widehat A_{\perp,12}^j-\widehat A_{\perp,11}^j\) into Eq.~\eqref{eq:mk} gives the outgoing potentials \(A_{\perp,22}^i\) and \(A_{22}\). With \(\Omega^f_{22}(0,\ctr)=\mathbf1\), the matched values carry over unchanged from \(\mathrm{FS}_{21}\) to \(\mathrm{FS}_{22}\). Equation~\eqref{eq:vertexpaths} then fixes the initial gauge transformation along \(P_{22}P_{23}\) to be \(\Omega^h_{22}(0)=\Omega_{22}=H_{22}K_{22}^{-1}\).

As a check, we set the color currents of both second sheets to zero while keeping the sheet positions fixed. Since neither third sheet can influence \(P_{22}\), the three incident limits describe the same Glasma field produced at first contact and evolved to \(P_{22}\). The three limits coincide in \(\mathrm{FS}_{21}\), although \(\Omega_{22}=H_{22}K_{22}^{-1}\) can still differ from \(\mathbf1\). The currents we set to zero affect neither \(H_{22}\) nor \(K_{22}\), since we obtain both from the unchanged solution in \((1,1)\) along the same two segments [Eqs.~\eqref{eq:sheetf} and~\eqref{eq:sheeth}]. Since \(\Delta_{1,22}^j=\Delta_{2,22}^j=0\), the commutator in Eq.~\eqref{eq:electric} vanishes and matching leaves the evolved field unchanged [Eq.~\eqref{eq:mk}]. The outgoing longitudinal electric field \(F_{22}^{+-}(P_{22})=\widehat F_{11}^{+-}\) is entirely inherited from region \((1,1)\) and can be nonzero (Sec.~\ref{sec:crossframes}).

\emph{Matching at \(P_{32}\) and \(P_{23}\).} We now return to the case in which sheet~2 of each nucleus carries color charge. Along each solid arrow in Fig.~\ref{fig:causalgrid}, one light-cone coordinate remains fixed, and Eq.~\eqref{eq:edgeevolve} determines the evolution. Along the dashed arrows from \(P_{21}\) to \(P_{32}\) and from \(P_{12}\) to \(P_{23}\), both light-cone coordinates change. We therefore need the solutions inside regions \((2,1)\) and \((1,2)\) (Secs.~\ref{sec:regional} and~\ref{sec:firstregions}). At \(P_{32}\), we evaluate the solution in \(\mathrm{FS}_{21}\) at \((\delta^-,\delta^+)\) measured from \(P_{21}\). Similarly, at \(P_{23}\), we evaluate the solution in \(\mathrm{FS}_{12}\) at the same displacements measured from \(P_{12}\).

\looseness=1 The same two regional solutions also supply the incident fields along the four solid arrows ending at \(P_{32}\) and \(P_{23}\) in Fig.~\ref{fig:causalgrid}. As at \(P_{22}\), we integrate Eqs.~\eqref{eq:sheeth} and~\eqref{eq:sheetf} along the vertical and horizontal segments to obtain \(H\) and \(K\), respectively. The transformation along \(P_{22}P_{23}\) starts with \(\Omega^h_{22}(0)=\Omega_{22}\), while the other three start at the identity (Secs.~\ref{sec:crossinggauges} and~\ref{sec:leading}). At each remaining crossing, the diagonal region supplies the regular fields for both incoming profiles [Eq.~\eqref{eq:rays}]. Each profile is in the FS gauge of the region indicated by its indices. We integrate Eq.~\eqref{eq:edgeevolve} with \(h^i\) on the vertical segment and \(f^i\) on the horizontal segment to obtain the limits from below and from the left, respectively. For \(X=A_\perp^i\) or \(F^{+-}\), the last three columns give the incident limits in the matching gauge for Eq.~\eqref{eq:mk}, with \(\Omega_{\kappa\lambda}=H_{\kappa\lambda}K_{\kappa\lambda}^{-1}\).
\[
\arraycolsep=3.5pt
\begin{array}{c|c|cc|ccc}
 &\text{Matching}&\multicolumn{2}{c|}{\text{Profiles}}&\multicolumn{3}{c}{\text{Incident limits}}\\
 P_{\kappa\lambda}&\text{gauge}&h^i&f^i&\text{Below}&\text{Left}&\text{Diagonal}\\\hline
 P_{32}&\mathrm{FS}_{31}&h^i_{31}&f^i_{22}&X_{31}&\mathcal T_{\Omega_{32}}[X_{22}]&\mathcal T_{H_{32}}[X_{21}]\\
 P_{23}&\mathrm{FS}_{22}&h^i_{22}&f^i_{13}&X_{22}&\mathcal T_{\Omega_{23}}[X_{13}]&\mathcal T_{H_{23}}[X_{12}]\\
 P_{33}&\mathrm{FS}_{32}&h^i_{32}&f^i_{23}&X_{32}&\mathcal T_{\Omega_{33}}[X_{23}]&\mathcal T_{H_{33}}[X_{22}]
\end{array}
\]
The three occurrences of \(X_{22}\) refer to different points in Fig.~\ref{fig:causalgrid}. Measured from \(P_{22}\), they are \(X_{22}(\delta^-,0)\) at \(P_{32}\), \(X_{22}(0,\delta^+)\) at \(P_{23}\), and \(X_{22}(\delta^-,\delta^+)\) at \(P_{33}\). We take all three limits from inside \((2,2)\). Applying Eq.~\eqref{eq:mk} to the first two rows gives the matched fields at \(P_{32}\) and \(P_{23}\).

\emph{Matching at \(P_{33}\).} The last row of the table corresponds to the three thick arrows in Fig.~\ref{fig:causalgrid}. Along \(P_{32}P_{33}\), the transformation from \(\mathrm{FS}_{22}\) to \(\mathrm{FS}_{32}\) starts with \(\Omega^h_{32}(0)=\Omega_{32}=H_{32}K_{32}^{-1}\) [Eq.~\eqref{eq:vertexpaths}]. The \(\mathbf1\) on this arrow refers to matching at \(P_{33}\), where the incident limit from \((3,2)\) is already in \(\mathrm{FS}_{32}\). Along \(P_{23}P_{33}\), the transformation from \(\mathrm{FS}_{22}\) to \(\mathrm{FS}_{23}\) starts with \(\Omega^f_{23}(0)=\mathbf1\) by our residual gauge choice (Sec.~\ref{sec:crossinggauges}).

Starting from the fields matched at \(P_{32}\) and \(P_{23}\), we integrate Eq.~\eqref{eq:edgeevolve} with \(h^i_{32}\) and \(f^i_{23}\), respectively, to obtain the limits from \((3,2)\) and \((2,3)\) at \(P_{33}\). Applying Eq.~\eqref{eq:mk} to the three limits in the last row of the table gives the outgoing potentials \(A_{\perp,33}^i\) and \(A_{33}\) at last contact.

The calculation at \(P_{33}\) illustrates the general procedure. The solution in \((2,2)\) supplies the diagonal limit directly and the two transverse field profiles needed to calculate the other two incident limits. The matched fields at \(P_{32}\) and \(P_{23}\) provide the initial values for evolution along the corresponding sheets.

\subsection{Recursive matching at \texorpdfstring{\(P_{\kappa\lambda}\) for \(\kappa,\lambda>1\)}{P\unichar{954}\unichar{955} for \unichar{954}, \unichar{955} > 1}}\label{sec:advance}

\begin{figure}[t]
\centering
\resizebox{\columnwidth}{!}{%
\begin{tikzpicture}[x=1pt,y=1pt,>=Latex,line cap=round,line join=round,
 every node/.style={font=\small,inner sep=1pt},
 point/.style={text=white,rounded corners=1.3pt,inner xsep=2.7pt,inner ysep=1.6pt},
 edge/.style={line width=1.2pt,-{Latex[length=5.5pt,width=4.7pt]},shorten >=2.6pt,shorten <=2.6pt},
 limit/.style={navy,dash pattern=on 2.5pt off 1.9pt,line width=.8pt,-{Latex[length=5pt,width=4pt]},shorten >=2.8pt}]
% The diagonal region of fig:fspaths, panel (a), with its four integration paths.
\fill[vio!6] (0,0) rectangle (158,108);
\fill[clay!7] (0,108) rectangle (158,161);
\fill[sea!7] (158,0) rectangle (244,108);
\fill[navy!5] (158,108) rectangle (244,161);
\foreach \x in {0,158} \draw[sea!75,line width=.6pt] (\x,108)--(\x,161);
\foreach \y in {0,108} \draw[clay!75,line width=.6pt] (158,\y)--(244,\y);
\draw[edge,clay] (0,0)--(158,0);
\draw[edge,sea] (0,0)--(0,108);
\draw[edge,clay] (0,108)--(158,108);
\draw[edge,sea] (158,0)--(158,108);
\node[point,fill=vio,below right=3pt] at (0,0) {\(P_{\kappa-1,\lambda-1}\)};
\node[point,fill=sea,below right=3pt] at (158,0) {\(P_{\kappa,\lambda-1}\)};
\node[point,fill=clay,above right=3pt] at (0,108) {\(P_{\kappa-1,\lambda}\)};
\node[point,fill=navy,above right=3pt] at (158,108) {\(P_{\kappa\lambda}\)};
\node[text=navy] at (25,-23) {\((-\delta^-,-\delta^+)\)};
\node[text=navy] at (179,-23) {\((0,-\delta^+)\)};
\node[text=navy] at (21,131) {\((-\delta^-,0)\)};
\node[text=navy] at (173,131) {\((0,0)\)};
\node[text=clay] at (79,149) {\textbf{Left}\enspace\(\mathrm{FS}_{\kappa-1,\lambda}\)};
\node[text=navy] at (201,149) {\textbf{Outgoing}\enspace\(\mathrm{FS}_{\kappa\lambda}\)};
\node[text=sea] at (201,22) {\textbf{Below}\enspace\(\mathrm{FS}_{\kappa,\lambda-1}\)};
\node[text=clay] at (89,-11) {\(\Omega^f_{\kappa-1,\lambda-1}\)};
\node[text=sea] at (26,60) {\(\Omega^h_{\kappa-1,\lambda-1}\)};
\node[text=clay] at (77,118) {\(\Omega^f_{\kappa-1,\lambda}\)};
\node[text=sea] at (190,60) {\(\Omega^h_{\kappa,\lambda-1}\)};
\node[text=clay] at (140,118) {\(K_{\kappa\lambda}\)};
\node[text=sea] at (175,94) {\(H_{\kappa\lambda}\)};
\draw[edge,vio,dashed,line width=.82pt] (0,0)--(158,108)
 node[pos=.46,sloped,above=2pt,text=vio]{Evolution in \(\mathrm{FS}_{\kappa-1,\lambda-1}\)};
\draw[limit] (97,82)--(97,108);
\draw[limit] (121,45)--(158,45);
\node[text=navy,anchor=east] at (93,92) {\(A^+_{\kappa-1,\lambda-1},\,F^{i+}_{\kappa-1,\lambda-1}\)};
\node[text=navy] at (109,29) {\(A^-_{\kappa-1,\lambda-1},\,F^{i-}_{\kappa-1,\lambda-1}\)};
\foreach \x/\y/\c in {0/108/clay,158/108/navy,0/0/vio,158/0/sea}
 \draw[fill=\c,draw=white,line width=.55pt] (\x,\y) circle(2.55pt);
\end{tikzpicture}}
\caption{The solution in \((\kappa-1,\lambda-1)\) supplies one incident limit at \(P_{\kappa\lambda}\) and the profiles needed to calculate the other two. Since the color currents are confined to the sheets, the fields between successive crossings obey the same source-free Yang--Mills equations as the fields after last contact (Fig.~\ref{fig:outgoing}). We obtain this solution from the fields matched at \(P_{\kappa-1,\lambda-1}\) and the profiles on the bottom and left edges (Sec.~\ref{sec:rec}). The drawing places \(P_{\kappa\lambda}\) at \((0,0)\), while the solution uses \(P_{\kappa-1,\lambda-1}\) as its origin. To obtain the diagonal limit at the tip of the long dashed arrow, evaluate that solution at \((\delta^-,\delta^+)\). The short dashed arrows select \(A^+,F^{i+}\) on the top edge and \(A^-,F^{i-}\) on the right, all approached from inside the diagonal region. In Fig.~\ref{fig:causalgrid}, each matrix acts on an incident limit at the destination. Here \(\Omega^f\) and \(\Omega^h\) denote gauge transformations along the horizontal and vertical edges, respectively, with the displacement measured from the start of each edge. With the initial matrices given in step~4 of Sec.~\ref{sec:advance}, integrating Eq.~\eqref{eq:sheetf} along the top edge and Eq.~\eqref{eq:sheeth} along the right edge gives \(K_{\kappa\lambda}\) and \(H_{\kappa\lambda}\), respectively. Equation~\eqref{eq:rays} transforms \(F^{i+}\) and \(F^{i-}\) into the profiles used in Eq.~\eqref{eq:edgeevolve}. Along the top edge, use \(f^i_{\kappa-1,\lambda}\) to evolve the fields matched at \(P_{\kappa-1,\lambda}\). Along the right edge, use \(h^i_{\kappa,\lambda-1}\) to evolve the fields matched at \(P_{\kappa,\lambda-1}\).}\label{fig:advance}
\end{figure}
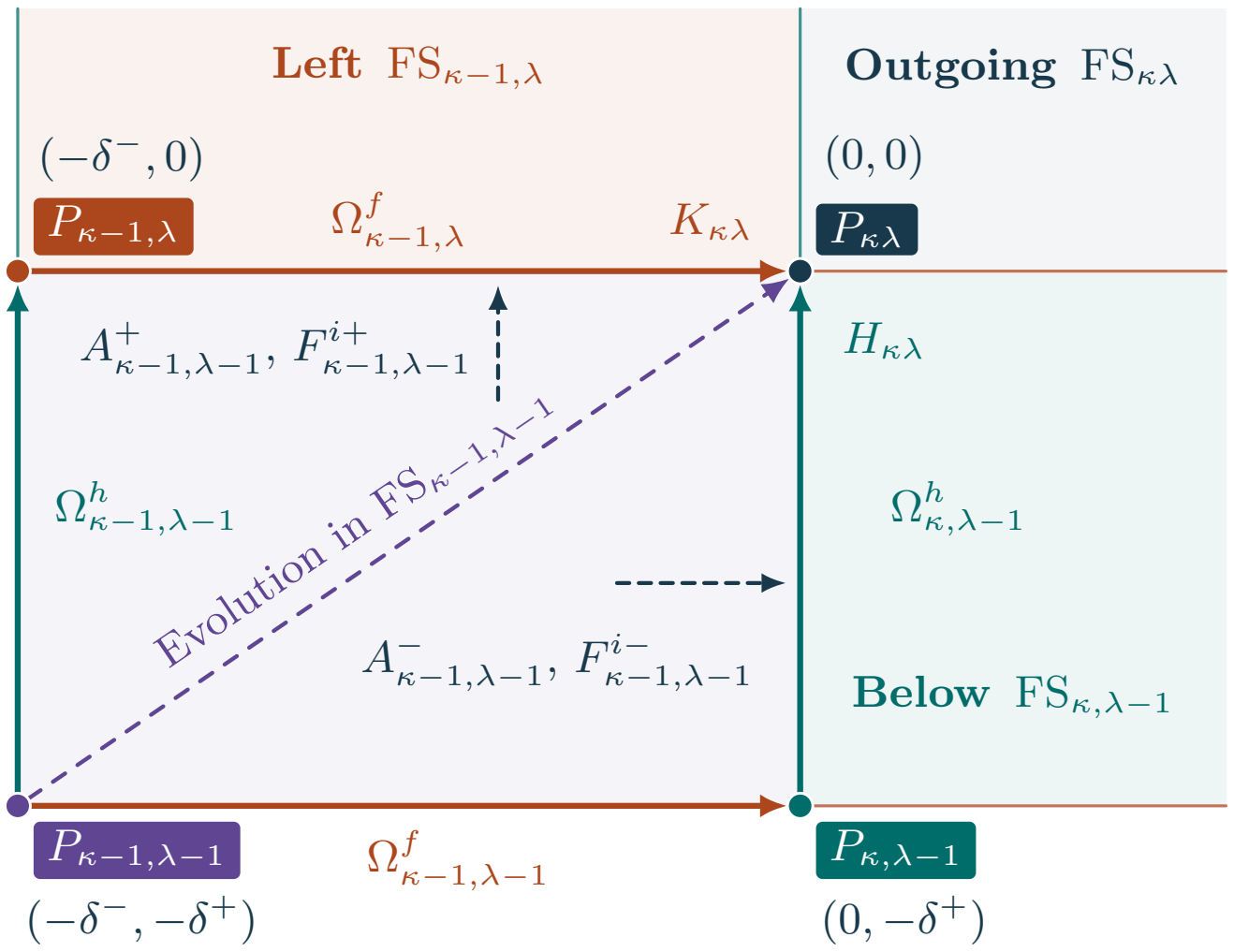

\begingroup\widowpenalty=10000
Figure~\ref{fig:advance} generalizes the calculation at \(P_{33}\) to any interior crossing \(P_{\kappa\lambda}\) (\(\kappa,\lambda>1\)). The regional solution starts at \(P_{\kappa-1,\lambda-1}\), where the sheet indices sum to \(\kappa+\lambda-2\). At the two adjacent crossings \(P_{\kappa,\lambda-1}\) and \(P_{\kappa-1,\lambda}\), they sum to \(\kappa+\lambda-1\). Starting at \(P_{11}\), we therefore match in order of increasing \(\kappa+\lambda\). Once the solutions for smaller sums are known, we can calculate the fields at all crossings with the same sum independently.
\par\endgroup

\begingroup\interlinepenalty=10000
\emph{1. Start at \(P_{\kappa-1,\lambda-1}\).} Take the matched potentials \(A_\perp^i\) and \(A\) from Eq.~\eqref{eq:outer} at a leading crossing or Eq.~\eqref{eq:mk} at an interior crossing. At this crossing \(F^{+-}=-2A\). The initial gauge transformations in Fig.~\ref{fig:advance} are \(\Omega^f_{\kappa-1,\lambda-1}(0)=\mathbf1\) on the bottom edge and \(\Omega^h_{\kappa-1,\lambda-1}(0)=\Omega_{\kappa-1,\lambda-1}\) on the left edge [Eq.~\eqref{eq:vertexpaths} and Secs.~\ref{sec:crossinggauges} and~\ref{sec:leading}].
\par\endgroup

\emph{2. Solve in \((\kappa-1,\lambda-1)\).} For \(\lambda>2\), use \(A^+\) and \(F^{i+}\) from \((\kappa-1,\lambda-2)\) in Eqs.~\eqref{eq:sheetf} and~\eqref{eq:rays}, respectively, to obtain \(f^i_{\kappa-1,\lambda-1}\) on the bottom edge. Similarly, for \(\kappa>2\), use \(A^-\) and \(F^{i-}\) from \((\kappa-2,\lambda-1)\) in Eqs.~\eqref{eq:sheeth} and~\eqref{eq:rays} to obtain \(h^i_{\kappa-1,\lambda-1}\) on the left edge. For \(\lambda=2\), the bottom edge lies on the leading sheet of nucleus~2, so \(f^i_{\kappa-1,1}=0\). For \(\kappa=2\), the left edge lies on the leading sheet of nucleus~1, so \(h^i_{1,\lambda-1}=0\). Along each such edge the gauge transformation remains \(\mathbf1\) (Sec.~\ref{sec:leading}). Use Eq.~\eqref{eq:edgeevolve} to evolve \(A_\perp^i\) and \(F^{+-}\) along both edges. With these boundary data, solve the source-free Yang--Mills equations in \(\mathrm{FS}_{\kappa-1,\lambda-1}\) (step~3 of Sec.~\ref{sec:gaugerec}). To obtain the diagonal limit, evaluate the solution at \((\delta^-,\delta^+)\) measured from \(P_{\kappa-1,\lambda-1}\).

\begingroup\clubpenalty=10000
\smallskip
\emph{3. Use the matched fields at the adjacent crossings.} Equation~\eqref{eq:edgeevolve} gives the limits at the ends of the bottom and left edges of Fig.~\ref{fig:advance} without requiring the solution inside \((\kappa-1,\lambda-1)\). These limits were therefore available at the preceding stage, when we matched the crossings with index sum \(\kappa+\lambda-1\). At each interior crossing we used the corresponding limit in Eq.~\eqref{eq:mk}. At a leading crossing we obtained the matched values directly from Eq.~\eqref{eq:outer}. The matched values of \(A_\perp^i\) and \(F^{+-}\) at \(P_{\kappa-1,\lambda}\) provide the initial values for evolution along the top edge, and those at \(P_{\kappa,\lambda-1}\) for evolution along the right edge.
\par\endgroup

\smallskip
\emph{4. Evolve to \(P_{\kappa\lambda}\).} Take the field limits on the top and right edges of Fig.~\ref{fig:advance} from inside \((\kappa-1,\lambda-1)\). Integrate Eq.~\eqref{eq:sheetf} with \(A^+\) along the top edge and Eq.~\eqref{eq:sheeth} with \(A^-\) along the right edge. The initial matrices (Secs.~\ref{sec:crossinggauges} and~\ref{sec:leading}) and their values at \(P_{\kappa\lambda}\) are
\[
 \begin{aligned}
 \Omega^f_{\kappa-1,\lambda}(0)&=\mathbf1,&
 K_{\kappa\lambda}&=\Omega^f_{\kappa-1,\lambda}(\delta^-),\\
 \Omega^h_{\kappa,\lambda-1}(0)&=\Omega_{\kappa,\lambda-1},&
 H_{\kappa\lambda}&=\Omega^h_{\kappa,\lambda-1}(\delta^+).
 \end{aligned}
\]
Along the top edge, Eq.~\eqref{eq:rays} transforms \(F^{i+}\) into \(f^i_{\kappa-1,\lambda}\) in \(\mathrm{FS}_{\kappa-1,\lambda}\). Similarly, along the right edge it transforms \(F^{i-}\) into \(h^i_{\kappa,\lambda-1}\) in \(\mathrm{FS}_{\kappa,\lambda-1}\). Integrating Eq.~\eqref{eq:edgeevolve} with these profiles and the initial values from step~3 gives the incident limits from \((\kappa-1,\lambda)\) and \((\kappa,\lambda-1)\), respectively.

\smallskip
\emph{5. Match at \(P_{\kappa\lambda}\).} We match in \(\mathrm{FS}_{\kappa,\lambda-1}\) (Sec.~\ref{sec:crossinggauges}). The incident limit from \((\kappa,\lambda-1)\) is already in this gauge. Transform the limit from \((\kappa-1,\lambda)\) by \(\Omega_{\kappa\lambda}=H_{\kappa\lambda}K_{\kappa\lambda}^{-1}\) and the diagonal limit from step~2 by \(H_{\kappa\lambda}\). Our residual gauge choice \(\Omega^f_{\kappa\lambda}(0,\ctr)=\mathbf1\) preserves the matched \(A_\perp^i\) and \(F^{+-}\) at the crossing. Substituting the three limits into Eq.~\eqref{eq:mk} gives the outgoing potentials \(A_{\perp,\kappa\lambda}^i\) and \(A_{\kappa\lambda}=-F_{\kappa\lambda}^{+-}/2\) in \(\mathrm{FS}_{\kappa\lambda}\).

Beyond \(P_{NN}\) there are no further crossings. The transverse field profiles on the two outgoing sheets can still drive the evolution of \(A_\perp^i\) and \(F^{+-}\) along those sheets [Eq.~\eqref{eq:edgeevolve}].

\subsection{Boundary data at last contact and the KMW limit}\label{sec:finitesum}

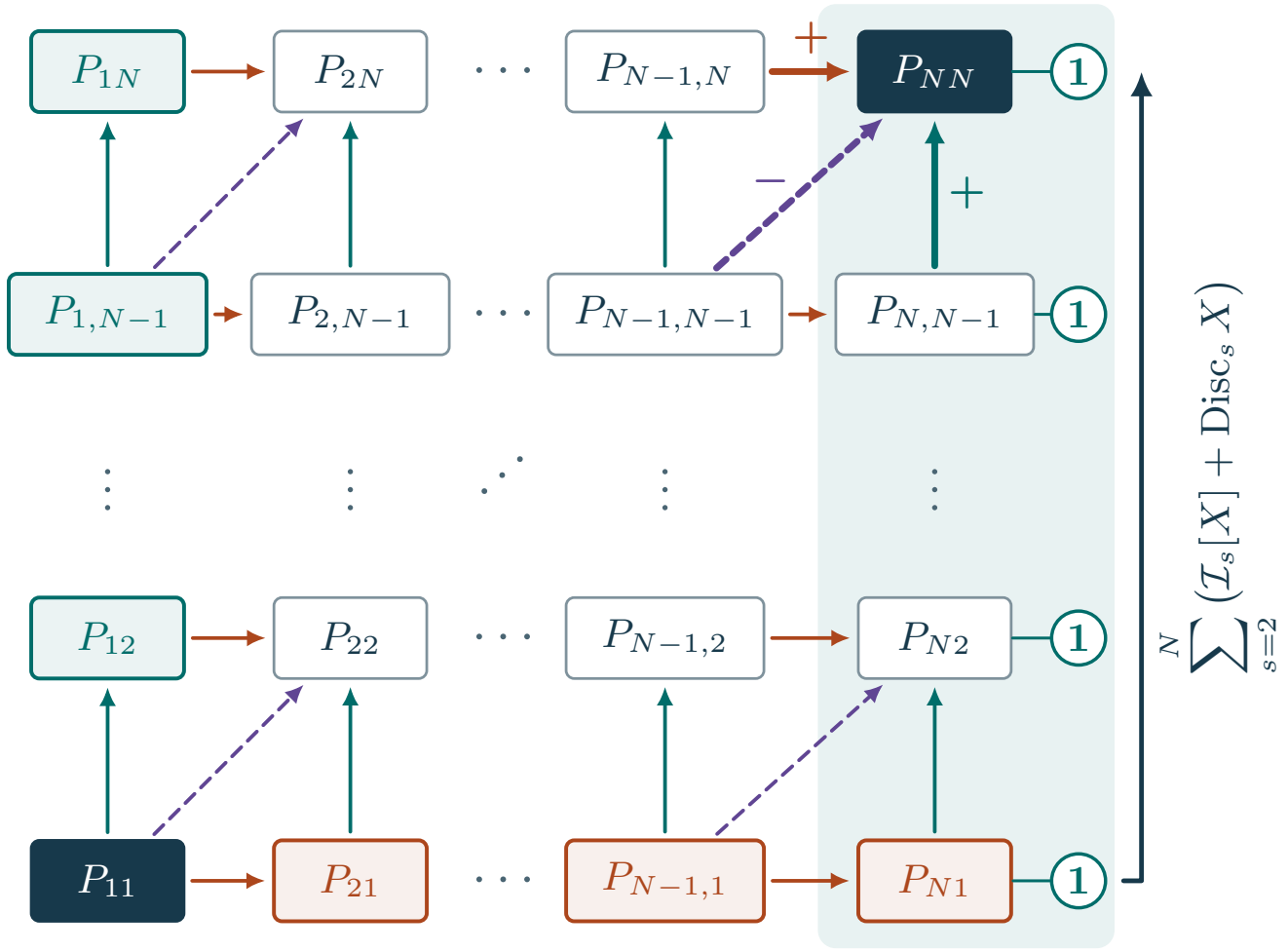
\begin{figure}[b]
\centering
\resizebox{\columnwidth}{!}{%
\begin{tikzpicture}[x=1pt,y=1pt,text=navy,line cap=round,line join=round,
  vertex/.style={draw=navy!55,fill=white,text=navy,rounded corners=1.8pt,
    line width=.60pt,inner sep=0pt,minimum width=29pt,minimum height=16pt},
  leadingone/.style={draw=sea,fill=sea!8,text=sea,line width=.85pt},
  leadingtwo/.style={draw=clay,fill=clay!8,text=clay,line width=.85pt},
  endpoint/.style={fill=navy,draw=navy,text=white},
  arrow/.style={line width=.82pt,-{Latex[length=4.2pt,width=3.8pt]},
                shorten >=1.5pt,shorten <=1.5pt},
  through/.style={draw=vio,dash pattern=on 2.9pt off 2pt},
  last/.style={line width=1.5pt,-{Latex[length=5.2pt,width=4.7pt]}},
  dots/.style={inner sep=0pt,font=\large,text=navy!78}]
% Follow sheet N of nucleus 1 from the bottom crossing to the last.
\fill[sea!9,rounded corners=4pt] (158,-15) rectangle (224,195);
\begin{scope}[vertex/.append style={minimum width=34pt,minimum height=18pt}]
\node[vertex,endpoint] (a11) at (0,0) {\(P_{11}\)};
\node[vertex,leadingtwo] (a21) at (54,0) {\(P_{21}\)};
\node[vertex,leadingtwo,minimum width=44pt] (a31) at (124,0) {\(P_{N-1,1}\)};
\node[vertex,leadingtwo] (a41) at (184,0) {\(P_{N1}\)};
\node[vertex,leadingone] (a12) at (0,54) {\(P_{12}\)};
\node[vertex] (a22) at (54,54) {\(P_{22}\)};
\node[vertex,minimum width=44pt] (a32) at (124,54) {\(P_{N-1,2}\)};
\node[vertex] (a42) at (184,54) {\(P_{N2}\)};
\node[vertex,leadingone,minimum width=44pt] (a13) at (0,126) {\(P_{1,N-1}\)};
\node[vertex,minimum width=44pt] (a23) at (54,126) {\(P_{2,N-1}\)};
\node[vertex,minimum width=52pt] (a33) at (124,126) {\(P_{N-1,N-1}\)};
\node[vertex,minimum width=44pt] (a43) at (184,126) {\(P_{N,N-1}\)};
\node[vertex,leadingone] (a14) at (0,180) {\(P_{1N}\)};
\node[vertex] (a24) at (54,180) {\(P_{2N}\)};
\node[vertex,minimum width=44pt] (a34) at (124,180) {\(P_{N-1,N}\)};
\node[vertex,endpoint] (a44) at (184,180) {\(P_{NN}\)};
\end{scope}
\foreach \a/\b in {11/12,21/22,31/32,13/14,23/24,33/34}
  \draw[arrow,sea] (a\a)--(a\b);
\foreach \a/\b in {11/21,12/22,13/23,14/24,31/41,32/42,33/43}
  \draw[arrow,clay] (a\a)--(a\b);
\foreach \a/\b in {11/22,13/24,31/42}
  \draw[arrow,through] (a\a)--(a\b);
\draw[arrow,sea] (a41)--(a42);
\draw[arrow,sea,last] (a43)--(a44);
\draw[arrow,clay,last] (a34)--(a44);
\draw[arrow,through,last] (a33)--(a44);
\foreach \y in {0,54,126,180} \node[dots] at (88,\y) {\(\cdots\)};
\foreach \x in {0,54,124,184} \node[dots] at (\x,90) {\(\vdots\)};
\node[dots,rotate=42] at (88,90) {\(\cdots\)};
\node[sea,inner sep=0pt] at (191.2,153) {\(\boldsymbol{+}\)};
\node[clay,inner sep=0pt] at (156.5,187.5) {\(\boldsymbol{+}\)};
\node[vio,inner sep=0pt] at (147.5,155.8) {\(\boldsymbol{-}\)};
% The identity is the change of gauge at a crossing, not a Wilson line on an edge.
\foreach \q in {1,2,3,4}{
 \draw[sea,line width=.65pt] (a4\q.east)--(216,0 |- a4\q);
 \node[circle,draw=sea,fill=white,text=sea,line width=.75pt,
       inner sep=0pt,minimum size=12pt] at (216,0 |- a4\q) {\(\mathbf1\)};
}
% Sum the changes from the value at the first crossing to the last.
\draw[navy,line width=1.05pt,-{Latex[length=5.5pt,width=5pt]}]
  (226,0)--(230,0)--(230,180);
\node[rotate=90,inner sep=0pt] at (247,90)
  {\(\displaystyle\sum_{s=2}^{N}\big(\mathcal I_s[X]+\operatorname{Disc}_s X\big)\)};
\end{tikzpicture}%
}
\caption{At last contact we obtain \(X=A_\perp^i\) or \(F^{+-}\) by following sheet \(N\) of nucleus~1 up the shaded column (\(N>1\)). Start with \(X_{N1}(P_{N1})\) from Eq.~\eqref{eq:outer}. The long arrow gives the net change \(X_{NN}(P_{NN})-X_{N1}(P_{N1})\) [Eq.~\eqref{sum:column}]. For \(s=2,\ldots,N\), \(\mathcal I_s[X]\) is the change due to Yang--Mills evolution along \(P_{N,s-1}P_{Ns}\) [Eq.~\eqref{eq:columnintegrals}], and \(\operatorname{Disc}_s X\) is the discontinuity across sheet \(s\) of nucleus~2 [Eq.~\eqref{eq:columndisc}, Fig.~\ref{fig:columnsum}]. Each circled identity matrix \(\mathbf1\) marks the residual gauge choice \(\Omega^f_{Ns}(0,\ctr)=\mathbf1\) at every \(\ctr\). The matched value of \(X\) at \(P_{Ns}\) is therefore the same in the matching gauge and in \(\mathrm{FS}_{Ns}\). It starts the next segment without a further gauge transformation. In Eq.~\eqref{eq:lastvertex} we add the incident limits indicated by the thick vertical and horizontal arrows \((+)\) at \(P_{NN}\) and subtract the limit indicated by the dashed arrow \((-)\). The vertical arrow gives \(X_{N,N-1}(P_{NN})\), the value reached after evolution from \(P_{N,N-1}\). To obtain \(\operatorname{Disc}_N X\) in \(\mathrm{FS}_{N,N-1}\), take the limit from \((N-1,N)\) (horizontal arrow) minus the limit from \((N-1,N-1)\) (dashed arrow, Fig.~\ref{fig:causalgrid}). For \(F^{+-}\) also add the commutator in Eq.~\eqref{eq:electric}. Dark boxes mark first and last contact. Teal and orange boxes mark the other crossings on the leading sheets. The two values at \(P_{NN}\) and one transverse field profile on each outgoing sheet give the full boundary data after last contact [Eq.~\eqref{eq:lastvertex}, Fig.~\ref{fig:outgoing}].}\label{fig:crossingorder}
\end{figure}

To evolve the Glasma in the charge-free region \((N,N)\), we need the transverse gauge potential \(A_\perp^i\) and the longitudinal electric field \(F^{+-}\) at \(P_{NN}=(L^-,L^+)\), together with one regular transverse field profile just behind each outgoing sheet. For \(N>1\), we set \(\kappa=\lambda=N\) in Eqs.~\eqref{eq:trans} and~\eqref{eq:electric} to match the three incident limits shown in Fig.~\ref{fig:crossingorder}. The hats denote the limits from \((N-1,N)\) and \((N-1,N-1)\) transformed into the matching gauge \(\mathrm{FS}_{N,N-1}\). Our residual gauge choice allows us to use the matched values directly in \(\mathrm{FS}_{NN}\) at \(P_{NN}\) (step~5 of Sec.~\ref{sec:advance}). Along each outgoing sheet, Eq.~\eqref{eq:rays} transforms the incident field strength into \(\mathrm{FS}_{NN}\) at each point. With \(\xi^\pm=x^\pm-L^\pm\), we obtain the regular boundary data from inside \((N,N)\),
\begingroup\displaywidowpenalty=10000
\begin{equation}
 \boxed{\begin{aligned}
 A_{\perp,NN}^i(P_{NN})&=A_{\perp,N,N-1}^i(P_{NN})\\
 &\quad+\widehat A_{\perp,N-1,N}^i-\widehat A_{\perp,N-1,N-1}^i,\\[3pt]
 F_{NN}^{+-}(P_{NN})&=F_{N,N-1}^{+-}(P_{NN})\\
 &\quad+\widehat F_{N-1,N}^{+-}-\widehat F_{N-1,N-1}^{+-}\\
 &\quad+\ii g[\Delta_{1,NN}^j,\Delta_{2,NN}^j],\\[5pt]
 f^i_{NN}(\xi^-)&=F^{i+}_{NN}(\xi^-,0^+)\\
 &=\mathcal T_{\Omega^f_{NN}(\xi^-)}
       \!\left[F^{i+}_{N,N-1}(\xi^-,\delta^+-0)\right],\\[3pt]
 h^i_{NN}(\xi^+)&=F^{i-}_{NN}(0^+,\xi^+)\\
 &=\mathcal T_{\Omega^h_{NN}(\xi^+)}
       \!\left[F^{i-}_{N-1,N}(\delta^--0,\xi^+)\right].
 \end{aligned}}
 \label{eq:lastvertex}
\end{equation}
\endgroup

The two matched values and two profiles in Eq.~\eqref{eq:lastvertex} generalize the KMW initial conditions. In the KMW case, both transverse field profiles vanish (Sec.~\ref{sec:leading}). At finite sheet spacing, the Glasma fields produced at earlier crossings evolve during nuclear passage. Consequently, even \(f^i_{NN}(0)\) and \(h^i_{NN}(0)\) can be nonzero at last contact. At \(P_{NN}\), \(A_{NN}=-F_{NN}^{+-}/2\) [Eq.~\eqref{eq:mk}]. Using Eq.~\eqref{eq:edgeevolve}, we evolve \(A_\perp^i\) and \(F^{+-}\) along sheet \(N\) of nucleus~2 (\(\xi^+=0\)) with \(f^i_{NN}\), and along sheet \(N\) of nucleus~1 (\(\xi^-=0\)) with \(h^i_{NN}\). In the formal expansion about \(P_{NN}\), the matched values fix the constant terms of both potentials. The profiles fix the coefficients of the pure powers of \(\xi^-\) and \(\xi^+\) in \(A_\perp^i\). The source-free Yang--Mills equations determine the remaining coefficients recursively (Secs.~\ref{sec:regional} and~\ref{sec:finalseries}).

\begin{figure}[t]
\centering
\resizebox{\columnwidth}{!}{%
\begin{tikzpicture}[x=1pt,y=1pt,>=Latex,line cap=round,line join=round,
 every node/.style={inner sep=1pt,text=navy},
 along/.style={draw=sea,line width=1.6pt,-{Latex[length=5.7pt,width=5.2pt]},
               shorten <=3.5pt,shorten >=3.5pt},
 across/.style={draw=discred,line width=1.4pt,-{Latex[length=5pt,width=4.5pt]},
                shorten <=3.5pt,shorten >=3.5pt},
 guide/.style={draw=navy!65,line width=.6pt},
 value/.style={anchor=west,inner xsep=3pt,inner ysep=2.5pt,rounded corners=1.5pt},
 operation/.style={text=discred,inner xsep=3pt},
 level/.style={font=\small}]
% One physical vertex for each pair of regular limits.
\draw[sea,line width=.85pt] (47,0)--(47,175) node[above,text=sea] {\(\kappa\)};
\foreach \s/\y in {1/10,2/82,3/154}{
 \draw[clay,line width=.85pt] (0,\y)--(85,\y);
 \node[above left=2pt] at (46,\y) {\(P_{\kappa\s}\)};
 \fill[navy] (47,\y) circle (2.25pt);
}
\draw[navy,->] (8,34)--(8,52) node[above] {\(x^+\)};
\draw[navy,->] (8,34)--(28,34) node[below] {\(x^-\)};
\draw[guide] (49,11)--(77,19);
\foreach \y in {82,154}{
 \draw[guide] (49,\y)--(77,\y-14);
 \draw[guide] (49,\y)--(77,\y+14);
}
% Each arrow starts at the value just reached by the preceding arrow.
\foreach \s/\a/\b in {2/19/68,3/96/140}{
 \draw[along] (77,\a)--(77,\b);
 \node[text=sea] at (105,{(\a+\b)/2}) {\(\mathcal I_{\s}[X]\)};
 \node[text=sea] at (158,{(\a+\b)/2}) {\(\Delta x^+=\delta^+\)};
}
\foreach \s/\y in {2/82,3/154}{
 \draw[across] (77,\y-14)--(77,\y+14);
 \node[operation] at (105,\y) {\(\operatorname{Disc}_{\s}X\)};
 \node[operation] at (158,\y) {\(\Delta x^+=2\epsilon\to0\)};
 \filldraw[draw=navy,fill=white,line width=.85pt] (77,\y-14) circle (2.15pt);
 \fill[navy] (77,\y+14) circle (2.45pt);
}
\fill[navy] (77,19) circle (2.45pt);
\foreach \y/\what/\field/\point in {68/Below~2/1/2,96/Above~2/2/2,140/Below~3/2/3}{
 \node[level] at (105,\y) {\what};
 \node[value,fill=navy!6] at (136,\y) {\(X_{\kappa\field}(P_{\kappa\point})\)};
}
\foreach \y/\what/\s in {19/Start/1,168/Above~3/3}{
 \node[level] at (105,\y) {\what};
 \node[value,fill=navy,text=white] at (136,\y) {\(X_{\kappa\s}(P_{\kappa\s})\)};
}
% The bracket spans the matched endpoint values, including the final discontinuity.
\draw[navy,line width=.8pt] (189,19)--(196,19)--(196,168)--(189,168);
\node[rotate=90] at (208,93.5) {\(X_{\kappa3}(P_{\kappa3})-X_{\kappa1}(P_{\kappa1})\)};
\end{tikzpicture}%
}
\caption{Along sheet \(\kappa>1\) of nucleus~1 at fixed \(\ctr\), the change in \(X=A_\perp^i\) or \(F^{+-}\) is the sum of the changes between crossings and the discontinuities across the sheets of nucleus~2 [Eq.~\eqref{sum:column}]. Read upward from \(P_{\kappa1}\). Teal arrows give the change \(\mathcal I_s[X]\) from Yang--Mills evolution over one spacing \(\delta^+\) [Eq.~\eqref{eq:columnintegrals}]. Red arrows give \(\operatorname{Disc}_s X\), the limit from \((\kappa,s)\) above sheet \(s\) of nucleus~2 (filled circle) minus the limit from \((\kappa,s-1)\) below it (open circle) [Eq.~\eqref{eq:columndisc}]. At step \(s\) we evaluate \(\mathcal I_s[X]\) and both limits in \(\operatorname{Disc}_s X\) in \(\mathrm{FS}_{\kappa,s-1}\), the gauge of region \((\kappa,s-1)\). The red arrows are enlarged. Their actual extent \(2\epsilon\) in \(x^+\) tends to zero at fixed \(\delta^+\) even when the discontinuity remains finite. With \(\Omega^f_{\kappa s}(0,\ctr)=\mathbf1\) at every crossing, the same \(X_{\kappa2}(P_{\kappa2})\) enters \(\operatorname{Disc}_2 X\) with a plus sign and \(\mathcal I_3[X]\) with a minus sign. All intermediate values cancel in this way, leaving \(X_{\kappa3}(P_{\kappa3})-X_{\kappa1}(P_{\kappa1})\). In the KMW limit both spacings shrink at fixed \(N\) and fixed partial Wilson lines. Under the bounds between first and last contact in Appendix~\ref{app:profiles}, the teal contributions vanish and the sum along the last column in Fig.~\ref{fig:crossingorder} gives the KMW values at last contact [Eq.~\eqref{eq:kmwlimit}].}\label{fig:columnsum}
\end{figure}
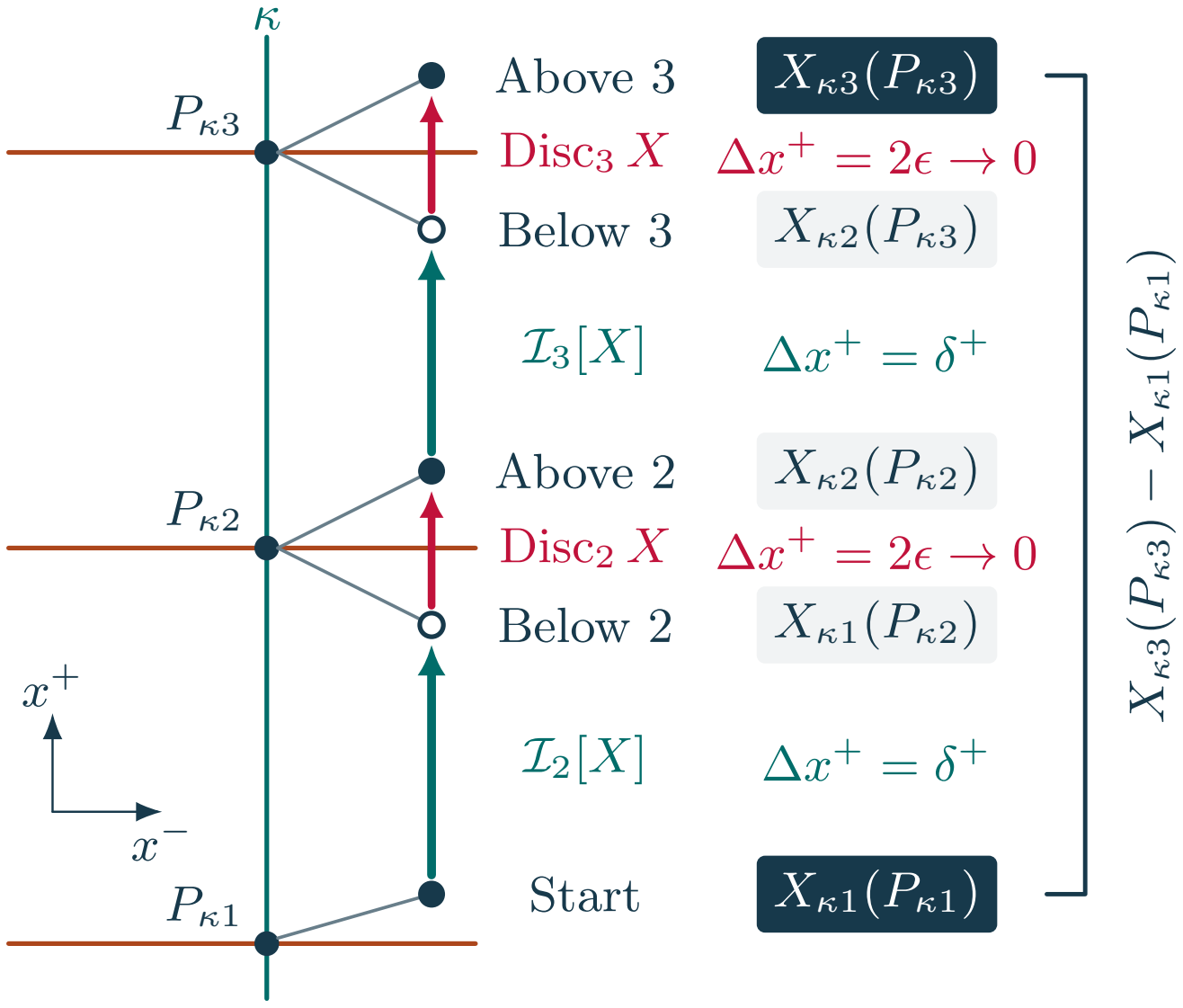

\emph{Adding successive changes.} To see how the KMW initial conditions emerge as the sheet spacings shrink, we separate the changes due to evolution between crossings from those due to matching at each crossing. Consider \(X=A_\perp^i\) or \(F^{+-}\) at fixed \(\ctr\). Follow sheet \(\kappa>1\) of nucleus~1 from \(P_{\kappa1}\) to \(P_{\kappa\lambda}\), starting with \(X_{\kappa1}(P_{\kappa1})\) from Eq.~\eqref{eq:outer}. The shaded column in Fig.~\ref{fig:crossingorder} illustrates the case \(\kappa=\lambda=N\). At each step \(s=2,\ldots,\lambda\), Yang--Mills evolution along \(P_{\kappa,s-1}P_{\kappa s}\) changes \(X\) by \(\mathcal I_s[X]\). Crossing sheet \(s\) of nucleus~2 adds the discontinuity \(\operatorname{Disc}_s X\) (Fig.~\ref{fig:columnsum}). We suppress the fixed index \(\kappa\) in both terms.

We evaluate both \(\mathcal I_s[X]\) and \(\operatorname{Disc}_s X\) in \(\mathrm{FS}_{\kappa,s-1}\), the matching gauge at \(P_{\kappa s}\). With our \hyperref[gauge:initial]{residual gauge choice} \(\Omega^f_{\kappa s}(0,\ctr)=\mathbf1\) at every \(\ctr\) (Sec.~\ref{sec:crossinggauges}), the matched value of \(X\) at \(P_{\kappa s}\) is the same in \(\mathrm{FS}_{\kappa,s-1}\) and \(\mathrm{FS}_{\kappa s}\). This allows us to add successive changes along the column without further gauge transformations between steps.

The residual gauge choice fixes how we pass from one segment to the next. Along \(P_{\kappa,s-1}P_{\kappa s}\), the transformation \(\Omega^h_{\kappa,s-1}(\xi^+)\) starts at \(\Omega_{\kappa,s-1}\) and compensates for the color rotation in \(\mathrm{FS}_{\kappa-1,s-1}\) [Sec.~\ref{sec:crossinggauges} and Eq.~\eqref{eq:wilsonproduct}]. Here \(\xi^+=x^+-x_{s-1}^+\). We use Eq.~\eqref{eq:rays} to obtain \(h^i_{\kappa,s-1}\) in \(\mathrm{FS}_{\kappa,s-1}\) from the regular \(F^{i-}\) in \((\kappa-1,s-1)\). Integrating Eq.~\eqref{eq:edgeevolve} from \(\xi^+=0\) to \(\delta^+\) gives
\begin{equation}
\begin{aligned}
 \mathcal I_s[A_\perp^i]&=-\int_0^{\delta^+}\!\dd\xi^{\prime+}\,h_{\kappa,s-1}^i(\xi^{\prime+}),\\
 \mathcal I_s[F^{+-}]&=\int_0^{\delta^+}\!\dd\xi^{\prime+}\,
             [D_{\kappa,s-1}^j,h_{\kappa,s-1}^j](\xi^{\prime+}).
\end{aligned}
 \label{eq:columnintegrals}
\end{equation}

To calculate \(\operatorname{Disc}_s X\), we subtract the regular field immediately below sheet \(s\) of nucleus~2 from that immediately above it (red arrows in Fig.~\ref{fig:columnsum}). At fixed \(\xi^-=x^--x_\kappa^->0\), take the limits at \(x^+=x_s^+\pm\epsilon\) as \(\epsilon\downarrow0\). Transform the upper limit from \((\kappa,s)\) into \(\mathrm{FS}_{\kappa,s-1}\) by \([\Omega^f_{\kappa s}(\xi^-)]^{-1}\) before subtracting the lower limit. Then take \(\xi^-\downarrow0\). In \(\mathcal I_s[X]\) we take \(\xi^-\downarrow0\) before \(x^+\uparrow x_s^+\). By continuity within region \((\kappa,s-1)\), both orders of limits give the same value \(X_{\kappa,s-1}(P_{\kappa s})\) (Sec.~\ref{sec:crossframes}).

With these limits, \(\operatorname{Disc}_s X\) is the matched value given by Eqs.~\eqref{eq:trans} and~\eqref{eq:electric} minus \(X_{\kappa,s-1}(P_{\kappa s})\). The hats denote the limits from \((\kappa-1,s)\) and \((\kappa-1,s-1)\) transformed into \(\mathrm{FS}_{\kappa,s-1}\) by \(\Omega_{\kappa s}\) and \(H_{\kappa s}\), respectively. We obtain
\begin{equation}
\begin{aligned}
 {}\operatorname{Disc}_s A_\perp^i&=\widehat A_{\perp,\kappa-1,s}^i
                   -\widehat A_{\perp,\kappa-1,s-1}^i
                   =\Delta_{2,\kappa s}^i,\\
 {}\operatorname{Disc}_s F^{+-}&=\widehat F_{\kappa-1,s}^{+-}
                  -\widehat F_{\kappa-1,s-1}^{+-}\\
                  &\quad+\ii g[\Delta_{1,\kappa s}^j,\Delta_{2,\kappa s}^j].
\end{aligned}
 \label{eq:columndisc}
\end{equation}

In Eq.~\eqref{eq:columndisc}, the difference of the two hatted limits gives the discontinuity across sheet \(s\) before the crossing (left red arrow in Fig.~\ref{fig:graphrules}). For \(F^{+-}\), the commutator generated at \(P_{\kappa s}\) adds to this inherited discontinuity to give \(\operatorname{Disc}_s F^{+-}\) (right red arrow).

To see how the intermediate values cancel, write the changes along the teal and red arrows in Fig.~\ref{fig:columnsum} as differences of their endpoint values,
\[
 \begin{aligned}
 \mathcal I_s[X]&=X_{\kappa,s-1}(P_{\kappa s})-X_{\kappa,s-1}(P_{\kappa,s-1}),\\
 \operatorname{Disc}_s X&=X_{\kappa s}(P_{\kappa s})-X_{\kappa,s-1}(P_{\kappa s}).
 \end{aligned}
\]
The value \(X_{\kappa,s-1}(P_{\kappa s})\) at the open circle enters the two differences with opposite signs. At each intermediate crossing, the matched value \(X_{\kappa s}(P_{\kappa s})\) at the filled circle similarly cancels against the starting value in \(\mathcal I_{s+1}[X]\). Summing over \(s\) gives
\begin{equation}
 X_{\kappa\lambda}(P_{\kappa\lambda})-X_{\kappa1}(P_{\kappa1})=
 \sum_{s=2}^{\lambda}\big(
 \underbrace{\mathcal I_s[X]}_{\text{along }\kappa}+
 \underbrace{\operatorname{Disc}_s X}_{\text{across }s}\big).
 \label{sum:column}
\end{equation}

For \(\kappa=\lambda=N\), we obtain the net change \(X_{NN}(P_{NN})-X_{N1}(P_{N1})\) directly by subtracting the two matched values. Summing instead along sheet \(N\) of nucleus~2 gives gauge-equivalent fields at \(P_{NN}\) [Eq.~\eqref{eq:rowfields}]. For \(\kappa=1\), \(h^i_{1,s-1}=0\) (Sec.~\ref{sec:leading}), so the evolution integrals vanish and summing the discontinuities recovers Eq.~\eqref{eq:outer}. The sum in Eq.~\eqref{sum:column} contains only \(\lambda-1\) pairs of terms. Evaluating the incident fields at finite sheet spacing can nevertheless require all orders of the power series introduced in Sec.~\ref{sec:rec}.

To see how the earlier crossings enter both parts of the boundary data in Eq.~\eqref{eq:lastvertex}, follow sheet~\(N\) of nucleus~1 through last contact (Fig.~\ref{fig:crossingorder}). Before last contact, the transverse field profile \(h^i_{N,s-1}\) determines the change \(\mathcal I_s[X]\) along each segment \(P_{N,s-1}P_{Ns}\) [Eq.~\eqref{eq:columnintegrals}]. Together with the discontinuities \(\operatorname{Disc}_s X\) across successive sheets of nucleus~2, these changes take \(X=A_\perp^i\) or \(F^{+-}\) from its value at \(P_{N1}\) to its matched value at \(P_{NN}\) [Eq.~\eqref{sum:column}].

Beyond \(P_{NN}\) there are no further crossings. On the same sheet the profile \(h^i_{NN}\), inherited from region \((N-1,N)\), now determines how \(A_\perp^i\) and \(F^{+-}\) continue to vary. Along sheet~\(N\) of nucleus~2 the corresponding profile is \(f^i_{NN}\), inherited from \((N,N-1)\) [Eqs.~\eqref{eq:rays} and~\eqref{eq:edgeevolve}]. Once \(A_\perp^i\) and \(F^{+-}\) are known at \(P_{NN}\), these two full profiles in \(\mathrm{FS}_{NN}\) are the only additional data needed to evolve the Glasma in \((N,N)\).

\phantomsection\label{sec:lastcrossing}\emph{KMW limit.} For \(N=1\), Eq.~\eqref{eq:outer} gives the KMW initial conditions and both profiles vanish. For \(N>1\), we first take \(w_1,w_2\to0\) at fixed positive spacings (Sec.~\ref{sec:crossframes}). We then scale \(\delta^\pm\to\zeta\delta^\pm\) at fixed \(N\), sheet ordering and partial Wilson lines. As \(\zeta\to0\), \(P_{NN}\to P_{11}\).

At fixed \(\ctr\), we assume the uniform bounds of Appendix~\ref{app:profiles} between first and last contact. As \(\zeta\to0\), the changes due to evolution between crossings vanish along the sheets of both nuclei. At interior crossings \(H_{\kappa\lambda}\), \(K_{\kappa\lambda}\) and \(\Omega_{\kappa\lambda}\) approach \(\mathbf1\) and their transverse derivatives vanish (Appendix~\ref{app:segments}). Each sheet thus retains the discontinuity in \(A_\perp^i\) from its first crossing [Eq.~\eqref{eq:trans}].

Follow sheet \(s\) of nucleus~2 through nucleus~1. The discontinuity in \(F^{+-}\) across sheet \(s\) is initially zero. In this limit it stays constant between crossings, and each crossing \(P_{\kappa s}\) adds \(\ii g[\Delta_{1,\kappa1}^j,\Delta_{2,1s}^j]\) [Eq.~\eqref{eq:electric}]. Since \(\sum_{\kappa=1}^N\Delta_{1,\kappa1}^j=A_{1[N]}^j\), the discontinuity after \(P_{Ns}\) tends to \(\ii g[A_{1[N]}^j,\Delta_{2,1s}^j]\). Equation~\eqref{eq:outer} supplies the \(s=1\) contribution at \(P_{N1}\). Adding the remaining sheets in Eq.~\eqref{sum:column} replaces the second entry by \(\sum_{s=1}^N\Delta_{2,1s}^j=A_{2[N]}^j\) (Appendix~\ref{app:profiles}). In \(\mathrm{FS}_{NN}\) we obtain
\begin{equation}
\begin{aligned}
 \lim_{\zeta\to0} A_{\perp,NN}^i(P_{NN})&=A_{1[N]}^i+A_{2[N]}^i,\\
 \lim_{\zeta\to0} F_{NN}^{+-}(P_{NN})&=\ii g[A_{1[N]}^j,A_{2[N]}^j].
\end{aligned}
\label{eq:kmwlimit}
\end{equation}
\phantomsection\label{sec:profilebounds}The outgoing profiles in Eq.~\eqref{eq:lastvertex} extend beyond the shrinking region of nuclear overlap. To bound these profiles we also consider two strips. One lies behind the last sheet of nucleus~1 and between the first and last sheets of nucleus~2. The other interchanges the roles of the nuclei. Under the additional bounds on transverse covariant derivatives in these strips (Appendix~\ref{app:profiles}), both profiles vanish uniformly as \(\ord(\zeta)\) on fixed finite segments of the outgoing sheets. This recovers the full KMW boundary data. Whether the fields converge to the KMW solution as \(\zeta\to0\) at fixed positive \(\tau_{NN}\) remains open.

\subsection{Pressure anisotropy and transverse energy flow at last contact}\label{sec:pressure}

Transverse fields generated during nuclear passage contribute positive longitudinal pressure at last contact, while the longitudinal fields produce tension along the beam direction. At fixed \(\ctr\), the endpoint values of the profiles in Eq.~\eqref{eq:lastvertex} give the energy density in transverse fields in the symmetric collider frame (Appendix~\ref{app:energyflow}),
\[
 \varepsilon_\perp=\mathrm{Tr}\!\left[f^i_{NN}(0)f^i_{NN}(0)+h^i_{NN}(0)h^i_{NN}(0)\right].
\]

The energy--momentum tensor \(T^{\mu\nu}\) is gauge invariant. We use \(\mathrm{FS}_{NN}\) because Eq.~\eqref{eq:lastvertex} gives both profiles in this gauge. We evaluate \(T^{\mu\nu}\) for the regular fields as we approach \(P_{NN}\) from inside region \((N,N)\). In the symmetric collider frame, the energy density is \(\varepsilon=T^{00}\), the longitudinal pressure is \(P_L=T^{zz}\) and the mean transverse pressure is \(P_T=(T^{xx}+T^{yy})/2\). The transverse and longitudinal pressures are \(P_T=\varepsilon-\varepsilon_\perp\) and \(P_L=2\varepsilon_\perp-\varepsilon\), respectively~\cite{GIM}. For \(\varepsilon>0\), the pressure anisotropy is therefore
\begin{equation}
 \boxed{\frac{P_T-P_L}{\varepsilon}
 =2-3\frac{\varepsilon_\perp}{\varepsilon}.}
 \label{eq:pressure}
\end{equation}
Any nonzero transverse field therefore reduces \(|P_T-P_L|/\varepsilon\) below the purely longitudinal KMW \emph{initial} value of \(2\). Under the bounds of Appendix~\ref{app:profiles}, \(\varepsilon_\perp=\ord(\zeta^2)\) as the spacings shrink. For nonzero limiting energy density, the reduction in the pressure anisotropy is therefore \(\ord(\zeta^2)\) (Appendix~\ref{app:energyflow}).

The transverse energy flow \(T^{0i}\) arises from products of transverse and longitudinal fields~\cite{ChenFlow,CFKL}. These contributions can cancel even when transverse fields are present. If \(F^{ij}\) is also uniformly bounded at last contact, \(T^{0i}=\ord(\zeta)\).

The fields produced at \(P_{11}\) can develop transverse components even if all later sheets are uncharged. Their evolution alone can therefore lower \(|P_T-P_L|/\varepsilon\) below \(2\) at \(P_{NN}\). To isolate the effect of sheet spacing on the pressure anisotropy, we must compare with the KMW solution evolved from \(P_{11}\) to \(P_{NN}\). Section~\ref{sec:diluteresum} makes the analogous comparison for the Fourier modes of the longitudinal electric field at \(P_{22}\) in the dilute limit. We leave the pressure comparison for future work.

\section{Recursive solution for the fields and gauge transformations}\label{sec:rec}

In Sec.~\ref{sec:stack} we took the solutions in the charge-free regions as given. For colliding nuclei of finite longitudinal extent, no general closed-form solution of the classical Yang--Mills equations is known for arbitrary source strengths. We develop a recursive analytical solution that retains the full nonlinear interactions of the Glasma fields throughout nuclear passage and after last contact. We now construct these solutions from the positions of the \(N\) sheets in each nucleus and the partial Wilson lines of Sec.~\ref{sec:leading}, which retain the order of the color rotations within each sheet. Consider, for example, two sheets per nucleus. The endpoint values \(f^i_{22}(0)\) and \(h^i_{22}(0)\) determine the energy density \(\varepsilon_\perp\) in transverse fields at \(P_{22}\) and hence contribute to the pressure anisotropy [Eq.~\eqref{eq:pressure}]. Equation~\eqref{eq:lastvertex} gives these values in \(\mathrm{FS}_{22}\) from the regular limits of \(F^{i+}\) in \((2,1)\) and \(F^{i-}\) in \((1,2)\), respectively.

To evolve the fields in each region, we need the full transverse field profiles along both outgoing sheets. Both profiles vanish in \((1,1)\). In \((2,1)\), only \(h^i_{21}\) can be nonzero, while in \((2,2)\) both \(f^i_{22}\) and \(h^i_{22}\) can be nonzero [Sec.~\ref{sec:leading} and Eq.~\eqref{eq:rays}]. The local proper time \(\tau_{\kappa\lambda}\) vanishes on both outgoing sheets, yet each profile can vary along its sheet. We therefore seek a formal expansion of the potentials in the two independent light-cone displacements \(\xi^-\) and \(\xi^+\) from \(P_{\kappa\lambda}\). At each crossing we use the incident fields to determine the gauge transformations and boundary data, then solve the Yang--Mills equations order by order in the outgoing region.

\subsection{Yang--Mills evolution and local boost invariance}\label{sec:regionalym}

Since the color currents are confined to the sheets, \(J^\nu=0\) in the interior of each region. The same Yang--Mills equations therefore govern the evolution between crossings and after last contact. Whether the solution is boost invariant about \(P_{\kappa\lambda}\) depends on the data on the two outgoing sheets. Before expanding in \(\xi^\pm\), we write the equations in local proper time and spacetime rapidity. This form shows how the equations simplify when \(A_\perp^i\) and \(A\) are independent of rapidity, as in the KMW solution.

In region \((\kappa,\lambda)\) we measure both proper time and spacetime rapidity from the FS origin \(P_{\kappa\lambda}\). With \(\xi^-=x^--x_\kappa^-\) and \(\xi^+=x^+-x_\lambda^+\), we have in the interior
\[
 \tau_{\kappa\lambda}=\sqrt{2\xi^-\xi^+},\qquad
 \eta_{\kappa\lambda}=\tfrac12\ln(\xi^+/\xi^-).
\]
Within a single region we abbreviate \(\eta_{\kappa\lambda}\) as \(\eta\). We reserve \(\tau\equiv\tau_{11}\) for proper time from first contact. Using \(\xi^\pm=\tau_{\kappa\lambda}e^{\pm\eta}/\sqrt2\), we apply the chain rule at fixed \(\eta\) for the proper-time derivative and at fixed \(\tau_{\kappa\lambda}\) for the rapidity derivative. This gives
\begin{equation}
\begin{aligned}
 \tau_{\kappa\lambda}\partial_{\tau_{\kappa\lambda}}&=\xi^-\partial_-+\xi^+\partial_+,\\
 \partial_\eta&=\xi^+\partial_+-\xi^-\partial_- .
\end{aligned}
 \label{eq:lcderivatives}
\end{equation}

We omit the region indices on the fields. In \(\mathrm{FS}_{\kappa\lambda}\) we write \(A^\pm=\pm\xi^\pm A\) (Sec.~\ref{sec:crossframes}). Applying the four-vector transformation law to the longitudinal components of the gauge potential gives
\[
 A^{\tau_{\kappa\lambda}}=\frac{\xi^-A^++\xi^+A^-}{\tau_{\kappa\lambda}}=0,\qquad
 A^\eta=\frac{A^+}{2\xi^+}-\frac{A^-}{2\xi^-}=A .
\]
Because the local coordinates and the FS gauge have the same origin, the numerator of \(A^{\tau_{\kappa\lambda}}\) vanishes by Eq.~\eqref{eq:localfs}. Thus \(\mathrm{FS}_{\kappa\lambda}\) is the temporal gauge for evolution in \(\tau_{\kappa\lambda}\), and the scalar potential \(A\) is the rapidity component \(A^\eta\). Since \(A_{\tau_{\kappa\lambda}}=A^{\tau_{\kappa\lambda}}=0\), the color covariant derivative \([D_{\tau_{\kappa\lambda}},X]\) of any color matrix \(X\) reduces to \(\partial_{\tau_{\kappa\lambda}}X\) at fixed \(\eta,\ctr\). In a global light-cone gauge \(A^+=0\), \(A^{\tau_{\kappa\lambda}}=\xi^+A^-/\tau_{\kappa\lambda}\) need not vanish. This gauge is therefore generally not a temporal gauge for evolution in \(\tau_{\kappa\lambda}\).

In \(\mathrm{FS}_{\kappa\lambda}\), we obtain \(F^{+-}\) by applying Eq.~\eqref{eq:lcderivatives} to Eq.~\eqref{eq:fsvertexfield} and \(F^{i\pm}\) by substituting \(A^\pm=\pm\xi^\pm A\) into Eq.~\eqref{eq:fieldstrength},
\begin{equation}
\begin{aligned}
 F^{+-}&=-(2+\tau_{\kappa\lambda}\partial_{\tau_{\kappa\lambda}})A,\\
 F^{i\pm}&=\pm\xi^\pm[D^i,A]-\partial^\pm A_\perp^i .
\end{aligned}
 \label{eq:fsfields}
\end{equation}

In light-cone coordinates we write the source-free Yang--Mills equations as \(R^\nu\equiv[D_\mu,F^{\mu\nu}]=0\). In \(\mathrm{FS}_{\kappa\lambda}\) we substitute Eq.~\eqref{eq:fsfields} into \(R^\nu\) and use Eq.~\eqref{eq:lcderivatives} to change variables, retaining all derivatives with respect to the local spacetime rapidity \(\eta\). The transverse equation \(R^i=0\) reads
\begin{equation}
\begin{aligned}
 &\frac{1}{\tau_{\kappa\lambda}}\partial_{\tau_{\kappa\lambda}}
    \big(\tau_{\kappa\lambda}\partial_{\tau_{\kappa\lambda}}A_\perp^i\big)\\
 &\quad=[D^j,F^{ji}]+\ii g\tau_{\kappa\lambda}^2[A,[D^i,A]]\\
 &\qquad+\frac{\partial_\eta^2 A_\perp^i}{\tau_{\kappa\lambda}^2}
     +[D^i,\partial_\eta A]+2\ii g[A,\partial_\eta A_\perp^i] .
\end{aligned}\label{eq:ymtrans}
\end{equation}
Transforming \(R^\pm\) as we did \(A^\pm\), we obtain the rapidity equation from \(\xi^-R^+-\xi^+R^-=0\). It governs the evolution of \(A^\eta=A\),
\begin{equation}
\begin{aligned}
 &\frac{1}{\tau_{\kappa\lambda}^3}\partial_{\tau_{\kappa\lambda}}
      \big(\tau_{\kappa\lambda}^3\partial_{\tau_{\kappa\lambda}}A\big)\\
 &\quad=[D^j,[D^j,A]]
       +\frac{1}{\tau_{\kappa\lambda}^2}[D^j,\partial_\eta A_\perp^j] .
\end{aligned}\label{eq:ymscalar}
\end{equation}
The sum \(\xi^-R^++\xi^+R^-=0\) gives the proper-time equation, Gauss's law. It constrains the electric fields at fixed \(\tau_{\kappa\lambda}\),
\begin{equation}
 [D^j,\tau_{\kappa\lambda}\partial_{\tau_{\kappa\lambda}} A_\perp^j]
      +[D_\eta,F^{+-}]=0 ,
 \label{eq:ymgauss}
\end{equation}
where \(D_\eta=\partial_\eta-\ii g A_\eta=\partial_\eta+\ii g\tau_{\kappa\lambda}^2 A\). Since \(A^\pm=\pm\xi^\pm A\), the contravariant component \(A^\eta=A\) has mass dimension two. Lowering the index with \(g_{\eta\eta}=-\tau_{\kappa\lambda}^2\) gives \(A_\eta=-\tau_{\kappa\lambda}^2 A\), which is dimensionless.

The gauge potential in \(D_\eta\) can contribute to Gauss's law even in the boost-invariant KMW solution. In region \((1,1)\), \(f_{11}^i=h_{11}^i=0\) for any \(N\) (Sec.~\ref{sec:leading}). The regular KMW solution is independent of \(\eta_{11}\). Setting \(\partial_\eta A_\perp^i=\partial_\eta A=0\) in Eqs.~\eqref{eq:ymtrans}--\eqref{eq:ymgauss} recovers the boost-invariant equations~\cite{KMW,CFKL}. In \([D_\eta,F^{+-}]\), boost invariance eliminates \(\partial_\eta F^{+-}\) but leaves the commutator \(\ii g\tau^2[A,F^{+-}]\) from the gauge potential. Substituting Eq.~\eqref{eq:fsfields} into Eq.~\eqref{eq:ymgauss} and dividing by \(\tau=\tau_{11}\) gives \([D^j,\partial_\tau A_\perp^j]=\ii g\tau^2[A,\partial_\tau A]\).

At a later crossing, the boundary data can require rapidity dependence. In \(\mathrm{FS}_{\kappa\lambda}\), a rapidity-independent \(A_\perp^i\) would depend only on \(\tau_{\kappa\lambda}\) at fixed \(\ctr\). Its regular limit as \(\tau_{\kappa\lambda}\to0\) would therefore be the same everywhere on both outgoing segments. By Eq.~\eqref{eq:edgeevolve}, a nonzero \(f_{\kappa\lambda}^i\) makes \(A_\perp^i\) vary along \(\xi^+=0\), and a nonzero \(h_{\kappa\lambda}^i\) makes it vary along \(\xi^-=0\). Thus, if either profile is nonzero, \(A_\perp^i\) in \(\mathrm{FS}_{\kappa\lambda}\) must depend on \(\eta_{\kappa\lambda}\).

In region \((2,1)\), \(f_{21}^i=0\) along the leading sheet of nucleus~2. Along the preceding segment \(P_{11}P_{21}\) of this sheet, transverse covariant gradients of the initial longitudinal fields can generate \(F_{11}^{i-}\). Its value at \(P_{21}\) gives \(h_{21}^i(0)\) [Sec.~\ref{sec:between} and Eq.~\eqref{eq:firsttransfer}]. In the expansion about \(P_{21}\), Eq.~\eqref{eq:edgeevolve} fixes the coefficients of \(\xi^-\) and \(\xi^+\) in the transverse potential to zero and \(-h_{21}^i(0)\), respectively. Substituting \(\xi^+=\tau_{21}e^{\eta_{21}}/\sqrt2\) gives, at fixed finite \(\eta_{21}\),
\[
\begin{aligned}
 A_{\perp,21}^i(\tau_{21},\eta_{21})
 &=A_{\perp,21}^i(P_{21})\\
 &\quad-\frac{\tau_{21}}{\sqrt2}e^{\eta_{21}}h_{21}^i(0)+\ord(\tau_{21}^2).
\end{aligned}
\]
Thus, when \(h_{21}^i(0)\ne0\), evolution between successive crossings generates rapidity dependence in the transverse potential already at first order in \(\tau_{21}\).

Since \(A_{\perp,21}^i\) is gauge dependent, we test for boost invariance about \(P_{21}\) using the energy density. Consider two inertial observers who pass through \(P_{21}\) at the same \(\ctr\) and move at different fixed spacetime rapidities \(\eta_{21}\). A longitudinal boost about \(P_{21}\) relates their trajectories, so boost invariance would require them to measure the same energy density at equal elapsed proper time \(\tau_{21}>0\).

Each observer measures \(T^{\tau_{21}\tau_{21}}_{21}=u_\mu u_\nu T^{\mu\nu}_{21}\), with four-velocity \(u_\pm=\partial_\pm\tau_{21}=e^{\mp\eta_{21}}/\sqrt2\) and \(u_i=0\). As we approach \(P_{21}\) from inside \((2,1)\) at fixed finite \(\eta_{21}\), \(F^{i+}_{21}\to0\) and \(F^{i-}_{21}\to h_{21}^i(0)\). By Eq.~\eqref{eq:fluxes} of Appendix~\ref{app:energyflow}, \(T^{++}_{21}\to0\) and \(T^{--}_{21}\to2\,\mathrm{Tr}[h_{21}^i(0)h_{21}^i(0)]\). With \(2u_+u_-=1\) and \(u_-^2=e^{2\eta_{21}}/2\), we obtain
\[
\begin{aligned}
 \lim_{\tau_{21}\to0^+}T^{\tau_{21}\tau_{21}}_{21}
 &=T^{+-}_{21}(P_{21})\\
 &\quad+e^{2\eta_{21}}\mathrm{Tr}[h_{21}^i(0)h_{21}^i(0)].
\end{aligned}
\]
The trace is gauge invariant and positive if any \(h_{21}^i(0)\ne0\). In that case the two limits differ, so the observers also measure different energy densities at equal, sufficiently small \(\tau_{21}>0\). This gauge-invariant difference rules out boost invariance about \(P_{21}\).

A boost about first contact \(P_{11}\) would preserve \(\tau_{11}\). At equal \(\tau_{21}>0\), however, the two measurements occur at different \(\tau_{11}\). Since \(x^-=\delta^-+\xi^-\) and \(x^+=\xi^+\) in \((2,1)\),
\[
 \tau_{11}^2=2x^-x^+=\tau_{21}^2+\sqrt2\,\delta^-\tau_{21}e^{\eta_{21}} .
\]
\begingroup\advance\baselineskip by 0pt plus .7pt
The two observers can therefore measure different energy densities even for fields that are boost invariant about \(P_{11}\). In Secs.~\ref{sec:shift} and~\ref{sec:strongboost} we test boost invariance about \(P_{11}\) by comparing the longitudinal electric energy density at different \(\eta_{11}\) for fixed \(\tau_{11}\) and \(\ctr\).

After last contact we use \((\tau_{NN},\eta_{NN})\) in Eqs.~\eqref{eq:ymtrans}--\eqref{eq:ymgauss}. If either profile in Eq.~\eqref{eq:lastvertex} is nonzero, we must retain the \(\eta_{NN}\) derivatives.
\par\endgroup

\subsection{Expansion of the gauge potentials in light-cone coordinates}\label{sec:regional}
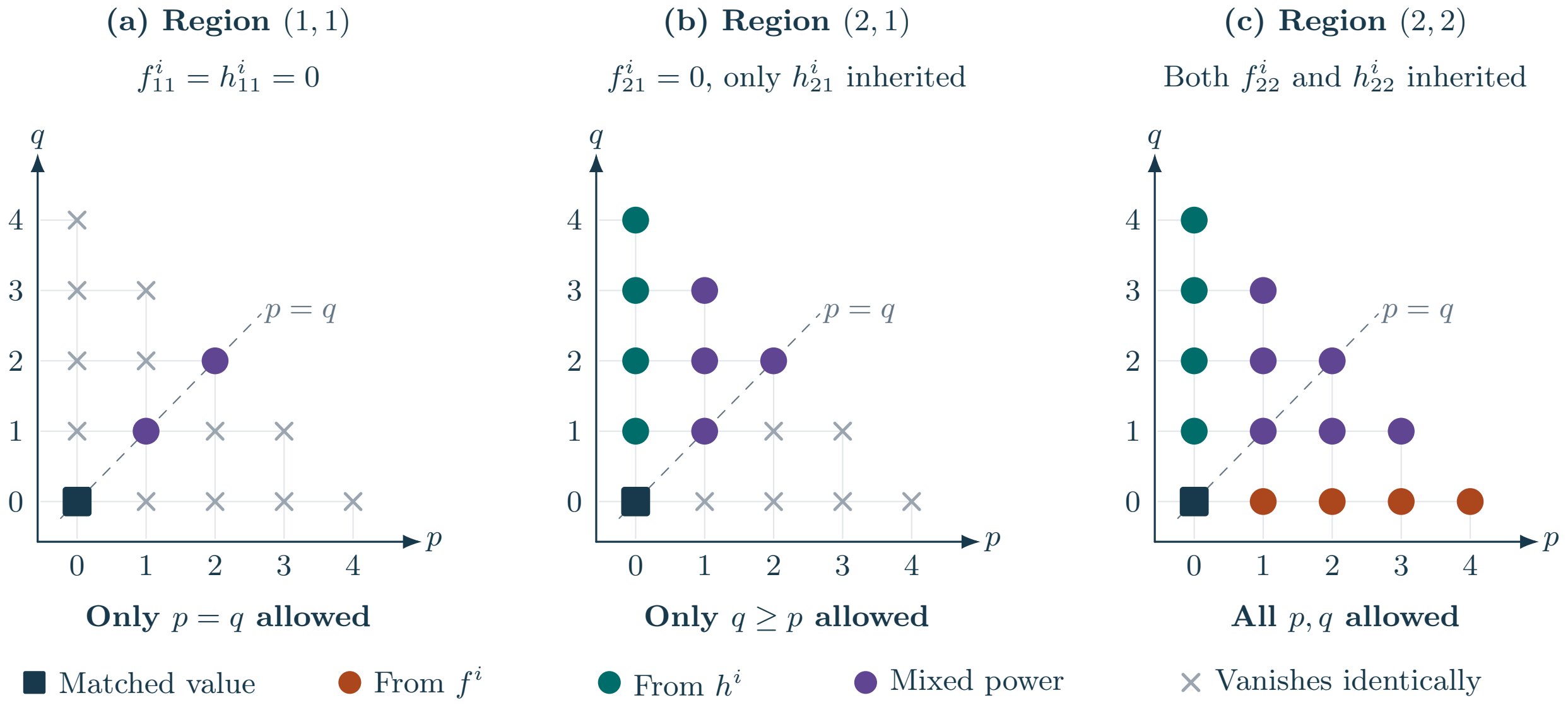
\begin{figure*}[t]
\centering
\definecolor{curvegray}{HTML}{637584}
\begin{tikzpicture}[x=.98pt,y=1pt,>=Latex,line cap=round,line join=round,text=navy,
 every node/.style={inner sep=1pt},font=\small]
\path[use as bounding box] (0,-60) rectangle (510,152);
\foreach \k/\lab/\inp/\ruletext in {
 0/{(a) Region \((1,1)\)}/{\(f_{11}^i=h_{11}^i=0\)}/{Only \(p=q\) allowed},
 1/{(b) Region \((2,1)\)}/{\(f_{21}^i=0\), only \(h_{21}^i\) inherited}/{Only \(q\ge p\) allowed},
 2/{(c) Region \((2,2)\)}/{Both \(f_{22}^i\) and \(h_{22}^i\) inherited}/{All \(p,q\) allowed}}{
\begin{scope}[shift={({170*\k+39},0)}]
 \node[font=\bfseries] at (46,143) {\lab};
 \node at (46,127) {\inp};
 \draw[->,navy,semithick] (-12,-12) -- (105,-12) node[right] {\(p\)};
 \draw[->,navy,semithick] (-12,-12) -- (-12,104) node[above] {\(q\)};
 \foreach \i in {0,...,4}{
  \node[below=3pt] at (21*\i,-12) {\(\i\)};
  \node[left=3pt] at (-12,21*\i) {\(\i\)};
  \draw[navy!12] (21*\i,-11) -- (21*\i,84-21*\i) -- (-11,84-21*\i);
 }
 \draw[curvegray,dashed,thin] (-5,-5) -- (56,56) node[right] {\(p=q\)};
 \foreach \i in {0,...,4}{
  \foreach \j in {0,...,4}{
   \ifnum\numexpr\i+\j\relax<5
    \pgfmathtruncatemacro{\allowed}{(\k==2 || (\k==1 && \j>=\i) || (\j==\i))?1:0}
    \begin{scope}[shift={({21*\i},{21*\j})}]
    \ifnum\allowed=0
      \draw[curvegray!65,line width=0.9pt](-2.4,-2.4)--(2.4,2.4) (-2.4,2.4)--(2.4,-2.4);
    \else
     \ifnum\i=0
       \ifnum\j=0 \fill[navy,rounded corners=1pt] (-4.4,-4.4)rectangle(4.4,4.4);
       \else\fill[sea] (0,0) circle(4pt);\fi
     \else
       \ifnum\j=0 \fill[clay] (0,0) circle(4pt);
       \else\fill[vio] (0,0) circle(4pt);\fi
     \fi
    \fi
    \end{scope}
   \fi}}
 \node[font=\bfseries] at (46,-35) {\ruletext};
\end{scope}}
\begin{scope}[shift={(26,-54)}]
\fill[navy,rounded corners=.6pt](-3.4,-3.4)rectangle(3.4,3.4);\node[right=6pt] at (0,0){Matched value};
\fill[clay](96,0)circle(3.4pt);\node[right=6pt] at (96,0){From \(f^i\)};
\fill[sea](175,0)circle(3.4pt);\node[right=6pt] at (175,0){From \(h^i\)};
\fill[vio](253,0)circle(3.4pt);\node[right=6pt] at (253,0){Mixed power};
\draw[curvegray!65,line width=.95pt](349.6,-2.4)--(354.4,2.4) (349.6,2.4)--(354.4,-2.4);
\node[right=6pt] at (352,0){Vanishes identically};
\end{scope}
\end{tikzpicture}
\caption{The profiles inherited from earlier crossings (Fig.~\ref{fig:boundarygauges}) allow \(A_\perp^i\) and the scalar potential \(A\) to depend on rapidity. In the local FS gauge, \(A^\pm=\pm\xi^\pm A\). In each region, \((p,q)\) labels the term \((\xi^-)^p(\xi^+)^q\) in the expansion about its FS origin. At fixed local proper time this term carries the factor \(e^{(q-p)\eta_{\kappa\lambda}}\). \textbf{(a)} Both profiles vanish at first contact. Only the dashed diagonal \(p=q\) remains, giving the boost-invariant solution. \textbf{(b)} Region \((2,1)\) inherits \(h_{21}^i\) along \(P_{21}P_{22}\), which supplies pure powers of \(\xi^+\) and allows \(q>p\). For \((1,2)\) the pattern is reflected across the diagonal. \textbf{(c)} Region \((2,2)\) inherits both profiles, so either power can be larger. The square marks the matched values \(A_\perp^i(0,0)\) and \(A(0,0)=-F^{+-}(0,0)/2\) [Eq.~\eqref{eq:fsvertexfield}]. We use Eq.~\eqref{eq:outer} in (a) and (b) and Eq.~\eqref{eq:mk} in (c). Orange and teal dots denote pure powers from \(f^i\) and \(h^i\), respectively [Eqs.~\eqref{eq:scalarlc} and~\eqref{eq:edgecoeff}], and purple dots denote mixed powers [Eqs.~\eqref{eq:mixedlc} and~\eqref{eq:scalarlc}]. Through \(p+q=4\), filled symbols mark allowed terms and crosses mark zeros required by the equations and boundary data.}\label{fig:regionalpowers}
\end{figure*}

\looseness=1 We now solve Eqs.~\eqref{eq:ymtrans} and~\eqref{eq:ymscalar} in an arbitrary region \((\kappa,\lambda)\), retaining the rapidity derivatives. At fixed finite \(\eta\), both displacements \(\xi^\pm=\tau_{\kappa\lambda}e^{\pm\eta}/\sqrt2\) (Sec.~\ref{sec:regionalym}) vanish as \(\tau_{\kappa\lambda}\to0\). This limit reaches only \(P_{\kappa\lambda}\). The profiles \(f_{\kappa\lambda}^i(\xi^-)\) and \(h_{\kappa\lambda}^i(\xi^+)\) can vary along \(\xi^+=0\) and \(\xi^-=0\), respectively. To impose both profiles in \(\mathrm{FS}_{\kappa\lambda}\), we seek a formal power series in the two \mbox{independent displacements},
\[
 X=\sum_{p,q\ge0}X_{[p,q]}(\ctr)(\xi^-)^p(\xi^+)^q,
 \qquad X=A_\perp^i,\ A .
\]
\begingroup\advance\baselineskip by 0pt plus .7pt
The bracketed indices \([p,q]\) denote the powers of \(\xi^-\) and \(\xi^+\), respectively. Thus \(A_{[1,1]}\) multiplies \(\xi^-\xi^+\), whereas \(A_{11}\) denotes the scalar potential in region \((1,1)\). Substituting the expressions for \(\xi^\pm\) above gives each monomial a factor \(e^{(q-p)\eta}\). At fixed \(\tau_{\kappa\lambda}\), only terms with \(p\ne q\) can therefore introduce rapidity \mbox{dependence}~(Fig.~\ref{fig:regionalpowers}).

The constant terms are the matched values of \(A_\perp^i\) and \(A=-F^{+-}/2\) at \(P_{\kappa\lambda}\) [Eq.~\eqref{eq:mk}, or Eq.~\eqref{eq:outer} at a leading crossing]. By Eq.~\eqref{eq:edgeevolve}, \(f_{\kappa\lambda}^i\) determines \(A_{\perp[p,0]}^i\) for \(p>0\), and \(h_{\kappa\lambda}^i\) determines \(A_{\perp[0,q]}^i\) for \(q>0\). Equation~\eqref{eq:ymscalar} then fixes the corresponding coefficients of \(A\) without additional boundary data. Mixed terms with \(p,q>0\) vanish on both sheets, so we determine their coefficients from the evolution equations in the interior.
\par\endgroup

\medskip
\emph{Recursion relations.} Let \(n=p+q\) be the local degree in \(\xi^-\) and \(\xi^+\) and \([Y]_{[p,q]}\) the coefficient of \((\xi^-)^p(\xi^+)^q\) in \(Y\). We set this coefficient to zero if either index is negative. In products we add the powers of \(\xi^-\) and \(\xi^+\) separately and preserve matrix order. Since \(\eta\) is undefined on the sheets, we use Eq.~\eqref{eq:lcderivatives} to express \(\tau_{\kappa\lambda}\partial_{\tau_{\kappa\lambda}}\) and \(\partial_\eta\) in light-cone coordinates before taking either boundary limit. These operators multiply each monomial by \(n\) and \(q-p\), respectively.

To find the mixed coefficients of \(A_\perp^i\), we multiply Eq.~\eqref{eq:ymtrans} by \(\tau_{\kappa\lambda}^2=2\xi^-\xi^+\) and move \(\partial_\eta^2 A_\perp^i\) to the left. The resulting operator \((\tau_{\kappa\lambda}\partial_{\tau_{\kappa\lambda}})^2-\partial_\eta^2\) multiplies each monomial by \(n^2-(q-p)^2=4pq\). On the right we use \([\tau_{\kappa\lambda}^2 Y]_{[p,q]}=2[Y]_{[p-1,q-1]}\). The double commutator already carries \(\tau_{\kappa\lambda}^2\) in Eq.~\eqref{eq:ymtrans}, so we apply this rule twice. Dividing by two gives, for \(p,q>0\),
\begin{equation}
\begin{aligned}
 2pq\, A_{\perp[p,q]}^i
 &=\Big[\,[D^j,F^{ji}]+[D^i,\partial_\eta A]\\[-2pt]
 &\quad+2\ii g[A,\partial_\eta A_\perp^i]\,\Big]_{[p-1,q-1]}\\
 &\quad+2\ii g\big[\,[A,[D^i,A]]\,\big]_{[p-2,q-2]} .
\end{aligned}\label{eq:mixedlc}
\end{equation}
We use Eq.~\eqref{eq:fieldstrength} for \(F^{ji}\).

Multiplying Eq.~\eqref{eq:ymscalar} by \(\tau_{\kappa\lambda}^2\) gives the operator \((\tau_{\kappa\lambda}\partial_{\tau_{\kappa\lambda}})(\tau_{\kappa\lambda}\partial_{\tau_{\kappa\lambda}}+2)\) on the left. On the right, \(\tau_{\kappa\lambda}^2\) cancels \(1/\tau_{\kappa\lambda}^2\) in the second term, so only the first term shifts both indices. For \(n>0\) we obtain
\begin{equation}
\begin{aligned}
 n(n+2)A_{[p,q]}
 &=2\big[\,[D^j,[D^j,A]]\,\big]_{[p-1,q-1]}\\
 &\quad+\big[\,[D^j,\partial_\eta A_\perp^j]\,\big]_{[p,q]} .
\end{aligned}\label{eq:scalarlc}
\end{equation}
For the pure powers \((\xi^-)^n\) and \((\xi^+)^n\) with \(n>0\), \(4pq=0\) while \(n(n+2)\ne0\). The profiles fix the corresponding coefficients of \(A_\perp^i\) through Eq.~\eqref{eq:edgeevolve}, and Eq.~\eqref{eq:scalarlc} fixes those of \(A\). Before calculating these coefficients for general profiles, we check that the recursion recovers the boost-invariant solution.

\emph{Relation to the boost-invariant solution.} In region \((1,1)\) both profiles vanish for any \(N\) (Sec.~\ref{sec:leading}), so neither potential contains pure powers of positive degree. The matched values have \(p=q=0\). Products and the index shifts in Eqs.~\eqref{eq:mixedlc} and~\eqref{eq:scalarlc} preserve \(p=q\) [Fig.~\ref{fig:regionalpowers}(a)]. Both potentials therefore depend on \(\xi^\pm\) only through \(\xi^-\xi^+=\tau_{11}^2/2\) and are independent of \(\eta_{11}\).

For \(p=q=m\ge0\), \((\xi^-)^p(\xi^+)^q=2^{-m}\tau_{11}^{2m}\), so both potentials contain only even powers of \(\tau_{11}\). Writing \(X_{(n)}\) for the coefficient of \(\tau_{11}^n\) in \(X\), we have \(X_{(2m)}=2^{-m}X_{[m,m]}\). With this conversion, Eqs.~\eqref{eq:mixedlc} and~\eqref{eq:scalarlc} for \(p=q=m\ge1\) reproduce Eq.~(13) of Fries, Kapusta, and Li (FKL)~\cite{FKL}, with \(A=\alpha\) and \(A_\perp^i=\alpha_3^i\).

\emph{Boundary coefficients.} At an arbitrary crossing \(P_{\kappa\lambda}\), we obtain \(A_{\perp[0,0]}^i\) and \(A_{[0,0]}=-F^{+-}_{[0,0]}/2\) from Eq.~\eqref{eq:outer} if \(\kappa=1\) or \(\lambda=1\) and from Eq.~\eqref{eq:mk} otherwise. Only terms with \(q=0\) survive on \(\xi^+=0\) and only those with \(p=0\) on \(\xi^-=0\). Suppressing the region indices \(\kappa,\lambda\), we expand the profiles in \(\mathrm{FS}_{\kappa\lambda}\),
\[
 f^i(\xi^-)=\sum_{r\ge0}f^i_{[r,0]}(\xi^-)^r,\qquad
 h^i(\xi^+)=\sum_{r\ge0}h^i_{[0,r]}(\xi^+)^r .
\]
Integrating Eq.~\eqref{eq:edgeevolve} for \(A_\perp^i(\xi^-,0)\) and \(A_\perp^i(0,\xi^+)\) raises the power of the corresponding displacement from \(n-1\) to \(n\). For \(n\ge1\) we obtain
\begin{equation}
\boxed{\begin{aligned}
 A_{\perp[n,0]}^i
 &=-\frac{1}{n}\,f^i_{[n-1,0]}\qquad\text{on }\xi^+=0,\\[4pt]
 A_{\perp[0,n]}^i
 &=-\frac{1}{n}\,h^i_{[0,n-1]}\qquad\text{on }\xi^-=0.
\end{aligned}}\label{eq:edgecoeff}
\end{equation}
On the leading sheets \(f_{\kappa1}^i=h_{1\lambda}^i=0\) (Sec.~\ref{sec:leading}). In Sec.~\ref{sec:gaugerec} we substitute the series for the gauge transformations [Eq.~\eqref{eq:gaugerec}] and the incident field strengths into Eq.~\eqref{eq:rays} to obtain the Taylor coefficients of the remaining profiles [Eq.~\eqref{eq:profilerec}].

\begingroup\advance\baselineskip by 0pt plus .6pt
For \(A_{[n,0]}\) and \(A_{[0,n]}\), the first term on the right of Eq.~\eqref{eq:scalarlc} selects the coefficients with indices \([n-1,-1]\) and \([-1,n-1]\), respectively. Each vanishes because one index is negative. In the second term we use \(\partial_\eta=\xi^+\partial_+-\xi^-\partial_-\) [Eq.~\eqref{eq:lcderivatives}] before taking the boundary limits. By Eq.~\eqref{eq:edgeevolve}, \(\partial_\eta A_\perp^j\) reduces to \(+\xi^- f^j\) on \(\xi^+=0\) and to \(-\xi^+ h^j\) on \(\xi^-=0\). Thus for \(n\ge1\),
\[
\begin{aligned}
 n(n+2)A_{[n,0]}
 &=\big[[D^j,f^j](\xi^-,0)\big]_{[n-1,0]},\\[4pt]
 n(n+2)A_{[0,n]}
 &=-\big[[D^j,h^j](0,\xi^+)\big]_{[0,n-1]} .
\end{aligned}
\]
Each \(D^j\) uses \(A_\perp^j\) along the corresponding sheet.

\medskip
\emph{Solution order by order.} On the sheets and in the interior, we determine \(A_\perp^i\) before \(A\) at each degree \(n\ge1\). Equation~\eqref{eq:edgecoeff} gives the two pure powers of \(A_\perp^i\) from the profile coefficients of order \(n-1\). For the mixed terms, Eq.~\eqref{eq:mixedlc} requires only potential coefficients through degree \(n-2\). We then determine \(A\) from Eq.~\eqref{eq:scalarlc}, since \([D^j,\partial_\eta A_\perp^j]\) can involve \(A_\perp^j\) at degree \(n\).
\par\endgroup

\begingroup\spaceskip=3.4pt plus 2.1pt minus 1.1pt
\smallskip
At \(n=1\) the profiles enter only through their values \(f^i(0)\) and \(h^i(0)\) at \(P_{\kappa\lambda}\), both functions of \(\ctr\). We construct \(D^j(0,0)\) from the matched potential \(A_\perp^j(0,0)=\nobreak A^j_{\perp[0,0]}\). Equations~\eqref{eq:scalarlc} and~\eqref{eq:edgecoeff} give
\[
\begin{aligned}
 A_{\perp[1,0]}^i&=-f^i(0), &3A_{[1,0]}&=[D^j(0,0),f^j(0)],\\
 A_{\perp[0,1]}^i&=-h^i(0), &3A_{[0,1]}&=-[D^j(0,0),h^j(0)] .
\end{aligned}
\]
\par\endgroup

At \(n=2\), Eq.~\eqref{eq:edgecoeff} fixes the pure powers of \(A_\perp^i\) from the slopes \(\partial_-f^i(0)\) and \(\partial_+h^i(0)\). The first mixed coefficients follow by setting \(p=q=1\) in Eqs.~\eqref{eq:mixedlc} and~\eqref{eq:scalarlc},
\[
\begin{aligned}
 2A_{\perp[1,1]}^i&=[D^j(0,0),F^{ji}_{[0,0]}],\\
 4A_{[1,1]}&=[D^j(0,0),[D^j(0,0),A_{[0,0]}]]\\
 &\quad-\ii g[f^j(0),h^j(0)] .
\end{aligned}
\]
Although \(\partial_\eta(\xi^-\xi^+)=0\), the two linear terms in \(A_\perp^j\) contribute to \(A_{[1,1]}\) through \(-\ii g[A_\perp^j,\partial_\eta A_\perp^j]\) in Eq.~\eqref{eq:scalarlc}. By Eq.~\eqref{eq:lcderivatives}, \(\partial_\eta\xi^\pm=\pm\xi^\pm\). Reversing the order in the commutator supplies a second minus sign, so the two contributions add to \(-2\ii g[f^j(0),h^j(0)]\) before division by two. The two profiles first enter the same coefficient through this commutator in \(A_{[1,1]}\). It vanishes in region \((1,1)\), where both profiles are zero. At later crossings it can change the rapidity-independent part of \(A\) because \(\xi^-\xi^+=\tau_{\kappa\lambda}^2/2\).

The next crossings, when present, lie at \((\delta^-,0)\), \((0,\delta^+)\), or \((\delta^-,\delta^+)\) relative to \(P_{\kappa\lambda}\). To obtain the incident field strengths there, we substitute the series for both potentials into Eq.~\eqref{eq:fsfields} and differentiate before taking the regular limits from inside \((\kappa,\lambda)\). In \(F^{+-}\), the operator \(\tau_{\kappa\lambda}\partial_{\tau_{\kappa\lambda}}\) multiplies each term by \(n\) [Eq.~\eqref{eq:lcderivatives}]. In \(F^{i+}\), the factor \(\xi^+\) raises the exponent from \(q-1\) to \(q\), while \(\partial^+=\partial_-\) lowers the exponent of \(\xi^-\) from \(p+1\) to \(p\). The roles of \(p\) and \(q\) are reversed in \(F^{i-}\). Matching powers of \(\xi^-\) and \(\xi^+\) gives
\begin{equation}
\begin{aligned}
 F^{+-}_{[p,q]}&=-(n+2)A_{[p,q]},\\
 F^{i+}_{[p,q]}&=\big[[D^i,A]\big]_{[p,q-1]}-(p+1)A^i_{\perp[p+1,q]},\\
 F^{i-}_{[p,q]}&=-\big[[D^i,A]\big]_{[p-1,q]}-(q+1)A^i_{\perp[p,q+1]} .
\end{aligned}\label{eq:fieldlc}
\end{equation}

The index shifts in the last two lines of Eq.~\eqref{eq:fieldlc} show that computing \(F^{i\pm}\) through local degree \(n\) can require \(A_\perp^i\) through degree \(n+1\). For \(n\ge1\), substituting \(A_{[n,0]}\) and \(A_{[0,n]}\) from Eq.~\eqref{eq:scalarlc} into the first line of Eq.~\eqref{eq:fieldlc} cancels the factor \(n+2\). Differentiating the resulting series along the two sheets cancels the remaining \(1/n\) and recovers both equations for \(F^{+-}\) in Eq.~\eqref{eq:edgeevolve}.

\emph{Gauss's law.} We derived Eqs.~\eqref{eq:mixedlc} and~\eqref{eq:scalarlc} using only Eqs.~\eqref{eq:ymtrans} and~\eqref{eq:ymscalar}. It remains to show that the resulting series satisfies Gauss's law~\eqref{eq:ymgauss} without additional boundary data. In the notation of Sec.~\ref{sec:regionalym}, we must show that \(\xi^-R^++\xi^+R^-=0\). The series already satisfies the rapidity equation~\eqref{eq:ymscalar}, which gives \(\xi^-R^+=\xi^+R^-\). Since \(R^\pm\) contain only nonnegative powers, both sides of this equality contain the factor \(\xi^-\xi^+\). Thus \(R^\pm=\xi^\pm S\) for a single regular series \(S\), and Gauss's law reduces to \(S=0\).

Antisymmetry of \(F^{\mu\nu}\) and \([D_\nu,D_\mu]=-\ii g F_{\nu\mu}\) give \([D_\nu,R^\nu]=-\tfrac{\ii g}{2}[F_{\nu\mu},F^{\mu\nu}]=0\). With \(R^i=0\) [Eq.~\eqref{eq:ymtrans}] and \(R^\pm=\xi^\pm S\), the gauge term \(-\ii g[\xi^-A^++\xi^+A^-,S]\) vanishes by the local FS condition~\eqref{eq:localfs}. The derivatives of \(\xi^\pm S\) give \((2+\xi^-\partial_-+\xi^+\partial_+)S=0\), or \((n+2)S_{[p,q]}=0\) for every \(n=p+q\ge0\). Hence \(S=0\) and \(R^+=R^-=0\). Gauss's law therefore holds at every order.

\subsection{From first contact to region \texorpdfstring{\((2,2)\)}{(2,2)}}\label{sec:firstregions}

To determine the boundary data for region \((2,2)\), we apply the recursion relations of Sec.~\ref{sec:regional} in \((1,1)\), \((2,1)\), and \((1,2)\) [Fig.~\ref{fig:boundarygauges}(a)]. Figure~\ref{fig:regionalpowers} shows which powers of \(\xi^-\) and \(\xi^+\) the inherited profiles allow. In each region \((\kappa,\lambda)\) we measure \((\xi^-,\xi^+)\) from its own FS origin \(P_{\kappa\lambda}\). The field immediately after the crossing is \(X_{\kappa\lambda}(0,0)\), the limit of \(X_{\kappa\lambda}(\xi^-,\xi^+)\) as both displacements approach zero from inside the region.

\emph{Region \((1,1)\).} In \(\mathrm{FS}_{11}\) the KMW initial conditions [Eq.~\eqref{eq:kmwdata}] give \(A_{\perp,11}^i(0,0)=A_1^i+A_2^i\) and \(A_{11}(0,0)=-E_0/2\). Both potentials contain only terms with \(p=q\) [Sec.~\ref{sec:regional} and Fig.~\ref{fig:regionalpowers}(a)]. Equation~\eqref{eq:fieldlc} then gives \(q=p+1\) in \(F^{i+}_{11}\) and \(p=q+1\) in \(F^{i-}_{11}\). On \(P_{11}P_{12}\) (\(\xi^-=0\)), \(F^{i-}_{11}=h^i_{11}=0\) and only the term linear in \(\xi^+\) survives in \(F^{i+}_{11}\). On \(P_{11}P_{21}\) (\(\xi^+=0\)), \(F^{i+}_{11}=f^i_{11}=0\) and only the term linear in \(\xi^-\) survives in \(F^{i-}_{11}\).

\begingroup\spaceskip=3.4pt plus 2.1pt minus 1.1pt
With \(D^j=\partial^j-\ii g A_{\perp,11}^j(0,0)\) and \(F^{ji}_{11}(0,0)=\epsilon^{ij}B_0\) (Sec.~\ref{sec:kmw}), Eq.~\eqref{eq:mixedlc} at \(p=q=1\) gives \(A_{\perp[1,1]}^i=\nobreak\tfrac12\epsilon^{ij}[D^j,B_0]\). Since \(\xi^-\xi^+=\tau_{11}^2/2\), the coefficient of \(\tau_{11}^2\) is half this value~\cite{FKL,CFKL}. We insert \(A_{\perp[1,1]}^i\) and \(A_{11}(0,0)\) into Eq.~\eqref{eq:fieldlc} and take the regular limits at \(P_{12}\) and \(P_{21}\) from inside \((1,1)\). Since \(\Omega^f_{12}(0)=\Omega^h_{21}(0)=\mathbf1\) (Sec.~\ref{sec:leading}), Eq.~\eqref{eq:rays} gives
\begin{equation}
\begin{aligned}
 f_{12}^i(0)&=F^{i+}_{11}(0^+,\delta^+-0)\\
 &=-\frac{\delta^+}{2}\big(\epsilon^{ij}[D^j,B_0]+[D^i,E_0]\big),\\
 h_{21}^i(0)&=F^{i-}_{11}(\delta^--0,0^+)\\
 &=-\frac{\delta^-}{2}\big(\epsilon^{ij}[D^j,B_0]-[D^i,E_0]\big) .
\end{aligned}\label{eq:firsttransfer}
\end{equation}
\par\endgroup

Transverse covariant gradients of \(E_0\) and \(B_0\) can thus generate transverse fields even though \(\tau_{11}=0\) along both segments. These fields are proportional to the elapsed laboratory time, \(\delta^+/\sqrt2\) on \(P_{11}P_{12}\) and \(\delta^-/\sqrt2\) on \(P_{11}P_{21}\). To compare with FKL~\cite{FKL}, we substitute \(\tau_{11}e^{\pm\eta_{11}}/\sqrt2=x^\pm\) in the first-order terms \(\tau_{11}F^{i\pm}_{(1)}\) of their Eq.~(17) before taking the boundary limits. This gives the same endpoint values.

Equation~\eqref{eq:firsttransfer} is exact for any sheet spacing. In \(\mathrm{FS}_{11}\), \(f_{11}^i=h_{11}^i=0\), so \(A_\perp^i\) and \(F^{+-}\) are constant along each segment at every \(\ctr\) [Eq.~\eqref{eq:edgeevolve}]. The transverse covariant gradients in Eq.~\eqref{eq:transversepair} are therefore constant along each segment and give constant slopes for \(F_{11}^{i+}\) on \(P_{11}P_{12}\) and \(F_{11}^{i-}\) on \(P_{11}P_{21}\). In Sec.~\ref{sec:gaugerec} we integrate Eq.~\eqref{eq:transversepair} directly without assuming convergence across the gaps.

\emph{Region \((2,1)\).} At \(P_{21}\), Eq.~\eqref{eq:firsttransfer} gives the initial value \(h_{21}^i(0)\). To evolve \(A_\perp^i\) and \(F^{+-}\) to \(P_{22}\), we need \(h_{21}^i(\xi^+)\) along the entire segment \(P_{21}P_{22}\) [Eq.~\eqref{eq:edgeevolve}]. We obtain the series for \(F_{11}^{i-}\) from Eq.~\eqref{eq:fieldlc} and transform its regular limit from \(\mathrm{FS}_{11}\) to \(\mathrm{FS}_{21}\) [Eq.~\eqref{eq:rays}],
\[
\begin{aligned}
 h_{21}^i(\xi^+)&=F_{21}^{i-}(0^+,\xi^+)\\
 &=\mathcal T_{\Omega^h_{21}(\xi^+)}
       [F_{11}^{i-}(\delta^--0,\xi^+)] .
\end{aligned}
\]
The arguments \(0^+\) and \(\delta^--0\) locate the same sheet \(x^-=x_2^-\) relative to \(P_{21}\) and \(P_{11}\), respectively. We determine \(\Omega^h_{21}\) from Eq.~\eqref{eq:sheeth} with \(\Omega^h_{21}(0)=\mathbf1\).

Equation~\eqref{eq:outer} fixes the constant terms at \(P_{21}\) from \(A_{1[2]}^i\) and \(A_{2[1]}^i\). Since \(f_{21}^i=0\) along the leading sheet of nucleus~2 (Sec.~\ref{sec:leading}), neither potential contains pure powers of \(\xi^-\). With \(\xi^-=x^--x_2^-\) and \(\xi^+=x^+\), Eqs.~\eqref{eq:mixedlc}--\eqref{eq:edgecoeff} give, through degree two,
\[
\begin{aligned}
 A_{\perp,21}^i
 &=A_{\perp,21}^i(0,0)-\xi^+ h_{21}^i(0)\\
 &\quad-\tfrac12(\xi^+)^2\partial_+ h_{21}^i(0)\\
 &\quad+\tfrac12\xi^-\xi^+[D^j_{21}(0,0),F^{ji}_{21}(0,0)]+\cdots,\\
 A_{21}
 &=A_{21}(0,0)-\tfrac{\xi^+}{3}[D^j_{21}(0,0),h_{21}^j(0)]\\
 &\quad-\tfrac{(\xi^+)^2}{8}[D^j_{21}(0,0),\partial_+h_{21}^j(0)]\\
 &\quad+\tfrac{\xi^-\xi^+}{4}[D^j_{21}(0,0),[D^j_{21}(0,0),A_{21}(0,0)]]+\cdots .
\end{aligned}
\]
Since \(\partial_+\Omega^h_{21}(0)\) need not vanish [Eq.~\eqref{eq:sheeth}], the slope \(\partial_+h_{21}^i(0)=(h^i_{21})_{[0,1]}\) includes derivatives of both \(F^{i-}_{11}\) and \(\Omega^h_{21}\) [Eq.~\eqref{eq:profilerec} at \(n=1\)]. To obtain the coefficient of \((\xi^+)^2\) in \(A_{21}\), we differentiate \([D^j_{21},h_{21}^j]\) at \(P_{21}\) [Eq.~\eqref{eq:scalarlc}]. By Eq.~\eqref{eq:edgeevolve}, \(\partial_+A_{\perp,21}^j(0,0)=-h_{21}^j(0)\), so differentiating \(D^j_{21}\) contributes \(\ii g[h_{21}^j(0),h_{21}^j(0)]=0\).

At \(P_{22}\), \((\xi^-,\xi^+)=(0,\delta^+)\) relative to \(P_{21}\), so only the constant terms and pure powers of \(\xi^+\) survive in the potentials. For \(N\ge3\), the displacements at \(P_{32}\) are \((\delta^-,\delta^+)\) [Fig.~\ref{fig:causalgrid}], so mixed terms can also contribute.

Mixed terms can first depend on local rapidity at degree three, since this requires \(p,q>0\) and \(p\ne q\). At this degree, \(\xi^-(\xi^+)^2\) can contribute at \(P_{32}\), whereas \((\xi^-)^2\xi^+\) is absent from both potentials in \((2,1)\) [Fig.~\ref{fig:regionalpowers}(b)]. Since \(f_{21}^i=0\), the boundary data supply only the matched values (\(p=q=0\)) and pure powers of \(\xi^+\) from \(h_{21}^i\) [Eqs.~\eqref{eq:scalarlc} and~\eqref{eq:edgecoeff}]. In Eqs.~\eqref{eq:mixedlc} and~\eqref{eq:scalarlc}, products add the differences \(q-p\), while transverse derivatives, \(\partial_\eta\) [Eq.~\eqref{eq:lcderivatives}] and equal shifts of both indices preserve them. Thus every term in either potential satisfies \(q\ge p\).

\emph{Region \((1,2)\).} Since \(h_{12}^i=0\) along the leading sheet of nucleus~1, the same argument gives \(p\ge q\). At \(P_{12}\), Eq.~\eqref{eq:outer} fixes the constant terms from \(A_{1[1]}^i\) and \(A_{2[2]}^i\), and Eq.~\eqref{eq:firsttransfer} gives \(f^i_{12}(0)\). Along \(P_{12}P_{22}\), \(\Omega^f_{12}(\xi^-)\) transforms \(F^{i+}_{11}(\xi^-,\delta^+-0)\) in \(\mathrm{FS}_{11}\) into \(f^i_{12}(\xi^-)\) in \(\mathrm{FS}_{12}\) [Eq.~\eqref{eq:rays}]. With \(\xi^-=x^-\) and \(\xi^+=x^+-x_2^+\), Eqs.~\eqref{eq:scalarlc} and~\eqref{eq:edgecoeff} give, through degree one,
\[
\begin{aligned}
 A_{\perp,12}^i&=A_{\perp,12}^i(0,0)-\xi^- f_{12}^i(0)+\cdots,\\
 A_{12}&=A_{12}(0,0)+\tfrac{\xi^-}{3}[D^j_{12}(0,0),f_{12}^j(0)]+\cdots .
\end{aligned}
\]
At \(P_{22}\), \(\xi^+=0\), so the mixed terms vanish in both potentials. For \(N\ge3\), they can contribute at \(P_{23}\), where \((\xi^-,\xi^+)=(\delta^-,\delta^+)\) [Fig.~\ref{fig:causalgrid}].

\emph{Region \((2,2)\).} At \(P_{22}\) we evaluate \(A_\perp^i\) and \(F^{+-}\) in each incident region's local coordinates, using Eq.~\eqref{eq:fieldlc} for \(F^{+-}\). We express the three regular limits in \(\mathrm{FS}_{21}\) [Sec.~\ref{sec:worked} and Fig.~\ref{fig:boundarygauges}(b)].
\[
\begin{array}{c|c|c}
 \text{Region}&(\xi^-,\xi^+)&\text{Transformation to }\mathrm{FS}_{21}\\ \hline
 (2,1)&(0^+,\delta^+-0)&\mathbf1\\
 (1,2)&(\delta^--0,0^+)&\Omega_{22}=H_{22}K_{22}^{-1}\\
 (1,1)&(\delta^--0,\delta^+-0)&H_{22}
\end{array}
\]
For \(A_\perp^i\) we include the transverse derivative term in \(\mathcal T_\Omega\) (Sec.~\ref{sec:crossinggauges}). Since \(\Omega^f_{22}(0)=\mathbf1\) at every transverse position, Eq.~\eqref{eq:mk} gives \(A_{\perp,22}^i(0,0)\) and \(A_{22}(0,0)\) directly in \(\mathrm{FS}_{22}\). At fixed sheet spacings, at least one displacement in each row is nonzero, so these constant terms can depend on arbitrarily high orders in the incident series.

If we expand in both the sheet spacings and the local displacements, keeping the partial Wilson lines fixed, only finitely many incident coefficients contribute at each total degree (Sec.~\ref{sec:gapaccuracy}). For \(N=2\), last contact occurs at \(P_{22}\). The first possible corrections there to the KMW values of \(A_\perp^i\) and \(F^{+-}\) [Eq.~\eqref{eq:kmwlimit}] are proportional to \(\delta^-\delta^+\).

% Full-width float for the opening of Sec. V D.
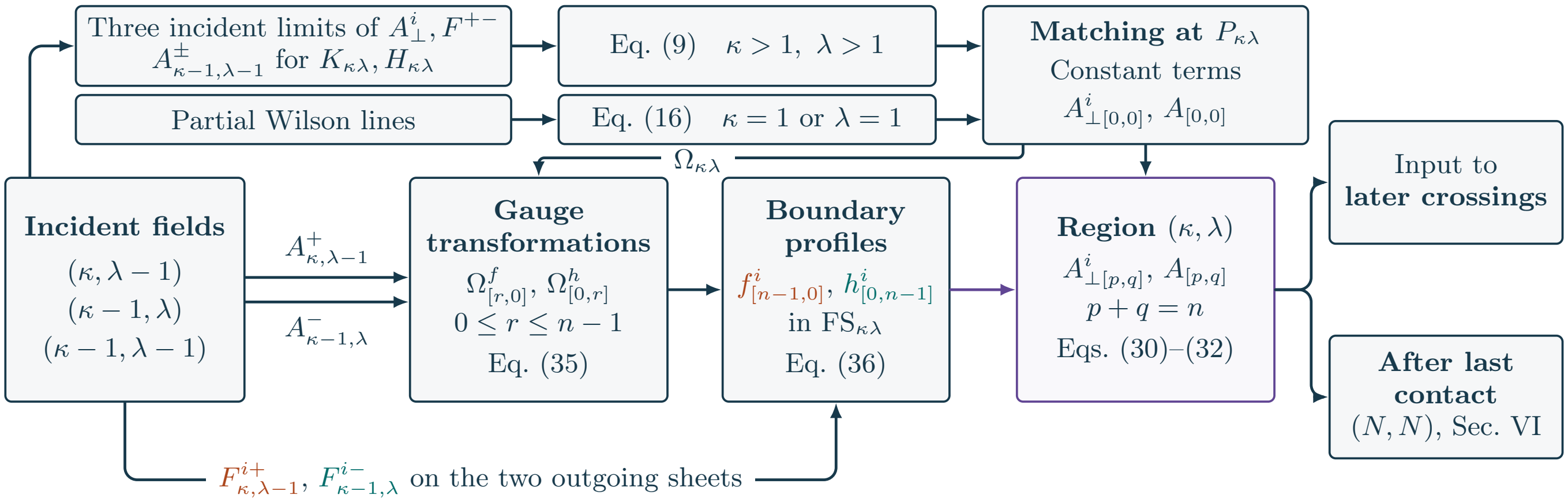
\begin{figure*}[t]
\centering
\begin{tikzpicture}[x=1pt,y=1pt,line cap=round,line join=round,
 every node/.style={inner sep=1pt,align=center},font=\small,text=navy,
 block/.style={draw=#1,fill=#1!4,line width=.7pt,rounded corners=2pt,
     minimum height=73pt,inner sep=3.5pt},
 flow/.style={draw=#1,line width=.9pt,-{Latex[length=5pt,width=4pt]},rounded corners=4pt},
 lab/.style={fill=white,inner xsep=4pt,inner ysep=1pt}]
 \node[block=navy,minimum width=78pt] (in) at (40,0)
  {\textbf{Incident fields}\\[4pt]
    \((\kappa,\lambda-1)\)\\[2pt]
    \((\kappa-1,\lambda)\)\\[2pt]
    \((\kappa-1,\lambda-1)\)};
 \node[block=navy,minimum width=84pt] (g) at (175,0)
  {\textbf{Gauge}\\\textbf{transformations}\\[3pt]
    \(\Omega^f_{[r,0]},\,\Omega^h_{[0,r]}\)\\[2pt] \(0\le r\le n-1\)\\[3pt] Eq.~\eqref{eq:gaugerec}};
 \node[block=navy,minimum width=74pt] (prof) at (272,0)
  {\textbf{Boundary}\\\textbf{profiles}\\[3pt]
    \(\textcolor{clay}{f^i_{[n-1,0]}},\,\textcolor{sea}{h^i_{[0,n-1]}}\)\\[2pt] in \(\mathrm{FS}_{\kappa\lambda}\)\\[3pt] Eq.~\eqref{eq:profilerec}};
 \node[block=vio,minimum width=84pt] (reg) at (373,0)
  {\textbf{Region \((\kappa,\lambda)\)}\\[3pt]
    \(A^i_{\perp[p,q]},\, A_{[p,q]}\)\\[2pt] \(p+q=n\)\\[3pt] Eqs.~\eqref{eq:mixedlc}--\eqref{eq:edgecoeff}};
 % Distinguish matching with three incident limits from a leading crossing.
 \node[block=navy,minimum width=142pt,minimum height=26pt,inner ysep=1.5pt] (limits) at (95,79.5)
  {Three incident limits of \(A_\perp^i,F^{+-}\)\\
   \(A^\pm_{\kappa-1,\lambda-1}\) for \(K_{\kappa\lambda},H_{\kappa\lambda}\)};
 \node[block=navy,minimum width=142pt,minimum height=16pt,inner ysep=1.5pt] (partial) at (95,55.5)
  {Partial Wilson lines};
 \draw[flow=navy] ([xshift=-31pt]in.north) |- (limits.west);
 \node[block=navy,minimum width=123pt,minimum height=26pt] (interior) at (243,79.5)
  {Eq.~\eqref{eq:mk}\quad \(\kappa>1,\ \lambda>1\)};
 \node[block=navy,minimum width=123pt,minimum height=16pt,inner ysep=1.5pt] (leading) at (243,55.5)
  {Eq.~\eqref{eq:outer}\quad \(\kappa=1\) or \(\lambda=1\)};
 \draw[flow=navy] (limits.east) -- (interior.west);
 \draw[flow=navy] (partial.east) -- (leading.west);
 \node[block=navy,minimum width=106pt,minimum height=45pt] (constants) at (373,70)
  {\textbf{Matching at \(P_{\kappa\lambda}\)}\\[2pt]Constant terms\\[2pt]\(A^i_{\perp[0,0]},\,A_{[0,0]}\)};
 \draw[flow=navy] (interior.east) -- (constants.west |- limits.east);
 \draw[flow=navy] (leading.east) -- (constants.west |- partial.east);
 \draw[flow=navy] (constants.south) -- (reg.north);
 \draw[flow=navy,rounded corners=1.8pt] ([xshift=-40pt]constants.south) -- (333,43) -| (g.north);
 \node[lab,inner ysep=0pt] at (227,42) {\(\Omega_{\kappa\lambda}\)};
 \draw[flow=navy] ([yshift=4pt]in.east) -- node[above=2pt] {\(A^+_{\kappa,\lambda-1}\)} ([yshift=4pt]g.west);
 \draw[flow=navy] ([yshift=-4pt]in.east) -- node[below=2pt] {\(A^-_{\kappa-1,\lambda}\)} ([yshift=-4pt]g.west);
 \draw[flow=navy] (g.east) -- (prof.west);
 \draw[flow=navy] (in.south) |- (156,-62) -| (prof.south);
 \node[lab] at (156,-62)
  {\(\textcolor{clay}{F^{i+}_{\kappa,\lambda-1}},\,\textcolor{sea}{F^{i-}_{\kappa-1,\lambda}}\) on the two outgoing sheets};
 \draw[flow=vio] (prof.east) -- (reg.west);
 \node[block=navy,minimum width=76pt,minimum height=40pt] (later) at (471,35)
  {Input to\\\textbf{later crossings}};
 \node[block=navy,minimum width=76pt,minimum height=40pt] (final) at (471,-35)
  {\textbf{After last}\\\textbf{contact}\\\((N,N)\), Sec.~\ref{sec:forward}};
 \draw[flow=navy] (reg.east) -- (427,0) |- (later.west);
 \draw[flow=navy] (reg.east) -- (427,0) |- (final.west);
\end{tikzpicture}
\caption{The Glasma fields in \((\kappa,\lambda)\) depend on both the matched values at \(P_{\kappa\lambda}\) and the profiles along the two outgoing sheets. The upper path gives the two constant terms (step~1 of Sec.~\ref{sec:gaugerec}). For \(\kappa,\lambda>1\), we use \(K_{\kappa\lambda}\) and \(H_{\kappa\lambda}\) [Eqs.~\eqref{eq:sheetf} and~\eqref{eq:sheeth}, Fig.~\ref{fig:advance}] to match the three incident limits in \(\mathrm{FS}_{\kappa,\lambda-1}\) [Eq.~\eqref{eq:mk}]. At a leading crossing we use Eq.~\eqref{eq:outer}.
In step~2 the middle arrows supply the potentials for Eq.~\eqref{eq:gaugerec}. We use \(A^+\) from \((\kappa,\lambda-1)\) for \(\lambda>1\) and \(A^-\) from \((\kappa-1,\lambda)\) for \(\kappa>1\). Here \(r\) counts powers of \(\xi^-\) in \(\Omega^f\) and \(\xi^+\) in \(\Omega^h\), with \(\Omega^f_{[0,0]}=\mathbf1\) and \(\Omega^h_{[0,0]}=\Omega_{\kappa\lambda}\). Transforming \(F^{i+}\) and \(F^{i-}\) (lower arrow) into \(\mathrm{FS}_{\kappa\lambda}\) gives the horizontal profile \(f^i\) (orange) and the vertical profile \(h^i\) (teal), respectively [Eq.~\eqref{eq:profilerec}]. The exterior fields give \(f^i_{\kappa1}=h^i_{1\lambda}=0\).
Step~3 uses the matched values and profiles through order \(n-1\) to calculate the potentials (purple box) through local degree \(n\ge1\) about \(P_{\kappa\lambda}\) [Eqs.~\eqref{eq:mixedlc}--\eqref{eq:edgecoeff}]. Equation~\eqref{eq:fieldlc} differentiates \(A_\perp^i\), so \(F^{i\pm}\) through degree \(n\) can require \(A_\perp^i\) through degree \(n+1\). At \(P_{\kappa\lambda}\) with \(\kappa,\lambda>1\), at least one of the two light-cone displacements from each incident region’s FS origin equals a full sheet spacing. Even the linear terms in the new region can therefore depend on arbitrarily high orders in an incident region. These fields supply incident data at later crossings or, in \((N,N)\), determine the evolution after last contact.}\label{fig:recursionflow}
\end{figure*}

With the constant terms fixed, the only additional data needed for the linear terms are the two profile values at \(P_{22}\) [Eqs.~\eqref{eq:scalarlc} and~\eqref{eq:edgecoeff}]. Our choice \(\Omega^f_{22}(0)=\mathbf1\) fixes \(\Omega^h_{22}(0)=\Omega_{22}\) by Eq.~\eqref{eq:vertexpaths}. Equation~\eqref{eq:rays} then gives these values in \(\mathrm{FS}_{22}\),
\[
\begin{aligned}
 f^i_{22}(0)&=F^{i+}_{21}(0^+,\delta^+-0),\\
 h^i_{22}(0)&=\Omega_{22}F^{i-}_{12}(\delta^--0,0^+)\Omega_{22}^\dagger .
\end{aligned}
\]

To evaluate \(F^{i+}_{21}\) and \(F^{i-}_{12}\), we differentiate before taking the limits at \(P_{22}\) [Eqs.~\eqref{eq:fsfields} and~\eqref{eq:fieldlc}]. For example, the \([1,1]\) terms in the transverse potentials vanish at \(P_{22}\), but their derivatives can contribute. In \((2,1)\), \(-\partial_-(\xi^-\xi^+)\to-\delta^+\), and in \((1,2)\), \(-\partial_+(\xi^-\xi^+)\to-\delta^-\).

To first order in the sheet spacings, Eqs.~\eqref{eq:mixedlc} and~\eqref{eq:fieldlc} give the same combinations of transverse covariant gradients as Eq.~\eqref{eq:firsttransfer}. For \(f^i_{22}(0)\) we use the expression for \(f^i_{12}(0)\), evaluating both covariant gradients of the longitudinal fields at \(P_{21}\) in \(\mathrm{FS}_{21}\). For \(h^i_{22}(0)\) we use the expression for \(h^i_{21}(0)\) with both gradients evaluated at \(P_{12}\) in \(\mathrm{FS}_{12}\). Since \(\Omega_{22}-\mathbf1\) starts at order \(\delta^-\delta^+\) (Appendix~\ref{app:segments}), the rotation can first affect \(h^i_{22}(0)\) at order \(\delta^+(\delta^-)^2\).

Each outgoing sheet now separates two Glasma regions [Fig.~\ref{fig:boundarygauges}(c)]. Both profiles can therefore be nonzero, allowing terms with \(p>q\) and with \(q>p\) [Fig.~\ref{fig:regionalpowers}(c)]. With \(\xi^\pm\) now measured from \(P_{22}\), Eqs.~\eqref{eq:scalarlc} and~\eqref{eq:edgecoeff} give, through degree one,
\[
\begin{aligned}
 A_{\perp,22}^i&=A_{\perp,22}^i(0,0)-\xi^- f^i_{22}(0)-\xi^+ h^i_{22}(0)
    +\cdots,\\
 A_{22}&=A_{22}(0,0)+\tfrac{\xi^-}{3}[D^j_{22}(0,0),f^j_{22}(0)]\\
 &\quad-\tfrac{\xi^+}{3}[D^j_{22}(0,0),h^j_{22}(0)]+\cdots .
\end{aligned}
\]

At degree two, the coefficients of \((\xi^-)^2\) and \((\xi^+)^2\) require the slopes \(\partial_-f^i_{22}(0)\) and \(\partial_+h^i_{22}(0)\), respectively. In Eq.~\eqref{eq:scalarlc} at \(p=q=1\), the two linear terms in \(A_{\perp,22}^j\) generate the contribution \(-\tfrac{\ii g}{4}\xi^-\xi^+[f^j_{22}(0),h^j_{22}(0)]\) to \(A_{22}\). The factor \(\xi^-\xi^+\) makes this contribution vanish on both outgoing sheets. A different commutator enters the matching at \(P_{22}\). In Eq.~\eqref{eq:mk}, \(\ii g[\Delta_{1,22}^j,\Delta_{2,22}^j]\) adds to the longitudinal electric field inherited from earlier crossings and thus contributes to the constant term \(A_{22}(0,0)\).

For \(N\ge3\), matching at \(P_{23}\) and \(P_{32}\) also requires the profiles \(f^i_{13}\) along \(P_{13}P_{23}\) and \(h^i_{31}\) along \(P_{31}P_{32}\), respectively (Fig.~\ref{fig:causalgrid}). To obtain their initial values, we extend Eq.~\eqref{eq:firsttransfer} to all leading crossings.

\subsection{Recursion for gauge transformations and boundary profiles}\label{sec:gaugerec}

\emph{Exact evolution along the leading sheets.} On the leading sheet of nucleus~1, \(h^i_{1s}=0\). On that of nucleus~2, \(f^i_{r1}=0\) (Sec.~\ref{sec:leading}). Thus \(A_\perp^i\) and \(F^{+-}\) are constant along each segment at fixed \(\ctr\) [Eq.~\eqref{eq:edgeevolve}], as are the transverse covariant gradients in Eq.~\eqref{eq:transversepair}. On \(P_{1s}P_{1,s+1}\) for \(s<N\), \(A^-=0\) in \(\mathrm{FS}_{1s}\), so the first line of Eq.~\eqref{eq:transversepair} gives a constant \(\partial_+F^{i+}_{1s}\). On \(P_{r1}P_{r+1,1}\) for \(r<N\), \(A^+=0\) in \(\mathrm{FS}_{r1}\), so the second line gives a constant \(\partial_-F^{i-}_{r1}\). Each of these transverse fields varies linearly along its segment, with a slope that can change at the next crossing [Eq.~\eqref{eq:outer}].

We integrate over \(\delta^+\) in \((1,s)\) and \(\delta^-\) in \((r,1)\), taking the regular limits from within each region. At \(P_{1\lambda}\), Eq.~\eqref{eq:rays} relates the regular limits of \(F^{i+}\) across sheet \(\lambda\) of nucleus~2. At \(P_{\kappa1}\) it relates those of \(F^{i-}\) across sheet \(\kappa\) of nucleus~1. At these crossings \(\Omega^f_{1\lambda}(0)=\Omega^h_{\kappa1}(0)=\mathbf1\) (Sec.~\ref{sec:leading}). By continuity within each region, the value reached at the end of one segment is therefore the initial value for the next. Starting with \(f^i_{11}(0)=h^i_{11}(0)=0\) and using \(F^{+-}=E^3\) and \(F^{ji}=\epsilon^{ij}B^3\), we obtain for \(2\le\lambda,\kappa\le N\)
\[
\begin{aligned}
 f^i_{1\lambda}(0)&=-\frac{\delta^+}{2}\sum_{s=1}^{\lambda-1}
 \big(\epsilon^{ij}[D^j,B^3]+[D^i,E^3]\big)_{1s}(0,0),\\
 h^i_{\kappa1}(0)&=-\frac{\delta^-}{2}\sum_{r=1}^{\kappa-1}
 \big(\epsilon^{ij}[D^j,B^3]-[D^i,E^3]\big)_{r1}(0,0).
\end{aligned}
\]
Each term uses the fields at the start of its segment. The first terms reproduce Eq.~\eqref{eq:firsttransfer}, and the piecewise linear evolution makes both sums exact at any spacing. We add the color matrices before calculating the energy density, so contributions can reinforce or cancel one another.

Along each leading sheet, the regular transverse fields can carry energy in the direction of the sheet's motion, \(+z\) for nucleus~1 and \(-z\) for nucleus~2. We take the regular limits at \(P_{1\lambda}\) and \(P_{\kappa1}\) from inside \((1,\lambda)\) and \((\kappa,1)\), respectively. Since \(h^i_{1\lambda}=f^i_{\kappa1}=0\), Eq.~\eqref{eq:fluxes} of Appendix~\ref{app:energyflow} gives \(T^{03}=(T^{++}-T^{--})/2=+\varepsilon_\perp\) at \(P_{1\lambda}\) and \(-\varepsilon_\perp\) at \(P_{\kappa1}\), where \(\varepsilon_\perp\) is the energy density in transverse fields defined in Sec.~\ref{sec:pressure}. At \(P_{NN}\), the two profiles in Eq.~\eqref{eq:lastvertex} contribute to \(T^{03}\) with opposite signs, so their contributions can cancel.

\begingroup\interlinepenalty=10000
\emph{Recursion in an arbitrary region.} We proceed in order of increasing \(\kappa+\lambda\). The index sum is smaller in all three incident regions, \((\kappa,\lambda-1)\), \((\kappa-1,\lambda)\) and \((\kappa-1,\lambda-1)\), so their fields are known from earlier crossings or the exterior solutions. Figure~\ref{fig:recursionflow} shows how these fields determine the matched values and the two profiles.
\par\endgroup\nopagebreak

For both matching and the calculation of the profiles, we may have to evaluate an incident series one full sheet spacing from its FS origin in \(\xi^-\), in \(\xi^+\), or in both. Absolute convergence of the field and derivative series up to the required endpoints permits regrouping and termwise limits. We do not prove convergence. If the series fail to reproduce the required one-sided limits of the fields and their transverse derivatives, one could obtain them by solving the source-free Yang--Mills equations numerically in the incident region. The exact sums along the leading sheets and the formal expansion of Sec.~\ref{sec:gapaccuracy} require no convergence assumption.

\begingroup\clubpenalties 4 10000 10000 10000 0
\emph{1. Match at the crossing.} At a leading crossing we use Eq.~\eqref{eq:outer}. For \(\kappa,\lambda>1\), we express the three incident limits of \(A_\perp^i\) and \(F^{+-}\) in \(\mathrm{FS}_{\kappa,\lambda-1}\) and apply Eq.~\eqref{eq:mk} (steps~4 and~5 of Sec.~\ref{sec:advance}). In transforming \(A_\perp^i\), we take the transverse derivatives of the gauge transformations at fixed sheet positions. With \(\Omega^f_{\kappa\lambda}(0)=\mathbf1\) (Sec.~\ref{sec:crossinggauges}), we obtain the constant terms \(A_{\perp[0,0]}^i\) and \(A_{[0,0]}\) in \(\mathrm{FS}_{\kappa\lambda}\).
\par\endgroup

\emph{2. Calculate the two profiles.} We measure \(\xi^\pm\) from \(P_{\kappa\lambda}\) and evaluate the incident series along the two outgoing sheets [Eq.~\eqref{eq:rays}]. On \(\xi^+=0\) with \(\lambda>1\), the incident fields in \(\mathrm{FS}_{\kappa,\lambda-1}\) have arguments \((\xi^-,\delta^+-0)\) measured from \(P_{\kappa,\lambda-1}\). On \(\xi^-=0\) with \(\kappa>1\), the arguments in \(\mathrm{FS}_{\kappa-1,\lambda}\) are \((\delta^--0,\xi^+)\) measured from \(P_{\kappa-1,\lambda}\). At fixed spacing, \([s,0]\) selects the coefficient of \((\xi^-)^s\) on the horizontal sheet and \([0,s]\) that of \((\xi^+)^s\) on the vertical sheet. These coefficients can depend on arbitrarily high powers of the corresponding spacing. We use \(A^\pm=\pm\xi^\pm A\) in the incident coordinates [Eqs.~\eqref{eq:sheetf} and~\eqref{eq:sheeth}]. Evaluating the series of Sec.~\ref{sec:regional} at the indicated arguments gives
\[
\begin{aligned}
 \big[A^+_{\kappa,\lambda-1}(\xi^-,\delta^+-0)\big]_{[s,0]}&=\delta^+\sum_{q\ge0} (\delta^+)^q(A_{\kappa,\lambda-1})_{[s,q]},\\
 \big[F^{i+}_{\kappa,\lambda-1}(\xi^-,\delta^+-0)\big]_{[s,0]}&=\sum_{q\ge0} (\delta^+)^q(F^{i+}_{\kappa,\lambda-1})_{[s,q]},\\
 \big[A^-_{\kappa-1,\lambda}(\delta^--0,\xi^+)\big]_{[0,s]}&=-\delta^-\sum_{p\ge0} (\delta^-)^p(A_{\kappa-1,\lambda})_{[p,s]},\\
 \big[F^{i-}_{\kappa-1,\lambda}(\delta^--0,\xi^+)\big]_{[0,s]}&=\sum_{p\ge0} (\delta^-)^p(F^{i-}_{\kappa-1,\lambda})_{[p,s]} .
\end{aligned}
\]

We expand each gauge transformation in the displacement from \(P_{\kappa\lambda}\) along its sheet. Suppressing the region indices \(\kappa,\lambda\), we write
\[
\begin{aligned}
 \xi^+=0:\quad \Omega^f(\xi^-)&=\sum_{r\ge0}\Omega^f_{[r,0]}(\xi^-)^r,\\
 \xi^-=0:\quad \Omega^h(\xi^+)&=\sum_{r\ge0}\Omega^h_{[0,r]}(\xi^+)^r .
\end{aligned}
\]
For the paths leaving \(P_{\kappa\lambda}\) [Fig.~\ref{fig:fspaths}(b)], we use the initial matrices fixed in Secs.~\ref{sec:crossinggauges} and~\ref{sec:leading}. On the horizontal sheet (\(\lambda>1\)), we substitute the series for \(\Omega^f\) and \(A^+_{\kappa,\lambda-1}(\xi^-,\delta^+-0)\) into Eq.~\eqref{eq:sheetf}. On the vertical sheet (\(\kappa>1\)), we substitute the series for \(\Omega^h\) and \(A^-_{\kappa-1,\lambda}(\delta^--0,\xi^+)\) into Eq.~\eqref{eq:sheeth}. At order \(n\), the derivatives select the transformation coefficients of order \(n+1\), and the products on the right include all pairs of nonnegative integers \(r,s\) with \(r+s=n\). Matching the coefficients of \((\xi^-)^n\) and \((\xi^+)^n\), respectively, we obtain
\begin{equation}
\begin{aligned}
 &\Omega^f_{[0,0]}=\mathbf1,\qquad \Omega^h_{[0,0]}=\Omega_{\kappa\lambda},\\
 &(n+1)\,\Omega^f_{[n+1,0]}\\
 &\quad=-\ii g\sum_{r+s=n}\Omega^f_{[r,0]} \big[A^+_{\kappa,\lambda-1}(\xi^-,\delta^+-0)\big]_{[s,0]},\\
 &(n+1)\,\Omega^h_{[0,n+1]}\\
 &\quad=-\ii g\sum_{r+s=n}\Omega^h_{[0,r]} \big[A^-_{\kappa-1,\lambda}(\delta^--0,\xi^+)\big]_{[0,s]} .
\end{aligned}\label{eq:gaugerec}
\end{equation}
In each product the incident potential stands to the right of the gauge transformation.

We next substitute the series for the gauge transformations [Eq.~\eqref{eq:gaugerec}] and the incident field strengths into Eq.~\eqref{eq:rays}. The indices \(r,s,t\ge0\) count powers in the gauge transformation, field strength and Hermitian conjugate, respectively. Matching powers of \(\xi^-\) on the horizontal sheet and \(\xi^+\) on the vertical sheet gives the profiles in \(\mathrm{FS}_{\kappa\lambda}\),
\begin{equation}
 \belowdisplayskip=\baselineskip
\begin{aligned}
 &f^i_{[n,0]}\\
 &\;=\sum_{r+s+t=n}\Omega^f_{[r,0]} \big[F^{i+}_{\kappa,\lambda-1}(\xi^-,\delta^+-0)\big]_{[s,0]}(\Omega^f_{[t,0]})^\dagger,\\
 &h^i_{[0,n]}\\
 &\;=\sum_{r+s+t=n}\Omega^h_{[0,r]} \big[F^{i-}_{\kappa-1,\lambda}(\delta^--0,\xi^+)\big]_{[0,s]}(\Omega^h_{[0,t]})^\dagger .
\end{aligned}\label{eq:profilerec}
\end{equation}
These formulas apply for \(\lambda>1\) on the horizontal sheet and \(\kappa>1\) on the vertical sheet, including at \(P_{NN}\) for \(N>1\). On the leading sheets, the exterior gauges \(A^+=0\) in \((\kappa,0)\) and \(A^-=0\) in \((0,\lambda)\) give \(\Omega^f_{\kappa1}=\Omega^h_{1\lambda}=\mathbf1\). The regular exterior fields vanish, so \(f^i_{\kappa1}=h^i_{1\lambda}=0\) (Sec.~\ref{sec:leading}).

\medskip
\emph{3. Calculate the fields in \((\kappa,\lambda)\).} At degree \(n\ge1\) we insert the profile coefficients \(f^i_{[n-1,0]}\) and \(h^i_{[0,n-1]}\) from Eq.~\eqref{eq:profilerec} into Eq.~\eqref{eq:edgecoeff} to obtain the pure powers of \(A_\perp^i\). We use Eq.~\eqref{eq:mixedlc} for its mixed terms and then Eq.~\eqref{eq:scalarlc} for \(A\). Equation~\eqref{eq:fieldlc} gives the fields for the next crossings or, in \((N,N)\), for the evolution after last contact (Sec.~\ref{sec:forward}).

\medskip
\emph{Example at successive crossings.} At \(n=0\), Eq.~\eqref{eq:gaugerec} gives the initial derivatives of the two gauge transformations. On \(P_{12}P_{22}\) and \(P_{21}P_{22}\), \(\Omega^f_{12}\) and \(\Omega^h_{21}\) both start at \(\mathbf1\) (Sec.~\ref{sec:leading}). At \(P_{12}\) and \(P_{21}\), one displacement from \(P_{11}\) vanishes. Since \(A_{11}\) contains only \(p=q\) terms, it reduces to \(A_{11}(0,0)\) at both points. Thus \(\partial_-\Omega^f_{12}(0)=-\ii g\delta^+ A_{11}(0,0)\) and \(\partial_+\Omega^h_{21}(0)=\ii g\delta^- A_{11}(0,0)\). Appendix~\ref{app:segments} uses these terms to obtain the leading correction to \(\Omega_{22}\).

For \(N\ge3\), \(\Omega^f_{22}\) along \(P_{22}P_{32}\) starts at \(\mathbf1\), and \(\Omega^h_{22}\) along \(P_{22}P_{23}\) starts at \(\Omega_{22}\) [Eq.~\eqref{eq:vertexpaths}]. By Eq.~\eqref{eq:gaugerec} at \(n=0\), their initial derivatives depend on \(A_{21}(0^+,\delta^+-0)\) and \(A_{12}(\delta^--0,0^+)\), respectively. At fixed spacing, even these first derivatives can depend on all pure powers of \(\xi^+\) in \(A_{21}\) and of \(\xi^-\) in \(A_{12}\).

\subsection{Finite-spacing corrections and truncation}\label{sec:gapaccuracy}
To limit the number of incident coefficients needed at each order, we expand in both the sheet spacings and the local displacements. The joint degree of a term is the sum of the powers of \(\delta^-,\delta^+,\xi^-\) and \(\xi^+\). Only finitely many terms contribute at each joint degree (Appendix~\ref{app:counting}). In this formal expansion at \(P_{NN}\), \(F^{i+}\) and \(F^{i-}\) can be linear in \(\delta^+\) and \(\delta^-\), respectively. The first possible corrections to the KMW values of \(A_\perp^i\) and \(F^{+-}\) [Eq.~\eqref{eq:kmwlimit}] are proportional to \(\delta^-\delta^+\).

We hold \(N\ge2\), the sheet ordering, the partial Wilson lines and \(\ctr\) fixed. In this subsection \(r,s\) count powers of the sheet spacings \(\delta^-,\delta^+\), respectively, and \(p,q\) count powers of the local displacements \(\xi^-,\xi^+\). In the local FS gauges of Sec.~\ref{sec:crossinggauges}, each term in \(X=A_\perp^i,A,F^{+-}\) or in a gauge transformation has equal total powers of \((\delta^-,\xi^-)\) and \((\delta^+,\xi^+)\) (Appendix~\ref{app:counting}),
\[
 (\delta^-)^r(\delta^+)^s(\xi^-)^p(\xi^+)^q,\qquad r+p=s+q .
\]

This equality expresses covariance under longitudinal boosts. When we boost both nuclei and the observation point by rapidity \(y_{\rm B}\), \(\delta^\pm\) and \(\xi^\pm\) acquire the same factors \(e^{\pm y_{\rm B}}\) as \(A^\pm\). The factors cancel in \(A^\pm_{\rm cov}\dd x^\mp\) and \(A^\pm\dd\xi^\mp\), leaving the partial Wilson lines and the gauge transformations of Sec.~\ref{sec:crossinggauges} unchanged [Eqs.~\eqref{eq:sheetf}, \eqref{eq:sheeth} and~\eqref{eq:partialwilson}]. At corresponding points \(A_\perp^i\), \(F^{+-}\) and the scalar potential \(A\) defined by \(A^\pm=\pm\xi^\pm A\) are also unchanged. The factor \(e^{(s+q-r-p)y_{\rm B}}\) must therefore equal unity for each monomial, giving \(r+p=s+q\). The components \(F^{i\pm}\) transform like \(x^\pm\) and carry one extra power in the corresponding direction.

Varying the observation rapidity at fixed sheet positions leaves \(\delta^\pm\) unchanged. Boost covariance therefore allows \(p\ne q\) and hence rapidity dependence at fixed local proper time.

At fixed fractions of the gaps, \(\xi^-=u\delta^-\) and \(\xi^+=v\delta^+\) with \(0\le u,v\le1\), the monomial reduces to \(u^pv^q(\delta^-\delta^+)^m\) with \(m=r+p=s+q\), even when \(p\ne q\). For example, the term \(-\xi^+ h_{21}^i(0)\) in \(A_{\perp,21}^i\) is proportional to \(\delta^-\xi^+\) by Eq.~\eqref{eq:firsttransfer}. Its local degree is \(p+q=1\) and its joint degree is \(r+s+p+q=2\).

At fixed \(u,v\), the profiles \(f^i\) and \(h^i\) carry one extra factor of \(\delta^+\) and \(\delta^-\), respectively (Appendix~\ref{app:counting}). In Eq.~\eqref{eq:columnintegrals}, \(h^i\) and \([D^j,h^j]\) each supply \(\delta^-\). Integration over one spacing supplies \(\delta^+\), so both integrals can first enter Eq.~\eqref{sum:column} at order \(\delta^-\delta^+\). These changes between crossings can therefore contribute at the first allowed order in the corrections to the KMW values in Eq.~\eqref{eq:kmwlimit}. At fixed \(u,v\) the displacements shrink with the spacings, so this counting does not bound the profiles on segments of fixed length beyond \(P_{NN}\). The \hyperref[sec:profilebounds]{bounds on these segments} in Sec.~\ref{sec:finitesum} require the additional assumptions of Appendix~\ref{app:profiles}.

The joint truncation order \(M\) is the largest joint degree \(r+s+p+q\) we retain. To keep \(X\) through \((\delta^-\delta^+)^m\) at fixed \(u,v\), we retain \(r+s+p+q\le M=2m\). The equality \(r+p=s+q\) then gives \(p,q\le m\). For \(M\ge2\), Eq.~\eqref{eq:fieldlc} gives \(F^{i\pm}\) through joint degree \(M-1\), since only odd joint degrees occur and a light-cone derivative of \(A_\perp^i\) lowers the degree by one.

In region \((\kappa-1,\lambda-1)\) of Fig.~\ref{fig:advance}, the local proper time reaches its maximum at \(P_{\kappa\lambda}\), where \(\tau_{\kappa-1,\lambda-1}=\sqrt{2\delta^-\delta^+}=\sqrt{2L^-L^+}/(N-1)\). In the symmetric frame this is \(t_{\rm pass}/(N-1)\). In boost-invariant calculations with saturation momentum \(Q_s=2~\mathrm{GeV}\), Carrington and collaborators estimated that their proper-time expansion of the pressure anisotropy remained reliable up to about \(0.05~\mathrm{fm}/c\) at sixth order~\cite{CCM,CCMAngular} and \(0.06~\mathrm{fm}/c\) at eighth order~\cite{Carrington23}. With the RHIC half-density estimate of Sec.~\ref{sec:geometry}, the maximum local proper time for \(N=3\) is \(0.060~\mathrm{fm}/c\), comparable to the eighth-order estimate. For \(N=2\) it is twice as long, \(0.12~\mathrm{fm}/c\).

These estimates for boost-invariant fields and the time between crossings give no error bound for a finite stack. Along the bottom and left edges of Fig.~\ref{fig:advance} the local proper time vanishes, yet the profiles can vary. In future work we will test the truncation by comparing the fields at successive even cutoffs \(M\) and \(M+2\) at fixed sources, sheet positions and observation point, with the same FS origins and residual gauge choice (Sec.~\ref{sec:crossinggauges}). After last contact we keep the sheet spacings fixed and expand in \(\tau_{NN}\).

\begin{figure*}[t]
\centering
\begin{tikzpicture}[x=1pt,y=1pt,>=Latex,text=navy,line cap=round,line join=round,
  every node/.style={inner sep=1.4pt},
  point/.style={fill=vio,text=white,circle,font=\sffamily\bfseries,minimum size=13pt,inner sep=.5pt},
  coeff/.style={rounded corners=2pt,minimum width=40pt,minimum height=18pt,inner sep=1pt},
  boundary/.style={coeff,align=center,minimum width=42pt,minimum height=26pt},
  hterm/.style={boundary,fill=sea!9,text=sea},
  fterm/.style={boundary,fill=clay!9,text=clay},
  mixed/.style={coeff,minimum width=36pt,fill=vio!10,text=vio}]
\node at (117,163) {\textbf{(a)}\quad Boundary data after last contact};
\node at (384,163) {\textbf{(b)}\quad Expansion of \(A_\perp^i\) through third order};
% At fixed proper time the product xi^- xi^+ is 112*68 in these plot units.
\begin{scope}[shift={(61,34)}]
\fill[vio!7] (0,0) rectangle (112,68);
\draw[vio,thick,dashed] (0,68)--(112,68)--(112,0);
\draw[sea,thick,->] (0,-6)--(0,111) node[above] {\(\xi^+\)};
\draw[clay,thick,->] (-6,0)--(168,0) node[right] {\(\xi^-\)};
\draw[sea,line width=2.2pt] (0,0)--(0,68);
\draw[clay,line width=2.2pt] (0,0)--(112,0);
\draw[sea,line width=1pt,-{Latex[length=6pt,width=7pt]}] (0,27)--(0,40);
\draw[clay,line width=1pt,-{Latex[length=6pt,width=7pt]}] (49,0)--(63,0);
\node[sea,right] at (4,102) {\(\eta_{NN}\to+\infty\)};
\node[clay,above] at (144,3) {\(\eta_{NN}\to-\infty\)};
% Identical units on both axes put xi^+ = xi^- at 45 degrees.
\draw[navy!70,line width=.75pt] (0,0)--(98,98);
\node[navy,rotate=45,above] at (40,40) {\(\eta_{NN}=0\)};
\draw[discblue,line width=1.15pt,-{Latex[length=5.6pt,width=5.5pt]}]
  plot[domain=174:64,samples=111] (\x,{7616/\x});
\node[discblue] at (111,113) {increasing \(\eta_{NN}\)};
\node[discblue] at (148,32) {\(\tau_{NN}=\mathrm{const.}\)};
\node[point,fill=sea] at (0,68) {A};
\node[point,fill=clay] at (112,0) {B};
\node[point] at (112,68) {P};
\node[left=8pt] at (0,68) {\(\xi_P^+\)};
\node[below=7pt] at (112,0) {\(\xi_P^-\)};
\node[right=9pt,text=vio] at (112,76) {\((\tau_{NN},\eta_{NN})\)};
\node[fill=navy,text=white,rounded corners=2pt,inner sep=2.1pt] at (0,0) {\(P_{NN}\)};
\node[below=9pt] at (0,0) {\(A_\perp^i,\ F^{+-}\)};
\node[sea,align=center] at (-33,32) {\(h^i_{NN}(\xi^+)\)\\[2pt]\(=F^{i-}(0^+,\xi^+)\)};
\node[clay,align=center] at (61,-18) {\(f^i_{NN}(\xi^-)\)\\[2pt]\(=F^{i+}(\xi^-,0^+)\)};
\node at (77,34) {Region \((N,N)\)};
\node at (77,17) {\(\displaystyle[D_\mu,F^{\mu\nu}]=0\)};
\end{scope}
% Coefficient indices mirror the two light-cone displacements on the left.
\begin{scope}[shift={(301,35)}]
\draw[->,sea] (-29,-17)--(-29,115) node[above] {\((\xi_P^+)^q\)};
\draw[->,clay] (-29,-17)--(170,-17) node[right] {\((\xi_P^-)^p\)};
\foreach \j in {0,1,2,3}{
  \node[clay,below=1pt] at (52*\j,-17) {\((\xi_P^-)^\j\)};
  \node[sea,left=1pt] at (-29,34*\j) {\((\xi_P^+)^\j\)};
}
% Label each p+q=n diagonal just before its orange endpoint.
\foreach \n/\power in {1/{\tau_{NN}},2/{\tau_{NN}^2},3/{\tau_{NN}^3}}{
  \draw[navy!75,line width=.8pt] (0,34*\n)--(52*\n,0);
  \path (52*\n-52,34)--(52*\n,0)
    node[pos=.525,sloped,above=0.8pt,inner sep=.4pt] {\(\power\)};
}
\node[boundary,minimum width=51pt,fill=navy,text=white] at (0,0) {\(A^i_{\perp[0,0]}\)\\ \(=A_\perp^i(P_{NN})\)};
\node[fterm] at (52,0) {\textcolor{navy}{\(A^i_{\perp[1,0]}\)}\\ \(=-f^i_{[0,0]}\)};
\node[fterm] at (104,0) {\textcolor{navy}{\(A^i_{\perp[2,0]}\)}\\ \(=-f^i_{[1,0]}/2\)};
\node[fterm] at (156,0) {\textcolor{navy}{\(A^i_{\perp[3,0]}\)}\\ \(=-f^i_{[2,0]}/3\)};
\node[hterm] at (0,34) {\textcolor{navy}{\(A^i_{\perp[0,1]}\)}\\ \(=-h^i_{[0,0]}\)};
\node[hterm] at (0,68) {\textcolor{navy}{\(A^i_{\perp[0,2]}\)}\\ \(=-h^i_{[0,1]}/2\)};
\node[hterm] at (0,102) {\textcolor{navy}{\(A^i_{\perp[0,3]}\)}\\ \(=-h^i_{[0,2]}/3\)};
\node[mixed] at (52,34) {\(A^i_{\perp[1,1]}\)};
\node[mixed] at (104,34) {\(A^i_{\perp[2,1]}\)};
\node[mixed] at (52,68) {\(A^i_{\perp[1,2]}\)};
\end{scope}
\draw[navy!28,thin] (5,-2)--(493,-2);
\node at (249,-24) {\(\displaystyle
 A_\perp^i(P)=\sum_{p,q\ge0} A^i_{\perp[p,q]}(\ctr)
 (\xi_P^-)^p(\xi_P^+)^q
 =\sum_{p,q\ge0} A^i_{\perp[p,q]}(\ctr)
 \left(\frac{\tau_{NN}}{\sqrt{2}}\right)^{p+q} e^{(q-p)\eta_{NN}}
 \)};
\end{tikzpicture}
\caption{The field at \(P\) requires the full profiles \(h^i_{NN}\) along \(P_{NN}\mathsf{A}\) and \(f^i_{NN}\) along \(P_{NN}\mathsf{B}\). Panel \textbf{(a)} generalizes the shaded rectangle in Fig.~\ref{fig:geometry}(b) to \(N\) sheets per nucleus, with the origin at the last crossing \(P_{NN}\). At fixed \(\ctr\), \(\mathsf{A}\) and \(\mathsf{B}\) lie on the past light cone of \(P\) (dashed lines \(P\mathsf{A}\) and \(P\mathsf{B}\)). Every earlier point on either segment lies inside it and can influence \(P\). Starting from \(A_\perp^i,F^{+-}\) at \(P_{NN}\) in \(\mathrm{FS}_{NN}\) [Eq.~\eqref{eq:lastvertex}], we integrate Eq.~\eqref{eq:edgeevolve} along both segments. The values at \(\mathsf{A}\) and \(\mathsf{B}\) alone cannot fix these integrals. We then solve the source-free Yang--Mills equations in \((N,N)\). At fixed \(\tau_{NN}\), increasing \(\eta_{NN}\) moves \(P\) up and left along the blue hyperbola since \(\xi_P^\pm=\tau_{NN}e^{\pm\eta_{NN}}/\sqrt{2}\). As \(\mathsf{A}\) moves up and \(\mathsf{B}\) moves left, the integration range grows for \(h^i_{NN}\) and shrinks for \(f^i_{NN}\). The \(45^\circ\) line marks \(\xi^+=\xi^-\) (\(\eta_{NN}=0\)). The labels \(\eta_{NN}\to+\infty\) and \(\eta_{NN}\to-\infty\) indicate the limits as we approach the vertical and horizontal sheets, respectively, at fixed positive displacement along each sheet. The transverse dimensions are suppressed. Data at other transverse positions can contribute from points on or inside the past light cone of \(P\). \textbf{(b)} To obtain each term in Eq.~\eqref{eq:properexpansion}, we multiply the boxed coefficient \(A^i_{\perp[p,q]}\) by \((\xi_P^-)^p\) below its column and \((\xi_P^+)^q\) beside its row. The navy box gives the zeroth-order term. Each diagonal \(p+q=n\) joins \(n+1\) terms of order \(\tau_{NN}^n\) with rapidity factors \(e^{(q-p)\eta_{NN}}\) (Fig.~\ref{fig:regionalpowers}). We compute the Taylor coefficients \(f^i_{[n,0]}\) of \(f^i_{NN}\) and \(h^i_{[0,n]}\) of \(h^i_{NN}\) recursively [Eqs.~\eqref{eq:gaugerec} and~\eqref{eq:profilerec}]. At order \(n\ge1\), Eq.~\eqref{eq:edgecoeff} uses \(f^i_{[n-1,0]}\) (orange) and \(h^i_{[0,n-1]}\) (teal). Equation~\eqref{eq:mixedlc} fixes the mixed terms in \(A_\perp^i\) (purple) using lower-order coefficients of the scalar potential \(A\) from Eq.~\eqref{eq:scalarlc}. At first order, \(e^{-\eta_{NN}}\) multiplies \(f^i_{NN}(0)\) and \(e^{\eta_{NN}}\) multiplies \(h^i_{NN}(0)\). For the regular boost-invariant KMW solution with origin at \(P_{NN}\), both profiles vanish. Only \(p=q\) terms remain, so \(A_\perp^i\) has no term linear in \(\tau_{NN}\) and is independent of \(\eta_{NN}\).}\label{fig:outgoing}
\end{figure*}

\section{Evolution after last contact and the breaking of boost invariance about first contact}\label{sec:forward}

After last contact the Glasma potentials \(A_\perp^i\) and \(A\) in \(\mathrm{FS}_{NN}\) can contain odd powers of the proper time \(\tau_{NN}\) measured from \(P_{NN}\). In the regular KMW solution, both potentials contain only even powers of \(\tau_{11}\) measured from first contact \(P_{11}\) (Sec.~\ref{sec:regional}). To see how the odd powers arise from the two boundary profiles, we regroup the formal light-cone series in powers of \(\tau_{NN}\) at fixed sheet spacings and fixed finite spacetime rapidity \(\eta_{NN}\).

In the dilute limit each pair of sheets contributes independently to the longitudinal electric field. We sum the series for each transverse Fourier mode. For two sheets per nucleus, we compare the sum of all four contributions at \(P_{22}\) with the KMW field evolved from \(P_{11}\) to the same point (Sec.~\ref{sec:diluteresum}). We also follow the field of the leading pair, sheet~1 of each nucleus, from its production at \(P_{11}\).

Even at fixed \(\tau_{NN}\), the proper time \(\tau_{11}\) elapsed since \(P_{11}\) can vary with \(\eta_{NN}\). To test boost invariance about first contact, we therefore compare the longitudinal electric energy density at different \(\eta_{11}\) with \(\tau_{11}\) and \(\ctr\) held fixed. In Secs.~\ref{sec:shift} and~\ref{sec:strongboost} we use a family of sources with two charged sheets per nucleus and a nonzero longitudinal electric field at first contact. We perform this test first in the dilute limit and then, just after last contact, without expanding in the source strengths.

\subsection{Proper-time expansion about last contact}\label{sec:finalseries}

To calculate the Glasma fields at \(P\) in Fig.~\ref{fig:geometry}, we use the local gauge \(\mathrm{FS}_{NN}\) with origin at \(P_{NN}\) [Eq.~\eqref{eq:localfs}]. Matching there fixes the zeroth-order potentials \(A_\perp^i\) and \(A=-F^{+-}/2\) [Eq.~\eqref{eq:mk}]. For \(N>1\), the boundary data also include two profiles [Eq.~\eqref{eq:lastvertex}, Fig.~\ref{fig:outgoing}(a)]. Equations~\eqref{eq:gaugerec} and~\eqref{eq:profilerec} give the coefficients of \(f^i_{NN}\) from region \((N,N-1)\) below and of \(h^i_{NN}\) from \((N-1,N)\) on the left, both in \(\mathrm{FS}_{NN}\). Their endpoint values \(f^i_{NN}(0)\) and \(h^i_{NN}(0)\) are the regular \(F^{i+}\) and \(F^{i-}\) at last contact. Both can be nonzero because the fields have already evolved during nuclear passage (Fig.~\ref{fig:planes}).

We use \(h^i_{NN}\) along \(P_{NN}\mathsf{A}\) and \(f^i_{NN}\) along \(P_{NN}\mathsf{B}\) to evolve the fields into the source-free region \(x^->L^-,\,x^+>L^+\). The transverse derivatives in Eqs.~\eqref{eq:mixedlc} and~\eqref{eq:scalarlc} couple neighboring transverse positions. The shaded rectangle in Fig.~\ref{fig:outgoing}(a) is the longitudinal projection of the part of this region that can influence \(P\).

In region \((N,N)\) we use Eqs.~\eqref{eq:ymtrans}--\eqref{eq:ymgauss} with \(\xi^\pm=x^\pm-L^\pm\), \(\tau_{NN}=\sqrt{2\xi^-\xi^+}\) and \(\eta_{NN}=\tfrac12\ln(\xi^+/\xi^-)\). We omit \(NN\) on the fields. For \(X=A_\perp^i,A,F^{+-}\), Eqs.~\eqref{eq:mixedlc}--\eqref{eq:fieldlc} determine the coefficients of the formal light-cone series. At fixed sheet spacings and fixed finite \(\eta_{NN}\), substituting \(\xi_P^\pm=\tau_{NN}e^{\pm\eta_{NN}}/\sqrt2\) in the expansion of Sec.~\ref{sec:regional} gives
\begin{equation}
\begin{aligned}
 X(P)&=\sum_{p,q\ge0}X_{[p,q]}(\ctr)(\xi_P^-)^p(\xi_P^+)^q\\
 &=\sum_{p,q\ge0}X_{[p,q]}(\ctr)
 \left(\frac{\tau_{NN}}{\sqrt2}\right)^{p+q}e^{(q-p)\eta_{NN}}.
\end{aligned}\label{eq:properexpansion}
\end{equation}
For each term, \(p+q\) fixes the order in proper time and \(q-p\) fixes the rapidity dependence. In \(X=\sum_{n\ge0}\tau_{NN}^n X_{(n)}\), each diagonal \(p+q=n\) in Fig.~\ref{fig:outgoing}(b) gives
\[
 X_{(n)}(\eta_{NN})=2^{-n/2}\sum_{p+q=n}e^{(q-p)\eta_{NN}}X_{[p,q]} .
\]

At \(n=0\), \(X_{(0)}=X_{[0,0]}=X(0,0)\). At \(n=1\) only the two boundary terms contribute. With \(D^j_{(0)}=D^j(0,0)\) evaluated using the matched potential at \(P_{NN}\), Eqs.~\eqref{eq:scalarlc} and~\eqref{eq:edgecoeff} give
\[
\begin{aligned}
 A_{\perp(1)}^i&=-\tfrac{1}{\sqrt{2}}\big(e^{-\eta_{NN}} f_{[0,0]}^i+e^{\eta_{NN}} h_{[0,0]}^i\big),\\
 A_{(1)}&=\tfrac{1}{3\sqrt{2}}\big(e^{-\eta_{NN}}[D^j_{(0)},f_{[0,0]}^j]
                         -e^{\eta_{NN}}[D^j_{(0)},h_{[0,0]}^j]\big).
\end{aligned}
\]
The profiles thus allow odd powers of \(\tau_{NN}\), starting with a linear term whose coefficient depends on \(\eta_{NN}\). In the example with three sheets per nucleus (Sec.~\ref{sec:worked}), setting \(n=0\) in Eq.~\eqref{eq:profilerec} and using the initial matrices in Eq.~\eqref{eq:gaugerec} gives \(f^i_{[0,0]}=F_{32}^{i+}\) and \(h^i_{[0,0]}=\Omega_{33}F_{23}^{i-}\Omega_{33}^\dagger\). Both incident fields are evaluated at \(P_{33}\). At this crossing our residual gauge choice \(\Omega^f_{33}(0)=\mathbf1\) leaves the limit from \((3,2)\) unchanged, while \(\Omega^h_{33}(0)=\Omega_{33}\) transforms the limit from \((2,3)\) into \(\mathrm{FS}_{33}\).

With the incident data held fixed, truncating the series in \(\tau_{NN}\) limits the local degree \(n=p+q\) of the retained terms [Eq.~\eqref{eq:properexpansion}]. By Eq.~\eqref{eq:edgecoeff}, order \(n>0\) requires the profiles through order \(n-1\). At finite spacing, even a single profile coefficient can depend on arbitrarily high orders of the incident fields (Sec.~\ref{sec:gaugerec}). For \(N\ge2\), including the powers \(r,s\) of \(\delta^-,\delta^+\) gives the joint degree \(2m\) of Sec.~\ref{sec:gapaccuracy},
\[
 n=p+q,\qquad 2m=n+r+s.
\]
A joint cutoff \(M\) thus retains only terms with \(r+s\le M-n\) in \(X_{(n)}\). Even joint degree allows odd \(n\), as in \(\delta^+\xi^-\) and \(\delta^-\xi^+\).

The expansion in \(\tau_{NN}\) shows how rapidity dependence modifies the boost-invariant recursion~\cite{FKL,CFKL} and gives a recursion for the longitudinal electric field \(F^{+-}\) [Eq.~\eqref{eq:longrec}]. The rapidity derivatives vanish when \(A_\perp^i\) and \(A\) in \(\mathrm{FS}_{NN}\) are independent of \(\eta_{NN}\). Multiplying Eq.~\eqref{eq:ymtrans} by \(\tau_{NN}^2\) and collecting the coefficient of \(\tau_{NN}^n\) gives, for \(n>0\),
\begin{equation}
\begin{aligned}
 (n^2-\partial_{\eta_{NN}}^2)A_{\perp(n)}^i
   &=\Big[\,[D^j,F^{ji}]+[D^i,\partial_{\eta_{NN}} A]\\[-2pt]
   &\quad+2\ii g[A,\partial_{\eta_{NN}} A_\perp^i]\,\Big]_{(n-2)}\\
   &\quad+\ii g\big[\,[A,[D^i,A]]\,\big]_{(n-4)} .
\end{aligned}\label{eq:transrec}
\end{equation}
Here \([Y]_{(\ell)}\) selects the coefficient of \(\tau_{NN}^\ell\) and vanishes for \(\ell<0\). Applying the same procedure to Eq.~\eqref{eq:ymscalar} gives
\begin{equation}
\begin{aligned}
 n(n+2)A_{(n)}
   &=\big[\,[D^j,[D^j,A]]\,\big]_{(n-2)}\\
   &\quad+\big[\,[D^j,\partial_{\eta_{NN}} A_\perp^j]\,\big]_{(n)} .
\end{aligned}\label{eq:scalarrec}
\end{equation}
Equations~\eqref{eq:transrec} and~\eqref{eq:scalarrec} regroup Eqs.~\eqref{eq:mixedlc} and~\eqref{eq:scalarlc} by local degree. For \(p+q=n\), the operator \(n^2-\partial_{\eta_{NN}}^2\) acting on \(e^{(q-p)\eta_{NN}}\) has eigenvalue \(4pq\). Equation~\eqref{eq:transrec} therefore fixes the mixed terms with \(p,q>0\). For either pure power the eigenvalue vanishes. Equation~\eqref{eq:edgecoeff} supplies their combined contribution to \(A_{\perp(n)}^i\),
\[
 -\frac{e^{-n\eta_{NN}}f_{[n-1,0]}^i+e^{n\eta_{NN}}h_{[0,n-1]}^i}{n\,2^{n/2}} .
\]

At \(n=2\), Eq.~\eqref{eq:edgecoeff} gives the boundary terms \([2,0]\) and \([0,2]\) in Fig.~\ref{fig:outgoing}(b), and Eq.~\eqref{eq:mixedlc} at \(p=q=1\) gives the mixed term \([1,1]\). Combining all three in Eq.~\eqref{eq:properexpansion} gives
\[
 A_{\perp(2)}^i=\tfrac14\big([D^j_{(0)},F^{ji}_{(0)}]-e^{-2\eta_{NN}}f_{[1,0]}^i
                                      -e^{2\eta_{NN}}h_{[0,1]}^i\big).
\]
By Eq.~\eqref{eq:edgecoeff}, the slopes \(f^i_{[1,0]}\) and \(h^i_{[0,1]}\) enter \(A_\perp^i\) through the terms proportional to \((\xi^-)^2\) and \((\xi^+)^2\), respectively. The relation \(r+p=s+q\) of Sec.~\ref{sec:gapaccuracy} (Appendix~\ref{app:counting}) gives \(s=r+2\) for \([2,0]\) and \(r=s+2\) for \([0,2]\). The two slopes can therefore first contribute at joint degree four, through \((\delta^+\xi^-)^2\) and \((\delta^-\xi^+)^2\), respectively.

Once \(A_{\perp(n)}^i\) is known, Eq.~\eqref{eq:scalarrec} also determines the longitudinal electric field directly. For \(n>0\), substituting \(A_{(\ell)}=-F^{+-}_{(\ell)}/(\ell+2)\) from Eq.~\eqref{eq:fieldlc} gives
\begin{equation}
\begin{aligned}
 n F^{+-}_{(n)}
 &=\sum_{\ell=0}^{n-2}\frac{\big[\,[D^j,[D^j,F^{+-}_{(\ell)}]]\,\big]_{(n-2-\ell)}}{\ell+2}\\
 &\quad-\big[\,[D^j,\partial_{\eta_{NN}} A_\perp^j]\,\big]_{(n)} .
\end{aligned}\label{eq:longrec}
\end{equation}
In the sum the two covariant derivatives supply the remaining order \(n-2-\ell\). At \(n=1\) the sum is empty, so only the term containing the rapidity derivative of \(A_\perp^j\) remains.

For \(N=1\) both profiles vanish and only terms with \(p=q\) survive (Sec.~\ref{sec:regional}). The potentials \(A_\perp^i,A\) are then independent of \(\eta_{11}\) and contain only even powers of \(\tau_{11}\). Equations~\eqref{eq:transrec} and~\eqref{eq:scalarrec} recover Eq.~(13) of Ref.~\cite{FKL} and Eq.~(21) of Ref.~\cite{CFKL}, and Eq.~\eqref{eq:longrec} recovers Eq.~(14) of Ref.~\cite{FKL}.

\subsection{Resummation of longitudinal electric field modes in the dilute limit}\label{sec:diluteresum}
The recursion in Sec.~\ref{sec:finalseries} holds for arbitrary source strengths. At first order in the source of each nucleus, we can sum the series for each transverse Fourier mode of \(F^{+-}\) in closed form. Each pair of sheets contributes a field that evolves from its own crossing. To find its initial amplitude, we integrate the covariant-gauge potentials across the two sheets,
\[
\begin{aligned}
 \alpha_{1,\kappa}&=\int_{x_\kappa^- - w_1}^{x_\kappa^- + w_1}\!\dd x^-\, A^+_{1,\kappa,\rm cov}(x^-,\ctr),\\
 \alpha_{2,\lambda}&=\int_{x_\lambda^+ - w_2}^{x_\lambda^+ + w_2}\!\dd x^+\, A^-_{2,\lambda,\rm cov}(x^+,\ctr).
\end{aligned}
\]
At fixed transverse boundary conditions, integrating the covariant-gauge Poisson equation~\eqref{eq:poissoncov} across sheet \(\kappa\) gives~\cite{CFKL,IVReview}
\[
 \rho_{1,\kappa,\rm cov}=\int_{x_\kappa^- - w_1}^{x_\kappa^- + w_1}\!\dd x^-\, J^+_{\rm cov}
 =-\Delta_\perp\alpha_{1,\kappa}.
\]
We expand the partial Wilson lines in Eq.~\eqref{eq:partialwilson} and its counterpart for nucleus~2 to first order in the respective sources. In the exterior light-cone gauges \(A^+=0\) for nucleus~1 and \(A^-=0\) for nucleus~2, the increments in the transverse potential are
\[
 \delta A_{1,\kappa}^j=-\partial^j\alpha_{1,\kappa},\qquad
 \delta A_{2,\lambda}^j=-\partial^j\alpha_{2,\lambda}.
\]

Since the regular field strengths vanish for either nucleus alone, Eqs.~\eqref{eq:trans} and~\eqref{eq:edgeevolve} preserve these linear increments along each sheet. Each pair first contributes to \(F^{+-}\) at bilinear order [Eq.~\eqref{eq:electric}]. With the \hyperref[gauge:initial]{residual gauge choice} of Sec.~\ref{sec:crossinggauges}, the transformations between regional FS gauges approach \(\mathbf1\) as the sources vanish. Even when \(\Omega^h_{\kappa\lambda}(0)\ne\mathbf1\), these rotations affect the produced field strength only at higher orders.

For a field \(X\) at fixed \(x^\pm\) we use the transverse Fourier transform
\[
 \widetilde X(\vec k_\perp)
 =\mathcal F_\perp\{X\}(\vec k_\perp)
 =\int\dd^2x_\perp\,e^{-\ii\vec k_\perp\cdot\ctr}X(\ctr).
\]
The inverse transform uses \(e^{\ii\vec k_\perp\cdot\ctr}\) and the measure \(\dd^2k_\perp/(2\pi)^2\). By Eq.~\eqref{eq:electric}, the contribution to \(F^{+-}\) produced at \(P_{\kappa\lambda}\) has Fourier amplitude
\[
 C_{\kappa\lambda}(\vec{k}_\perp)
 =\ii g\,\mathcal F_\perp\!\left\{[\delta A_{1,\kappa}^j,\delta A_{2,\lambda}^j]\right\}.
\]
We take the commutator at each \(\ctr\) before transforming.

At this order the Yang--Mills equations in each source-free region reduce to \(\partial_\mu F^{\mu\nu}=0\). With \(\Box=2\partial_-\partial_+-\Delta_\perp\), taking the divergence of the linearized Bianchi identity then gives \(\Box F^{+-}=0\). After a transverse Fourier transform, each mode \(\widetilde F^{+-}=\mathcal F_\perp\{F^{+-}\}\) obeys \(2\partial_-\partial_+\widetilde F^{+-}=-k_\perp^2\widetilde F^{+-}\), with \(k_\perp=|\vec k_\perp|\). Expanding about the crossing \(P_{\kappa\lambda}\) and matching coefficients of \((\xi^-)^p(\xi^+)^q\) gives
\begin{equation}
 2(p+1)(q+1)\widetilde F^{+-}_{[p+1,q+1]}
 =-k_\perp^2\widetilde F^{+-}_{[p,q]} .
 \label{eq:dilutemode}
\end{equation}

For an isolated pair both profiles vanish (Sec.~\ref{sec:leading}). Equation~\eqref{eq:edgeevolve} fixes \(\widetilde F^{+-}=C_{\kappa\lambda}\) on both outgoing sheet segments, with the limits taken from inside the forward light cone of \(P_{\kappa\lambda}\). Starting with \(C_{\kappa\lambda}\), each step of Eq.~\eqref{eq:dilutemode} raises both indices by one. Only \(p=q\) contributes to the expansion about this crossing, giving
\[
 C_{\kappa\lambda}\sum_{\ell\ge0}
 \frac{(-k_\perp^2\tau_{\kappa\lambda}^2/4)^\ell}{(\ell!)^2}.
\]
The sum is \(C_{\kappa\lambda}J_0(z_{\rm B})\), where \(z_{\rm B}=k_\perp\tau_{\kappa\lambda}\) and \(J_0,J_1\) denote Bessel functions of the first kind.

This result agrees with the weak-field evolution derived by Kovner, McLerran, and Weigert~\cite{KMWweak}. In the Abelian limit of the boost-invariant recursion [Eqs.~(22) and (24) of Ref.~\cite{CFKL}], the scalar potential has Fourier mode \(2\widetilde A(0,0)J_1(z_{\rm B})/z_{\rm B}\). At the crossing, Eq.~\eqref{eq:mk} gives \(\widetilde A(0,0)=-C_{\kappa\lambda}/2\). \phantomsection\label{sec:besselidentity}Using \(\widetilde F^{+-}=-(2+z_{\rm B}\partial_{z_{\rm B}})\widetilde A\) from Eq.~\eqref{eq:fsfields} and \(\dd[z_{\rm B}J_1(z_{\rm B})]/\dd z_{\rm B}=z_{\rm B}J_0(z_{\rm B})\) yields \(\widetilde F^{+-}=C_{\kappa\lambda}J_0(z_{\rm B})\). The same \(J_0\) dependence appears in Refs.~\cite{GuerreroLappi,RobicheauxFries}.

\phantomsection\label{sec:dilutematching}To superpose the fields of isolated pairs, we must show that later sheets do not alter the evolution of earlier contributions. At this order the gauge rotations drop out of Eq.~\eqref{eq:rays}, so the regular limits of \(F^{i+}\) agree on both sides of a horizontal sheet. In the regular limit on the incident side, the \(\nu=+\) component of the linearized Yang--Mills equations gives \(\partial_-F^{+-}=-\partial^j F^{j+}\). Equation~\eqref{eq:edgeevolve} gives the same relation on the outgoing side, so \(\partial_-F^{+-}\) is continuous across the sheet. Similarly, continuity of \(F^{i-}\) across a vertical sheet implies continuity of \(\partial_+F^{+-}\). In each case the discontinuity in \(F^{+-}\) is constant between crossings. At \(P_{\kappa\lambda}\), Eq.~\eqref{eq:electric} adds \(\ii g\) times the commutator of the two single-sheet increments. The new contribution has constant Fourier amplitude \(C_{\kappa\lambda}\) along both outgoing sheets and thus evolves as it would for an isolated pair. All earlier contributions continue to evolve from their own crossings by linearity.

In region \((N,N)\) we again measure \(\xi^\pm=x^\pm-L^\pm\) from \(P_{NN}\). For \(N\ge2\), the proper time from \(P_{\kappa\lambda}\) satisfies \(\tau_{\kappa\lambda}^2=2[\xi^-+(N-\kappa)\delta^-][\xi^++(N-\lambda)\delta^+]\). Summing over all pairs gives the discrete counterpart of the dilute integrals over source positions~\cite{IMSS,dilute},
\begin{equation}
\begin{aligned}
 \widetilde F^{+-}_{NN}
 &=\sum_{\kappa,\lambda=1}^{N} C_{\kappa\lambda}(\vec{k}_\perp)\,
                      J_0(k_\perp\tau_{\kappa\lambda}),\\
 \tau_{\kappa\lambda}^2&=2(x^--x_\kappa^-)(x^+-x_\lambda^+).
\end{aligned}\label{eq:dilutesum}
\end{equation}
Kovchegov and Rischke~\cite{KovchegovRischke} also summed over pairs of color charges in their calculation of the gauge potential through order \(g^3\). They measured the proper time for each pair from its own crossing.

The matching rule in Eq.~\eqref{eq:electric} fixes the overall sign in Eq.~\eqref{eq:dilutesum}, in agreement with the KMW initial condition [Eq.~\eqref{eq:kmwdata}].\footnote{Nuclei \(A\) and \(B\) in Refs.~\cite{IMSS,dilute} correspond to nuclei~2 and~1 here, respectively. For one dilute pair, Eq.~(17) of Ref.~\cite{IMSS} gives the initial value \(\widetilde F^{+-}=+C_{\kappa\lambda}\) just inside the forward light cone. Raising the indices in its Eq.~(80) reverses the sign of the \(+-\) component and gives \(-C_{\kappa\lambda}\) in the same limit, as does Eq.~(A4) of Ref.~\cite{dilute}. In Ref.~\cite{IMSS}, \(a^\mu\) is the gauge potential produced in the dilute limit and \(S^\mu\) is its effective source. With \(\Box=\partial_t^2-\nabla^2\), the retarded Green function \(G_{\rm ret}\) in their Eq.~(38) satisfies \(\Box G_{\rm ret}=-\delta^{(4)}\). To solve \(\Box a^\mu=S^\mu\) [their Eq.~(32)], we therefore use \(a^\mu=-G_{\rm ret}*S^\mu\) in the notation of their Eq.~(37), where \(*\) denotes spacetime convolution. The overall sign drops out of the longitudinal electric energy in their Eq.~(81).} The contributions from earlier crossings can vary along the two outgoing sheets. Setting \(\xi^+=0\) or \(\xi^-=0\) in Eq.~\eqref{eq:dilutesum} fixes the coefficients of the pure powers about \(P_{NN}\). Equation~\eqref{eq:dilutemode} then fixes all mixed coefficients.

At fixed \(k_\perp\) the series for \(J_0\) converges for all proper times~\cite{CFKL}. This convergence need not survive integration over arbitrarily large transverse momenta~\cite{GuerreroLappi}. For example, consider a single pair with \(C_{\kappa\lambda}\) proportional to \(e^{-k_\perp/\Lambda}\), \(\Lambda>0\). To evaluate the radial integral at \(\ctr=0\), write \(k=k_\perp\) and use the Laplace transform
\[
 \int_0^\infty\!\dd k\,e^{-bk}J_0(k\tau_{\kappa\lambda})
 =(b^2+\tau_{\kappa\lambda}^2)^{-1/2},\qquad b>0 .
\]
Applying \(-\partial_b\) and setting \(b=\Lambda^{-1}\) gives
\[
 \int_0^\infty k\,\dd k\,e^{-k/\Lambda}J_0(k\tau_{\kappa\lambda})
 =\frac{\Lambda^2}{(1+\Lambda^2\tau_{\kappa\lambda}^2)^{3/2}} .
\]
The nearest singularities in complex proper time are at \(\tau_{\kappa\lambda}=\pm\ii/\Lambda\), so the Taylor series about zero has radius \(1/\Lambda\). For this spectrum with \(\Lambda=2~\mathrm{GeV}\), the radius is \(0.099~\mathrm{fm}/c\). The series for the leading pair would then fail to reach last contact in the Au+Au example of Sec.~\ref{sec:geometry}, where \(t_{\rm pass}\simeq0.12~\mathrm{fm}/c\). With an integrable spectrum of bounded support, termwise integration is valid on every finite proper-time interval.

At last contact, Eq.~\eqref{eq:dilutesum} gives \(\tau_{\kappa\lambda}^2(P_{NN})=2(N-\kappa)(N-\lambda)\delta^-\,\delta^+\) for \(N\ge2\). In the symmetric frame \(\tau_{11}(P_{NN})=t_{\rm pass}\) independently of \(N\). At \(k_\perp=2~\mathrm{GeV}\), the factor \(J_0(k_\perp t_{\rm pass})\) multiplying \(C_{11}\) is \(0.664\) for Au+Au at \(200~\mathrm{GeV}\) and \(0.9994\) for Pb+Pb at \(5.02~\mathrm{TeV}\), using the half-density estimates in Sec.~\ref{sec:geometry}. By last contact the amplitude of the leading pair's contribution to this mode has therefore decreased by \(33.6\%\) in Au+Au and \(0.06\%\) in Pb+Pb.

For two sheets per nucleus, Eq.~\eqref{eq:dilutesum} at last contact reduces to
\[
 \widetilde F^{+-}_{22}(P_{22})=C_{11}J_0(k_\perp\sqrt{2\delta^-\,\delta^+})+C_{21}+C_{12}+C_{22}.
\]
Only the leading pair has evolved for a positive proper time at \(P_{22}\). At fixed sources and \(k_\perp\), expanding its Bessel function for small gaps gives
\[
\begin{aligned}
 \widetilde F^{+-}_{22}(P_{22})
 &=\sum_{\kappa,\lambda=1}^2 C_{\kappa\lambda}
   -\tfrac12 k_\perp^2\delta^-\delta^+ C_{11}\\
 &\quad+\ord\!\left((k_\perp^2\delta^-\delta^+)^2\right)C_{11}.
\end{aligned}
\]
The sum gives the dilute KMW initial field in Fourier space [Eq.~\eqref{eq:kmwlimit}]. The first correction is proportional to \(\delta^-\delta^+ C_{11}\), in agreement with the power counting of Sec.~\ref{sec:gapaccuracy}.

To isolate the effect of sheet spacing, we compare the longitudinal electric fields at the same spacetime point, as proposed for the pressure anisotropy in Sec.~\ref{sec:pressure}. We therefore evolve the dilute KMW field to \(P_{22}=(L^-,L^+)\), the last crossing of the separated sheets. For the KMW solution we place both sheets of each nucleus on its leading light front, so all four pairs meet at \(P_{11}\). Evolution in \(\mathrm{FS}_{11}\) over the proper time \(\tau_*=\tau_{11}(P_{22})\) multiplies the entire initial sum by \(J_0(k_\perp\tau_*)\). We evaluate the field of the separated sheets in \(\mathrm{FS}_{22}\). In both calculations we use the same color basis in region \((0,0)\), where \(A^\mu=0\). Rotations between regional gauges affect only higher orders in the sources. Subtracting the evolved KMW field from the field of the separated sheets gives
\[
\begin{aligned}
 &\widetilde F^{+-}_{22}(P_{22})-\widetilde F^{+-}_{\rm KMW}(P_{22})\\
 &\qquad=[1-J_0(k_\perp\tau_*)](C_{21}+C_{12}+C_{22}).
\end{aligned}
\]
The \(C_{11}\) terms cancel because the leading pair evolves from \(P_{11}\) in both calculations. At \(P_{22}\) the proper time since each of the other three crossings is zero for the separated sheets. In the KMW solution all three contributions have evolved for \(\tau_*\). At \(k_\perp=2~\mathrm{GeV}\), the factor multiplying \(C_{21}+C_{12}+C_{22}\) is \(0.336\) for Au+Au and \(0.0006\) for Pb+Pb in the examples above. The three color amplitudes can cancel. If only the leading sheets carry charge, the fields agree at every spacing.

\begin{figure*}[t]
\centering
\definecolor{curvegray}{HTML}{637584}
\begin{tikzpicture}[x=.98pt,y=1pt,>=Latex,line cap=round,line join=round,text=navy,
 every node/.style={inner sep=1.5pt},font=\small]
\path[use as bounding box] (0,-27) rectangle (510,212);
% With t and z in units of the passage time, P22 is at t=1, z=0.
% P and Q have tau_22=1.2. P and Q' have tau_11=2.2.
% The latter hyperbola meets t=1+|z| at |z|=(2.2^2-1)/2=1.92.
\foreach \k in {0,1}{
 \begin{scope}[shift={({128+254*\k},0)},x=44pt,y=44pt]
  \ifnum\k=0
   \node[font=\bfseries] at (0,4.53) {(a) Fixed \(\tau_{22}\) from last contact};
  \else
   \node[font=\bfseries] at (0,4.53) {(b) Fixed \(\tau_{11}\) from first contact};
  \fi
  \fill[vio!6] (-2.5,3.5)--(0,1)--(2.5,3.5)--(2.5,3.92)--(-2.5,3.92)--cycle;
  \draw[navy!33] (-2.5,2.5)--(0,0)--(2.5,2.5);
  \draw[sea!80,semithick] (0,1)--(2.5,3.5);
  \draw[clay!80,semithick] (0,1)--(-2.5,3.5);
  \draw[navy,->] (-2.56,0)--(2.6,0) node[below] {\(z\)};
  \draw[navy,->] (0,-.08)--(0,4.04) node[above]{\(t\)};
  \fill[navy] (0,0)circle[radius=2.6pt] (0,1)circle[radius=2.6pt];
  \ifnum\k=0
   \node[anchor=south west,xshift=14pt,yshift=2pt] at (0,0){\(P_{11}\)};
  \else
   \draw[sea!80,semithick] (-.5,.5)--(0,1);
   \draw[clay!80,semithick] (.5,.5)--(0,1);
   \fill[navy] (-.5,.5)circle[radius=2.1pt] (.5,.5)circle[radius=2.1pt];
   \node[left=4pt] at (-.5,.5){\(P_{21}\)};
   \node[right=4pt] at (.5,.5){\(P_{12}\)};
   \fill[navy] (0,1)circle[radius=2.6pt];
   \node[anchor=south west,xshift=14pt,yshift=2pt] at (0,0){\(P_{11}\)};
  \fi
  \node[right=3pt] at (0,1){\(P_{22}\)};
  \node[font=\small,text=vio] at (0.95,3.73) {Region \((2,2)\)};
  \ifnum\k=0
   \draw[curvegray,dashed,semithick,domain=-2.5:2.5,samples=110] plot (\x,{sqrt(4.84+\x*\x)});
   \draw[curvegray,dashed,semithick,domain=-2.5:2.5,samples=110] plot (\x,{sqrt(2.44+2*sqrt(1.44+1.8*1.8)+\x*\x)});
   \draw[discblue,line width=1.5pt,domain=-2.5:2.5,samples=110] plot (\x,{1+sqrt(1.44+\x*\x)});
   \fill[discblue] (0,2.2)circle[radius=3.2pt] node[below right=2pt]{\(P\)};
   \fill[discblue] (1.8,{1+sqrt(1.44+1.8*1.8)})circle[radius=3.2pt] node[above left=2pt]{\(Q\)};
   \node[fill=vio!6,text=discblue] at (-1.42,3.68) {\(\tau_{22}=\mathrm{const.}\)};
   \draw[discblue,->] (-1.42,3.47)--(-1.36,2.85);
   \node[fill=white,text=curvegray] at (-1.84,1.16) {\(\tau_{11}(P)\)};
   \draw[curvegray,->] (-1.84,1.35)--(-1.5,2.64);
   \node[fill=vio!6,text=curvegray] at (-.83,3.08) {\(\tau_{11}(Q)\)};
   \draw[curvegray,->] (-.83,2.93)--(-.62,2.70);
   \node[font=\normalsize] at (0,-.45) {\(\tau_{11}(Q)>\tau_{11}(P)\)};
  \else
   \draw[curvegray,dashed,semithick,domain=-2.5:2.5,samples=110] plot (\x,{sqrt(4.84+\x*\x)});
   \draw[vio,line width=1.6pt,domain=-1.92:1.92,samples=110]plot(\x,{sqrt(4.84+\x*\x)});
   \foreach \u in {-1.92,1.92}
    \draw[draw=vio,fill=white,line width=1.05pt](\u,2.92)circle[radius=2.8pt];
   \node[text=vio,below right=4pt] at (1.92,2.92) {\(Q_1\)};
   \node[text=vio,below left=4pt] at (-1.92,2.92) {\(Q_2\)};
   \fill[vio] (0,2.2)circle[radius=3.2pt] node[below right=2pt]{\(P\)};
   \fill[vio] (1.35,{sqrt(4.84+1.35*1.35)})circle[radius=3.2pt] node[above left=2pt]{\(Q'\)};
   \node[fill=vio!6,text=vio] at (-1.15,3.35) {\(\tau_{11}=\mathrm{const.}\)};
   \draw[vio,->] (-1.15,3.16)--(-1.15,2.51);
   \node[font=\normalsize] at (0,-.45) {\(\tau_{11}(Q')=\tau_{11}(P)\)};
  \fi
 \end{scope}}
\end{tikzpicture}
\caption{The choice of time origin matters when testing boost invariance. A field that is boost invariant about \(P_{11}\) can vary with \(\eta_{22}\) at fixed \(\tau_{22}\). Each nucleus has two sheets, shown in the symmetric frame at fixed \(\ctr\) [Fig.~\ref{fig:geometry}(a)]. The leading sheets (gray) meet at \(P_{11}\). Sheet~2 of nucleus~1 (teal) and sheet~2 of nucleus~2 (orange) meet at \(P_{22}\) and bound the shaded region \((2,2)\). \textbf{(a)} On the blue curve of fixed \(\tau_{22}\), the rapidity \(\eta_{22}\) measured from \(P_{22}\) increases from zero at \(P\) to a positive value at \(Q\). The dashed curves show that more proper time has elapsed since \(P_{11}\) at \(Q\) than at \(P\). Even if only the leading sheets carry charge, the field can therefore differ at these points. \textbf{(b)} To test boost invariance about \(P_{11}\), we compare the longitudinal electric energy density \(\mathrm{Tr}[(F^{+-})^2]\) at different \(\eta_{11}\) and the same \(\tau_{11}\), as at \(P\) and \(Q'\). Only the purple segment lies inside \((2,2)\). The open circles \(Q_1\) and \(Q_2\) mark the excluded endpoints on sheet~2 of nuclei~1 and~2, respectively. Unequal regular limits at these endpoints from inside \((2,2)\) rule out boost invariance about \(P_{11}\). The sheet positions are symmetric under \(z\to-z\). The color charge distributions in Secs.~\ref{sec:shift} and~\ref{sec:strongboost} break this symmetry. Only the transverse potential contributed by sheet~2 of nucleus~1 carries the extra factor \(\cos(kx)\), where \(x\) is a transverse coordinate and \(k\) is the transverse wave number. In the dilute limit the contributions to \(F^{+-}\) from \(P_{11}\) and \(P_{12}\) remain constant, while those from \(P_{21}\) and \(P_{22}\) carry this modulation. Both endpoints lie on the forward light cone of \(P_{22}\), so \(\tau_{22}=0\) at both. The teal sheet passes through \(P_{21}\), \(P_{22}\) and \(Q_1\), so \(\tau_{21}(Q_1)=0\). Point \(Q_2\) lies inside the forward light cone of \(P_{21}\), so \(\tau_{21}(Q_2)>0\). Thus only the contribution from \(P_{21}\) differs between the endpoints. At \(x=0\) the longitudinal electric energy density is larger at \(Q_1\) than at \(Q_2\) [Eq.~\eqref{eq:diluteboost}]. The purple curve illustrates the comparison. At arbitrary source strength, Eq.~\eqref{eq:strongboost} establishes the same ordering for curves whose endpoints are sufficiently close to \(P_{22}\).}\label{fig:timeorigins}
\end{figure*}
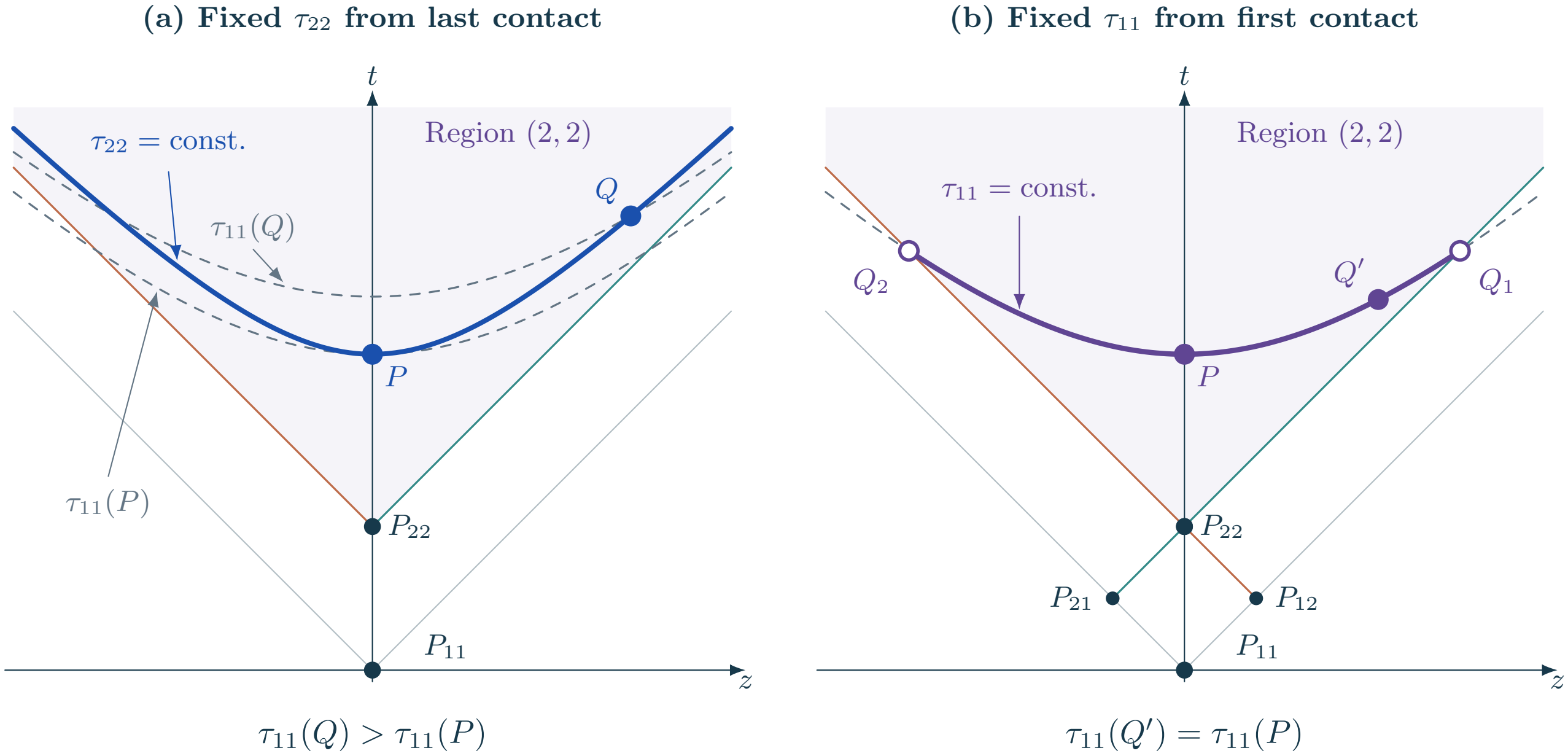

\subsection{Breaking of boost invariance about first contact in the dilute limit}\label{sec:shift}
For two sheets per nucleus, even the field of the leading pair can vary with \(\eta_{22}\) at fixed \(\tau_{22}\). We first isolate this effect of changing the origin from \(P_{11}\) to \(P_{22}\) [Fig.~\ref{fig:timeorigins}(a)]. We then show that the fields produced at later crossings can make the longitudinal electric energy density vary with \(\eta_{11}\) at fixed \(\tau_{11}\) and \(\ctr\) [Fig.~\ref{fig:timeorigins}(b)].

The coordinates of \(P_{22}\) relative to \(P_{11}\) are \(\tau_*=\tau_{11}(P_{22})\) and \(\eta_*=\eta_{11}(P_{22})=\tfrac12\ln(L^+/L^-)\). In the symmetric frame, \(\tau_*=t_{\rm pass}\) and \(\eta_*=0\). Expressing the elapsed times in Eq.~\eqref{eq:dilutesum} in terms of \(\tau_{22}\) and \(\eta_{22}\) gives
\[
\begin{aligned}
 \tau_{11}^2&=\tau_*^2+2\tau_*\tau_{22}\cosh\eta_{22}+\tau_{22}^2,\\
 \tau_{21}^2&=\tau_{22}^2+\tau_*\tau_{22} e^{-\eta_{22}},\qquad
 \tau_{12}^2=\tau_{22}^2+\tau_*\tau_{22} e^{\eta_{22}} .
\end{aligned}
\]
In Fig.~\ref{fig:timeorigins}(a), \(P\) and \(Q\) have the same \(\tau_{22}>0\). Since \(\eta_{22}(Q)>\eta_{22}(P)=0\), the \(\cosh\eta_{22}\) term gives \(\tau_{11}(Q)>\tau_{11}(P)\). The field produced at \(P_{11}\) has therefore evolved for a longer proper time at \(Q\) than at \(P\).

At fixed \(\eta_{22}\) we substitute these elapsed times into Eq.~\eqref{eq:dilutesum} and collect the coefficient of \(\tau_{22}\). For the leading pair, \(\tau_{11}=\tau_*\) at \(P_{22}\) and \(\left.\partial_{\tau_{22}}\tau_{11}\right|_{\tau_{22}=0^+}=\cosh\eta_{22}\) in the symmetric frame. We therefore use \(J_0'(z_{\rm B})=-J_1(z_{\rm B})\) at \(z_{\rm B}=k_\perp\tau_*\). Although \(\tau_{21}=\tau_{12}=0\) at \(P_{22}\), their squares grow linearly with \(\tau_{22}\). We use \(J_0(z_{\rm B})=1-z_{\rm B}^2/4+\cdots\) for the pairs created at \(P_{21}\) and \(P_{12}\). Adding their contributions to that of the leading pair gives the initial slope
\begin{equation}
\begin{aligned}
 \widetilde F^{+-}_{(1)}
 ={}&-k_\perp J_1(k_\perp \tau_*)\,C_{11}\cosh\eta_{22}\\
    &-\frac{k_\perp^2\tau_*}{4}
       \big(C_{21}e^{-\eta_{22}}+C_{12}e^{\eta_{22}}\big).
\end{aligned}\label{eq:diluteslope}
\end{equation}
The \(C_{22}\) term has zero initial slope because \(J_0(k_\perp\tau_{22})\) starts with a constant and a quadratic term.

We can check this slope independently using the fields on the two incident sheets. At dilute order we take the transverse divergence of each line of Eq.~\eqref{eq:transversepair}. Antisymmetry gives \(\partial^i\partial^j F^{ji}=0\). On \(P_{21}P_{22}\) the first line reduces to \(2\partial_+\partial^i F^{i+}_{21}=-\Delta_\perp F^{+-}_{21}\). We integrate from \(F^{i+}_{21}(P_{21})=0\) over \(0<x^+<L^+\), using the incident Fourier mode \(C_{11}J_0(k_\perp\sqrt{2L^-x^+})+C_{21}\). We evaluate the integral using the \hyperref[sec:besselidentity]{derivative of \(z_{\rm B}J_1(z_{\rm B})\)} in Sec.~\ref{sec:diluteresum}. Equations~\eqref{eq:rays} and~\eqref{eq:edgeevolve} then give, with \(z_{\rm B}=k_\perp\tau_*\),
\[
 \partial_-\widetilde F^{+-}_{22}(P_{22})=
 -\frac{k_\perp^2 L^+}{2}
 \left[\frac{2J_1(z_{\rm B})}{z_{\rm B}}C_{11}+C_{21}\right].
\]
At \(z_{\rm B}=0\) we use \(\lim_{z_{\rm B}\to0}2J_1(z_{\rm B})/z_{\rm B}=1\). For \(\partial_+\widetilde F^{+-}_{22}\) we integrate the second line of Eq.~\eqref{eq:transversepair} along \(P_{12}P_{22}\). The term containing \(F^{+-}\) in Eq.~\eqref{eq:transversepair} and the transverse divergence in Eq.~\eqref{eq:edgeevolve} both change sign. The two sign changes cancel, so we need only interchange \(L^+\) and \(L^-\) and replace \(C_{21}\) by \(C_{12}\). At first order Eq.~\eqref{eq:properexpansion} weights the two derivatives by \(e^{-\eta_{22}}/\sqrt2\) and \(e^{\eta_{22}}/\sqrt2\), respectively. With \(L^\pm=\tau_*/\sqrt2\) their weighted sum reproduces Eq.~\eqref{eq:diluteslope}.

The same slope follows from the scalar recursion. At \(p+q=1\), the first line of Eq.~\eqref{eq:fieldlc} gives \(\widetilde F^{+-}_{(1)}=-3\widetilde A_{(1)}\) after regrouping as in Sec.~\ref{sec:finalseries}. At dilute order we insert the Fourier transforms of the two transverse divergences calculated above into the expression for \(\widetilde A_{(1)}\). Multiplication by \(-3\) then reproduces Eq.~\eqref{eq:diluteslope}.

If only the leading sheets carry charge, Eq.~\eqref{eq:dilutesum} reduces to \(C_{11}J_0(k_\perp\tau_{11})\). This mode is boost invariant about first contact, yet its slope in Eq.~\eqref{eq:diluteslope} can depend on \(\eta_{22}\). This effect of changing the origin persists at any source strength. For a continuously differentiable boost-invariant scalar \(I(\tau_{11},\ctr)\), we differentiate at fixed \(\eta_{22},\ctr\) and approach \(P_{22}\) from inside \((2,2)\). In a general frame the chain rule gives
\[
 \lim_{\tau_{22}\downarrow0}\left.\partial_{\tau_{22}} I\right|_{\eta_{22}}
 =\cosh(\eta_{22}-\eta_*)\,
   \left.\partial_{\tau_{11}} I\right|_{\tau_*}.
\]
The rapidity factor comes entirely from the change of time origin.

Comparisons of rapidity profiles must therefore specify the origin. Previous calculations have placed the origin at maximum overlap~\cite{GIM}, at the maximum of the mean transverse pressure~\cite{IM}, or at the coincidence of the nuclear centers~\cite{SS}. McDonald, Jeon, and Gale~\cite{MJG} use the rear edges of the two nuclei to define a source-free forward light cone. Reference~\cite{dilute} places the Milne origin beyond the overlap (its Fig.~4). Its Appendix~B models longitudinal flow by superposing boost-invariant flows with displaced origins.

\emph{Breaking of boost invariance about first contact.} In the KMW solution used for comparison in Sec.~\ref{sec:diluteresum}, all four pairs meet at \(P_{11}\) and the solution is boost invariant about this point. To test whether this symmetry survives at finite spacing, we compare the longitudinal electric energy density \(\mathcal E=\mathrm{Tr}[(F^{+-}_{22})^2]\) at different \(\eta_{11}\) and fixed \(\tau_{11},\ctr\), as at \(P\) and \(Q'\) in Fig.~\ref{fig:timeorigins}(b). Both points lie in \((2,2)\) for \(\tau_{11}>\tau_*\) and \(|\eta_{11}-\eta_*|<\ln(\tau_{11}/\tau_*)\) (Sec.~\ref{sec:geometry}). Under a longitudinal boost of rapidity \(y_{\rm B}\), the two indices of \(F^{+-}\) give the factor \(e^{y_{\rm B}}e^{-y_{\rm B}}=1\). Any accompanying gauge transformation leaves the trace unchanged.

Boost invariance about \(P_{11}\) would therefore make \(\mathcal E\) constant along the open purple curve, with equal regular limits at its two ends. Unequal limits suffice to rule out boost invariance. Equal limits alone cannot establish it. In the symmetric frame, reflection \(z\to-z\) interchanges the endpoints. For reflection-symmetric sources the limits would agree even if \(\mathcal E\) varied between them. We therefore choose sources that break this reflection symmetry.

We use the same four charged sheets here and in the strong-field calculation of Sec.~\ref{sec:strongboost}. The leading pair produces a nonzero longitudinal electric field. We modulate the transverse potential contributed by sheet~2 of nucleus~1 with a cosine. In the dilute limit the resulting field from \(P_{21}\) has a nonzero transverse wave number. At the two ends of the purple curve in Fig.~\ref{fig:timeorigins}(b), the same proper time has elapsed since \(P_{11}\) but different proper times have elapsed since \(P_{21}\).

With \(L^\pm=\delta^\pm>0\) and \(\tau_*^2=2L^-L^+\), we label each curve of constant \(\tau_{11}>\tau_*\) by \(\epsilon=(\tau_{11}^2-\tau_*^2)/\tau_*^2\). In the light-cone coordinates \((\xi^-,\xi^+)\) measured from \(P_{22}\), the curve satisfies \(2(L^-+\xi^-)(L^++\xi^+)=\tau_{11}^2\). We denote the endpoints on the second sheets of nuclei~1 and~2 by \(Q_1\) and \(Q_2\), respectively. Setting each displacement in turn to zero gives
\[
 Q_1=(0,\epsilon L^+),\qquad Q_2=(\epsilon L^-,0).
\]
The right and left open circles in Fig.~\ref{fig:timeorigins}(b) mark \(Q_1\) and \(Q_2\), respectively. In the \((\xi^-,\xi^+)\) plane, \(Q_1\) lies on the vertical sheet and \(Q_2\) on the horizontal sheet. We denote the regular limits of \(\mathcal E\) at these points from inside \((2,2)\) by \(\mathcal E_v\) and \(\mathcal E_h\), respectively. By continuity, unequal limits imply different values at two interior points on the curve.

\phantomsection\label{sec:fourcharges}\emph{The incoming charges.} Write \(\ctr=(x,y)\) and take the fields to be independent of \(y\). We compare the fields at \(x=0\) and denote the longitudinal electric field there at first contact \(P_{11}\) by \(E_0\). Two noncommuting color matrices \(X\) and \(Y\) give \(E_0\ne0\). We choose the same color rotation \(V(x)\) for all four sheets so that a single gauge transformation makes \(F^{+-}\) uniform in \((1,1)\). The constant matrix \(K_0\) in its exponent gives each sheet a nonzero charge at \(x=0\) already at first order in the source strength. Only the contribution of sheet~2 of nucleus~1 to the transverse potential carries the modulation \(u(x)\).

In an \(\mathrm{SU}(2)\) subgroup of \(\mathrm{SU}(3)\) choose \([t^{\underline{1}},t^{\underline{2}}]=\ii t^{\underline{3}}\). For \(a,k>0\) with units of momentum define
\[
\begin{aligned}
 X&=a t^{\underline{1}},\quad Y=a t^{\underline{2}},\quad K_0=(k/g)t^{\underline{3}},\\
 E_0&=\ii g[X,Y]=-ga^2t^{\underline{3}},\\
 V(x)&=e^{\ii g(X+Y+K_0)x},\qquad u(x)=\cos(kx).
\end{aligned}
\]

We write \(\delta A^x_{\rm full}\) for the full change in the transverse potential across one sheet. Its part linear in the sources is \(\delta A^x\) of Sec.~\ref{sec:diluteresum}. In the exterior light-cone gauges \(A^+=0\) for nucleus~1 and \(A^-=0\) for nucleus~2 (Sec.~\ref{sec:leading}), we set \(A^y=0\). The four increments \(\delta A^x_{\rm full}\) are
\[
\begin{array}{c|cc}
 &\text{sheet 1}&\text{sheet 2}\\ \hline
 \text{nucleus 1}&V^\dagger XV&u V^\dagger XV\\
 \text{nucleus 2}&V^\dagger YV&V^\dagger YV .
\end{array}
\]

At first contact Eq.~\eqref{eq:outer} gives \(F^{+-}_{11}(P_{11},x)=V^\dagger(x)E_0V(x)\) in \(\mathrm{FS}_{11}\). Since \(V(0)=\mathbf1\), the field at \(x=0\) is \(E_0\). The gauge transformation by \(V\) in Sec.~\ref{sec:strongboost} makes this field uniform and gives a transverse potential \(-K_0\) that commutes with \(E_0\). We can then solve for the fields in \((1,1)\) exactly.

We impose these potentials throughout the transverse domain that can influence the two measurements. An interval containing \(|x|\le\tau_{11}\) suffices, since none of the four elapsed proper times exceeds \(\tau_{11}\). Each cumulative \(A^x\) is a pure gauge since \(A^y=0\) and \(A^x\) is independent of \(y\). For the corresponding partial Wilson line \(U^\dagger\), Eq.~\eqref{eq:partialwilson} gives \(\partial_x U^\dagger=\ii g U^\dagger A^x\).

Within each layer we increase the coefficient of its increment smoothly from zero to one. In the exterior gauge of each isolated nucleus, \(F^{+-}=0\) and \(F^{x\pm}=-\partial^\pm A^x\). At fixed \(x\) both increments of a given nucleus are proportional to the same color matrix. Hence \(A^x\) commutes with its longitudinal derivative, and Gauss's law reduces to \(J^\pm=-\partial_x\partial^\pm A^x\), with \(+\) for nucleus~1 and \(-\) for nucleus~2. Integrating across the layer gives the surface charge \(-\partial_x\delta A^x_{\rm full}\) in the corresponding exterior gauge. Differentiating \(V^\dagger XV\) gives \(\ii g V^\dagger[X,X+Y+K_0]V\), and likewise for \(Y\). Applying the product rule to the modulated sheet, we obtain
\[
\begin{aligned}
 \rho_{1,1}&=-V^\dagger(E_0+kY)V,\\
 \rho_{1,2}&=u\rho_{1,1}-u' V^\dagger XV,\\
 \rho_{2,1}&=\rho_{2,2}=V^\dagger(E_0+kX)V .
\end{aligned}
\]
Here \(u'=\partial_x u\). All four sheets carry charge at \(x=0\). The \(K_0\) term makes the charges nonzero already at first order in \(a\).

\emph{Dilute limit.} At fixed \(g,k,L^\pm\) we retain the leading field of order \(a^2\). In the increments we can replace \(V\) by \(e^{\ii kxt^{\underline{3}}}\), which commutes with \(E_0\). Before the transverse Fourier transform, the four contributions \(\ii g[\delta A^j_{1,\kappa},\delta A^j_{2,\lambda}]\) to the longitudinal electric field are \(E_0,E_0,uE_0,uE_0\) at \(P_{11},P_{12},P_{21},P_{22}\), respectively. In Eq.~\eqref{eq:dilutesum} the constant contributions stay fixed. Each cosine evolves from its own crossing with transverse wave number \(k\), giving
\[
 F_{22}^{+-}=E_0\big\{2+u[J_0(k\tau_{21})+J_0(k\tau_{22})]\big\}.
\]

At both endpoints \(\tau_{22}=0\). The time \(\tau_{21}\) vanishes at \(Q_1\) and equals \(\tau_*\sqrt\epsilon\) at \(Q_2\), since \(\tau_{21}^2=2\xi^-(L^++\xi^+)\). At \(x=0\) the field is therefore \(4E_0\) at \(Q_1\) and \([3+J_0(k\tau_*\sqrt\epsilon)]E_0\) at \(Q_2\). Subtracting the trace of the squared field at \(Q_2\) from that at \(Q_1\) gives
\begin{equation}
\begin{aligned}
 \mathcal E_v-\mathcal E_h
 &=\big\{16-[3+J_0(k\tau_*\sqrt\epsilon)]^2\big\}\\
 &\quad\times\mathrm{Tr}(E_0^2)>0 .
\end{aligned}\label{eq:diluteboost}
\end{equation}
For \(z_{\rm B}>0\), \(J_0(z_{\rm B})=\pi^{-1}\int_0^\pi\dd v\,\cos(z_{\rm B}\sin v)\) lies between \(-1\) and \(1\), strictly below \(1\). Thus Eq.~\eqref{eq:diluteboost} rules out boost invariance about \(P_{11}\) for these sources.

For illustration, take \(k=2~\mathrm{GeV}\) and \(\epsilon=1\), so \(\tau_{11}=\sqrt2\,\tau_*\). For these four sheets at \(x=0\), we evaluate \((\mathcal E_v-\mathcal E_h)/\mathcal E_v\) from Eq.~\eqref{eq:diluteboost} using the passage times estimated from the half-density radii in Sec.~\ref{sec:geometry}. The relative difference is \(16.1\%\) for the Au+Au passage time at \(\sqrt{s_{NN}}=200~\mathrm{GeV}\) and \(0.0315\%\) for the Pb+Pb passage time at \(5.02~\mathrm{TeV}\).

Only the field produced at \(P_{21}\) differs between the endpoints. The elapsed time from \(P_{12}\) also differs, but that pair produces a transversely uniform field. Writing \(J=J_0(k\tau_*\sqrt\epsilon)\), the factor in Eq.~\eqref{eq:diluteboost} is
\[
 16-(3+J)^2=(1-J^2)+6(1-J).
\]
The first term comes from squaring the field produced at \(P_{21}\). The second comes from its interference with the three unchanged contributions. At arbitrary source strength the pairs interact, so we return to the regional solution to test boost invariance.

\subsection{Breaking of boost invariance about first contact for strong fields}\label{sec:strongboost}

For the \hyperref[sec:fourcharges]{four sources of Sec.~\ref*{sec:shift}} we now calculate \(\mathcal E_v-\mathcal E_h\) just after last contact at fixed positive spacings \(L^\pm\). We expand in \(\epsilon\) and retain all orders in the source strength \(a\).

\emph{Why the first-order coefficients suffice.} As \(\epsilon\downarrow0\), \(Q_1=(0,\epsilon L^+)\) and \(Q_2=(\epsilon L^-,0)\) approach \(P_{22}\) along different outgoing sheets [Fig.~\ref{fig:timeorigins}(b)]. Both have \(\tau_{22}=0\). We therefore expand along each sheet in its own light-cone displacement. The two first derivatives determine the term linear in \(\epsilon\).

Write \(E_{\kappa\lambda}=F^{+-}_{\kappa\lambda}(P_{\kappa\lambda})\) for the outgoing field. Denote the coefficients of \(\xi^-\) and \(\xi^+\) in \(F^{+-}_{22}\) by \(F^{+-}_{[1,0]}\) and \(F^{+-}_{[0,1]}\), respectively. Equation~\eqref{eq:edgeevolve} gives these one-sided derivatives directly,
\[
\begin{aligned}
 F^{+-}_{[1,0]}&=-[D^i_{22}(0,0),f^i_{22}(0)],\\
 F^{+-}_{[0,1]}&=\phantom{-}[D^i_{22}(0,0),h^i_{22}(0)] .
\end{aligned}
\]
These are also the first-order coefficients of the recursion [Eq.~\eqref{eq:fieldlc} and Sec.~\ref{sec:firstregions}]. In the difference of the two traces the common term \(\mathrm{Tr}(E_{22}^2)\) cancels. Cyclicity of the trace gives
\begin{equation}
\begin{aligned}
 \mathcal E_v-\mathcal E_h
 &=2\epsilon\,\mathrm{Tr}\!\left[E_{22}
 \big(L^+ F^{+-}_{[0,1]}-L^- F^{+-}_{[1,0]}\big)\right]\\
 &\quad+o(\epsilon).
\end{aligned}\label{eq:strongcriterion}
\end{equation}
Equation~\eqref{eq:strongcriterion} compares the changes in \(\mathcal E\) along the two outgoing sheets as \(\tau_{11}\) increases from \(\tau_*\) to the same value at \(Q_1\) and \(Q_2\). If both transverse field profiles vanished identically, Eq.~\eqref{eq:edgeevolve} would give \(F^{+-}_{22}=E_{22}\) along both sheets, and the coefficient of \(\epsilon\) would vanish. If the coefficient of \(\epsilon\) is nonzero, the two limits differ for all sufficiently small positive \(\epsilon\). By continuity, \(\mathcal E\) then varies with \(\eta_{11}\) inside \((2,2)\) at fixed \(\tau_{11}\) and \(\ctr\).

\emph{Strong fields at first contact.} We first apply Eq.~\eqref{eq:outer} using the matching gauges of Sec.~\ref{sec:leading}. At \(P_{11}\) we use the gauge with \(A^\mu=0\) throughout region \((0,0)\). At \(P_{21}\) we use the light-cone gauge \(A^+=0\) of nucleus~1 in \((2,0)\), and at \(P_{12}\) we use \(A^-=0\) for nucleus~2 in \((0,2)\).

We then apply the gauge transformation \(V(x)\) of Sec.~\ref{sec:shift} to every region. Since \(V\) depends only on \(x\), it preserves each local FS condition. The derivative term in the transformation of \(A_\perp^x\) subtracts \(X+Y+K_0\) once from each rotated potential. Writing \(Z_{\kappa\lambda}=A^x_{\perp,\kappa\lambda}(P_{\kappa\lambda})\) in this gauge, we obtain
\[
\begin{array}{c|ccc}
 (\kappa,\lambda)&(1,1)&(2,1)&(1,2)\\ \hline
 Z_{\kappa\lambda}&-K_0&uX-K_0&Y-K_0\\
 E_{\kappa\lambda}&E_0&(1+u)E_0&2E_0 .
\end{array}
\]
The longitudinal magnetic field vanishes since \(A^y=\partial_y A^x=0\). In \((1,1)\), \(A_\perp^x=-K_0,\ A=-E_0/2\) solve Eqs.~\eqref{eq:ymtrans}--\eqref{eq:ymgauss} exactly because \([K_0,E_0]=0\). The transverse fields vanish throughout \((1,1)\), so Eq.~\eqref{eq:rays} gives \(h_{21}^i=f_{12}^i=0\). The exterior also gives \(f_{21}^i=h_{12}^i=0\).

\emph{Matching and evolution at last contact.} By Eq.~\eqref{eq:edgeevolve}, \(A_\perp^i\) and \(F^{+-}\) are constant along \(P_{21}P_{22}\) in \((2,1)\) and along \(P_{12}P_{22}\) in \((1,2)\). Applying \(V\) on both sides of a sheet conjugates the transformation between the two regions by \(V\). Hence the initial matrices remain \(\Omega^h_{21}(0)=\Omega^f_{12}(0)=\mathbf1\). With \(A_{11}=-E_0/2\), we insert \(A^-_{11}=L^-E_0/2\) in Eq.~\eqref{eq:sheeth} on \(P_{21}P_{22}\) and integrate over \(L^+\). On \(P_{12}P_{22}\) we insert \(A^+_{11}=-L^+E_0/2\) in Eq.~\eqref{eq:sheetf} and integrate over \(L^-\). The resulting matrices \(H_{22}=\exp(-\ii gL^-L^+E_0/2)\) and \(K_{22}=H_{22}^{-1}\) are independent of \(x\) and \(y\) in these gauges.

At \(P_{22}\) we match in the FS gauge of \((2,1)\) after the transformation by \(V\). Equation~\eqref{eq:vertexpaths} gives the transformation from the corresponding FS gauge of \((1,2)\) to this gauge,
\[
 \Omega_{22}=H_{22}K_{22}^{-1}=e^{\ii\theta t^{\underline{3}}},\qquad
 \theta=g^2a^2L^-L^+ .
\]
The color rotations \(H_{22}\) and \(\Omega_{22}\) used in matching leave \(K_0\) and \(E_0\) unchanged. With \(Y'=\Omega_{22}Y\Omega_{22}^\dagger=Y\cos\theta+X\sin\theta\), Eq.~\eqref{eq:incidentdiff} gives \(\Delta^x_{1,22}=uX\) and \(\Delta^x_{2,22}=Y'\). Since \(\ii g[X,Y']=E_0\cos\theta\), Eq.~\eqref{eq:mk} gives
\begin{equation}
\begin{aligned}
 Z_{22}&=uX+Y'-K_0,\\
 E_{22}&=(2+u+u\cos\theta)E_0 .
\end{aligned}\label{eq:strongmatch}
\end{equation}

Write \(\mathcal D_Z W=-\partial_x W-\ii g[Z,W]\) for the transverse covariant derivative of a color matrix \(W\) when \(A_\perp^x=Z\). Although \(F^{+-}_{21}\) is constant along \(P_{21}P_{22}\), its transverse covariant derivative can generate \(F^{i+}_{21}\). Since \(A^-_{21}=0\) on this segment and \(F^{ji}_{21}=0\), we integrate the first line of Eq.~\eqref{eq:transversepair} from \(F^{i+}_{21}(P_{21})=0\) over \(L^+\). Similarly, on \(P_{12}P_{22}\), \(A^+_{12}=0\) and \(F^{ji}_{12}=0\). We integrate the second line from \(F^{i-}_{12}(P_{12})=0\) over \(L^-\). Applying Eq.~\eqref{eq:rays} at \(P_{22}\) with initial matrices \(\mathbf1\) and \(\Omega_{22}\), respectively, gives
\[
\begin{aligned}
 f^x_{22}(0)&=-\tfrac{L^+}{2}\mathcal D_{uX-K_0}[(1+u)E_0],\\
 h^x_{22}(0)&=\tfrac{L^-}{2}\mathcal D_{Y'-K_0}(2E_0).
\end{aligned}
\]
The \(y\) components vanish.

In the local FS gauges after the transformation by \(V\), the incident longitudinal electric fields \(2E_0\) on \(P_{12}P_{22}\) and \((1+u)E_0\) on \(P_{21}P_{22}\) agree at \(x=0\). Only the field on \(P_{21}P_{22}\) varies with \(x\). Since \(f^x_{22}(0)\) already contains one transverse covariant derivative of \((1+u)E_0\), its covariant divergence in Eq.~\eqref{eq:edgeevolve} retains the curvature \(u''(0)\) even though \(u'(0)=0\).

Using the matched potential of Eq.~\eqref{eq:strongmatch} in Eq.~\eqref{eq:edgeevolve} gives the combination needed in Eq.~\eqref{eq:strongcriterion}. Writing \(\mathcal B\) for the difference of the two incident covariant gradients, we obtain
\[
\begin{aligned}
 &L^+F^{+-}_{[0,1]}-L^-F^{+-}_{[1,0]}
 =\tfrac{L^-L^+}{2}\mathcal D_{Z_{22}}\mathcal B,\\
 \mathcal B&=\mathcal D_{Y'-K_0}(2E_0)-\mathcal D_{uX-K_0}[(1+u)E_0]\\
 &=u'E_0-\ii g[2Y'-u(1+u)X,E_0].
\end{aligned}
\]

We differentiate \(\mathcal B\) before setting \(x=0\) so that we retain the curvature of \(u(x)\). There \(u=1,\ u'=0,\ u''=-k^2\), so
\[
 \mathcal D_{Z_{22}}\mathcal B=k^2E_0-2g^2[X+Y'-K_0,[Y'-X,E_0]] .
\]
In the trace with \(E_0\), the \(K_0\) term vanishes by cyclicity. By the Jacobi identity, the mixed terms combine into \([[X,Y'],E_0]\), which vanishes because \(\ii g[X,Y']=E_0\cos\theta\). The remaining double commutators cancel since \([X,[X,E_0]]=[Y',[Y',E_0]]=a^2E_0\). Substituting \(E_{22}=(3+\cos\theta)E_0\) at \(x=0\) into Eq.~\eqref{eq:strongcriterion} gives
\begin{equation}
\begin{aligned}
 \mathcal E_v-\mathcal E_h
 &=\epsilon L^-L^+ k^2(3+\cos\theta)\,\mathrm{Tr}(E_0^2)\\
 &\quad+o(\epsilon).
\end{aligned}\label{eq:strongboost}
\end{equation}
The factor \(k^2=-u''(0)\) comes from the transverse modulation on sheet~2 of nucleus~1. The relative color rotation \(\Omega_{22}\) between the incident regions enters through \(3+\cos\theta\ge2\). Since \(\mathrm{Tr}(E_0^2)=g^2a^4/2>0\), the limits differ for sufficiently small positive \(\epsilon\) at any fixed positive spacings. Thus these sources break boost invariance about \(P_{11}\) at arbitrary strength. We used exact evolution along the incident segments, so the result requires no assumption about convergence across a finite gap.

\emph{Recovery of the dilute result.} We first compare the coefficients of \(\epsilon\) in Eqs.~\eqref{eq:diluteboost} and~\eqref{eq:strongboost} after factoring out \(\mathrm{Tr}(E_0^2)\). Using \(J_0(z_{\rm B})=1-z_{\rm B}^2/4+\ord(z_{\rm B}^4)\) and \(\tau_*^2=2L^-L^+\), we obtain
\[
 16-[3+J_0(k\tau_*\sqrt\epsilon)]^2
 =4k^2L^-L^+\epsilon+\ord(\epsilon^2).
\]
In Eq.~\eqref{eq:strongboost} the coefficient of \(\epsilon\) is \(k^2L^-L^+(3+\cos\theta)\). As \(a\to0\) at fixed \(k,g,L^\pm\), \(\theta=g^2a^2L^-L^+\to0\) and this coefficient tends to \(4k^2L^-L^+\), in agreement with the dilute slope.

Equation~\eqref{eq:strongboost} determines only the initial slope in \(\epsilon\). To recover the full \(\epsilon\) dependence in Eq.~\eqref{eq:diluteboost}, we take the dilute limit of the regional equations at fixed \(\epsilon>0\) before expanding about last contact. As \(a\to0\) at fixed \(g,k,L^\pm\), the transverse gauge transformation \(V\) tends to \(e^{\ii kxt^{\underline{3}}}\). The order \(a^0\) potential \(-K_0\) commutes with the leading field strengths, which remain proportional to \(t^{\underline{3}}\) under differentiation. The order \(a\) part of the transverse potential first contributes to their covariant derivatives at order \(a^3\). Since \(A^\pm=\ord(a^2)\), the longitudinal commutators in Gauss's law are of order \(a^4\) or higher.

The transformations between regional FS gauges start at \(\mathbf1\) or \(\Omega_{22}=\mathbf1+\ord(a^2)\). Since \(A^+\) in Eq.~\eqref{eq:sheetf} and \(A^-\) in Eq.~\eqref{eq:sheeth} are both of order \(a^2\), these transformations remain \(\mathbf1+\ord(a^2)\) on fixed segments and can affect an order \(a^2\) field strength only at order \(a^4\) or higher. Thus at order \(a^2\) we can use ordinary derivatives and equate the regular transverse fields specified by Eq.~\eqref{eq:rays} on the two sides of each sheet.

All four boundary profiles in \((2,1)\) and \((1,2)\) vanish. We apply the mode recursion in Eq.~\eqref{eq:dilutemode} to the fields at \(P_{21}\) and \(P_{12}\) and take \(\theta\to0\) in Eq.~\eqref{eq:strongmatch}. At order \(a^2\) we obtain
\[
\begin{aligned}
 F^{+-}_{21}&=[1+uJ_0(k\tau_{21})]E_0,\quad F^{+-}_{12}=2E_0,\\
 E_{22}&=2(1+u)E_0 .
\end{aligned}
\]
The \hyperref[sec:dilutematching]{matching of derivatives along the sheets} in Sec.~\ref{sec:diluteresum} gives \(\partial_+F^{+-}_{22}=\partial_+F^{+-}_{12}=0\) on \(P_{22}Q_1\) and \(\partial_-F^{+-}_{22}=\partial_-F^{+-}_{21}\) on \(P_{22}Q_2\). Integrating from \(P_{22}\) at \(x=0\) gives
\[
\begin{aligned}
 F^{+-}_{22}(Q_1)&=4E_0,\\
 F^{+-}_{22}(Q_2)&=4E_0+F^{+-}_{21}(Q_2)-F^{+-}_{21}(P_{22})\\
 &=[3+J_0(k\tau_*\sqrt\epsilon)]E_0 .
\end{aligned}
\]
Subtracting \(\mathrm{Tr}[(F^{+-}_{22}(Q_2))^2]\) from \(\mathrm{Tr}[(F^{+-}_{22}(Q_1))^2]\) recovers Eq.~\eqref{eq:diluteboost} for the full range of \(\epsilon\) covered by the prescribed transverse domain.

For these four charged sheets, the longitudinal electric energy density at \(x=0\) thus varies with \(\eta_{11}\) at fixed \(\tau_{11}\) in the dilute limit [Eq.~\eqref{eq:diluteboost}] and, just after last contact, at arbitrary source strength [Eq.~\eqref{eq:strongboost}].

\section{Conclusion and outlook}\label{sec:outlook}

For nuclei of finite longitudinal extent, the Glasma can already carry transverse electric and magnetic fields at last contact. We modeled each nucleus as a stack of \(N\) uniformly spaced sheets of color charge. We derived the matching conditions at successive crossings assuming that each sheet moves at the speed of light and carries a covariantly conserved color current. Under the assumptions of Sec.~\ref{sec:crossframes} and Appendix~\ref{app:thin}, matching at fixed incident field limits is independent of the internal charge profiles and the relative rates at which the sheet widths vanish.

Equation~\eqref{eq:lastvertex} gives the boundary data that generalize the KMW initial conditions. The transverse gauge potential and longitudinal electric field at \(P_{NN}\) include the accumulated changes due to evolution between crossings and matching across successive sheets [Eq.~\eqref{sum:column}]. With the residual gauge choices of Sec.~\ref{sec:finitesum} and Appendix~\ref{app:rowsum}, the sums along sheet~\(N\) of either nucleus give the same \(A_\perp^i\) and \(F^{+-}\) at \(P_{NN}\) up to the gauge transformation in Eq.~\eqref{eq:rowfields}. The Glasma produced at earlier crossings also supplies the full profiles of \(F^{i+}\) just behind sheet~\(N\) of nucleus~2 and \(F^{i-}\) just behind sheet~\(N\) of nucleus~1. These profiles determine how \(A_\perp^i\) and \(F^{+-}\) continue to vary along the outgoing sheets [Eq.~\eqref{eq:edgeevolve}]. Together, the matched values and the two profiles contain all the information from nuclear passage needed to evolve the Glasma inside the forward light cone of \(P_{NN}\).

Equation~\eqref{eq:firsttransfer} gives the transverse fields at \(P_{12}\) and \(P_{21}\) in terms of covariant gradients of the initial longitudinal fields. Summing the linear changes along successive segments of each leading sheet gives the exact transverse fields at every leading crossing for arbitrary source strengths (Sec.~\ref{sec:gaugerec}). The general recursion gives a formal series whose convergence across finite gaps remains unproved. The sums along the leading sheets and the strong-field result of Sec.~\ref{sec:strongboost} require no such convergence. In the formal expansion of Sec.~\ref{sec:gapaccuracy} at fixed \(N\) and partial Wilson lines, the transverse fields at \(P_{NN}\) can be linear in the spacings. The first allowed corrections to the KMW values of \(A_\perp^i\) and \(F^{+-}\) are proportional to \(\delta^-\delta^+\).

We take the KMW limit by reducing the spacings at fixed \(N\). We do not consider \(N\to\infty\) at fixed nuclear thickness. The uniform bounds between first and last contact in Appendix~\ref{app:profiles} suffice to recover the KMW values at \(P_{NN}\). With the additional bounds on transverse covariant derivatives beyond the shrinking overlap region, both profiles vanish uniformly on fixed finite segments of the outgoing sheets at each \(\ctr\). In the joint expansion of Sec.~\ref{sec:gapaccuracy}, the spacing-independent terms in the two potentials and the longitudinal electric field carry equal powers of \(\xi^-\) and \(\xi^+\). They obey the boost-invariant recursion of Sec.~\ref{sec:regional}. To infer convergence of the fields to the KMW solution at positive proper time from last contact, we would also need continuous dependence of the evolution on the boundary data in a norm in which they converge.

In the symmetric collider frame, \(|P_T-P_L|/\varepsilon\) at last contact is below the purely longitudinal KMW initial value of \(2\) whenever transverse fields are present [Eq.~\eqref{eq:pressure}]. Interference with the longitudinal fields can also produce transverse energy flow. The leading pair alone can generate transverse fields by \(P_{NN}\). To isolate the effect of sheet spacing on the pressure anisotropy, we must compare the fraction of energy in transverse fields at \(P_{NN}\) with that in the KMW solution evolved from \(P_{11}\) to the same point. We leave this comparison for future work.

The two boundary profiles allow odd powers of \(\tau_{NN}\) in \(A_\perp^i,A\) and \(F^{+-}\). In the dilute limit we summed the series for each transverse Fourier mode of the longitudinal electric field. Each pair of sheets contributes a field evolving from its own crossing [Eq.~\eqref{eq:dilutesum}]. For the passage times estimated from the half-density radii in Sec.~\ref{sec:geometry}, we evaluated the change in the leading pair's contribution to the \(k_\perp=2~\mathrm{GeV}\) mode. From first to last contact its amplitude decreases by \(33.6\%\) in Au+Au at \(\sqrt{s_{NN}}=200~\mathrm{GeV}\) and by \(0.06\%\) in Pb+Pb at \(5.02~\mathrm{TeV}\). For two sheets per nucleus, we compared the field at \(P_{22}\) with the KMW field evolved to the same point (Sec.~\ref{sec:diluteresum}). The leading pair evolves from \(P_{11}\) in both solutions, so only the other three pairs contribute to the difference.

Even for a field boost invariant about \(P_{11}\), the initial slope in \(\tau_{NN}\) can vary with \(\eta_{NN}\) [Eq.~\eqref{eq:diluteslope} for \(N=2\)]. In Secs.~\ref{sec:shift} and~\ref{sec:strongboost} we showed analytically that finite longitudinal extent can break boost invariance about \(P_{11}\). For the same four charged sheets, the longitudinal electric energy density varies with \(\eta_{11}\) at fixed \(\tau_{11}\) and \(\ctr\) in the dilute limit and, just after last contact, at arbitrary source strength.

In this example the leading sheets produce a nonzero longitudinal electric field at \(P_{11}\). In the dilute limit, the fields from \(P_{11}\) and \(P_{12}\) are transversely uniform and remain constant. Of the two modulated fields, only the one from \(P_{21}\) differs between the ends of the constant-\(\tau_{11}\) curve. The time \(\tau_{22}\) vanishes at both ends, whereas \(\tau_{21}\) vanishes at one and is positive at the other [Eq.~\eqref{eq:diluteboost}]. For strong sources, the first-order coefficients in the two light-cone displacements from \(P_{22}\) give unequal limits of the longitudinal electric energy density just after last contact [Eq.~\eqref{eq:strongboost}]. At fixed positive spacings and source strength, this holds for all \(\tau_{11}\) in a sufficiently small interval just above \(\tau_{11}(P_{22})\). The calculation retains the full color rotation between the incident regions at finite sheet spacing. Taking the dilute limit before expanding about \(P_{22}\) recovers Eq.~\eqref{eq:diluteboost}, including its full Bessel function dependence.

We propose testing successive truncations against real-time Yang--Mills simulations~\cite{GIM,SS,MH} with the same incident fields, sheet positions, and gauge group. Equation~\eqref{eq:firsttransfer} provides an exact intermediate check.

In the dilute limit the rapidity profile of the transverse pressure depends on both nuclear thickness and longitudinal correlations~\cite{IMSS}. To determine how the sheet spacings affect the rapidity profiles of the energy density and longitudinal energy flux, we would vary \(\delta^\pm\) at fixed \(N\) and fixed partial Wilson lines. In Milne coordinates \((\tau_{11},\eta_{11})\) with origin at first contact, an observer at fixed \(\eta_{11}\) and \(\ctr\) measures the energy density \(T^{\tau_{11}\tau_{11}}\) and longitudinal energy flux \(\tau_{11} T^{\tau_{11}\eta_{11}}\) in the local orthonormal frame. At fixed \(\tau_{11},\ctr\) we would compare these quantities over the rapidity interval common to all spacings considered (Sec.~\ref{sec:geometry}). We would retain the full transverse maps and average only over collision events at the same \(\ctr\). To quantify how the energy densities at two rapidities fluctuate together from event to event, we would divide their connected correlation by the product of their ensemble means at the same \(\ctr\). This gives the covariance of the fractional energy density fluctuations.

\begingroup\interlinepenalty=10000
We could also study how the sheet spacings affect field angular momentum~\cite{FriesAngular,CCMAngular,CMAngular,MHObservables}, topological charge fluctuations~\cite{MHObservables}, and color forces on jets and heavy quarks~\cite{Avramescu}.
\par\endgroup

Chen and Fries~\cite{CFMethod} calculated ensemble averages of the midrapidity energy density and pressures through twelfth order in proper time for the boost-invariant Glasma. For finite stacks, the next step is to compute the rapidity-dependent Glasma energy--momentum tensor for each event. Evolving this tensor through the pre-equilibrium stage and matching it to viscous hydrodynamics would determine the initial energy density, flow velocity, and viscous stresses. Measurements of hadron rapidity distributions and longitudinal flow decorrelations could then constrain the longitudinal structure of the color sources. Better constraints on this structure could reduce uncertainties in extracting the transport properties of the quark--gluon plasma.

\begin{acknowledgments}
The author thanks Joseph I. Kapusta for their earlier collaboration on the near-field expansion of the Glasma. Special thanks go to Rainer J. Fries for introducing the author to Glasma physics and for his support and collaboration ever since. This work benefited from his thoughtful comments and the discussions they prompted.
\end{acknowledgments}

\section*{Data availability}
The results are analytical and can be derived from the equations in this paper. No experimental or simulation datasets enter the reported results.

\section*{AI Use Disclosure}
OpenAI's GPT-6 was used to assist with deriving and verifying the equations and generating the figures in this paper. The author takes responsibility for the scientific content of this paper, including all equations.

\appendix

\section{Thin-sheet limit at fixed sheet positions}\label{app:thin}

At fixed incident limits, the matching conditions in Eqs.~\eqref{eq:trans} and~\eqref{eq:electric} are independent of the current profiles within the sheets and of the relative rates at which the widths vanish, provided the assumptions below hold. We show how the incident discontinuities in \(A_\perp^j\) determine the change \(\ii g[\Delta_{1,\kappa\lambda}^j,\Delta_{2,\kappa\lambda}^j]\) in the discontinuity of \(F^{+-}\) across either sheet.

\subsection{Currents and regional limits}\label{app:cornerlimits}

We evaluate the nonlinear terms in Gauss's law at finite sheet widths. The product of a delta function and a discontinuous potential is ambiguous~\cite{JKMW}, and longitudinal ordering can matter even at zero thickness~\cite{FukushimaMV}. Finite widths have been used for a single nucleus~\cite{CFKL} and at first contact~\cite{BMT,CCM}. At a later crossing the incident regions can already contain Glasma fields.

We fix \(N\), the sheet positions and the partial Wilson lines of Sec.~\ref{sec:leading}. For \(N\ge2\) we isolate the crossing by taking \(2w_1<\delta^-\) and \(2w_2<\delta^+\). We let both widths vanish at arbitrary relative rates. At finite widths we impose covariant conservation of each smooth sheet current separately, as in Sec.~\ref{sec:crossframes}.

For sheet \(\kappa\) of nucleus~1 we choose \(A^-=0\) throughout the layer \(|\xi^-|\le w_1\). At fixed \(\xi^+,\ctr\) we prescribe
\begin{equation}
 \int_{-w_1}^{w_1}\!\dd\xi^-\,\varphi(\xi^-)J^+_{1,\kappa}
 \ \longrightarrow\ \varphi(0)\rho_{1,\kappa}
 \label{eq:weakcurrent}
\end{equation}
for every smooth test function of compact support. For sheet \(\lambda\) of nucleus~2 we choose \(A^+=0\) throughout its layer, interchange \(+\) and \(-\) and replace \(1,\kappa\) by \(2,\lambda\).

As in Sec.~\ref{sec:crossframes}, we assume that the three incident corner limits of \(A_\perp^i\) and \(F^{+-}\) in the local \(A^-=0\) gauge agree with the adjoining regional limits in the gauge used for matching. We also identify the fourth corner limit, determined by the Yang--Mills equations, with the regular limit from the outgoing region. It suffices that the fields converge at fixed interior points in the same local gauge and have uniformly bounded longitudinal derivatives outside the layers up to their edges. Integration along two coordinate segments then bounds the field difference between a moving corner and a nearby interior point by a constant times their separation. We first let the widths vanish and then let the interior point approach the crossing. Bounds inside the overlap alone do not suffice.

\subsection{Bounds at and away from crossings}\label{app:crossbounds}

In the \(A^-=0\) gauge on the overlap we use the bounds of Sec.~\ref{sec:crossframes}, including the total variation bound
\begin{equation}
 \sup_{|\xi^+|\le w_2}\int_{-w_1}^{w_1}\!\dd\xi^-\,
 \|\partial_-A^i(\xi^-,\xi^+)\|\le V_i
 \label{eq:thintv}
\end{equation}
for each \(i\). We use the operator norm and denote its supremum by \(\|\cdot\|_\infty\). All bounds are uniform in both widths on a compact transverse neighborhood.

To apply Gauss's law at fixed \(\xi^-\), we transform from \(A^-=0\) to \(A'{}^+=0\) in the overlap using \(u\). We impose the corresponding bounds with the two directions interchanged, including Eq.~\eqref{eq:thintv} across sheet \(\lambda\). The \hyperref[gauge:action]{transformation law} of Sec.~\ref{sec:crossinggauges} gives \(\partial_-u=-\ii g\,uA^+\). We set \(u(0,\xi^+,\ctr)=\mathbf1\). Transverse differentiation and unitarity give
\begin{equation}
 \partial_-\big[(\partial^i u)u^\dagger\big]
 =-\ii g\,u(\partial^i A^+)u^\dagger .
 \label{eq:uderivative}
\end{equation}
Since \(\partial^i A^+=[D^i,A^+]+\ii g[A^i,A^+]\) is bounded, integrating both equations from \(\xi^-=0\) gives \(u-\mathbf1,\partial^i u=\ord(w_1)\) uniformly. The derivative term in the transformation of \(A_\perp^i\) therefore vanishes in the limit, so \(F^{+-}\) and \(A_\perp^i\) have the same corner limits in both gauges.

On each compact sheet segment away from crossings, including beyond last contact, we separately assume uniform bounds on \(F^{+-}\), \([D^i,F^{+-}]\) and \([D^j,F^{ji}]\) across the layer as the widths vanish. For sheet \(\lambda\) in \(A^-=0\), we assume that \(A^+\) and \(F^{i+}\) at each edge approach the adjoining regional limits. For sheet \(\kappa\) in \(A^+=0\), we assume the same for \(A^-\) and \(F^{i-}\). As shown in Sec.~\ref{sec:between}, integrating Eq.~\eqref{eq:transversepair} across each layer under these assumptions gives continuity of the regular \(F^{i+}\) across sheet \(\lambda\) in \(A^-=0\) and of the regular \(F^{i-}\) across sheet \(\kappa\) in \(A^+=0\). Equation~\eqref{eq:rays} expresses these relations in the regional FS gauges.

\subsection{The commutator in Gauss's law}\label{app:flux}

In the overlap gauge \(A^-=0\), \(F^{j+}\) can grow as \(w_1\) decreases, but the first line of Eq.~\eqref{eq:transversepair} bounds \(\|\partial_+F^{j+}\|\) by a width-independent constant \(b_F\). Thus \(\Delta_{\xi^+}F^{j+}=\ord(w_2)\) between the lower and upper edges of Fig.~\ref{fig:layeroverlap}(c). Applying \(\Delta_{\xi^+}\) to \(\partial_-A^j=[D^j,A^+]-F^{j+}\) and using the bound on \([D^j,A^+]\) gives a width-independent bound \(b_A\) on \(\|\partial_-\Delta_{\xi^+}A^j\|\). Integrating the two derivative bounds in \(\xi^+\) and \(\xi^-\), respectively, gives
\begin{align}
 \|\Delta_{\xi^+}F^{j+}\|_\infty&\le 2w_2 b_F,\label{eq:thinpulse}\\
 \|\Delta_{\xi^+}A^j(\xi^-)-\Delta_{\xi^+}A^j(-w_1)\|
 &\le 2w_1 b_A .\label{eq:thinshift}
\end{align}
In the \hyperref[eq:thinflux]{commutator identity} of Sec.~\ref{sec:crossframes}, \(\Delta_{\xi^+}F^{j+}\) enters a commutator with the bounded upper-edge potential \(A^j(\xi^-,w_2)\). By Eq.~\eqref{eq:thinpulse} this term is \(\ord(w_2)\), so its integral over \(-w_1\le\xi^-\le w_1\) is \(\ord(w_1w_2)\). The integral of \(-\partial^j\Delta_{\xi^+}F^{j+}\) has the same order after integration by parts against a smooth transverse test function of compact support.

The term containing \(\Delta_{\xi^+}A^j\) involves \(F^{j+}\) on the lower edge. For each \(j\), \(F^{j+}=[D^j,A^+]-\partial_-A^j\) and Eq.~\eqref{eq:thintv} give
\[
 \int_{-w_1}^{w_1}\!\dd\xi^-\,\|F^{j+}\|
 \le V_j+2w_1\|[D^j,A^+]\|_\infty .
\]
We integrate this term in \(\xi^-\) against \(\varphi\) as in Eq.~\eqref{eq:weakcurrent}. By Eq.~\eqref{eq:thinshift} and the incident corner limits, \(\varphi\Delta_{\xi^+}A^j\) tends to \(\varphi(0)\Delta_{2,\kappa\lambda}^j\) uniformly in \(\xi^-\) at fixed \(\ctr\). Replacing this factor by its limit changes the integrated commutator by at most twice the uniform error times the integral above. The lower-edge integral of \(F^{j+}\) tends to \(-\Delta_{1,\kappa\lambda}^j\). For \(\varphi=1\) near zero, summing over \(j\) then gives the commutator in Eq.~\eqref{eq:electric}. The uniform bounds on the support of the transverse test function allow us to take this limit under the transverse integral. Equation~\eqref{eq:electric} holds in the sense of distributions in \(\ctr\) and pointwise for continuous regional limits. The estimates need not be uniform in \(N\).

\section{Compatibility of the regional gauges}\label{app:frames}

We first give a sufficient condition for the two paths across a single crossing in Fig.~\ref{fig:fspaths}(c) to give the same gauge transformation as the sheet widths vanish. We then estimate the transformations between crossings and show why summing along sheet~\(N\) of either nucleus gives gauge-equivalent fields at last contact even when the Wilson lines along the two finite paths differ.

\subsection{Two paths across one crossing}\label{app:paths}

To obtain a sufficient condition for Eq.~\eqref{eq:vertexpaths}, we compare the Wilson lines along the two paths from the lower left to the upper right corner of the overlap in Fig.~\ref{fig:layeroverlap}(a). At each \(\ctr\) we fix the regional color bases without using \(H\) or \(K\), so the construction does not assume Eq.~\eqref{eq:vertexpaths}. For all widths we start with the same basis ahead of both nuclei. We parallel transport this basis first along increasing \(x^-\) ahead of nucleus~2 and then along increasing \(x^+\) to \(Q_{\kappa\lambda}=(x_\kappa^-+w_1,x_\lambda^++w_2)\). Continuing along straight lines from this corner fixes the FS gauge with origin \(Q_{\kappa\lambda}\), which approaches \(P_{\kappa\lambda}\) as the widths vanish. We use this prescription in each region and the same basis for both edges meeting at each corner.

In the overlap gauge \(A^-=0\) the two vertical Wilson lines are \(\mathbf1\). Let \(W_{\rm t}(s)\) and \(W_{\rm b}(s)\) run from \(\xi^-=-w_1\) to \(s\) along the top and bottom edges. With the path ordering of Eq.~\eqref{eq:partialwilson}, differentiating \(W_{\rm b}^\dagger(s)W_{\rm t}(s)\) with respect to \(s\) inserts \(\ii g[A^+(s,w_2)-A^+(s,-w_2)]\) between the factors. Using unitarity and \(\partial_+A^+=-F^{+-}\), we integrate over \(s\) to obtain
\[
 \|W_{\rm t}(w_1)-W_{\rm b}(w_1)\|\le 4|g|w_1w_2\|F^{+-}\|_\infty .
\]

A Wilson line transforms as \(W'=\Omega_{\rm end}W\Omega_{\rm start}^\dagger\)~\cite{BoussarieMT}. In the regional bases the intermediate rotations cancel on each path, and the common endpoint rotations preserve the bound. The paths that fix the bases at the two ends of the right edge coincide up to its lower corner. Continuing along this edge fixes the basis at the upper corner, so the Wilson line along the edge in these bases is \(\mathbf1\). In the thin-sheet limit this implements the residual gauge choice \(\Omega^f_{\kappa\lambda}(0,\ctr)=\mathbf1\) of Sec.~\ref{sec:crossinggauges}. We assume that in these bases the bottom, left and top Wilson lines converge to the differentiable maps \(H,K,\Omega^h(0)\), respectively. The overlap bounds alone do not imply these identifications. In the limit the two paths give \(H\) along the bottom and right edges and \(\Omega^h(0)K\) along the left and top edges. As the bound vanishes with the overlap area, \(H=\Omega^h(0)K\) at each \(\ctr\) [Fig.~\ref{fig:fspaths}(c)]. We may differentiate this identity after taking the limit.

\subsection{Wilson lines between crossings}\label{app:segments}

After taking the thin-sheet limit, we evaluate the Wilson lines \(W_f,W_h\) from \(P_{\kappa\lambda}\) along the outgoing horizontal and vertical segments in the incident gauges of Eqs.~\eqref{eq:sheetf} and~\eqref{eq:sheeth}, respectively. In \(\mathrm{FS}_{\kappa\lambda}\), \(A^+=0\) on the horizontal segment and \(A^-=0\) on the vertical segment, so \(W'=\mathbf1\) on each. Applying the endpoint law of Appendix~\ref{app:paths} with the initial matrices of Sec.~\ref{sec:crossinggauges} gives
\begin{equation}
 \Omega^f_{\kappa\lambda}=W_f^{-1},\qquad
 \Omega^h_{\kappa\lambda}=\Omega_{\kappa\lambda} W_h^{-1}.
 \label{eq:wilsonproduct}
\end{equation}

We now apply Eq.~\eqref{eq:wilsonproduct} to the segments ending at an interior crossing \(P_{\kappa\lambda}\) [Fig.~\ref{fig:fspaths}(a)]. The endpoint transformations are \(H\) on the vertical segment from \(P_{\kappa,\lambda-1}\) and \(K\) on the horizontal segment from \(P_{\kappa-1,\lambda}\). For both incident potentials we measure \(\xi^\pm\) from \(P_{\kappa-1,\lambda-1}\). When we scale the gaps by \(\zeta\) (Sec.~\ref{sec:lastcrossing}), the segments have length \(\ord(\zeta)\). Under the bounds of Appendix~\ref{app:profiles}, the incident \(A^\pm=\pm\xi^\pm A\) and their transverse derivatives are also \(\ord(\zeta)\). Integrating the Wilson line equation and Eq.~\eqref{eq:uderivative} for \(u=W^{-1}\), with the directions interchanged for \(W_h\), gives \(W-\mathbf1,\partial^i W=\ord(\zeta^2)\). Thus \(K=\mathbf1+\ord(\zeta^2)\) and \(H=\Omega_{\kappa,\lambda-1}+\ord(\zeta^2)\), with transverse derivatives of both remainders also of order \(\zeta^2\). Iterating \(\Omega_{\kappa\lambda}=HK^{-1}\) from \(\Omega_{\kappa1}=\mathbf1\) at fixed \(N\) gives \(\Omega_{\kappa\lambda}-\mathbf1,\partial^i\Omega_{\kappa\lambda}=\ord(\zeta^2)\).

At \(P_{22}\), the \(n=0\) terms in Eq.~\eqref{eq:gaugerec} give opposite leading corrections \(+\ii g\,\delta^-\delta^+ A_{11}(P_{11})\) to \(H_{22}\) and \(-\ii g\,\delta^-\delta^+ A_{11}(P_{11})\) to \(K_{22}\). Inverting \(K_{22}\) reverses the second sign, so the corrections add in \(H_{22}K_{22}^{-1}\). Using \(F^{+-}_{11}(P_{11})=-2A_{11}(P_{11})\) from the limit of Eq.~\eqref{eq:fsvertexfield} at \(P_{11}\) and the power counting of Appendix~\ref{app:counting}, we find the formal expansion
\[
 \Omega_{22}=\mathbf1-\ii g\,\delta^-\delta^+ F^{+-}_{11}(P_{11})
 +\ord((\delta^-\delta^+)^2).
\]

\subsection{Gauge equivalence of the fields obtained from the two sums}\label{app:rowsum}

In Sec.~\ref{sec:finitesum} we sum along sheet~\(N\) of nucleus~1 and match at interior crossings in \(\mathrm{FS}_{\kappa,\lambda-1}\). Here we sum along sheet~\(N\) of nucleus~2. We use an overbar for quantities in this horizontal sum and keep the FS origins and exterior gauges of Sec.~\ref{sec:stack}. We choose \(\overline\Omega^h_{\kappa\lambda}(0)=\mathbf1\) at every crossing and match in the barred FS gauge of \((\kappa-1,\lambda)\) at interior crossings. The horizontal counterpart of Eq.~\eqref{sum:column} starts at \(P_{1\lambda}\) and sums over successive sheets of nucleus~1. By Eq.~\eqref{eq:edgeevolve}, we replace \(h^i\) in Eq.~\eqref{eq:columnintegrals} by \(\overline f^i\) and integrate in \(\xi^-\) from \(0\) to \(\delta^-\) in the barred gauge. Only the \(F^{+-}\) integral changes sign. The discontinuity is the matched field minus the incident limit from \((\kappa-1,\lambda)\). The commutator retains the order in Eq.~\eqref{eq:electric}.

Let \(G_{\kappa\lambda}(\ctr)\) map the barred gauge to the gauge used for the vertical sum in Sec.~\ref{sec:finitesum}. Set \(G_{1\lambda}=\mathbf1\) and \(G_{\kappa\lambda}=\Omega_{\kappa\lambda}G_{\kappa-1,\lambda}\) for \(\kappa>1\). These transformations depend only on \(\ctr\) and preserve the FS condition. A gauge transformation \(\Omega\) from region \(R\) to \(S\) becomes \(\overline\Omega=G_S^{-1}\Omega G_R\). This gives \(\overline\Omega^h(0)=\mathbf1\), and the intermediate \(G\)'s cancel along either route in Eq.~\eqref{eq:vertexpaths}. In the respective outgoing gauges, the same \(G_{\kappa\lambda}\) maps each barred incident limit to its unbarred counterpart. The transverse derivative term in \(\mathcal T_{G_{\kappa\lambda}}\) cancels in each potential difference in Eq.~\eqref{eq:incidentdiff} and enters the matched potential once by Eq.~\eqref{eq:mk}. For \(X=A_\perp^i,F^{+-}\) we obtain at \(P_{NN}\)
\begin{equation}
 X_{NN}=\mathcal T_{G_{NN}}[\overline X_{NN}],\qquad
 G_{NN}=\Omega_{NN}\cdots\Omega_{2N}.
 \label{eq:rowfields}
\end{equation}
For \(N=2\), \(G_{22}=\Omega_{22}=H_{22}K_{22}^{-1}\) maps \(\mathrm{FS}_{12}\) to \(\mathrm{FS}_{21}\) at \(P_{22}\) [Fig.~\ref{fig:boundarygauges}(b)].

We compare two Wilson lines from \(P_{11}\) to \(P_{NN}\) in a common gauge with bounded potentials and the same color basis at \(P_{11}\) as in both sums. In Fig.~\ref{fig:crossingorder}, \(W_{\rm vert}\) follows the bottom and right sides and \(W_{\rm horiz}\) the left and top sides. In each convention the FS condition and the initial matrices give a unit Wilson line along its own path. The endpoint transformations are therefore \(W_{\rm vert}^\dagger\) and \(W_{\rm horiz}^\dagger\), so \(G_{NN}=W_{\rm vert}^\dagger W_{\rm horiz}\). The two sums give the same gauge-invariant observables at each \(\ctr\) even when this Wilson loop is nontrivial.

\section{The KMW limit, finite-spacing corrections and the energy--momentum tensor at last contact}\label{app:gaps}

\subsection{Recovery of the KMW boundary conditions}\label{app:profiles}

After taking the thin-sheet limit, we scale both spacings by \(\zeta\) at fixed \(N>1\), sheet ordering, partial Wilson lines and \(\ctr\) (Sec.~\ref{sec:lastcrossing}). In each local FS gauge with the residual choice of Sec.~\ref{sec:crossinggauges}, we assume uniform bounds on \(X,\partial_\pm X,A,\partial^i A\) for \(X=A_\perp^i,F^{+-}\) throughout \(0\le x^\pm\le\zeta L^\pm\), including the regular one-sided limits at edges and vertices.

The bounds on \(\partial_\pm X\) limit the change in \(X\) over one gap to \(\ord(\zeta)\). The gauge transformations change the incident limits by \(\ord(\zeta^2)\) (Appendix~\ref{app:segments}). By Eq.~\eqref{eq:trans}, the discontinuity in \(A_\perp^i\) across each sheet approaches its value at that sheet's first crossing [Eq.~\eqref{eq:outer}].

We sum Eq.~\eqref{eq:electric} over all \(N^2\) crossings. Each region \((\kappa,\lambda)\) with \(1\le\kappa,\lambda<N\) contributes four corner values of \(F^{+-}\), two with each sign. A Glasma region with only one index equal to \(N\) contributes two values with opposite signs. Within each region the values differ by at most \(\ord(\zeta)\), so these contributions cancel as \(\zeta\to0\) at fixed \(N\). Since the exterior \(F^{+-}\) vanishes, \(F_{NN}^{+-}(P_{NN})\) is the sum of one commutator per sheet pair in this limit. The increments for each nucleus sum to its full transverse potential. Adding the two potentials gives the first line of Eq.~\eqref{eq:kmwlimit}. Bilinearity of the commutator gives the second.

To bound the profiles on fixed intervals beyond the shrinking overlap, we measure \(\xi^\pm=x^\pm-\zeta L^\pm\) from last contact. For fixed \(L_{\rm out}>0\) we assume that the norms of \([D^i,F^{+-}]\) and \([D^j,F^{ji}]\) are bounded by \(C_{\rm out}\) independently of \(\zeta\) in both strips
\[
\begin{aligned}
 0<\xi^-\le L_{\rm out},\qquad &0<x^+<\zeta L^+,\\
 0<\xi^+\le L_{\rm out},\qquad &0<x^-<\zeta L^- ,
\end{aligned}
\]
including regular one-sided limits. In the first strip we integrate the first line of Eq.~\eqref{eq:transversepair} in \(x^+\) at fixed \(\xi^->0\), starting with \(F^{i+}=0\) in the \(A^+=0\) gauge of \((N,0)\). In the second strip we integrate the second line in \(x^-\) at fixed \(\xi^+>0\), starting with \(F^{i-}=0\) in the \(A^-=0\) gauge of \((0,N)\). Parallel transport within each region and the gauge rotations at intervening sheets [Eq.~\eqref{eq:rays}] preserve the norm. Including \(P_{NN}\) by continuity gives
\[
\begin{aligned}
 \sup_{0\le\xi^-\le L_{\rm out}}\|f_{NN}^i(\xi^-)\|&\le \zeta L^+ C_{\rm out},\\
 \sup_{0\le\xi^+\le L_{\rm out}}\|h_{NN}^i(\xi^+)\|&\le \zeta L^- C_{\rm out}.
\end{aligned}
\]
These estimates control neither the transverse divergences in Eq.~\eqref{eq:edgeevolve} nor convergence at positive proper time.

\subsection{Counting powers of the spacings}\label{app:counting}

\begingroup\hyphenpenalty=5000 \looseness=1 We verify by induction that the recursion preserves the equality \(r+p=s+q\) required by longitudinal boost covariance in Sec.~\ref{sec:gapaccuracy}. For each monomial, \(r+p\) is the total power of \(\delta^-\) and \(\xi^-\), and \(s+q\) is the total power of \(\delta^+\) and \(\xi^+\). Both totals vanish for the incident pure gauges. Suppose \(r+p=s+q\) for every term in the incident potentials \(A_\perp^i\) and \(A\). Products, transverse derivatives and substitutions of spacings for the corresponding displacements preserve this equality.\par\endgroup

In Eqs.~\eqref{eq:sheetf} and~\eqref{eq:sheeth}, each integration supplies \(\delta^+\dd\xi^-\) or \(\delta^-\dd\xi^+\). The initial matrices are \(\mathbf1\) or \(HK^{-1}\), with \(H,K\) inherited from the incoming segments [Eq.~\eqref{eq:vertexpaths}]. Thus the gauge transformations, their inverses and the matching in Eq.~\eqref{eq:mk} preserve \(r+p=s+q\).

In \(F^{i+}\) [Eq.~\eqref{eq:fieldlc}], multiplication by \(\xi^+\) adds a plus power and \(\partial_-\) removes a minus power. Either operation leaves one extra plus power. Similarly \(F^{i-}\) has one extra minus power, while \(F^{+-}\) retains equal powers. Equation~\eqref{eq:profilerec} passes the extra powers to \(f^i,h^i\), respectively. Integrating \(f^i\) in \(\xi^-\) and \(h^i\) in \(\xi^+\) restores equality in Eq.~\eqref{eq:edgecoeff}.

The index shifts in Eqs.~\eqref{eq:mixedlc} and~\eqref{eq:scalarlc} add equally to both totals, and \(\partial_\eta\) leaves them unchanged. Induction from \(P_{11}\) proves the rule without assuming convergence. At joint degree \(2m\), \(p\) and \(q\) independently range from \(0\) to \(m\) and fix \(r=m-p\) and \(s=m-q\), giving \((m+1)^2\) possible index quadruples.

\subsection{Transverse fields and the energy--momentum tensor at last contact}\label{app:energyflow}

Since \(g^{\pm\pm}=F^{\pm\pm}=0\), only terms with a contracted transverse index contribute to \(T^{++}\) and \(T^{--}\). The Yang--Mills energy--momentum tensor~\cite{IMSS,CFKL} therefore gives
\begin{equation}
 T^{\pm\pm}=2\,\mathrm{Tr}(F^{i\pm}F^{i\pm}),
 \label{eq:fluxes}
\end{equation}
where we choose the same sign throughout. Away from crossings, the color rotations in Eq.~\eqref{eq:rays} leave the trace unchanged. Thus the regular \(T^{++}\) is continuous across sheet \(\lambda\) and the regular \(T^{--}\) across sheet \(\kappa\).

At \(P_{NN}\) we take the regular limit in \(\mathrm{FS}_{NN}\) from inside \((N,N)\). Adding the squares of the two \hyperref[def:transversefields]{field combinations} in Sec.~\ref{sec:kmw} cancels the mixed electric and magnetic terms. Equation~\eqref{eq:lastvertex} then gives
\[
 \begin{aligned}
 \varepsilon_\perp&=\tfrac12(T^{++}+T^{--})\\
 &=\mathrm{Tr}\!\left(f^i_{NN}(0)f^i_{NN}(0)+h^i_{NN}(0)h^i_{NN}(0)\right).
 \end{aligned}
\]
Thus \(T^{00}+T^{zz}=2\varepsilon_\perp=\ord(\zeta^2)\) under the bounds of Appendix~\ref{app:profiles}. For nonzero limiting energy density, the pressure anisotropy in Eq.~\eqref{eq:pressure} differs from \(2\) by \(\ord(\zeta^2)\). If \(F^{ij}\) is also uniformly bounded at last contact, \(T^{0i}=\ord(\zeta)\) since each term contains one transverse and one longitudinal field~\cite{ChenFlow,CFKL}.

\end{document}